\documentclass[trackchanges]{aastex701}

\usepackage{starfont}
\usepackage{xspace}

\DeclareSymbolFont{UPM}{U}{eur}{m}{n}
\DeclareMathSymbol{\umu}{0}{UPM}{"16}
\newcommand\micro{$\umu$}
\newcommand\microns{\micro m\xspace}

\def\subsun{\mbox{$_{\normalsize\odot}$}}
\newcommand{\POSEIDON}{\texttt{POSEIDON}\xspace}
\usepackage{amsmath,amssymb,amstext}
\usepackage{xcolor, colortbl, booktabs}

\usepackage{caption}
\usepackage{subcaption}

\defcitealias{Lustig-YaegerFu2023}{Lustig-Yaeger \& Fu et al.}
\defcitealias{Moran2023}{Moran \& Stevenson et al.}
\defcitealias{MayMacDonald2023}{May \& MacDonald et al.}
\newcommand{\APL}{Johns Hopkins APL, 11100 Johns Hopkins Rd, Laurel, MD 20723, USA}

\definecolor{xkcdbrightblue}{RGB}{43, 103, 252}

\begin{document}

\title{Atmospheric Characterization of TRAPPIST-1 h and its Active Host Star with JWST/NIRSpec-PRISM}

\shorttitle{Atmospheric Constraints for TRAPPIST-1 h}
\shortauthors{Peacock \& Rustamkulov}

\author[0000-0002-1046-025X]{Sarah Peacock} 
\altaffiliation{These authors contributed equally}
\affiliation{University of Maryland, Baltimore County, MD 21250, USA} 
\affiliation{NASA Goddard Space Flight Center, Greenbelt, MD 20771, USA}
\email{sarah.r.peacock@nasa.gov}

\author[0000-0003-4408-0463]{Zafar Rustamkulov}
\altaffiliation{These authors contributed equally}
\affiliation{IPAC/Caltech, Pasadena, CA}
\affiliation{Department of Earth and Planetary Sciences, Johns Hopkins University, Baltimore, MD, USA}
\email{zafar@caltech.edu}

\author[0000-0002-6721-3284]{Sarah E. Moran}
\altaffiliation{NHFP Sagan Fellow}
\affiliation{Space Telescope Science Institute, 3700 San Martin Drive, Baltimore, MD 21218, USA}
\email{samoran@stsci.edu}

\author[0000-0001-7393-2368]{Kristin S. Sotzen}
\affiliation{\APL}
\email{Kristin.Sotzen@jhuapl.edu}
 
\author[0000-0003-4816-3469]{Ryan J. MacDonald}
\affiliation{School of Physics and Astronomy, University of St Andrews, North Haugh, St Andrews, KY16 9SS, UK}
\email{ryanjmac@umich.edu}

\author[0000-0002-0746-1980]{Jacob Lustig-Yaeger}
\affiliation{\APL}
\email{jacob.lustig-yaeger@jhuapl.edu}

\author[0000-0003-4157-832X]{Munazza K. Alam}
\affiliation{Space Telescope Science Institute, 3700 San Martin Drive, Baltimore, MD 21218, USA}
\email{malam@stsci.edu}

\author[0000-0002-9030-0132]{Katherine A. Bennett}
\affiliation{Department of Earth and Planetary Sciences, Johns Hopkins University, Baltimore, MD, USA}
\email{kbenne50@jhu.edu}

\author[0000-0002-4207-6615]{James Kirk}
\affiliation{Department of Physics, Imperial College London, Prince Consort Road, SW7 2AZ, London, United Kingdom}
\email{j.kirk22@imperial.ac.uk}

\author[0000-0002-9032-8530]{Junellie Perez}
\affiliation{Department of Earth and Planetary Sciences, Johns Hopkins University, Baltimore, MD, USA}
\email{jgonza70@jhu.edu}

\author[0000-0001-6050-7645]{David K. Sing}
\affil{Department of Earth \& Planetary Sciences, Johns Hopkins University, Baltimore, MD, USA}
\affil{William H.\ Miller III Department of Physics \& Astronomy, Johns Hopkins University, 3400 N Charles St, Baltimore, MD, USA}
\email{dsing@jhu.edu}

\author[0000-0002-7352-7941]{Kevin B. Stevenson}
\email{Kevin.Stevenson@jhuapl.edu}
\affiliation{\APL}

\author[0000-0003-3305-6281]{Jeff A. Valenti}
\affiliation{Space Telescope Science Institute, 3700 San Martin Drive, Baltimore, MD 21218, USA}
\email{valenti@stsci.edu}

\author[0000-0002-2739-1465]{E. M. May}
\email{erin.may@jhuapl.edu}
\affiliation{\APL}

\begin{abstract}

We present ultra-precise JWST/NIRSpec-PRISM transit spectroscopy of the terrestrial exoplanets TRAPPIST-1 b and h, together with a comprehensive characterization of their variable ultracool dwarf host star. Two transits of TRAPPIST-1 h, separated by 150 days, yield markedly different transmission spectra. The second visit included a bright flare with a possible post-flare quasi-periodic pulsation and a simultaneous transit of planet b. Joint spectral–light-curve modeling of both visits constrains the planetary transits, stellar limb darkening, flare emission, and instrumental systematics. For TRAPPIST-1 h, both forward models and atmospheric retrievals favor a flat spectrum as the best-fitting scenario. We rule out clear-sky low–mean-molecular-weight atmospheres up to $\sim$1000$\times$ solar metallicity and place upper limits on allowable surface pressures for a range of compositions; however, neither approach can conclusively exclude a ${\rm N_2}$/${\rm CH_4}$-rich Titan-like atmosphere. Correcting the Visit 2 stellar signal using planet b’s simultaneous transit produces negligible changes to the inferred atmospheric constraints. The stellar analysis incorporates the flare properties, the Visit 1 contamination spectrum, wavelength-dependent limb darkening, and the evolution of chromospheric activity indicators over a full rotation. The flare is typical for TRAPPIST-1, with a temperature of $\sim$6100 K and a bolometric energy of $\sim10^{32}$ erg. We compute new PHOENIX models to analyze multiple stellar parameters that influence the shape of the near-infrared spectrum. Further investigation is required to determine whether a discrepancy in modeling the 1.5--2 $\mu$m region arises primarily from limitations in atmospheric structure, opacities, or surface inhomogeneity treatments.

\end{abstract}

\keywords{}

\section{Introduction} \label{sec:intro}

The enigmatic planetary system TRAPPIST-1 hosts 7 terrestrial exoplanets uniquely amenable to atmospheric spectroscopy due to their relatively deep $\sim1\%$ transit depths \citep{Gillon2016, Gillon2017, Luger2017, Agol2021}. The planets are diverse, with equilibrium temperatures spanning 400 to 170 K, and radii from 0.76 to 1.1 $R_\oplus$. While no atmospheres have yet been detected in the system, even high mean molecular weight Earth-like atmospheres would have $\sim$50 ppm signatures, which is just within the capabilities of transmission spectroscopy with \textit{JWST} \citep{Morley2017, deWit2018, LustigYaeger2019}. The parent star is a nearby small, 0.12 $R_\odot$, fully convective 2550 K ultracool red dwarf \citep{VanGrootel2018} with frequent flaring and magnetic activity variations that threaten both the stability and detectability of terrestrial atmospheres. 

Cool M dwarfs like TRAPPIST-1 remain magnetically active for extraordinarily long periods, with saturated levels of high-energy emission persisting for up to several gigayears of their lifetimes \citep[][]{pass2025receding}. During this phase, they evolve from ultra-rapid rotation (periods of a few hours to a day) to rotation periods of tens-to-hundreds of days as they slowly spin down under magnetic breaking \citep{Engle2024, pass2025receding}. Because late M dwarfs retain rapid rotation and strong magnetic dynamos for so long, their high-energy output remains elevated well into their early evolution. Meanwhile, the inner edge of the habitable zone (HZ) around a fully convective dwarf moves inward from $\approx$0.2 to $\approx$0.02 AU over this same $\sim$1 Gyr interval. As a result, assuming negligible orbital migration, even the outermost planet h (0.06 AU) would have spent the first $\sim$30 Myr of its life interior to the HZ inner edge \citep{Luger2015}, exposed to intense and persistent high-energy radiation. This paints a pessimistic picture for the retention of a primordial atmosphere and places strong constraints on the survival of any secondary atmosphere, particularly given that the planet today still receives hundreds to thousands of times Earth's X-ray and EUV flux budget \citep[e.g.,][]{Peacock2019, VanLooveren2024}. 

TRAPPIST-1 exhibits a 3.3 day rotation rate and frequent flaring activity despite its old age inferred from kinematics (7.6 $\pm$ 2.2 Gyr, \citealt{Burgasser2017}). Various studies across a wide wavelength range have monitored TRAPPIST-1 to characterize its flare activity. \citet{Vida2017} analyzed 42 flare events in optical Kepler/K2 light curves, and found that typical flare energies ranged between 10$^{30}$-10$^{33}$ erg, consistent with the high-energy flaring behavior seen in both the most powerful solar flares and in other active M-dwarf stars, such as AD Leo \citep[e.g.,][]{Hawley1991, Hawley2003} and Proxima Centauri \citep{Howard2018}. They also characterized 12\% of these events as complex, multi-peaked eruptions. Analysis of additional K2 and Evryscope observations have placed constraints on the flare frequencies for TRAPPIST-1: flares with energies above 10$^{29}$ ergs occur every 1--2 days, and a superflare with energies above 10$^{33}$ ergs happens 4--6 times per year \citep{Paudel2018,Paudel2019,Glazier2020}. The temperatures of these flares have been found to be cooler than typically assumed for white light M-dwarf flares, which are typically described by 9000--10000 K blackbody curves \citep{Hawley1992}. Using the MuSCATI and MuSCAT2 instruments and the NIRSpec and NIRISS instruments on \textit{JWST}, \citet{Maas2022} and \citet{Howard2023} each found TRAPPIST-1 flares to have effective blackbody temperatures between 2900--8000 K. 

The host star's variability makes it challenging to combine or stack multiple transit observations of the same planet. Spatially varying thermal and compositional inhomogeneities on the stellar disk contaminate the planet's transmission spectrum via the ``transit light source effect" (TLS) \citep[e.g.,][]{Pont2013,Oshagh2014,Llama2015,McCullough2014,Rackham2018,Rackham2023}. The TLS effect can mimic, obscure, or confuse atmospheric signals, depending on the prevalence and location of hot and cold regions at the time of transit. In TRAPPIST-1, the relatively low temperature of the photosphere allows for the formation of molecular water, which is a dominant feature in the star's spectrum. The star's optical flux varies by $\sim1\%$ on timescales of minutes, hours, and days due to short-lived flares and thermal features such as evolving cool (``spots") and hot (``faculae") regions that move with the star's 3.3-day rotation period \citep{Gillon2016, Vida2017, Morris2018}. These dynamic, unpredictable phenomena introduce confounding signals into the planetary transit light curves, often at the level of hundreds of ppm, while simultaneously exposing the planets to ultraviolet and X-ray fluxes thousands of times more intense than at Earth \citep{Bourrier2017, Wheatley2017,Peacock2019}. Combined with the planets' tidally-locked nature and resulting extreme day-night temperature contrasts, these effects likely limit atmospheric survival, though predictions vary across models, particularly for the outer planets \citep[e.g.][]{Bourrier2017, Dong2018, Turbet2018, Turbet2020, Gialluca2024, VanLooveren2024, Ji2025}. 


Exploration of rocky planet atmospheres requires bona fide atmosphere detections. Such positive atmosphere detections remain elusive for temperate worlds (or even those that are simply not ultra-hot ``lava worlds,'' $\rm T_{eq}<2000~K$) in the first several years of extensive searches with \textit{JWST}. No published spectra quite achieve the required sensitivity for convincing compact 1-bar atmosphere detections, and no hydrogen-dominated atmospheres have been detected on any rocky planets. Published \textit{JWST} transmission spectra of the innermost two planets for the TRAPPIST-1 system, b and c, rule out cloud-free, hydrogen-rich atmospheres, but both are contaminated by stellar inhomogeneities \citep{Lim2023, Radica2024}. Thermal emission measurements of TRAPPIST-1 b and c taken with the MIRI instrument yield dayside temperatures consistent with a thin or no atmosphere \citep{Greene2023, Zieba2023}. A MIRI observation of TRAPPIST-1 b at 12.8 $\mu$m \citep{Ducrot2024} is similarly inconclusive. A recent phase curve of TRAPPIST-1 b and c provided stronger confirmation that b is unlikely to possess a substantial atmosphere, but c is more ambiguous as it could retain a tenuous atmosphere or be airless with a more reflective surface than b \citep{Gillon2025}. Meanwhile, a recent NIRISS SOSS spectrum of planet c rules out $>$1 bar atmosphere models with tentative 2-$\sigma$ significance \citep{Radica2025}, and of planet f rules out cloud-free, H$_2$ and He-dominated atmospheres with surface pressures greater than 3 mbar, but cannot rule out the presence of a $>$1 bar N$_2$-dominated atmosphere \citep{Lim2026}.

Atmospheric reconnaissance has also begun for the temperate TRAPPIST-1 planets with JWST/NIRSpec PRISM transmission spectroscopy now extending these searches to TRAPPIST-1 d and e. For TRAPPIST-1 d, \citet{Piaulet-Ghorayeb2025} found visit-dependent 500–1000 ppm stellar-contamination slopes in two 0.6–5.2 \microns transits. After correcting for the contamination, the spectrum is flat to $\pm$100–150 ppm, successfully ruling out clear $\rm H_2$-dominated atmospheres at ${>}3\sigma$ and disfavoring several cloud-free high mean-molecular-weight (MMW) compositions, while still allowing very thin or high-altitude aerosol-rich atmospheres. For TRAPPIST-1 e, four PRISM transits likewise show visit-dependent stellar contamination that current stellar models cannot reproduce. \citet{Espinoza2025} marginalized over these stellar features, but only ruled out cloudy primary $\rm H_2$-dominated atmospheres with ${\ge}80\%$ $\rm H_2$ at ${>}3\sigma$. \citet{Glidden2025} advanced the analysis to secondary atmospheres but found no decisive evidence for or against them as $\rm CO_2$-rich Venus/Mars-like scenarios are weakly disfavored, but bare-rock and $\rm N_2$-rich atmospheres with trace $\rm CO_2$/$\rm CH_4$ remain viable.

Recent \textit{JWST}/NIRSpec PRISM observations of contemporaneous transits of multiple TRAPPIST-1 planets presents a path to correcting the persistent contamination that challenges these efforts. A dedicated TRAPPIST-1 e/b campaign has commenced to use close-in-time transits of TRAPPIST-1 b to test model-independent stellar-contamination corrections for TRAPPIST-1 e, with initial observations demonstrating both its promise in clean epochs and its sensitivity to flares and analysis choices \citep{Allen2026jwst}. Recent contemporaneous transits of TRAPPIST-1 b and c reveal that their transit spectra exhibit similar levels of stellar contamination \citep{Rathcke2025}. By using TRAPPIST-1 b to correct the transit spectrum of TRAPPIST-1 c, \cite{Rathcke2025} found that stellar contamination was reduced by a factor of 2.5 at shorter wavelengths. These initial investigations imply that, in principle, the contamination spectrum of one planet may be used to correct the spectrum of the other. Analysis of the star's out-of-transit spectrum suggests that contamination persists across the spectrum, but the decontamination method may hold promise for future efforts to stack transits \citep{Rathcke2025, Espinoza2025, Glidden2025, Allen2026jwst}.

In this paper, we present transmission spectra of the outermost planet, TRAPPIST-1 h, obtained with the NIRSpec/PRISM mode, selected for its broad wavelength coverage and superior throughput. These observations are a part of the Cycle 1 \textit{JWST} General Observer (GO) Program 1981 (PIs: K. Stevenson \& J. Lustig-Yaeger), which aims to detect rocky planet atmospheres around M-dwarf stars. All targets in this program were selected to empirically search for the ``cosmic shoreline" \citep{Zahnle2017} as it extends to M-dwarf systems. The cosmic shoreline is an empirical trend between planet insolation ($I$) and escape velocity ($v_{\rm esc}$) that demarcates bodies with and without atmospheres in the Solar System. The relationship goes as $I \propto v^4_{\rm esc}$, and each target in this program was selected for its proximity to the line, while spanning a range in equilibrium temperature so as to test this Solar System hypothesis in the laboratory of compact, cool M-dwarf systems. Planets below the line are hypothesized to retain atmospheres. The results from the first four planets in our program (LHS 475 b, GJ 486 b, GJ 1132 b, and GJ 341 b) have been inconclusive as they statistically allow for very thin high mean molecular weight atmospheres as well as bare rock interpretations \citep{Lustig-YaegerFu2023, Moranstevenson2023, MayMacDonald2023, Kirk2024, Bennett2025b}. In principle, dayside thermal emission measurements are sensitive to heat redistribution to the nightside by a thick, conducting, advecting atmosphere, which cools the dayside \citep{koll2019identifying}. These atmosphere inferences require priors on the albedo and emissivity of the surface \citep{mansfield2019identifying}, which are only now starting to be measured for rock and regolith at the relevant high temperatures \citep[e.g.,][]{Paragas2025}. In practice, these secondary eclipses are comparable in depth and timescale to the systematic red noise fluctuations often seen in \textit{JWST} time series data ($\sim100$ppm/hr), making atmosphere claims difficult to validate. Several works report non-detections of thick atmospheres \citep[e.g.,][]{Zieba2023, Monaghan2025, WeinerMansfield2024, Luque2025, MeierValdes2025, Fortune2025, Xue2025, August2025, Allen2025, Wachiraphan2025}, while others claim detections using data fraught with red noise amplitudes comparable to the eclipse depths \citep[e.g.,][]{Hu2024, Teske2025}. The lack of convincing atmosphere detections with \textit{JWST} may indicate that the shoreline should be more conservative for X-ray-active M-dwarf host stars.


TRAPPIST-1 h has the lowest equilibrium temperature of all confirmed transiting terrestrial planets ($T_{\rm eq} = 172~\mathrm{K}$; \citealp{Christiansen2025, mullally2019exo}), and is also relatively small ($M_p = 0.326 \pm 0.02~M_\earth$; $R_p = 0.755 \pm 0.014~R_\earth$; escape velocity $v_{\rm esc} = 7.3~\mathrm{km~s}^{-1}$) \citep{Agol2021}. From the cosmic shoreline \citep{Zahnle2017}, TRAPPIST-1h's low irradiation suggests that it has a higher likelihood of retaining an atmosphere than most of the other, warmer planets in the system, despite it also having a low surface gravity. Previous HST/WFC3 observations only rule out an aerosol-free H/He-dominated atmosphere \citep[e.g.,][]{Gressier2021,Garcia2022}. Water and carbon dioxide gas readily freeze out at its low equilibrium temperature, perhaps indicating a priori that a Titan- or Earth-like nitrogen-dominated atmosphere would be the most likely to survive (N$_{\rm 2}$ condenses at $\approx$77 K at 1 bar).

Here, we present new \textit{JWST} observations of the TRAPPIST-1 system, focused on the outermost planet h, which serendipitously captured a stellar flare preceding a coincident transit of planet b, allowing us to characterize both planets in the context of the star's activity. The manuscript is organized as follows: in Section \ref{sec:obs} we describe the \textit{JWST}/NIRSpec/PRISM observations, reductions, and light curve extractions done using two separate pipelines. In Section \ref{sec:planets}, we describe the transmission spectra, stellar limb darkening measurements and considerations, and show our attempt to decontaminate the spectrum of planet h using the simultaneous transit of planet b. Next, in Section \ref{sec:trans_spec}, we interpret the planetary spectra using both forward models and atmospheric retrievals. Section \ref{sec:star} presents the host star characterization, including a separate analysis of the observed flare and stellar modeling to refine the host's parameters and quantify the heterogeneity of the visible disk during the observations. Conclusions are summarized in Section \ref{sec:conclusion}.

\section{JWST Observations}\label{sec:obs}
\subsection{Summary of PRISM Observations}
We observed two transits of TRAPPIST-1 h with JWST on July 14 and December 11, 2023. Each visit amassed 10,550 integrations over a 4.036-hour span with NIRSpec's PRISM mode in the Bright Object Time Series configuration (BOTS) with the SUB512 32$\times$512-pixel subarray and the 1.6"$\times$1.6" SUB1600A1 slit. Each integration is assembled from 5 groups, and is read out using the NRSRAPID readout pattern. This combination of settings culminates in an effective observing cadence of 1.377 seconds, with a duty cycle of 67$\%$. The PRISM spectra cover the wavelength range 0.6-5.3 $\mu$m with spectral resolution R ($\lambda$/$\Delta\lambda$) varying from 200 in the optical, dropping to 65 at 1.2$\mu$m, and increasing linearly to 850 at the detector's red edge. To improve the duty cycle, the integrations partially saturate in the bright 1.1-1.8 $\mu$m region, where there is an overlap between the spectral resolution minimum and the star's spectral flux maxima. The bright core of this region reaches saturation after two groups. Aside from a short-lived 200-ppm settling slope in the first 30 minutes of observation, the data are of exquisite quality, showing minimal bad pixels, systematics, and weak milli-pixel trace jitter. We reduce the data using two different pipelines as a consistency check.

\subsection{PRISM Transits}
\subsubsection{Data Reduction: \texttt{FIREFly}}\label{sec:firefly-reduction}
We begin the \texttt{FIREFly} analysis \citep{Rustamkulov2022, Rustamkulov2023, Sing2024} with the uncalibrated \texttt{uncal.fits} data files. These files are processed through the first two stages of the \texttt{jwst} reduction pipeline (Version 1.12.5, \citealp{Bushouse2022}). At this step, we perform the default linearity, saturation, superbias, and gain corrections. The context-specific calibration and reference files for the two observations correspond to CRDS pipeline context mappings 1188 and 1197, chronologically (\texttt{jwst\_1188.pmap}, \texttt{jwst\_1197.pmap}). We skip the jump step to avoid erroneously affecting a sharp flux increase from the flare in Visit 2, and mirror this for Visit 1 to maintain uniformity. Before applying the default linearity correction, we manually assign saturation flags to select pixels in the group stage data quality array in order to mitigate uneven default saturation flagging in the bright regions of the stellar spectrum. We chose regions visually by viewing the count level as a function of group number in the uncalibrated data using \texttt{ds9}. No part of the spectrum showed nonlinearity within the first three groups (Appendix \ref{sec:nonlinearity}), and the flux peaks at 1.2 and 1.6 $\mu$m only showed noticeable plateauing in the last group. In order to ensure that pixels affected by non-linearity and saturation do not affect the flux estimates derived from up-the-ramp fitting, we manually flag their quality values for saturation at the group before they surpass $\sim80\%$ of full-well (65536 counts). For Visit 1, we manually flag the 3rd group for pixels 100 $\leq$ x $\leq$ 108, the 4th group for 94 $\leq$ x $\leq$ 126, and the 5th group for 91 $\leq$ x $\leq$ 130. For Visit 2, we flag the 4th group in the pixel range 103 $\leq$ x $\leq$ 111, and the 5th group in the ranges 99 $\leq$ x $\leq$ 118 and 124 $\leq$ x $\leq$ 132. This choice mitigates linearity related distortions of the prominent jagged molecular absorption bands in the stellar spectrum, and ideally helps reduce biases to the planetary transmission spectra, though a rigorous test of this assertion was beyond the scope of this analysis. Despite their differences in saturation flagging, the resulting stellar count rate spectra agree between visits to within a few percent, even in the saturated region. After the nonlinearity correction step, we perform group-level $1/f$ destriping using a PSF mask that excludes the stellar trace. The mask's width as a function of x-pixel column depends on the faint edges of the PSF wings, and ranges from $\sim$3 pixels at the extreme ends of the detector, to $\sim$10 pixels at the bright center. At each group, we subtract the median vertical count rate value in the unilluminated region from the entire pixel column. We perform ramp fitting, and save the resulting calibrated and up-the-ramp sampled integrations for spectral extraction. 

Next, we clean the integration-level images of bad pixels and cosmic rays. To identify the reliably bad pixels, we reference the time series of pixel data quality flags, treating all non-zero pixels as bad. Remaining anomalous pixels are identified by detecting their sharp prominence relative to a spatially-smoothed stack of the time series images. Cosmic rays and telegraphing pixels are identified with a twofold approach: employing \texttt{lacosmic}, and by detecting 10-$\sigma$ outliers relative to the surrounding 10-integration median image. We replace each bad pixel with the spatially and temporally smoothed local value. 

With the majority of bad pixels mitigated and cosmic rays removed, we perform $1/f$ destriping a second time, now at the integration-level. This step also naturally subtracts the background flux level, and any remaining bias current. We then measure the x- and y-shifts of the trace through time using 1-D cross-correlation of each image against the median of all images. For both visits, we find negligible, $\leq$0.01 pixel RMS jitter, with the exception of a brief 0.06-pixel shift imposed by the bright blue flare in Visit 2. For both visits, the x-shifts show structure imparted by the chromaticity of the limb-darkened transits, so they are not used for detrending the light curves. We stabilize the time series images against the shifts using a 3rd order 2-D spline interpolation of each image onto the new x/y pixel grid. This procedure conserves flux to within the digitization noise of the count levels.

\begin{figure*}[t!]
    \centering
    \includegraphics[width=1.0\linewidth]{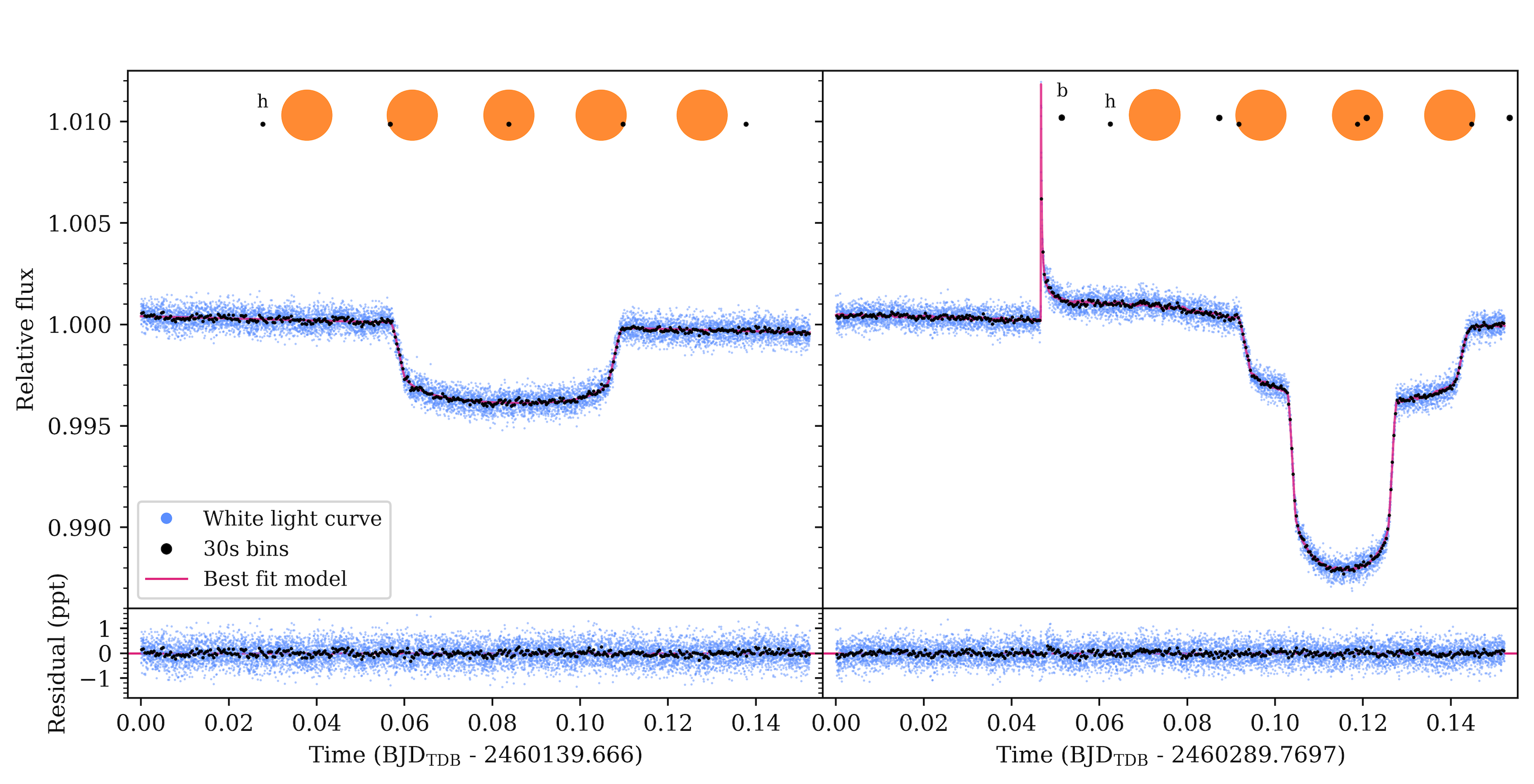}
    \caption{\texttt{FIREFLy} white light curves (\textit{top}) and residuals (\textit{bottom}) from two visits of TRAPPIST-1. Both visits yield a transit of the outermost planet, TRAPPIST-1 h. Visit 2 (\textit{right}) also captured a stellar flare preceding the simultaneous transit of planet h with the innermost planet, b. The Visit 2 light curve shows no evidence of a planet-planet transit event, owing to the planets' measurably different impact parameters.}
    \label{fig:wlc}
\end{figure*}

Next, we proceed to extract the spectrophotometry from the calibrated, cleaned, and shift-stabilized count rate images. At each wavelength-pixel, we extract the flux from a 4.3-pixel wide region surrounding the trace center at all cross-dispersion columns, corresponding to 3 times the FWHM of the trace. Intrapixel extraction is employed to collect flux from partially covered pixels, with their contribution weighted by the fraction of the pixel's area enclosed by the extraction region. This 1-D stellar spectrophotometry is stored for light curve fitting.

\subsubsection{Data Reduction: \texttt{Eureka!} } \label{sec:reduction_eureka}

We also reduced the data using $\texttt{Eureka!}$ \citep{Bell2022}. \texttt{Eureka!} is an established data reduction pipeline that provides the capability to reduce JWST time-series data from \texttt{uncal} JWST files through light curve fitting.  We adopted similar methods to those used for previous analysis efforts (\citealt{ERSFirstLook, Ahrer2023, Alderson2023, Rustamkulov2023}; \citetalias{Lustig-YaegerFu2023} \citeyear{Lustig-YaegerFu2023}; \citetalias{Moran2023} \citeyear{Moran2023}).  

We used the regular \texttt{jwst} for Stages 1 and 2 with some customizations for Stage 1. For \texttt{Eureka!}’s Stage 1, starting with the \texttt{uncal.fits} files, we performed group-level background subtraction prior to determining the flux per integration.  For each group, we masked a region within 8 pixels of the trace for pixel columns 70 -- 450 and then estimated the per-column background as the median of the remaining pixels in a column with a 3$\sigma$ outlier rejection threshold.  In Stage 1, we used a jump detection threshold of 15$\sigma$ for both visits.  We then processed the \texttt{jwst} Stage 1 {\em\_rateints.fits} output files through the regular \texttt{jwst} Stage 2 pipeline, in which we skipped the flat fielding and absolute photometric calibration steps when deriving the planet’s spectrum.  Stage 3 of \texttt{Eureka!} applies a second round of background subtraction before performing optimal spectral extraction \citep{Horne1986}.  We used a spectral aperture half-width of 2 pixels from the trace and a background half-width of 6 pixels from the trace with a background outlier threshold of 3$\sigma$ applied by column for both visits. These parameters were selected as they were the combination that produced the lowest median absolute deviation (MAD) in the white light curves.  When constructing the median frame for optimal spectral extraction, we used an outlier rejection threshold of 6$\sigma$, and we employed an outlier rejection threshold of 6$\sigma$ during spectral extraction. In Stage 4, we extracted fluxes from 47 channels spanning 0.8-5.3{\microns} for Visit 1 and 30 channels over the same wavelength range for Visit 2. We decreased the number of channels for the Visit 2 analysis to preserve sufficient signal-to-noise ratio per channel for our MCMC analysis, which included several more parameters for Visit 2 than for Visit 1 (see Section \ref{subsub:eureka-wlc-slc}).  In this stage, we estimated the quadratic limb darkening coefficients using a model based on the \texttt{SPAM} method \citep{Howarth2011, Espinoza2015}, assuming a stellar metallicity of 0.04 \citep{Gillon2017}, a log(g) of 5.24 cgs, and an effective temperature of 2566 K \citep{Agol2021}.

\subsection{Light Curve Fitting}

\subsubsection{\texttt{FIREFLy} White Light Curve}\label{subsub:firefly}

For each visit, we generate white light curves by taking the unweighted sum of the spectrophotometric count levels over all wavelengths (Figure \ref{fig:wlc}). We fit the white light curves with transit models to obtain values for the relevant planet system parameters, which we later fix at the spectroscopic level. Visit 1 is well-fit by a simple transit with a linear trend, but Visit 2 shows a double transit and a flare with an oscillation in the decay phase which we identify as a potential Quasi-Periodic Pulsation (QPP) (Figure \ref{fig:fullpage_layout}, top left panel) due to the oscillation continuing through the end of the observing window. We fit the flare with a simple piece-wise impulse-decay model, and the potential QPP with a damped harmonic oscillator. The flare flux model $\phi_f(t)$ is defined by the time of the initial impulse $T_f$, the flare's linear rise-time to maximum $\tau_r$, a power-law decay term $\tau_d$, a linear decay slope $\tau_l$, and a new baseline flux level $b_f$:

\begin{equation}
\label{eq:flare}
\phi_{\mathrm{f}}(t)=
    \begin{cases}
        0 & 0< t < T_\mathrm{f}\\
        
        \phi_\mathrm{max} \frac{t - T_\mathrm{f}}{\tau_\mathrm{r}} & T_\mathrm{f} < t < T_\mathrm{f} + \tau_\mathrm{r}\\

        \phi_\mathrm{max} [\frac{t - T_\mathrm{f}}{\tau_l}(t - T_\mathrm{f})^{-\tau_d}] + b_f
        
         & t > T_\mathrm{f} + \tau_\mathrm{r}\\
        
    \end{cases}
\end{equation}

We model the periodic signal in the flare's aftermath with a damped harmonic oscillator, allowing both the period and amplitude of the wave to vary with time. The time-varying exponential components are given by

\begin{equation}
\label{eq:osc_amp}
    A(t) = A_0 e^{-\tau_A (t-T_\mathrm{f})}
\end{equation}

\begin{equation}
\label{eq:osc_per}
    P(t) = P_0 e^{-\tau_P (t-T_\mathrm{f})}
\end{equation}

where $A_0$ and $P_0$ are the initial oscillation amplitude and period, and $\tau_A$ and $\tau_P$ are their respective decay timescales. The oscillation signal is given by:

\begin{equation}
\label{eq:QPP_eq}
\phi_{\mathrm{QPP}}(t)=
    \begin{cases}
        0 & 0< t < T_\mathrm{f} \\
        
        A(t) \mathrm{sin}\bigg{(}\frac{2\pi}{P(t)}(t-T_f)\bigg{)} & t > T_\mathrm{f} \\
        
    \end{cases}
\end{equation}

We also include a simple systematic flux model to fit the linear trends and slight jitter-related variations often seen in time series observations:

\begin{equation}
\phi_{\mathrm{s}}(t) = m_l t + a_x x(t) + a_y y(t)
\end{equation}

where $m_l$ is the linear slope coefficient, $x(t)$ and $y(t)$ are the measured standard deviation-normalized x- and y- shifts of the trace position, and $a_x$ and $a_y$ are their scaling coefficients. Our linear regression tests on the out-of-transit regions of the photometry show that the data prefer only first-order jitter terms, which is sensible since the curvature of the sub-pixel response function over $\sim$0.01-pixel jitter distances is minimal \citep[e.g.,][]{Rustamkulov2022}. The x-shift vector shows distinct features during the flare and the transit of planet b due to their strong chromaticity, so we fix the term to 0 to prevent erroneous biases to the light curve fits. 

The full light curve model is described by the product of its components:

\begin{equation}
    \phi(t) = f_0 \times \Phi(t) \times \phi_f(t) \times \phi_{\mathrm{QPP}}(t) \times \phi_s(t)
\end{equation}

where $f_0$ is the average baseline count level and $\Phi(t)$ is the transit light curve model. We use Batman \citep{Kreidberg2015} to model the transit light curves with quadratic stellar limb darkening.

\subsubsection{\texttt{FIREFLy} White Light Curve Fitting}\label{subsub:wlc-fit}

In practice, transit light curve fits sample the highly non-multivariate-normal and wavelength-dependent degeneracy space between stellar limb darkening, orbital inclination, and transit depth. In the era of high precision space-based infrared transit spectrophotometry, tensions between these parameters have been alleviated to fractions of a percent due to the relative ``flatness" of the stellar limb flux at these wavelengths. The weaker limb darkening allows for better time-resolution of the relatively sharper ingress/egress contact points, which together encode an occulter's orbital inclination, semi-major axis, eccentricity, and the stellar density. Also at these wavelengths, thermal inhomogeneities traversing the stellar limb appear at lower contrast, meaning that an occulted hot or cold spot on the limb would have a weaker influence on the inferred transit parameters relative to optical wavelengths. In order to sample this network of complex covariances, we fit our white and subsequent spectral light curves using deep MCMC runs with wide, uninformative priors. We use the package $\texttt{lmfit}$ \citep{Newville2014} with the $\texttt{emcee}$ MCMC plugin \citep{emcee2013} with sufficient steps (1,200), burn-in (400 steps), and function calls (120k) to ensure chain convergence. For all runs, we use 100 walkers and discard the first 33\% of samples as a burn-in.

In the case of the ultracool dwarf star TRAPPIST-1, due to its molecule-rich, spectroscopically variable, spatially inhomogeneous, and magnetically active atmosphere, details of the treatment of the stellar limb with wavelength strongly affect any signals inferred as planetary. In order to mitigate such contamination, it is prudent to standardize some system parameters to enable direct intercomparisons between studies, and eventually to co-add the transit spectra to build SNR. With this in mind, we mandate consistency between our fits and the comparably precise orbital and stellar parameters listed by \cite{Agol2021}. Their usage of 447 independent transit observations to inform a full photo-dynamical model of the system makes it a robust, reliable, and self-consistent analysis of the TRAPPIST-1 system. We therefore fix the stellar bulk density to their central value of 75.05 g cm$^{-3}$ and the planet orbital periods to those listed in Table \ref{tab:wlc_fits}. This choice has the added benefit of reducing the number of free parameters in our white light curve fits, which is especially useful in the case of the overlapping double transit/pulsation in Visit 2. We re-parameterize the scaled semimajor axes $a/R_\star$ of both planets, anchored to their periods, via the stellar bulk density $\rho_\star$ and their orbital periods $P$ using the following equation, derived from Kepler's third law \citep{Seager2003}: 

\begin{equation}
    \frac{a}{R_\star} = \bigg{(}\frac{3\pi}{GP^2}\frac{1}{\rho_\star}\bigg{)}^{-\frac{1}{3}}
\end{equation}

We initially attempted fitting for $\rho_\star$ in both visits (rather than fixing it), and found excellent agreement---albeit at a lower precision---with the \cite{Agol2021} value (75.05$^{+1.02}_{1.66}$ g cm$^{-3}$) in Visit 1, and somewhat worse agreement in Visit 2, likely due to cross-talk with the flare model, the second transit, and the limb darkening coefficients. Given that the Agol value is derived from hundreds of transits of multiple planets, it is more reliable and precise. We choose to fix the stellar density to the central value of $\rho_\star$ = 75.05 g cm$^-3$ to enforce better consistency between the studies in the fitted impact parameters and limb darkening coefficients, which correlate with stellar density. 
For both planets and visits, we fit the limb darkening coefficients, impact parameters, and transit depths. Maintaining consistency with \cite{Agol2021}, we re-parameterize the quadratic limb darkening coefficients following \citet{Kipping2013}:

\begin{equation}
    q_1 = (u_1+u_2)^2 \quad q_2 = \frac{u_1}{2(u_1+u_2)}
    \label{ldc}
\end{equation}

The best-fitting white light curve fit parameters are in Table \ref{tab:wlc_fits}. The table lists each planet's transit duration and ingress/egress duration ($T, \tau$), which we calculate using Eqs. 14 and 15 of \cite{Seager2003}. The small yet 2.5-$\sigma$-significant difference in planet h's impact parameter between visits (and the related difference in ingress/egress durations) is likely a spurious outcome of minute-timescale instrumental or stellar red noise propagating through the complex covariances shared between the posteriors of stellar density, impact parameter, transit depth, limb darkening, and the overlapping planet transit, flare, and oscillation. Planet h's white-light transit depth is 3-$\sigma$ discrepant between the two visits, which we confirm at the spectroscopic level, and is not sensitive to treatment of the impact parameter. We attribute this difference to the transit light source effect (TLS) imprinting two different instances of inhomogeneities on the stellar photosphere (which we explore at the spectroscopic level in Section \ref{subsec:TLS}). A direct occultation of the flare region by the planet may also serve to change its white-light transit depth, but the likelihood of such an event is small, and the lack of sharp residual structure in-transit disfavors the scenario.

The uncertainties of our inferred parameters are propagated using the \texttt{uncertainties} package$\footnote{\texttt{Uncertainties}: a Python package for calculations with uncertainties, Eric O. LEBIGOT}$, which linearly propagates errors using auto-differentiation in a way that captures the correlations between variables. It assumes for simplicity Gaussian, multivariate-normal posteriors, which may somewhat underestimate the reported uncertainties on $T$ and $\tau$. The computed transit duration uncertainty of planet h is 6 seconds in both visits, and the central values nonetheless agree to 3.6 seconds. These quantities may be useful in the future for detailed dynamical characterization of the system via transit duration variations \citep[e.g.,][]{Agol2018}. 


The simultaneous deep transit of planet b in Visit 2 provides a second near-independent measurement of the stellar limb darkening, while sampling both a different transit chord and a different red noise timescale. This unique transit configuration enables precise determination of the stellar limb darkening by breaking the degeneracy with impact parameter and each planet's transit depth, since a single coefficient is sampled at each wavelength by both planets. Visit 1's white light curve has the advantage of being uncontaminated by any obvious confounding phenomena, and perhaps therefore yields an unbiased impact parameter measurement. The impact parameter of h appears to have a well-behaved and largely uncorrelated posterior in both visits. Therefore, rather than fix the impact parameter of both visits to a single value, we elect to preserve their respective (and 2.5-$\sigma$ discordant) values and propagate them through the spectral analysis. For each transit of planet h, we fix the impact parameter to its Visit-specific white-light curve value at the spectroscopic level to ensure self-consistency within the observation. We use wide, uninformative priors for the transit center time, transit depth, impact parameter, and limb darkening coefficients.

\begin{figure*}[p]
    
    
    \begin{subfigure}[b]{1\textwidth}
        \centering
        \includegraphics[width=\textwidth]{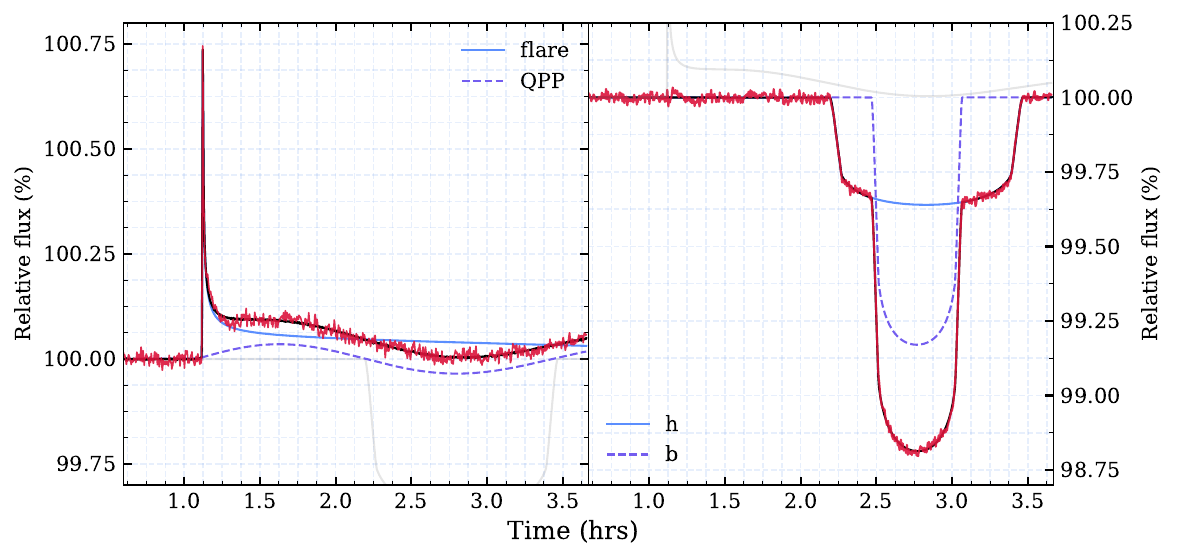}
        \caption{Separate components of the \texttt{FIREFLy} white light curve for Visit 2. \textit{Left panel}: the excess flux produced by the stellar flare and potential quasi-periodic pulsation can be fit with a combination of a simple piece-wise impulse-decay model (solid blue) and a damped harmonic oscillator (dashed purple). \textit{Right panel}: baseline normalized transits for planets h (solid blue) and b (dashed purple).}
        \label{fig:wlc_components}
    \end{subfigure}
    
    \vskip\baselineskip  
    
    \begin{subfigure}[b]{0.45\textwidth}
        \centering
        \includegraphics[width=\textwidth]{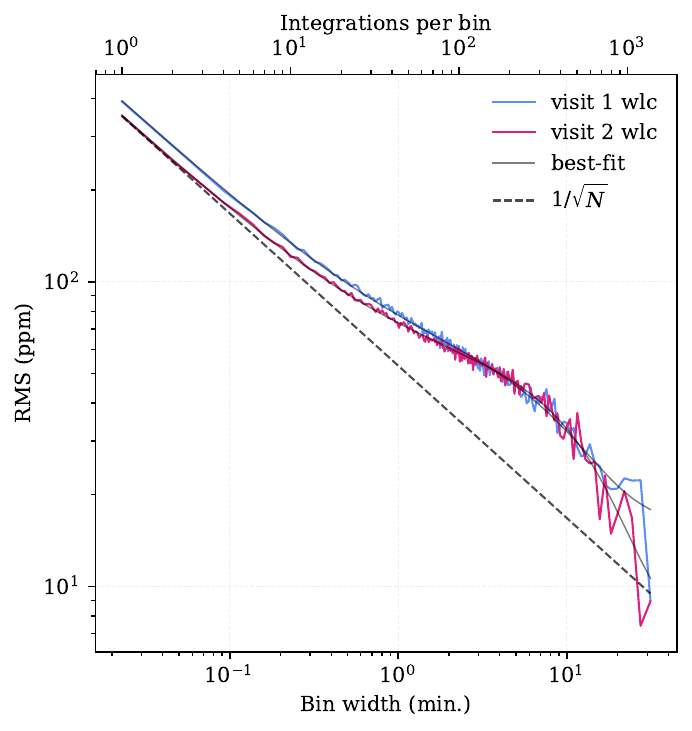}
        \caption{RMS scatter versus bin width for the \texttt{FIREFLy} reductions of both visits, overplotted with a 1/$\sqrt{N}$ power law, and simple best-fit logistic red noise models. The spectra bin down to the white noise level at the timescale of the transit durations ($\geq$30 min.), but exhibit a ``knee" of excess noise from 1 to 20 minute timescales, perhaps due to instrumental systematics or stellar granulation noise.}
        \label{fig:wlc_variance}
    \end{subfigure}
    \hfill
    \begin{subfigure}[b]{0.5\textwidth}
        \centering
        \includegraphics[width=\textwidth]{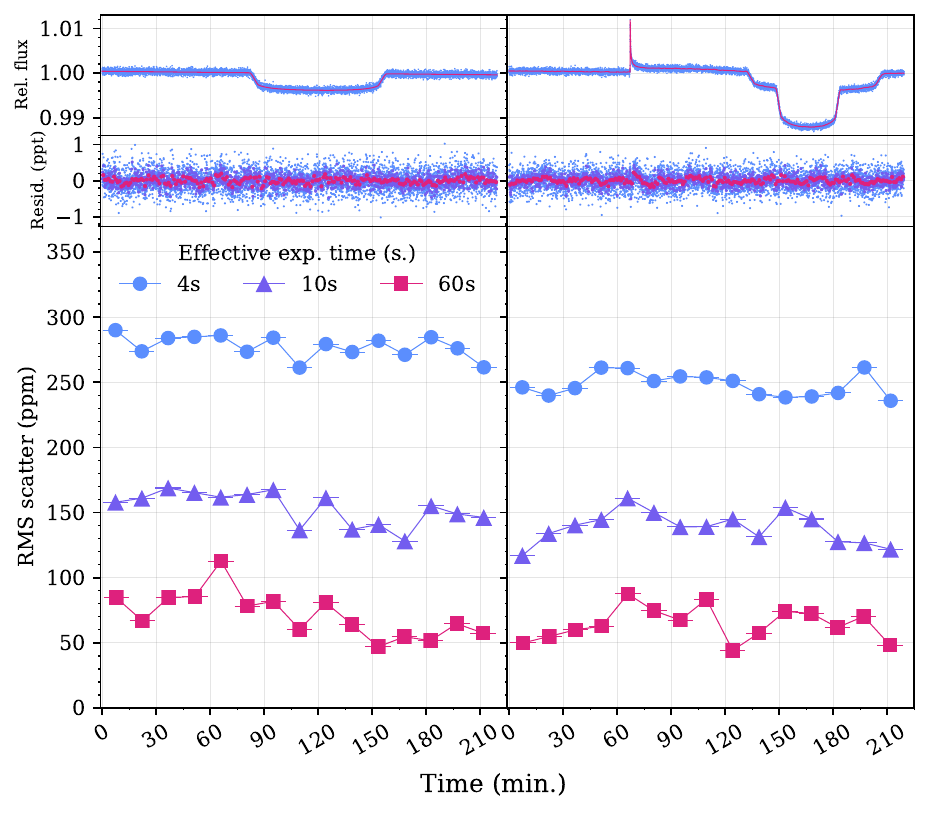}
        \caption{The white light curve residual noise levels at 4, 10, and 60s timescales across both PRISM observations in the same 14-minute temporal bins. The
        residual scatter levels change insignificantly across each observation, and their magnitude does not increase in-transit, despite a slight increase in the 60s noise in the aftermath of the flare. This indicates the planets did not occult large, high-contrast inhomogeneities, and that the flare is well-fit by a single flare model.}
        \label{fig:wlc_noise_summary}
    \end{subfigure}
    
    \caption{Summary of white light curve diagnostics.}
    \label{fig:fullpage_layout}
\end{figure*}

The white light curve residuals of both visits bin down to the 20 ppm level at transit duration timescales ($\sim$1 hr), while also exhibiting 50 $\pm{10}$ ppm excess red noise at 1-10 minute timescales, which then bins out and falls sharply below 10 ppm beyond 20 minute timescales. The timescale versus residual scatter curve (Figure \ref{fig:fullpage_layout}, panel b) is well-fit by a white noise profile quadrature-added to a logistic curve which represents the additional red noise ``knee", perhaps due to granulation flicker noise (identified in other NIRSpec/PRISM observations of TRAPPIST-1 \citep{Piaulet-Ghorayeb2025}), or from observatory thermal or detector systematics. This same noise profile has been observed on the ground and in other PRISM time series observations of different stellar types, perhaps pointing to an instrumental origin \citep[e.g.,][]{Rustamkulov2022, Rustamkulov2023}. Panel c of Fig. \ref{fig:fullpage_layout}, shows the white-light residual noise time series at 4, 10, and 60-second timescales, within 14-minute bins. This highlights how the residual noise levels changed over the duration of each observation, with Visit 2 showing a short-lived 60s-timescale noise enhancement during the flare's decay. Despite the extra flare and oscillation morphology of Visit 2, the much more stable Visit 1 photometry shows similar residual noise structure, indicating that our joint flare/oscillation model is largely sufficient at capturing the non-planetary flux variations in the data.

\begin{table*}[ht!]
    \centering
    \footnotesize
    \begin{tabular}{ccccccc} \hline
Parameter & Description & Units & \multicolumn{2}{c}{Value} & Visit & Prior \\ \cline{4-5}
 & & & Planet b & Planet h & & \\ \hline

\textit{Fixed parameters} \\

$\rho_\star$ & stellar density & g cm$^{-3}$ & \multicolumn{2}{c}{75.05} & - & fixed \\

$P$ & orbital period & days & 1.510826 & 18.772866 & - & fixed \\

$a/R_\star$ & scaled semi-major axis &  & 20.84 & 111.8 & - & from $P,\rho_\star$ \\

$e$ & eccentricity &  & 0 & 0 & - & fixed \\

\hline
\textit{Fitted parameters} \\

$T_0$ & transit center time & BJD$_\mathrm{TDB}$ & $289.884951(7)$ & $289.887558(24)$ & 2 & $\mathcal{U}(T_{0,\rm pred}\!\pm\!0.07)$ \\
 &  & +2460000 & - & $139.749270(23)$ & 1 & $\mathcal{U}(T_{0,\rm pred}\!\pm\!0.07)$ \\

$b$ & impact parameter &  & $0.1144\pm0.0100$ & $0.3673\pm0.0032$ & 2 & $\mathcal{U}(0,0.9)$ \\
 &  &  & - & $0.3748\pm0.0043$ & 1 & $\mathcal{U}(0,0.7)$ \\

$\delta$ & transit depth & \% & $0.7275\pm0.0024$ & $0.3184\pm0.0031$ & 2 & \shortstack{$b:\mathcal{U}(0.6,0.9)$\\$h:\mathcal{U}(0.2,0.6)$} \\
 &  &  & - & $0.3408\pm0.0014$ & 1 & $\mathcal{U}(0.2,0.6)$ \\

$q_1$ $\&$ $q_2$ & limb darkening &  & \multicolumn{2}{c}{$0.2197\pm0.0181$ $\&$ $0.2975\pm0.0311$} & 2 & $\mathcal{U}(-0.2,2)$ \\
 & coefficients &  & \multicolumn{2}{c}{$0.3112\pm0.0369$ $\&$ $0.1578\pm0.0471$} & 1 & $\mathcal{U}(-0.2,2)$ \\

 \hline
\textit{Inferred parameters} \\

$i$ & orbital inclination & degrees & $89.685\pm0.027$ & $89.8118\pm0.0016$ & 2 & -- \\
 &  &  & - & $89.8079\pm0.0022$ & 1 & -- \\

$R_{\mathrm{p}}/R_{\star}$ & radius ratio &  & $0.085293\pm0.000140$ & $0.056430\pm0.000276$ & 2 & -- \\
 &  &  & - & $0.058379\pm0.000120$ & 1 & -- \\

$R_{\mathrm{p}}$ & radius & km & $7073\pm12(78)$ & $4680\pm23(56)$ & 2 & -- \\
 &  &  & - & $4841\pm10(54)$ & 1 & -- \\

T & total transit & min. & $35.881\pm0.033$ & $76.240\pm0.098$ & 2 & -- \\
 & duration &  & - & $76.184\pm0.115$ & 1 & -- \\

$\tau$ & ingress/egress & min. & $2.857\pm0.007$ & $4.671\pm0.023$ & 2 & -- \\
 & duration &  & - & $4.848\pm0.018$ & 1 & -- \\

\hline
\\

    \end{tabular}
    \footnotesize{}
    \caption{Fixed, best-fit (with 1$\sigma$ uncertainties given in parentheses), and inferred system parameters from each visit. Fitted parameters come from \texttt{FIREFLy} white light curve results. Stellar parameter values (density and limb darkening coefficients) are printed centrally between the columns for planetary parameter values. A version of this table with parameters from \texttt{Eureka!} can be found in Appendix \ref{tdepthtable} (Table \ref{tab:wlc_fits_eureka}).}
    \label{tab:wlc_fits}
\end{table*}

\subsubsection{\texttt{FIREFLy} Spectral Light Curve Fitting}
\begin{figure*}[ht!]
    \centering
    \includegraphics[width=0.65\textwidth]{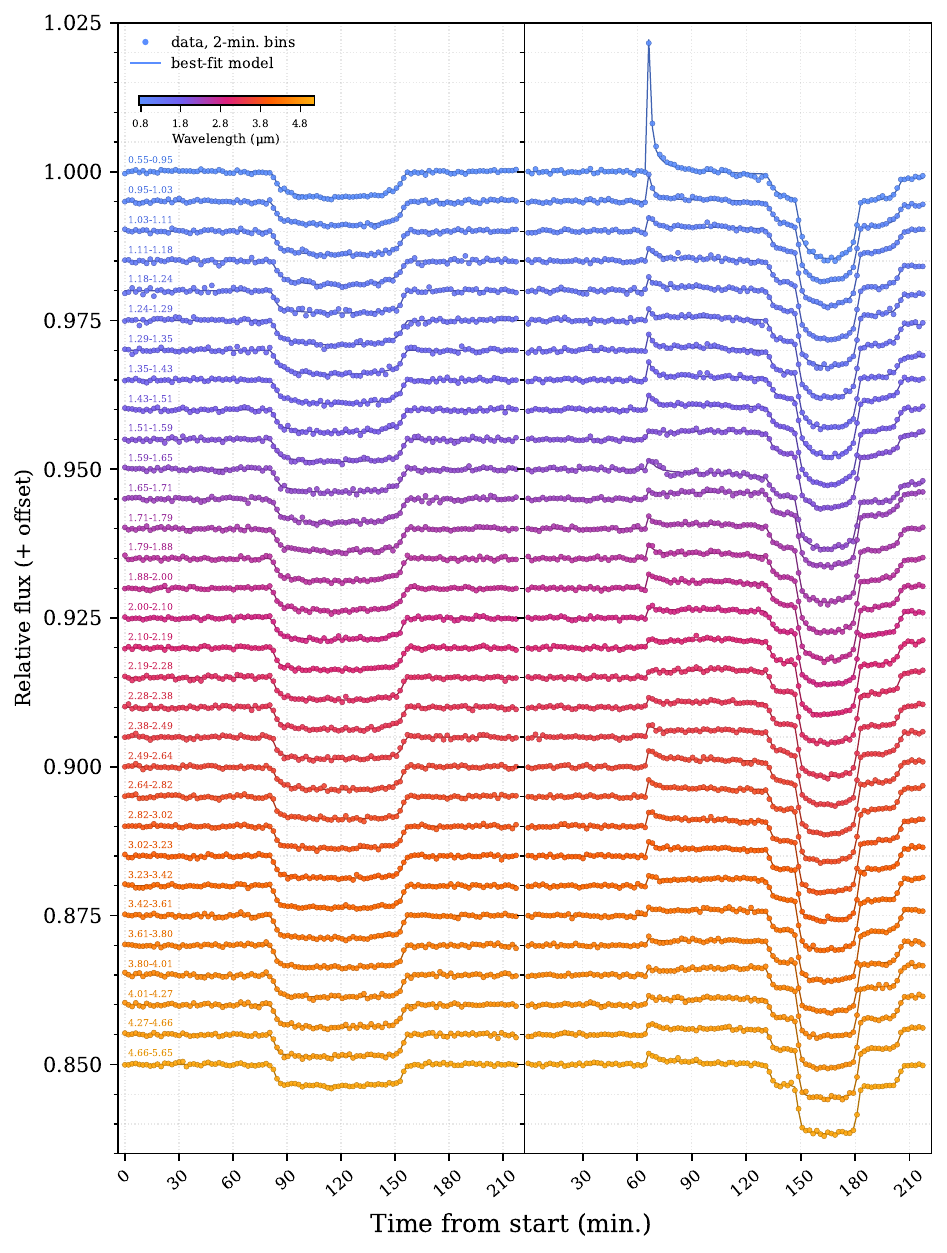}
    \caption{Spectroscopic light curves for the fiducial R = 17 low-resolution FIREFLy fit for Visits 1 and 2. The strong chromaticity of the stellar limb darkening and the flare amplitude are visibly evident.}
    \label{fig:waterfall}
\end{figure*}

\begin{figure*}
    \centering
    \includegraphics[width=0.7\linewidth]{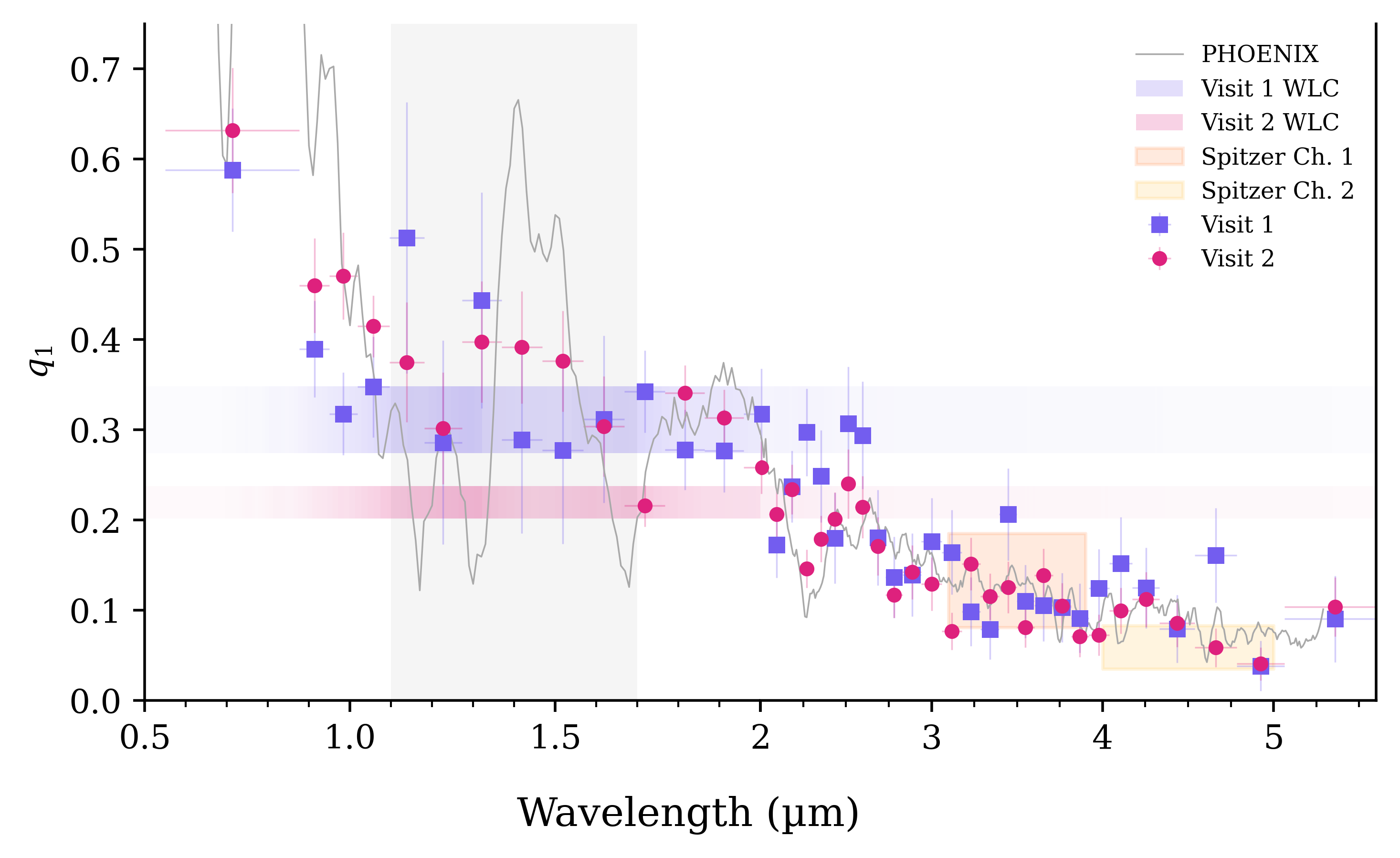}
    \caption{The JWST Visit 1 and Visit 2 $q_1$ stellar limb darkening spectra of TRAPPIST-1 compared to their white light curve values (shaded magenta/purple regions), a PHOENIX model (gray line), and the \cite{Agol2021} Spitzer Channel 1 and 2 values (shaded orange and yellow regions). The heights of the shaded regions correspond to the 1-$\sigma$ uncertainty intervals of the respective measurements, while the weight of the shading is proportional to the wavelength-dependent flux of the star. Our value of $q_2$ is fixed to the white-light curve value of 0.3, since it shows no fluctuation with wavelength. The two JWST visits show similar limb spectra, with a few statistically significant outliers. The 1.1-1.7 $\mu$m region is affected by saturation effects, and therefore may have underestimated uncertainties.}
    \label{fig:limbdarkening}
\end{figure*}

The spectral channels are fit similarly to the white-light curve, using \texttt{lmfit} with the \texttt{emcee} MCMC sampler plugin, with enough samples to ensure convergence. We fit the cleaned spectrophotometry for both visits with three different wavelength binnings, with average spectral resolutions of $R = \Delta\lambda/\lambda = $ 17, 23, and 51. The bins are irregularly spaced and smoothly varying in width, selected to balance the number of counts (and thus SNR) per channel, while maintaining a relatively constant resolution with wavelength (Fig. \ref{fig:waterfall}). At each channel, we fix the impact parameter and stellar density to the white-light value, while varying the transit depth, and fitting only the limb darkening term $q_1$. Iterative test fits at varying resolutions (even as low as R = 2) revealed that $q_2$ shows no significant wavelength dependence, as also shown by \cite{Bennett2025b}, so we fix it to the Visit 2 white-light value of 0.3. This is consistent with the \cite{Agol2021} Spitzer Ch. 1 and Ch. 2 values of 0.26 $\pm$0.19 and 0.49 $\pm$0.2, respectively. As discussed in greater detail in Appendix \ref{LDconsid}, we choose to fit rather than fix the limb darkening coefficient $q_1$ due to its uncertain nature, and to mitigate biasing effects on the transit depths. We show the recovered limb darkening spectra for both visits in Fig. \ref{fig:limbdarkening} and find that our $q_1$ values also agree with those of \cite{Agol2021}. Further, we omit fitting x- and y-shift jitter systematics entirely, since the x-shifts correlate strongly with the flare's chromatic behavior, and the y-shifts are not statistically favored. This is sensible given the low, $\sim$0.01-pixel amplitudes of the shifts. 

For Visit 2, additional parameters are fit to account for the flare, the oscillation, and planet b. The flare parameters fit here are not used in our subsequent flare analysis, which is performed at native resolution. We find that the time of the flare peak is not significantly wavelength dependent, so we fix it to the white-light value. We fit the other flare parameters, including the new post-flare baseline flux level, and find no significant chromaticity. Similarly, the oscillation does not show strong indications of having a wavelength-dependent period or amplitude decay, but future work should explore this in more depth. Therefore we only fit for the oscillation amplitude, fixing all other flare parameters to the white-light value.

\subsubsection{\texttt{Eureka!} White Light Curve and Spectral Light Curve Fitting} \label{subsub:eureka-wlc-slc}

We began the \texttt{Eureka!} Stage 5 analysis by fitting the white light curve and associated systematics.  We fixed the orbital period to the estimate published by \citet{Agol2021} and the eccentricity to 0, and we fit $R_p/R_\star$, $a/R_\star$, orbital inclination, the transit midpoint, and the linear term of the temporal ramp using \texttt{batman} \citep{Kreidberg2015}. For the white-light and spectroscopic fits, the quadratic limb-darkening coefficients were fixed to the \texttt{SPAM}-derived values described in \autoref{sec:reduction_eureka}. For the white light curve (WLC) analysis for Visit 1, we find that the data are consistent with a simple transit with a linear trend, based on the lowest Bayesian Information Criterion (BIC). For the Visit 1 spectroscopic analysis, we fixed $a/R_\star$, the orbital inclination, and the transit midpoint to the estimates from the WLC analysis and, for each channel, fit for the $R_p/R_\star$ and the linear temporal ramp.

For Visit 2, we performed an initial WLC analysis in which we cut the first 4800 integrations to remove the initial flare activity, and then for both planets fit the same terms as for the Visit 1 WLC.  We fixed the orbital periods for both planets to the estimates published by \citet{Agol2021} and the eccentricities to 0. This initial analysis with the flare masked allowed us to fit the planets' orbital parameters not affected by the flare, while reducing the dimensionality of the WLC model prior to introducing the flare parameterization.  In a second WLC analysis, we included a Lorentzian function to model the stellar flare and a damped oscillator function to model the potential stellar QPP. \texttt{Eureka!} uses a Lorentzian function to model stellar flares, per Equation~\eqref{eq:flare_eureka}, which can be modeled as either a symmetric or asymmetric function, per Equation~\eqref{eq:flare_eureka} and Equation~\eqref{eq:flare_eureka_gamma}. For the Lorentzian, \texttt{Eureka!} permits fitting of the peak amplitude ($A_F$) and peak time ($T_\mathrm{f}$), the half-width at half-maximum (HWHM) of the profile ($\Gamma$), and the exponential value ($p$). If appropriate, the left- and right-side amplitudes and left- and right-side HWHMs can be fit to represent an asymmetric profile. For this analysis, we fit both sides of the Lorentzian to fully capture the profile of the flare.  

\begin{equation}
\label{eq:flare_eureka}
L(t)=1 + \frac{A_F(t)}{1 + x^p}
\end{equation}

where

\begin{equation}
\label{eq:flare_eureka_gamma}
x=
    \begin{cases}
        \frac{T_\mathrm{f}-t}{\Gamma_{lhs}} & t < T_\mathrm{f}, \text{left-hand side (lhs)}\\[6pt]
        
        \frac{t-T_\mathrm{f}}{\Gamma_{rhs}} & T_\mathrm{f} < t, \text{right-hand side (rhs)}
    \end{cases}
\end{equation}

Equation~\eqref{eq:QPP_eq_eureka} provides the \texttt{Eureka!} model for the damped oscillation signal, where $A(t)$ and $P(t)$ are given by Equation~\eqref{eq:osc_amp} and Equation~\eqref{eq:osc_per} respectively, as in \texttt{FIREFLy}. \texttt{Eureka!} allows fitting of the oscillator amplitude ($A_0$), amplitude decay rate ($\tau_A$), period ($P_0$), period decay rate ($\tau_P$), $t_0$ (start time of the oscillations, approximately the time of the flare ($T_\mathrm{f}$)), and phase offset time ($t_\phi$) parameters.

\begin{equation}
\label{eq:QPP_eq_eureka}
\phi_{\mathrm{QPP}}(t)=
    \begin{cases}
        1 & t < t_0 \\
        
        1 + A(t) \mathrm{sin}\bigg{(}\frac{2\pi}{P(t)}(t-t_\phi)\bigg{)} & t > t_0 \\
        
    \end{cases}
\end{equation}

For the second WLC analysis, we fixed the $a/R_\star$, orbital inclination, and transit midpoint for each planet to the estimates from the first WLC and fit the $R_p/R_\star$ for both planets as well as the Lorentzian (left- and right-side amplitudes, left- and right-side halfwidths, time of peak, and power value) and QPP (oscillator amplitude, amplitude decay rate, period, period decay rate, oscillation start time, and phase offset time) parameters.

For the spectroscopic analysis, we fixed the planets’ orbital inclinations, $a/R_\star$, and transit midpoints to the estimates from the first WLC analysis, and we fixed the TRAPPIST-1b $R_p/R_\star$ and Lorentzian time of peak to the estimates from the second WLC, therefore fitting for the $R_p/R_\star$ for TRAPPIST-1h, the additional Lorentzian parameters, the QPP parameters, and the linear temporal ramp.  

All fits for both visits used \texttt{emcee} \citep{emcee2013} and were run with a sufficient burn-in and number of steps to ensure chain convergence.  For Visit 2, the first 1000 integrations were cut from both the white light curve and spectroscopic analyses to minimize the impact of scatter and noise at the beginning of the observation and for consistency with the \texttt{FIREFly} reduction. Table \ref{tab:wlc_fits_eureka} in Appendix \ref{tdepthtable} provides the fixed and fitted parameters from the \texttt{Eureka!} white light curve analyses for both visits.

\section{Planet Transit Spectra}\label{sec:planets}

\begin{figure*}[ht]
    \centering
    \includegraphics[width=0.7\linewidth]{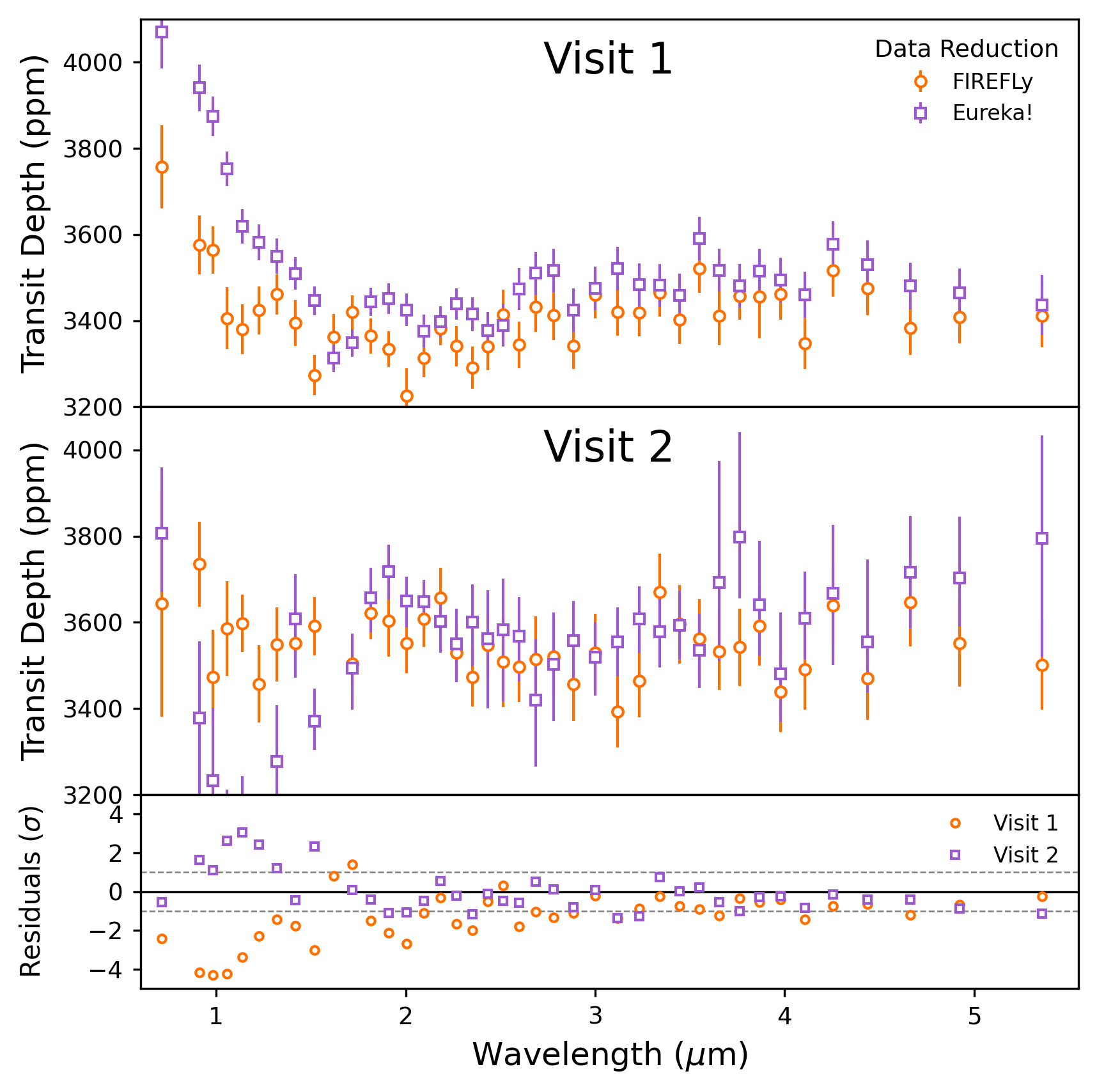}
    \caption{Transmission spectra of TRAPPIST-1 h produced using the \texttt{FIREFLy} (orange) and \texttt{Eureka!} (purple) data reduction pipelines for Visit 1 (top panel) and Visit 2 (middle panel), with residuals shown in the bottom panel. The spectra from the two pipelines are in excellent agreement across both visits; the small discrepancy around 1 $\mu$m in Visit 1 is likely due to differences in the treatment of stellar limb darkening.}
    \label{fig:transmission_spectra_reduction_comparison}
\end{figure*}

Figure \ref{fig:transmission_spectra_reduction_comparison} compares the transmission spectrum for TRAPPIST-1 h produced from the \texttt{FIREFLy} and \texttt{Eureka!} data reduction pipelines for Visits 1 and 2. In general, excellent agreement is obtained for the two independent analyses. All apparent structure in the spectrum is reproduced in both analyses. The greatest region of disagreement is in the slope of the Visit 1 spectrum at the bluest wavelengths, where slight differences in the treatment of limb darkening are the likely cause. Throughout much of the rest of the paper, we lean more heavily on the \texttt{FIREFLy} reduction as our preferred choice of data reduction due to a multitude of additional tests that we performed for this analysis, as discussed below. The \texttt{FIREFLy} transit depths are printed in Tables \ref{tab:transit_depths_ppm1} and \ref{tab:transit_depths_ppm2} in Appendix \ref{tdepthtable}.

\begin{figure*}[ht]
    \centering
    \includegraphics[width=0.8\linewidth]{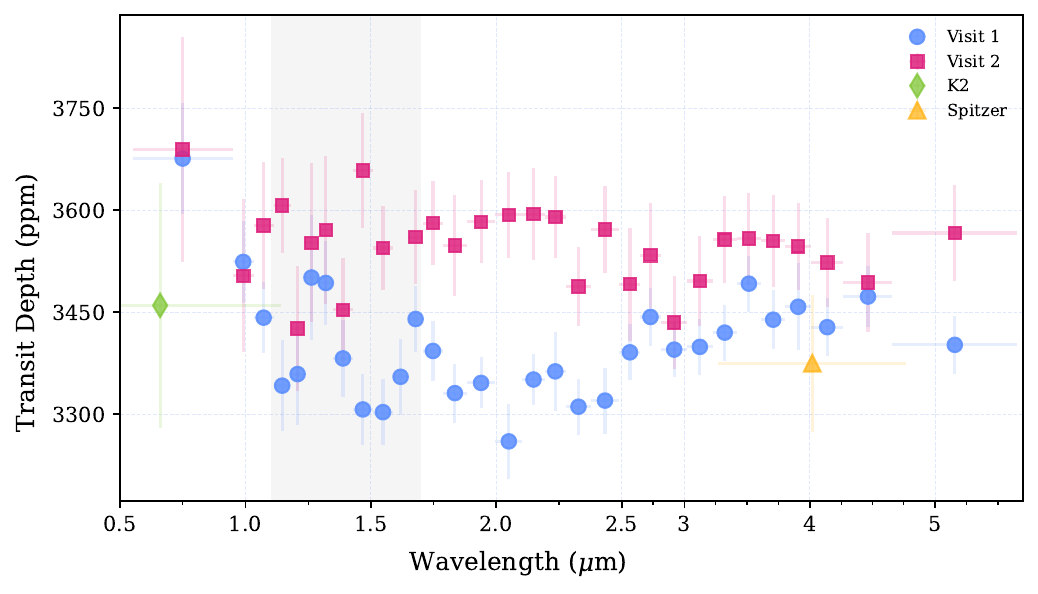}
    \caption{Transmission spectra of TRAPPIST-1 h from each NIRSpec PRISM transit compared to the white-light transit depths derived from joint Spitzer and K2 analyses, with Spitzer providing the primary constraint \citep{Agol2021,Luger2017}. The two spectra differ significantly, with the structure in Visit 1 indicating contamination by cool spots in the stellar photosphere. The flatness of the Visit 2 spectrum suggests weaker or destructively interfering contamination in that epoch. The region affected by saturation is indicated with a faint vertical gray bar.}
    \label{fig:transmission_spectra_h}
\end{figure*}

 The measured transmission spectrum of TRAPPIST-1 h varies significantly between our two visits, with Visit 1 showing significant $\sim$500 ppm morphology likely linked to cool water-rich inhomogeneities of the stellar photosphere. Figure \ref{fig:transmission_spectra_h} shows the \texttt{FIREFLy} reduction for both visits with the constraints from Spitzer and K2 overlain for comparison. Visit 2 shows less structure and is statistically consistent with a flat line. We analyze and summarize the effects that potentially affect the transit depths in Appendix \ref{LDconsid}, and find that our planetary spectra are not significantly sensitive to the underlying fitting assumptions and parameter correlations. Despite the astrophysical complexity captured in Visit 2, both analyses produce results in remarkably good agreement. In this section, we use planet b to correct the spectrum of planet h in Visit 2, and attempt to fit the contaminated spectrum of planet h in Visit 1.

\begin{figure*}[ht!]
    \centering
    \includegraphics[width=0.75\linewidth]{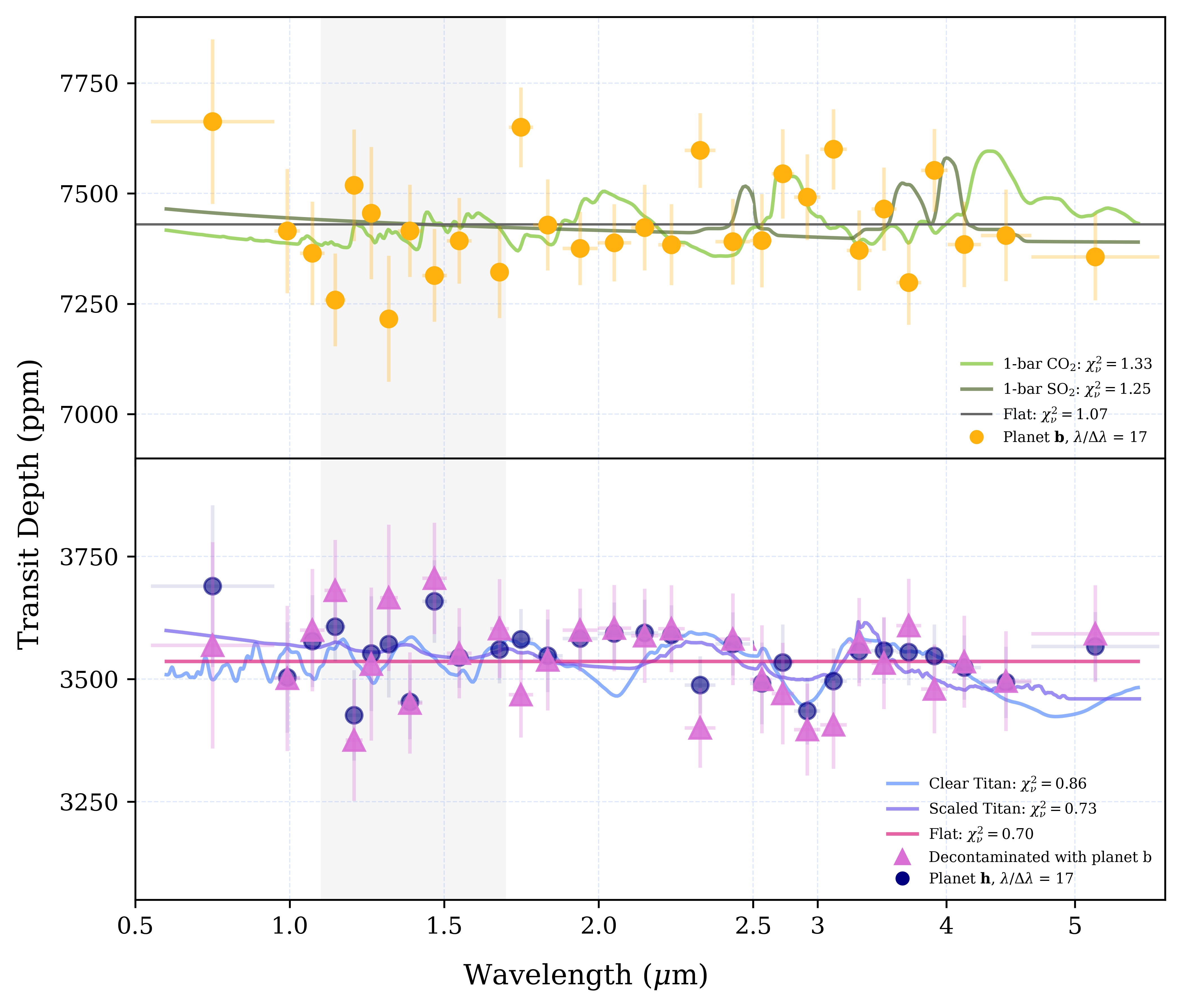}
    \caption{The Visit 2 transmission spectra of TRAPPIST-1 b (top) and h (bottom) compared to statistically allowed (h) and disfavored (b) forward models. The contamination-corrected spectrum of planet h, using the spectrum of b, is shown as triangles in the bottom panel and is used to compute the $\chi_{\nu}^2$ values given. Neither the original nor the corrected spectra show significant evidence for atmospheric features. While the Titan-like models remain statistically permissible, a flat line is the most favored fit to the data. The region affected by saturation is indicated with a faint vertical gray bar.}
    \label{fig:t1hb_fiducial}
\end{figure*}

The simultaneous transits of planets b and h in Visit 2 probe the variable photosphere of TRAPPIST-1 at the same epoch such that the contamination of the planetary spectra by unocculted inhomogeneities may be similar for both planets. If the spectrum of a planet's transit chord differs from the star's average spectrum, then the measured transit depths will be biased by the ratio of the two spectra, as seen in Visit 1. Under the assumptions that: 1) the occulted stellar photosphere along the two pencil-beam transit chords have similar spectra; 2) the stellar spectrum changes insignificantly over the timescales of both transits (e.g. due to flares or active regions crossing the limb); and 3) planet b is an airless world; then the spectrum of planet h can be decontaminated, or debiased, using planet b's transit depth deviations from a flat line \citep[similar to the method of][]{Rathcke2025}. We apply a correction to planet h's transit spectrum by multiplying it by the mean-normalized transit spectrum of b, as below:

\begin{equation}
    \delta_{\mathrm{h, corr.}} = \delta_{\mathrm{h}}\frac{\bar{\delta_\mathrm{b}}}{\delta_\mathrm{b}}
\end{equation}

where $\delta_\mathrm{h}$ and $\delta_\mathrm{b}$ are the transit depth spectra of planets h and b, respectively. This simple ratio was most recently applied to planets b and c by \cite{Rathcke2025}, and is numerically equivalent to Eq. 5 in \cite{Sing2011}. The transit depth uncertainties add in quadrature, resulting in an increase in planet h's mean transit depth uncertainty from 68 to 96 ppm due to planet b's larger error bars. The RMS scatter of the spectrum likewise grows from 57 to 83 ppm. Figure \ref{fig:t1hb_fiducial} shows the Visit 2 fiducial low resolution transit spectrum of each planet with selected planetary atmosphere models overplotted (details on the forward modeling are given in Section \ref{subsec:forward}). The data prefer a flat line (with reduced chi-squared, $\chi^2_{\mathrm{\nu}}$ = 1.07) for planet b, with the 1-bar SO$_2$ and CO$_2$ models providing fits that are worse than the flat model at the 1.39 and 1.60$\sigma$ levels, respectively, calculated from the upper-tail probability of the $\chi_{\nu}^2$ distribution for each model. Thus, the spectrum is not appreciably modulated by planetary or stellar signals, and planet h's spectrum is similarly consistent with a flat line. The lower panel of Figure \ref{fig:t1hb_fiducial} shows the original and corrected spectra of planet h as circles and triangles, respectively. The corrected spectrum transit depths remain within 1-$\sigma$ of the uncorrected values. However, the increased uncertainty from the correction neutralized the tentative $\sim$2$\sigma$ positive excursion of the optical 0.55–0.95 $\mu$m channel, suggesting that the procedure may have removed a weak level of contamination by low-temperature regions. We show that applying this same procedure to the other two spectral resolutions yields similar results (see Section \ref{subsec:forward}). Therefore, in this case planet b has limited information content and is only marginally useful for contamination correction. For this unusually inactive epoch, an activity correction does not meaningfully change the $\chi^2_\nu$ values (as shown in Table \ref{tab:fit_stats}), and we prefer the original planetary spectrum. We note however that the lacking evidence for stellar contamination features in both planet b's and h's transmission spectrum for Visit 2 may hint that underlying assumptions upon which correction method rests are holding (e.g., they probe sufficiently similar portions of the stellar disk for positive correlations in contamination). The JWST program GO 6456 (P.I. Allen) has observed 6 pairs of near-simultaneous and near-coplanar b and e transits, and its forthcoming results will help clarify this issue and improve planetary-signal recovery.

An important caveat to note is that all three of the aforementioned assumptions are also difficult to verify. Namely, the impact parameters of b and h are different by $\sim$ 0.25, and the transited stellar latitudes by 15$^\circ$. The first assumption fails if TRAPPIST-1's latitudinal distribution of photospheric activity is non-uniform like the Sun's, which has concentrated activity bands at mid-latitudes. The second assumption is called into question by our own observations of TRAPPIST-1, which show 0.1$\%$ wavelength-dependent changes across the 3-hours of Visit 2 which may be instrumental systematics, and 1$\%$ differences between visits which are more likely to be stellar. The star's limb darkening profile also shows possible chromatic differences between the two visits in the 0.7-1.7 $\mu$m range (see Fig. \ref{fig:limbdarkening}), which may imply large scale and structured photospheric activity variations. To make matters more complicated, the possible oscillation following the Visit 2 flare overlaps with both transits, introducing wavelength-dependent structure to the spectral light curves that is weakly covariant with the transit depths of both planets. Lastly, while the assumption of planet b being airless is somewhat bolstered by the sensitive transit and eclipse observations of \cite{Ih2023}, \cite{Lim2023}, and \cite{Ducrot2025}, none of them can rule out atmospheres much beyond the limit of our sensitivity from Visit 2. These practical considerations make it difficult to ensure the reliability and validity of using simultaneous transits to jointly decontaminate planetary signals in the TRAPPIST-1 system, at least with the two observations presented here.

\subsection{Activity Contamination of Visit 1}\label{subsec:TLS}
The low activity Visit 2 spectrum of planet h rules out planetary features larger than 100 ppm, implying that the substantial 600 ppm spectral transit depth variations seen in Visit 1 are of stellar origin. If planet h is an airless world, and given the lack of obvious flare activity or spot crossing events, then the Visit 1 signals can safely be attributed to the TLS effect, by which the distribution of spatial and spectral inhomogeneities on the photosphere biases the planet's transit spectrum. Under this assumption, the transit depth variations of Visit 1 can be termed the ``stellar contamination spectrum." 

\begin{figure*}
    \centering
    \includegraphics[width=0.9\linewidth]{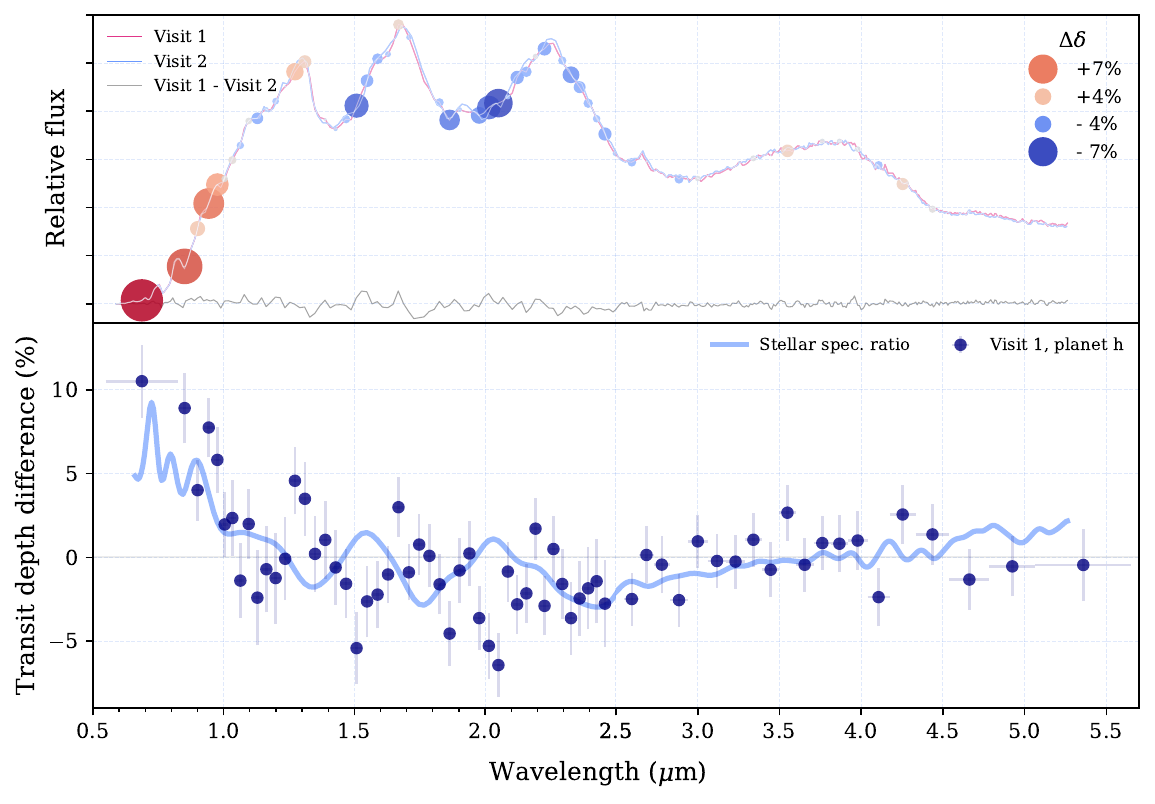}
    \caption{Top: The Visit 1 and 2 pre-transit (and pre-flare for Visit 2) stellar spectra (faint red and blue lines) overlaid with the Visit 1 stellar contamination spectrum, which is represented as dots of varying size/color proportional to signal magnitude/direction. The Visit 1 stellar activity modulates planet h's transit depths to larger values via the TLS effect at visible wavelengths and near the peaks of the stellar spectrum, while significant transit depth decreases are present on the red sides of the water absorption bands.
    Bottom: The same Visit 1 contamination spectrum plotted with the smoothed ratio of the calibrated stellar out-of-transit spectrum (($F_2/F_1$ - 1)$\times100\%$; light blue), which shows a similar blue upward trend and a striking anti-correlation with the measured sharp peaks and troughs between 1 and 2.5 $\mu$m.}
    \label{fig:h_contam}
\end{figure*}

The 500 ppm transit depth increase in the bluest channel indicates that planet h's transit chord occults a bluer/hotter-than-average region of the star, or that the rest of the star has a higher proportion of redder/colder-than-average regions. We compute the transit depth change using the equation

\begin{equation}
    \epsilon_\lambda = \frac{\Delta \delta_\mathrm{h, \lambda}}{\bar{\delta_\mathrm{h}}}
\end{equation}

where $\Delta \delta_\mathrm{h, \lambda}$ is the transit depth spectrum minus the median value, and $\bar{\delta_\mathrm{h}}$ is the median transit depth. The Visit 2 deviations range from $\epsilon_{\mathrm{2.05 \\\ \mu m}} = -6.4\%\pm2$ to $\epsilon_{\mathrm{0.7 \\\ \mu m}} = 10\%\pm 2$ (Fig. \ref{fig:h_contam}). The region blueward of 1 $\mu$m shows elevated transit depths by $\sim7 \%$, and there are prominent ridges between 1 and 2.5$\mu$m. These structures are prominent across all 3 reduction resolutions, and survive regardless of our treatment of limb darkening. There are local minima at 1.1, 1.5, and 2.0 $\mu$m, and local maxima at 1.28, 1.68, and possibly at 1.95 and 2.25 $\mu$m. 


Looking more closely at Fig. \ref{fig:h_contam}, it is interesting to note the correlations between the contamination spectrum, the stellar spectrum, and the visit-to-visit change in the stellar spectrum. The light blue line shows the fractional change in the pre-transit baseline stellar spectrum between the two visits, ($F_2/F_1$ - 1)$\times100\%$. The Visit 1 local transit depth maxima at 1.3, 1.7, and 2.2 $\mu$m correlate with the bright peaks between water bands in the stellar spectrum, which emanate from deeper, hotter regions of the photosphere. Likewise, the local minima at 1.1, 1.5, and 2.0 $\mu$m correlate with the bottoms of the water absorption features, which correspond to higher, colder regions of the photosphere. Together, this suggests that the planet occulted a relatively hotter and drier region of the star, or that significant regions of water-rich cold spots exist outside the transit chord. This stands in stark contrast to the Visit 2 spectra, which show at least $\sim$3 times less structured scatter. 

Curiously, these Visit 1 activity peaks also positively correlate with the maxima in the Visit 1 limb darkening spectrum, and less so in Visit 2 (see Fig. \ref{fig:limbdark} in Appendix \ref{LDconsid}). Whether this is a spurious coincidence or evidence of a causal relationship requires a closer look at the nature of limb darkening in ultracool dwarfs. To first order, the center-to-limb brightness profile of a star traces the vertical temperature and opacity gradients of the photosphere, as convolved with the 3D geometric effects of convective granulation \citep[e.g.,][]{Magic2015}. Limb darkening increases for cooler type stars, and its magnitude is secondarily sensitive to growing metallicity and gravity. \cite{Kostogryz2024} find that magnetic fields enhance the brightness at the limb because they serve to flatten the temperature profile while enhancing the ``corrugation of the optical surface". Namely, toward the limb, deeper/hotter granular walls are more geometrically pronounced, resulting in a higher brightness than for an un-magnetized photosphere. This is especially relevant for TRAPPIST-1, a fully-convective and magnetically-active cool dwarf, which shows weaker-than-expected limb darkening relative to the PHOENIX model values. Photosphere models tailored for M dwarfs must now jointly reconcile the changing inhomogeneities alongside the thermal profile and the 3D granulation. Alternatively, photospheric dust can have broadly similar effects, and is known to influence M dwarf spectra \citep[e.g.,][]{Jones1997}.

The observations presented in this work give a uniquely intimate perspective on the spatial and radial variations in the largely unknown thermal structure of an ultracool dwarf. A satisfying, unifying physical model for the photosphere of TRAPPIST-1 is now within reach thanks to a growing number of high-SNR simultaneous spectroscopic measurements of its: 1. photospheric SED, 2. TLS spatial inhomogeneities, 3. limb darkening, 4. variations with phase, and 5. flares and chromospheric indicators. Going much beyond our preliminary conjectures is outside the scope of this work. Future uniform reanalyses of several PRISM transits in this system promise to clarify the delicate 3D magnetohydrodynamics of TRAPPIST-1's photosphere, which may result in a deeper understanding of the mysterious dynamos of fully-convective red dwarfs.


\section{Interpretation of Transmission Spectra}\label{sec:trans_spec}


\subsection{Atmosphere Forward Models}\label{subsec:forward}

To evaluate whether our observations of either TRAPPIST-1 b or h show evidence for atmospheric molecular features, we compare our transmission spectra for both planets to a suite of atmospheric forward models. These include 1) single species composition atmospheres at 1 bar, 2) varying solar metallicity atmospheres, and 3) for TRAPPIST-1~h, the empirical Titan transmission spectrum from \citet{Robinson2014}, rescaled to the planet’s expected scale height ($\sim$9~km versus Titan’s $\sim$20~km), assuming an N$_2$-rich atmosphere.

Our forward models use planet and star parameters from \citet{Agol2021}, including a stellar radius of 0.1192 R$_{\odot}$. For planet b, the mass, radius, and equilibrium temperatures used are M$_p$ = 1.374 M$_\oplus$, R$_p$ = 1.116 R$_\oplus$, and T$_{eq}$ = 400 K. For planet h, these are M$_p$ = 0.326 M$_\oplus$, R$_p$ = 0.755 R$_\oplus$, and T$_{eq}$ = 170 K.

For thermochemical equilibrium models in terms of solar metallicity, we use the \texttt{CHIMERA} framework \citep{Line2013a,Line2013b,Line2014-C/O} containing opacity from H$_2$O, CH$_4$, CO, CO$_2$, NH$_3$, HCN, H$_2$S, H$_2$, and He as well as H$_2$-H$_2$ and H$_2$-He collision-induced absorption (CIA) to generate the composition of an atmosphere under a parameterized \citep{Guillot2010} pressure-temperature profile with the equilibrium temperature of either TRAPPIST-1 b or h, an intrinsic temperature set to 150\,K, and a surface pressure of 10\,bar. We also generate atmospheres composed of entirely CH$_4$ and CO$_2$, under an isothermal temperature-pressure profile set to the equilibrium temperature. Under these compositions, we generate synthetic spectra using the radiative transfer scheme of \texttt{PICASO} \citep{Batalha2019}, using opacities \citep{Batalha2020} resampled to R = 60k, which uses the following line lists: H$_2$-H$_2$ \citep{Saumon12,Lenzuni1991h2h2} H$_2$-He \citep{Saumon12}, H$_2$O \citep{Polyansky2018}, CH$_4$ \citep{yurchenko13vibrational, yurchenko_2014, Hargreaves2020ch4}, CO \citep{HITEMP2010,HITRAN2016,li15rovibrational}, CO$_2$ \citep{HUANG2014reliable}, NH$_3$ \citep{Coles2019NH3,ExoMol15NH3}, HCN \citep{Harris2006hcn,Barber2014HCN,hitran2020}, H$_2$S \citep{azzam16exomol}, and H$_2$ \citep{HITRAN2016}. We also include a flat line model to represent a very cloudy or hazy planet or a planet without an atmosphere at all. We then bin our synthetic spectra to the resolution of each dataset to which we compare and compute a reduced-$\chi^2$ to evaluate the model fit.

We note that, although we performed model fits for CO$_2$ atmospheres, we expect this molecule to fully condense out even in the case of a very tenuous atmosphere at TRAPPIST-1 h temperatures. We performed these fits in part to evaluate the robustness of the models that are more physically plausible.

\begin{figure*}
    \centering
    \includegraphics[width=0.95\linewidth]{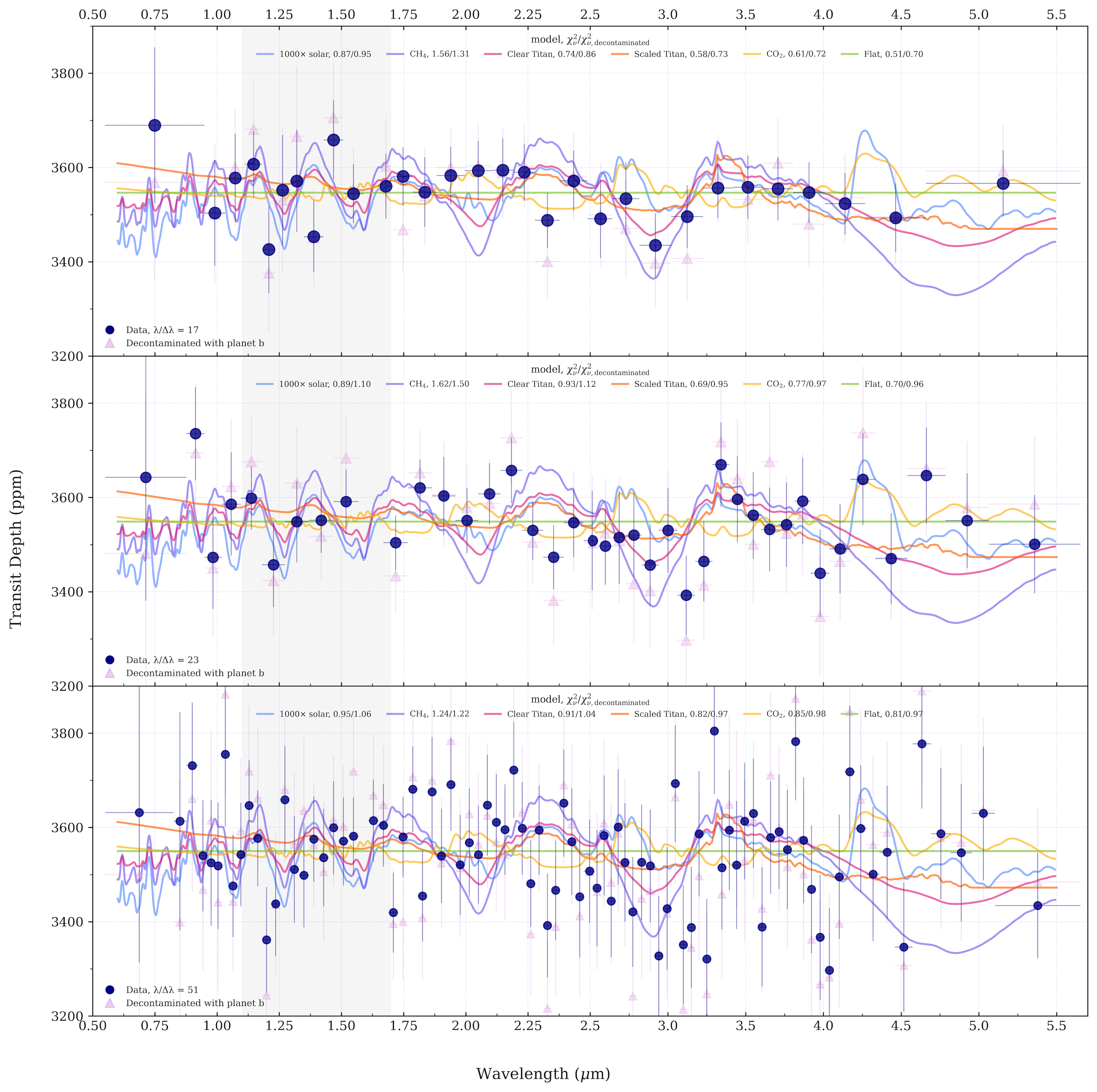}
    \caption{The Visit 2 transmission spectrum of planet h at three spectral resolutions: $\lambda/\Delta\lambda$ = 17 (top), 23 (middle), and 51 (bottom), shown alongside six atmosphere forward models. Contamination-corrected transit depths are shown as faint triangles in the background. The goodness-of-fit of each model is shown as $\chi^2_\nu$ in the legend, with the contamination-corrected spectra generally showing poorer fits. All three resolutions similarly favor the flat line/no air scenario. The region affected by saturation is indicated with a faint vertical gray bar.}
    \label{fig:h_spectra}
\end{figure*}

Due to the significant contamination in Visit 1, we focus primarily on fitting results from Visit 2.
Figure \ref{fig:t1hb_fiducial}, top, shows that all models for planet b are ruled out, although not with strong significance, suggesting that stellar contamination dominates the measured spectrum, consistent with findings from previous studies of the planet \citep{Lim2023}. Comparing directly with the planet b SOSS spectrum from \cite{Lim2023}, the spectra show similar wavelength-dependent structure but differ in their absolute transit-depth levels, likely due to differences in stellar contamination and instrumental/systematic effects between the two visits. We determine the significance of the model rejection from the $\chi^2$ distribution given the number of data points, converting the resulting probability to an equivalent Gaussian ($\sigma$); following the criteria of \citet{Trotta2008}, we consider models with rejection significance ($>$2.1$\sigma$) to be weakly rejected.
The forward model scenarios considered are statistically compatible with both the contaminated and decontaminated TRAPPIST-1h transmission spectra, with the flat-line and scaled empirical Titan spectra providing among the lowest $\chi_{\nu}^2$ values (Figure \ref{fig:h_spectra}). Table \ref{tab:fit_stats} summarizes the results from our suite of forward model comparisons for the fiducial and decontaminated h transmission spectra. For the contaminated spectra, the flat-line and scaled-Titan models provide statistically comparable fits, with $\chi_{\nu}^2$ values of 0.51--0.81 and 0.58--0.82, respectively, depending on the resolution of the data (Figure \ref{fig:h_spectra}). The decontaminated spectra show the same behavior, with $\chi_{\nu}^2$ values of 0.70--0.97 for the flat-line model and 0.73--0.97 for the scaled-Titan model. Therefore, the data do not statistically distinguish between a flat spectrum and a Titan-like atmosphere. Since we expect carbon dioxide to condense out at TRAPPIST-1 h temperatures unless an extremely thick atmosphere is present \citep{Turbet2018,Lincowski2018}, we can discard this scenario. Previous works have investigated the likelihood of TRAPPIST-1h as an exo-Titan \citep{Mandt2022}. Here, to investigate just how Titan-like our observations of TRAPPIST-1h are, we also generate models for a clear Titan-like TRAPPIST-1h atmosphere (isothermal at 170 K, with abundances of 0.94 N$_2$, 0.057 CH$_4$, and 0.001 H$_2$, surface pressure of 1.5 bar), and find that this scenario is similarly compatible with the data for TRAPPIST-1h, with a $\chi_{\nu}^2$ of 0.95--1.03 for the original uncontaminated spectrum.

\begin{table*}[ht!]
    \centering
    \renewcommand{\arraystretch}{1.3}
    \arrayrulecolor{black}
    \setlength{\tabcolsep}{6pt}
    \newcommand{\bad}{\cellcolor{red!40}}
    \newcommand{\moot}{\cellcolor{gray!40}}
    \newcommand{\medium}{\cellcolor{orange!40}}
    \newcommand{\weak}{\cellcolor{yellow!40}}
    \newcommand{\allowed}{\cellcolor{green!40}}
     \begin{tabular}{lccc|ccc|ccc|c}
        Model & \multicolumn{3}{c}{Residual RMS (ppm)} & \multicolumn{3}{c}{Reduced $\chi^2_{\nu}$} & \multicolumn{3}{c}{$\sigma$ Rejection} & Verdict \\
        \cmidrule(lr){2-4} \cmidrule(lr){5-7} \cmidrule(lr){8-10}
        & Low & Med & High & Low & Med & High & Low & Med & High & \\ \midrule
        Pure CO$_2$ & \allowed 61.0 & \allowed 76.1 & \medium 111.7 & \allowed 0.61 & \allowed 0.77 & \allowed 0.85 & \allowed 0.06 & \allowed 0.19 & \allowed 0.21 & \moot Allowed but unphysical \\
        Pure CH$_4$ & \medium 91.4 & \medium 107.7 & \bad 134.0 & \bad 1.56 & \medium 1.62 & \weak 1.24 & \bad 2.19 & \bad 2.61 & \weak 1.85 & \weak Weakly rejected \\
        1000$\times$ Solar & \weak 77.4 & \weak 82.0 & \medium 117.1 & \weak 0.87 & \allowed 0.89 & \allowed 0.95 & \weak 0.43 & \allowed 0.44 & \allowed 0.49 & \allowed Allowed \\
        Clear Titan & \allowed 67.2 & \weak 82.4 & \medium 115.1 & \allowed 0.74 & \allowed 0.93 & \allowed 0.91 & \allowed 0.20 & \allowed 0.54 & \allowed 0.36 & \allowed Allowed \\
        Scaled Titan & \allowed 58.2 & \allowed 69.4 & \weak 108.7 & \allowed 0.58 & \allowed 0.69 & \allowed 0.82 & \allowed 0.05 & \allowed 0.09 & \allowed 0.15 & \allowed Allowed \\
        Flat & \allowed 57.4 & \allowed 72.0 & \weak 108.8 & \allowed 0.51 & \allowed 0.70 & \allowed 0.81 & \allowed 0.02 & \allowed 0.10 & \allowed 0.13 & \allowed Allowed \\
    \end{tabular}\par
      \begin{tabular}{lccc|ccc|ccc|c}
        \multicolumn{11}{c}{\textbf{Decontaminated}} \\ \midrule
        Model & \multicolumn{3}{c}{Residual RMS (ppm)} & \multicolumn{3}{c}{Reduced $\chi^2_{\nu}$} & \multicolumn{3}{c}{$\sigma$ Rejection} & Verdict \\
        \cmidrule(lr){2-4} \cmidrule(lr){5-7} \cmidrule(lr){8-10}
        & Low & Med & High & Low & Med & High & Low & Med & High & \\ \midrule
        Pure CO$_2$ & \allowed 85.4 & \medium 112.2 & \bad 165.2 & \allowed 0.72 & \allowed 0.97 & \allowed 0.98 & \allowed 0.17 & \weak 0.65 & \allowed 0.62 & \moot Allowed but unphysical \\
        Pure CH$_4$ & \weak 109.4 & \bad 138.2 & \bad 182.6 & \weak 1.31 & \bad 1.50 & \weak 1.22 & \medium 1.53 & \bad 2.26 & \weak 1.74 & \weak Weakly rejected \\
        1000$\times$ Solar & \weak 98.6 & \medium 115.5 & \bad 168.8 & \weak 0.95 & \weak 1.10 & \allowed 1.06 & \allowed 0.61 & \weak 1.01 & \allowed 0.99 & \allowed Allowed \\
        Clear Titan & \allowed 90.3 & \bad 118.4 & \bad 168.5 & \allowed 0.86 & \weak 1.12 & \allowed 1.04 & \allowed 0.40 & \weak 1.06 & \allowed 0.86 & \allowed Allowed \\
        Scaled Titan & \allowed 84.1 & \medium 110.7 & \bad 164.3 & \allowed 0.73 & \allowed 0.95 & \allowed 0.97 & \allowed 0.19 & \allowed 0.59 & \allowed 0.59 & \allowed Allowed \\
        Flat & \allowed 83.2 & \medium 110.3 & \bad 163.9 & \allowed 0.70 & \allowed 0.96 & \allowed 0.97 & \allowed 0.14 & \allowed 0.60 & \allowed 0.59 & \allowed Allowed \\
    \end{tabular}\par
    \caption{Fit statistics for different atmospheric models, showing residual RMS (ppm), $\chi^2_\nu$, and $\sigma$-rejection for both the original/nominal and decontaminated transmission spectra of TRAPPIST-1 h in Visit 2 at the three resolutions. Color-coded for clarity.}
    \label{tab:fit_stats}
\end{table*}


\subsection{Atmospheric Retrievals}

\subsubsection{Retrieval Configuration} \label{sec:retrieval_config}

We also assess any evidence for an atmosphere on TRAPPIST-1~h using Bayesian atmospheric retrievals. Our retrieval analysis uses the open source code \POSEIDON \citep{MacDonald2017, MacDonald2023}, following a similar approach to other recent studies (\citetalias{Moran2023} \citeyear{Moran2023}; \citetalias{MayMacDonald2023} \citeyear{MayMacDonald2023}; \citealt{Bennett2025b}). Given the strongly time-variable nature of TRAPPIST-1~h's two transmission spectra (Figure~\ref{fig:transmission_spectra_reduction_comparison}), we test for stellar contamination in our retrieval models for both Visit 1 and Visit 2. Specifically, we test models with a flat, featureless spectrum, stellar contamination, and an atmosphere jointly with stellar contamination. Alongside the retrievals on the TRAPPIST-1~h visits, we additionally consider Visit 2 decontaminated by TRAPPIST-1~b with a series of atmosphere-only models. All retrievals use the highest-resolution $R \sim 51$ variant of the \texttt{FIREFly} TRAPPIST-1~h transmission spectrum. This choice ensures sensitivity to any molecular bands with minimal information loss compared to lower resolution (e.g. \citealt{Schmidt2025} found decreased sensitivity to CH$_4$ bands for data resolutions as low as $R = 25$).

We consider stellar contamination within our retrievals using a two-heterogeneity model (i.e. including both cold and hot active regions), as previously applied to TRAPPIST-1~b's transmission spectrum \citep{Lim2023}. The five parameters defining the stellar contamination are the stellar photosphere temperature, $T_{\rm{phot}}$, the hot (`faculae') and cold (`spot') region temperatures, $T_{\rm{fac}}$ and $T_{\rm{spot}}$, and their respective heterogeneity covering fractions, $f_{\rm{fac}}$ and $f_{\rm{spot}}$. The retrieval with only stellar contamination (i.e. no planetary atmosphere) also includes an additional parameter for the planetary radius, $R_{\mathrm{p, \, ref}}$, for a total of 6 free parameters. The stellar spectra of the active regions and the photosphere are calculated from interpolated \texttt{PHOENIX} models \citep{Husser2013} via the \texttt{PyMSG} package \citep{Townsend2023}. For TRAPPIST-1's fixed stellar properties, we use the radius, effective temperature, and surface gravity from \citet{Agol2021} ($R_{*} = 0.12\,R_{\odot}$; $T_{\rm{eff}}$ = 2566\,K; $\log_{10} g_{*}$ = 5.2396) and the metallicity from \citet{Gillon2017} ([Fe/H] = $0.04$). The priors for the stellar parameters are summarized in Table~\ref{tab:retrieval_priors}.

\begin{deluxetable}{lcc}[t!]
\centering
\tablewidth{0pt}
\tablecaption{Atmospheric Retrieval Parameters and Priors \label{tab:retrieval_priors}}
\tablehead{
Parameter & \colhead{Prior}
}
\startdata
    \multicolumn{2}{l}{\textbf{Stellar Contamination Parameters}} \\[2pt]
    Photosphere Temperature ($T_{\rm{phot}}$) & $\mathcal{N}(2566, 50^{2})$\,K \\
    Cold Region Temperature ($T_{\rm{spot}}$) & $\mathcal{U}(2300, 2716)$\,K \\
    Hot Region Temperature ($T_{\rm{fac}}$) & $\mathcal{U}(2416, 3079)$\,K \\
    Cold Region Covering Fraction ($f_{\rm{spot}}$) & $\mathcal{U}(0, 0.5)$ \\
    Hot Region Covering Fraction ($f_{\rm{fac}}$) & $\mathcal{U}(0, 0.5)$ \\[2pt]
    \multicolumn{2}{l}{\textbf{Atmosphere Parameters}} \\[2pt]
    Reference Reference Radius ($R_{\mathrm{p, \, ref}}$) & $\mathcal{U}(0.9605, 1.2995)\,R_{\Earth}$ \\
    Surface Pressure ($\log_{\rm{10}} (P_{\rm{surf}}$ / bar)) & $\mathcal{U}(-7, 2)$ or $\mathcal{U}(-7, 0)$ \\
    Atmospheric Temperature ($T$) & $\mathcal{U}(200, 900)$\,K \\
    Volume Mixing Ratios ($\log_{\rm{10}} X_i$) & $\mathcal{CLR}(-12, 0)$ \\
    Haze Power-law Exponent ($\gamma$) & $\mathcal{U}(-20, 2)$ \\
    Rayleigh Enhancement Factor ($\log_{\rm{10}} a$) & $\mathcal{U}(-4, 8)$ \\[2pt]    
    \hline
\enddata
\tablecomments{The Gaussian prior for $T_{\rm{phot}}$ is expressed as $\mathcal{N}(\mu, \sigma^2)$, where $\mu$ and $\sigma$ are the mean and standard deviation, respectively, for the stellar effective temperature. Multi-gas atmosphere models have the mixing ratios of N$_2$, H$_2$O, CH$_4$, CO$_2$, CO, NH$_3$, and SO$_2$ as free parameters, while single-gas models have an assumed 100\% composition without these parameters. `CLR' refers to the centered log-ratio prior, whereby any gas can \emph{a priori} be the dominant background gas \citep[e.g.][]{Benneke2012}. There planetary reference radius is defined at a pressure of 1\,bar. The upper limit on $P_{\rm{surf}}$ is 100\,bar when refraction is neglected or set to 1\,bar to roughly approximate the maximum pressure that can be probed for TRAPPIST-1~h due to refraction. 
}
\end{deluxetable}

\begin{deluxetable}{lcccccc}[t!]
\centering
\tablewidth{0pt}
\tablecaption{Retrieval Model Statistics \label{tab:retrieval_stats}}
\tablehead{
Model & $N_{\rm{param}}$ & $\ln \mathcal{Z}$ & $\chi^2$ & d.o.f. & $\chi^2_{\nu}$
}
\startdata
    \hspace{1pt} \textbf{Visit 1} & & & & \\
    \hspace{4pt} Flat & 1 & 652.3 & 196.1 & 87 & 2.25 \\
    \hspace{4pt} Stellar Contam. & 6 & 659.4 & 157.8 & 82 & 1.92 \\
    \hspace{4pt} Stellar Contam. + & 17 & 663.0 & 131.0 & 71 & 1.85 \\
    \hspace{4pt} Atm. (no refraction) & & & & & \\
    \hspace{4pt} Stellar Contam. +  & 17 & 655.4 & 152.3 & 71 & 2.15 \\
    \hspace{4pt} Atm. (with refraction) & & & & & \\[2pt]
    \hspace{1pt} \textbf{Visit 2} & & & & \\
    \hspace{4pt} Flat & 1 & 668.7 & 73.0 & 86 & 0.85 \\
    \hspace{4pt} Stellar Contam. & 6 & 665.8 & 72.1 & 81 & 0.89 \\
    \hspace{4pt} Stellar Contam. + & 17 & 664.4 & 72.2 & 70 & 1.03 \\
    \hspace{4pt} Atm. (no refraction) & & & & & \\
    \hspace{4pt} Stellar Contam. + & 17 & 664.6 & 72.0 & 70 & 1.03 \\
    \hspace{4pt} Atm. (with refraction) & & & & & \\[2pt]
    \hspace{1pt} \textbf{Visit 2 (decontam.)} & & & & \\
    \hspace{4pt} Flat & 1 & 632.1 & 86.3 & 86 & 1.00 \\
    \hspace{4pt} 100\% CH$_4$ & 5 & 631.1 & 86.3 & 82 & 1.05 \\
    \hspace{4pt} 100\% NH$_3$ & 5 & 631.2 & 86.3 & 82 & 1.05 \\
    \hspace{4pt} 100\% H$_2$O & 5 & 631.6 & 86.3 & 82 & 1.05 \\
    \hspace{4pt} 100\% SO$_2$ & 5 & 631.6 & 86.3 & 82 & 1.05 \\
    \hspace{4pt} 100\% CO & 5 & 632.1 & 86.17 & 82 & 1.05 \\
    \hspace{4pt} 100\% CO$_2$ & 5 & 632.1 & 86.2 & 82 & 1.05 \\
    \hspace{4pt} Titan-like & 6 & 632.2 & 86.3 & 81 & 1.06 \\
    \hspace{4pt} Multi-gas & 12 & 631.3 & 86.1 & 75 & 1.15 \\[2pt]
    \hline
\enddata
\tablecomments{$\mathcal{Z}$ is the Bayesian evidence, d.o.f. is the degrees of freedom ($N_{\rm{data}} - N_{\rm{param}}$), and $\chi^2_{\nu}$ is the reduced chi squared. The `multi-gas' retrieval model for Visit 2 (decontaminated) is the same model as `Atmosphere (with refraction)', but without stellar contamination.}
\end{deluxetable}

Our retrieval treatment for planetary atmospheres considers both multi-gas models, spanning a range of possible compositions, and simple single-gas models. For Visit 1, Visit 2, and the decontaminated Visit 2, we run multi-gas retrievals with the volume mixing ratios of 7 gases (N$_2$, H$_2$O, CH$_4$, CO$_2$, CO, NH$_3$, and SO$_2$) as free parameters. An 8$^{\rm{th}}$ gas (H$_2$ + He in a 0.8547:0.1453 ratio) is included but not a free parameter since mixing ratios must sum to unity. In the multi-gas model, any of these 8 gases can dominate the atmospheric composition due to the use of the background-gas agnostic centered log-ratio prior (e.g. \citealt{Benneke2012}). The single-gas models (only used for the decontaminated Visit 2 spectrum) investigate atmospheres with 100\% pure H$_2$O, CH$_4$, CO$_2$, CO, NH$_3$, or SO$_2$, respectively. We also ran a `Titan-like' model for the decontaminated Visit 2 with an assumed N$_2$ background gas and the CH$_4$ abundance as a free parameter. Each model atmosphere ranges from $10^{-7}$--$100$\,bar, split into 100 isothermal layers spaced uniformly in log-pressure, with a freely-fit effective surface pressure (corresponding to either a solid surface or cloud-top). The single-gas models allow us to quantify the range of surface pressures that can be ruled out for the decontaminated Visit 2 spectrum. Finally, we fit for the atmospheric radius at the 1\,bar reference pressure, which sets the overall spectral baseline. The priors for the atmosphere parameters are also listed in Table~\ref{tab:retrieval_priors}.

For the atmosphere models, the molecular cross sections are from the opacity database in \POSEIDON v1.2 \citep{Mullens2024}. Here, our TRAPPIST-1~h retrievals employ the following ExoMol \citep{Tennyson2018,Tennyson2024} line lists: H$_2$O \citep{Polyansky2018}, CH$_4$ \citep{Yurchenko2024}, CO$_2$ \citep{Yurchenko2020}, CO \citep{Li2015}, NH$_3$ \citep{Coles2019}, and SO$_2$ \citep{Underwood2016}. We also consider continuum opacity from collision-induced absorption (CIA) from H$_2$-H$_2$, H$_2$-He, and various pairs with N$_2$, from HITRAN \citep{Karman2019}. All our retrieval models calculate model transmission spectra using these opacities at a resolving power of $R =$ 20,000 from 0.46--6.0\,$\micron$ and explore their parameter space using 2,000 \texttt{PyMultiNest} \citep{Feroz2009,Buchner2014} live points.

The physics of refraction can also play an important role for transiting planets on wide orbits around small stars, such as TRAPPIST-1~h. Specifically, transiting planets with high $a/R_s$ exhibit a maximum pressure that can be probed above which stellar rays cannot plausibly leave the finite-sized stellar disk and still reach a distant observer \citep{Misra2014, Betremieux2015, Robinson2017}. For the system parameters of TRAPPIST-1~h, and a 100\% N$_2$ atmosphere, refractive limit imposes a maximum pressure of 0.1--1\,bar (depending on temperature, using the analytic expressions from \citealt{Robinson2017b}). Therefore, we additionally explore retrievals with a maximum surface pressure of 1\,bar to roughly approximate the impact of refraction on our retrieval inferences. We stress that this is only an approximation to a full ray-tracing treatment, and while TRAPPIST-1 h could theoretically possess an atmosphere thicker than 1 bar, we would not see it as such in transit.

\subsubsection{Retrieval Results} \label{sec:retrieval_results}

\begin{figure*}
    \centering
    \includegraphics[width=0.7\linewidth]{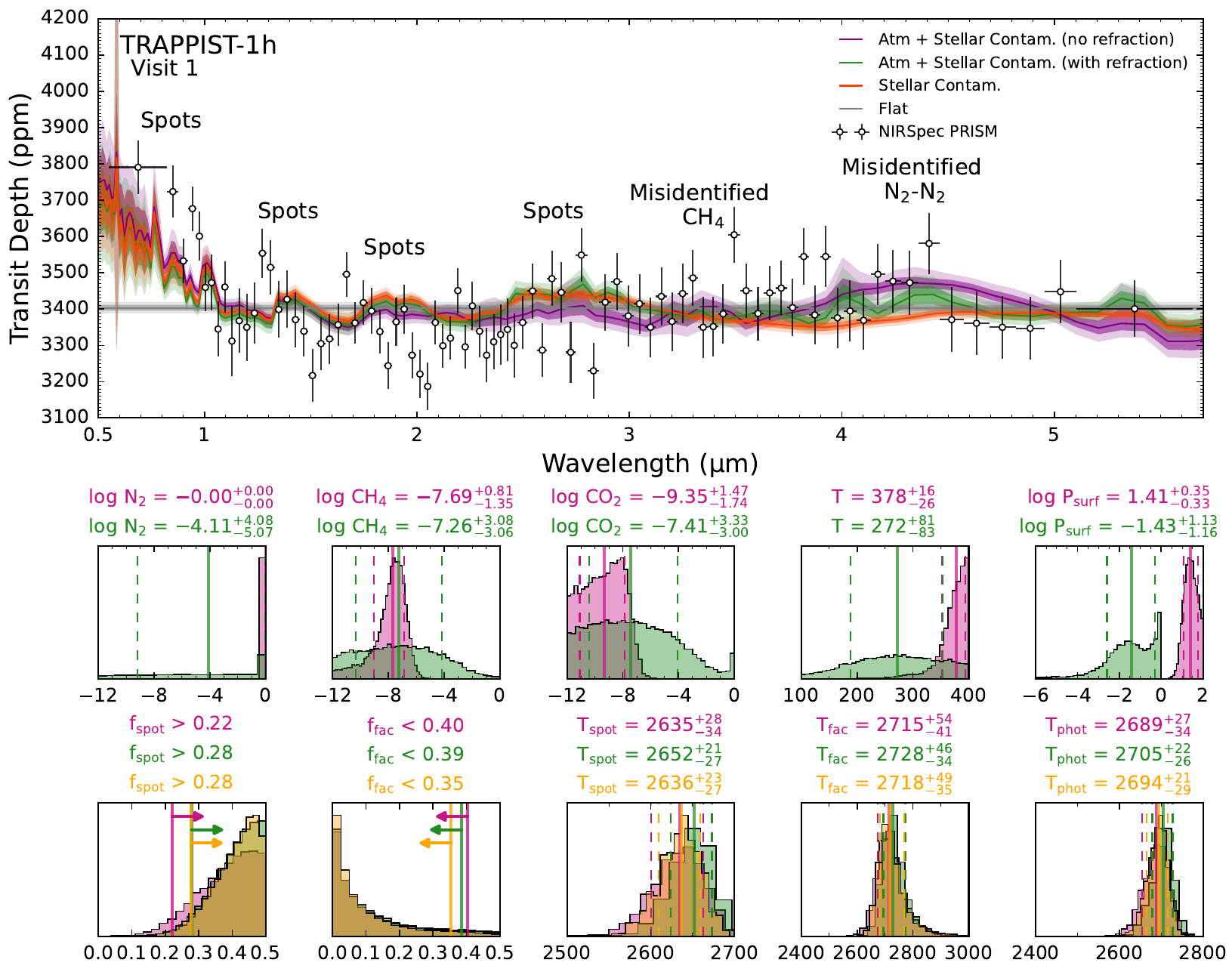}
    \includegraphics[width=0.7\linewidth]{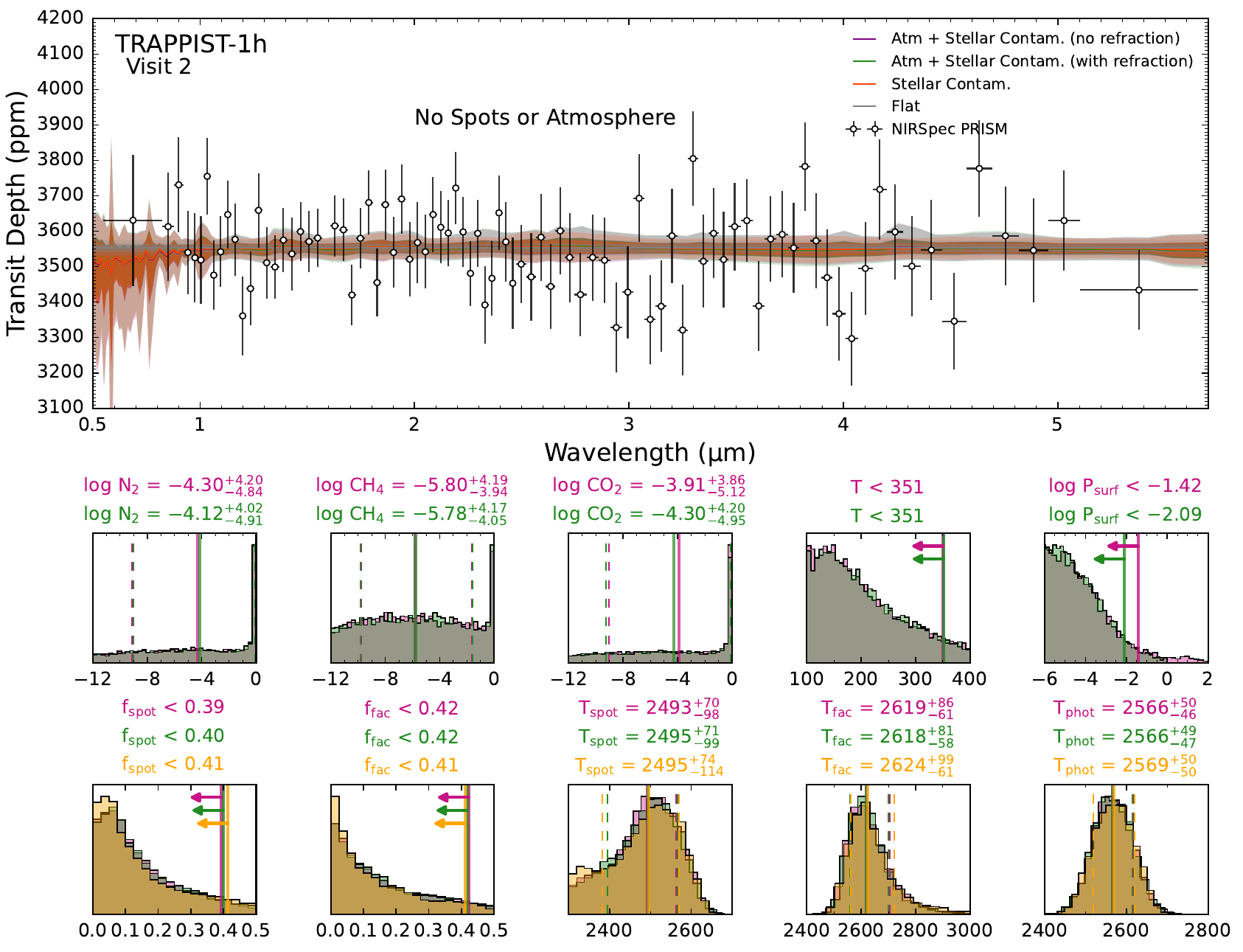}
    \caption{
    Retrieval results for TRAPPIST-1~h. Full width panels: retrieval model transmission spectra for Visit 1 (top) and Visit 2 (bottom) for three retrieval models: (i) stellar contamination alone (orange); stellar contamination and an atmosphere neglecting refraction (purple); and (iii) the same, but including refraction (green). For each model, the median retrieved spectra (solid lines) and 1$\sigma$ and 2$\sigma$ credible intervals (dark and light contours) are overlaid. Square panels: corresponding posterior distributions for the atmosphere and stellar parameters. The Visit 1 atmosphere model without refraction erroneously identifies an N$_2$-rich thick atmosphere solution (left, purple histograms; likely due to inaccurate stellar models being compensated by N$_2$-N$_2$ collision-induced absorption), but this is ruled out when refraction is included for Visit 1 (left, green histograms) and by Visit 2's independent constraints (right histograms).
    }
    \label{fig:retrieval_spectra}
\end{figure*}

\begin{figure}
    \centering
    \includegraphics[width=0.5\linewidth]{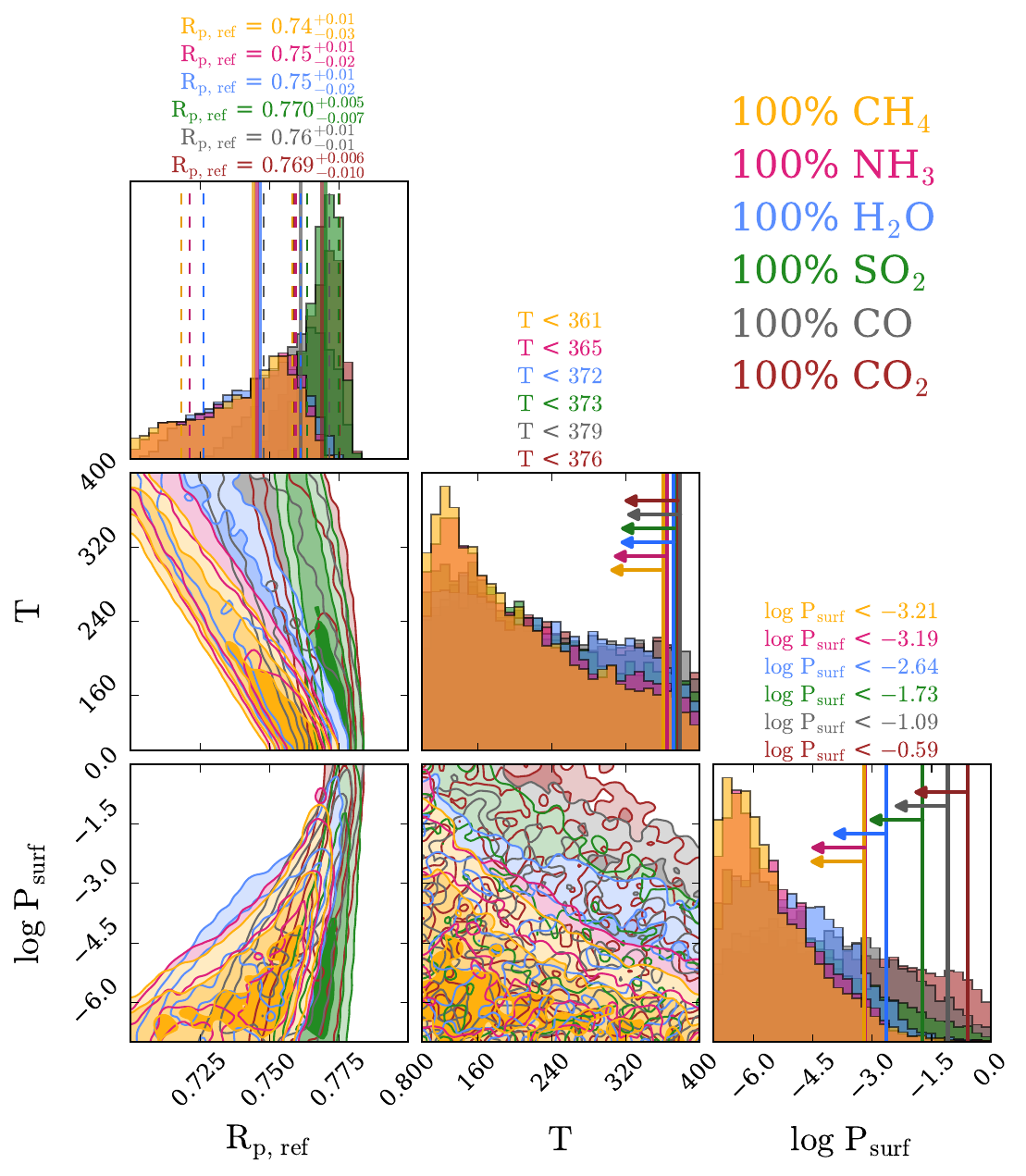}
    \caption{TRAPPIST-1~h atmosphere constraints from the decontaminated Visit 2 transmission spectrum. A subset of the corner plots for 6 single-gas retrievals are overplotted: 100\% CH$_4$ (orange), NH$_3$ (pink), H$_2$O (blue), SO$_2$ (green), CO (grey), and CO$_2$ (brown). While no atmospheric features are detected, 95\% upper limits (arrows and associated text labels) can be placed on the allowable surface pressure for each composition.}
    \label{fig:retrieval_atmosphere_constraints}
\end{figure}

\begin{figure*}
    \centering
    \includegraphics[width=\textwidth]{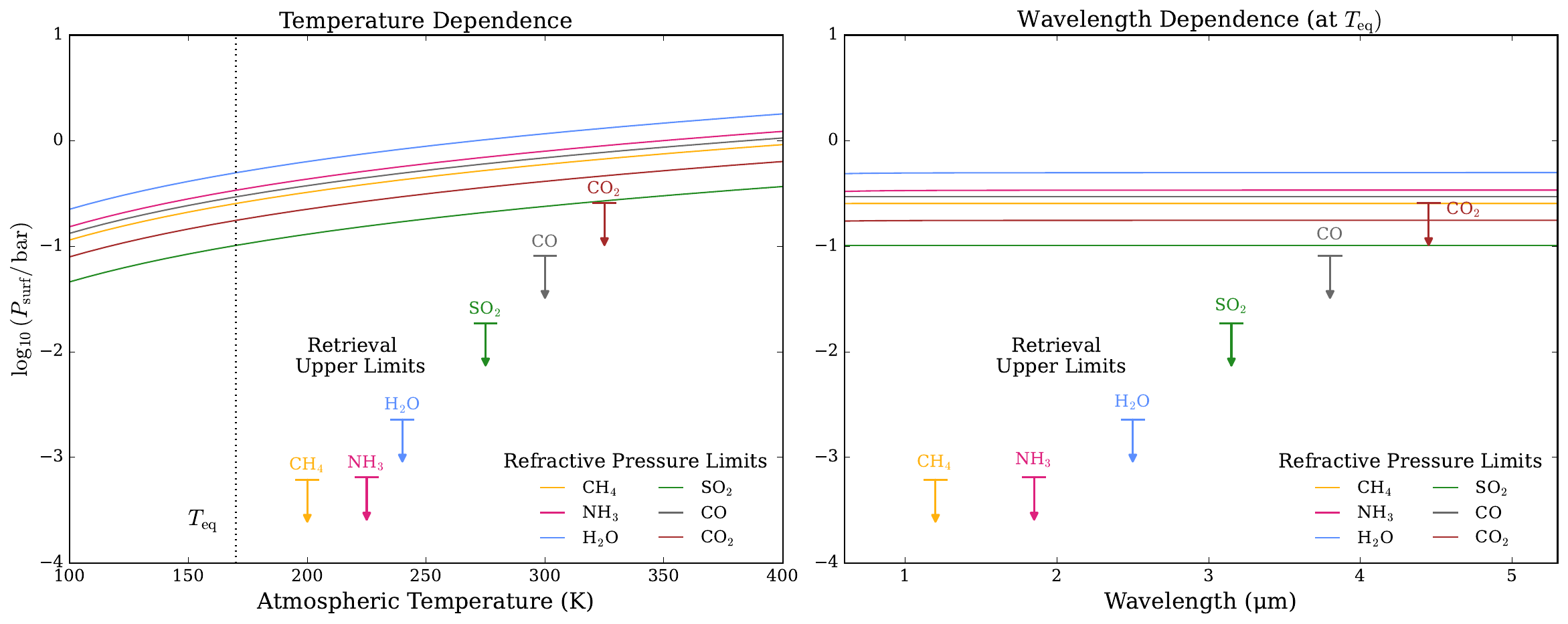}
    \caption{Surface pressure limits vs the maximum accessible pressures due to refraction. Left: comparison between the retrieved 95\% upper limits for various single-gas atmospheres (downward arrows) and the temperature-dependent maximum pressure that can be probed for a clear atmosphere with the corresponding composition (curves, after Equation~15 in \citealt{Robinson2017b}). The temperature-dependent refractive limits are shown for wavelength-averaged refractivities from 0.6--5.3\,$\micron$, and TRAPPIST-1h's equilibrium temperature ($\approx 170\,K$) is annotated. Right: the same, but evaluated at TRAPPIST-1h's equilibrium temperature and showing the (weak) wavelength-dependence of the maximum pressure due to refraction.
    The x-axis locations of the upper limit arrows are arbitrary. With the exception of CO$_2$, the retrieval upper limits are more stringent than the surfaces induced by refraction, and hence thick clear atmospheres can be largely ruled out.
    }
    \label{fig:refraction_limits}
\end{figure*}

Our retrieval analysis for TRAPPIST-1~h's Visit 1 transmission spectrum shows clear evidence of stellar contamination. Comparing a flat line model to a model with stellar contamination only (no atmosphere) results in a clear preference for stellar contamination (Bayes factor of 1212, and $\chi^2_{\nu} = 1.92$ vs. 2.25; see Table~\ref{tab:retrieval_stats}), with spots $\approx 80$\,K colder than the photosphere covering $> 28$\% of the stellar hemisphere (Figure~\ref{fig:retrieval_spectra}, lower left histograms). The statistical improvement for the stellar contamination model vs a flat line arises from unocculted starspots producing a slope shortwards of 1\,$\micron$ and various bands associated with H$_2$O absorption in the stellar spots (see Figure~\ref{fig:retrieval_spectra}, top panel). However, the stellar contamination model cannot explain a cluster of elevated transit depths from 4.2--4.4\,$\micron$ and under-predicts most of the transit depths shortwards of 1\,$\micron$. The remaining residuals for the stellar contamination model ($\chi^2_{\nu} = 1.92$) are likely caused by inaccuracies in the assumed M-dwarf stellar models (e.g. outdated molecular line lists in the \citealt{Husser2013} models), as has been highlighted by similar difficulties fitting stellar contamination models to transmission spectra of TRAPPIST-1~e \citep{Espinoza2025}.

The large residuals seen in Visit 1 for the stellar contamination model can result in an unphysical atmospheric solution when planetary atmospheres are jointly fit with stellar inhomogeneities. Using standard retrieval priors for a joint stellar contamination + atmosphere model (i.e. neglecting refraction) results in an $\sim$ 10\,bar N$_2$-dominated atmosphere with $\sim$ 10\,ppb CH$_4$ (Figure~\ref{fig:retrieval_spectra}, upper histograms), resulting in an improved fit compared to stellar contamination alone ($\chi^2_{\nu} = 1.85$ vs 1.92). The better fit is due to (misidentified) CH$_4$ absorption at 3.3\,$\micron$ and a broad N$_2$-N$_2$ CIA feature from 3.7--5.2\,$\micron$. However, such a thick atmosphere cannot be probed in transmission geometry for TRAPPIST-1~h due to refraction, which imposes a maximum effective surface pressure of $\sim$ 1\,bar for this planet \citep{Robinson2017b}. When we explicitly include this physical constraint on the allowed surface pressure in our retrievals, we no longer find any evidence for an atmosphere on TRAPPIST-1~h. This finding is further supported by the absence of any atmospheric features in the Visit 2 spectrum (see below), which demonstrates that the residuals in Visit 1 are likely stellar in origin. These results highlight both an important failure mode in joint stellar + atmosphere retrievals for rocky planets transiting ultra-cool M dwarf stars and the importance of accounting for the effect of refraction in atmospheric retrievals for rocky planets with larger values of $a/R_s$.

Unlike TRAPPIST-1~h's first Visit, the Visit 2 spectrum shows no evidence for stellar contamination nor any planetary atmosphere features (Figure~\ref{fig:retrieval_spectra}, bottom panels). The statistically favored model for Visit 2 is a flat line ($\chi^2_{\nu} = 0.85$; see Table~\ref{tab:retrieval_stats}). However, the flatness of the Visit 2 spectrum does allow constraints on the surface pressure of possible atmospheres. From the joint stellar contamination and planetary atmosphere model including the prior from refraction, we find a surface pressure upper limit of $\log_{10} P_{\rm{surf}} < - 2.09$, or $<$ 8\,mbar (95\% credible region). This stringent constraint on TRAPPIST-1~h's atmospheric surface pressure, during a fortuitous epoch with little stellar contamination, confirms that the atmospheric solution seen for Visit 1 is merely a mirage.

Finally, our retrievals of the TRAPPIST-1~h Visit 2 decontaminated by TRAPPIST-1~b confirm that no atmospheric features are present. As with the Visit 2 (non-decontaminated) spectrum, a flat line provides a better fit than any of the 100\% molecular composition models or the multi-gas model (Table~\ref{tab:retrieval_stats}). Given that the data are statistically flat, but many of the 100\% molecular compositions would produce significant bands for a clear atmosphere (e.g. H$_2$O, CH$_4$, NH$_3$), the atmospheric retrievals must add a surface to truncate spectral features. Figure~\ref{fig:retrieval_atmosphere_constraints} demonstrates that the strongest surface pressure limits are for atmospheres with pure CH$_4$ ($<$ 0.6\,mbar), NH$_3$ ($<$ 0.6\,mbar), H$_2$O ($<$ 2\,mbar), SO$_2$ ($<$ 19\,mbar), or CO ($<$ 81\,mbar). We assessed the sensitivity of our results to using a lower data resolution by repeating the pure CH$_4$ retrieval with the low-resolution $R \sim 17$ data variant, finding the CH$_4$ constraint weakens to $\log P_{\rm{surf}} <$ 5\,mbar. This reaffirms our choice of the $R \sim 51$ data for our retrievals to ensure the most stringent atmospheric constraints. Finally, we find that a Titan-like atmosphere (N$_2$-dominated with CH$_4$ as a minor component) yields a 95\% upper limit on the CH$_4$ abundance of $\approx$ 10\% ($\log_{10}$ CH$_4$ $<$-1.02), but offers no surface pressure constraints (i.e. even a clear 1\,bar atmosphere would still produce a flat spectrum consistent with the Visit 2 data) --- consistent with Section~\ref{subsec:forward}. 

We compare our surface pressure upper limits for each single-gas model with the maximum pressure that can be probed by refraction for each composition in Figure~\ref{fig:refraction_limits}. These temperature and wavelength-dependent refractive pressure limits are calculated via Equation~15 in \citealt{Robinson2017b} using the wavelength-dependent refractivities for CH$_4$, NH$_3$, H$_2$O, SO$_2$, CO, and CO$_2$ implemented within \POSEIDON \citep{Hohm1994,Sneep2005,Hill1986,Haynes2014}. We find that the refractive limits are generally at higher pressures than the upper limits from our retrievals, which demonstrates that a thick clear atmosphere made of 100\% of these gases would not be rendered sufficiently featureless due to refraction. The one exception is a clear pure CO$_2$ atmosphere, for which the refractive limit is consistent with our non-detection of an atmosphere. However, a pure CO$_2$ atmosphere would, as noted in Section~\ref{subsec:forward}, be unphysical for a cold planet like TRAPPIST-1~h.

In summary, our retrieval analysis finds that thick clear atmospheres dominated by CH$_4$, NH$_3$, H$_2$O, SO$_2$, or CO are ruled out by our TRAPPIST-1~h Visit 2 data, but a Titan-like composition \citep[e.g.][]{Mandt2022} remains viable. The latter scenario will require additional transit observations of TRAPPIST-1~h to assess its viability. While a thick clear CO$_2$ atmosphere is allowed by our retrievals, such an atmosphere would be expected to condense onto the surface \citep{Turbet2018} and hence is unphysical. Our flat spectrum for TRAPPIST-1~h cannot rule out thick atmospheres with high-altitude clouds, which would be expected from 3D General Circulation Models \citep[e.g.][]{Turbet2023}.

\section{Host Star Characterization}\label{sec:star}

Despite TRAPPIST-1 being a kinematically old star, its daily flare activity is well documented \citep[e.g.,][]{Vida2017,Paudel2018, Maas2022,Howard2023, Lim2026}. As such, it is unsurprising that each JWST NIRSpec visit presents unique stellar phenomena that complicate the interpretation of the transmission spectrum of TRAPPIST-1 h. We detect unocculted thermal/compositional inhomogeneities in Visit 1, as evidenced by the slope on the blue end of the transmission spectrum and the inverted water bands throughout (Sec. \ref{subsec:TLS}). During Visit 2, a flare preceded the transits of both planets h and b. The decay phase exhibited a quasi periodic behavior that lasted through the planet transits and the end of the observation. We analyze this event and characterize the stellar inhomogeneity below. 

In addition to these observations, we conducted a 5-day contemporaneous ground based activity monitoring campaign with the KOSMOS spectrograph mounted on the Apache Point Observatory's 3.5-meter telescope. We describe these observations of the star's strong chromospheric variations in Appendix \ref{sec:KOSMOS}.

\subsection{Flare Analysis}

We visually identified a flare in the second NIRSpec visit, preceding the coincident transits of planets b and h, evidenced by its characteristic steep initial rise and gradual decay. We created light curves for the flux in various chromospheric emission lines and continuum broadband passes for a detailed look at the behavior of the event and for comparison to previously documented flares on TRAPPIST-1. 

In this analysis, we interpolated the light curve models of the high resolution \texttt{FIREFLy} reduction along the wavelength axis, and then resampled it onto the native resolution data, and divided out the systematics model. With each detrended light curve, we created a quiescent spectrum and a flare-only spectrum. To do this, we first binned the native $\sim$1.3 s cadence of the observations to $\sim$30 s to increase the signal to noise ratio by 3.3--5.4$\times$, similar to the previous study of TRAPPIST-1 flares measured with NIRSpec \citep{Howard2023}. For each light curve, we then calculated the median out-of-flare flux from integrations preceding the flare (between 22 -- 85 min after the start of the observation), using this to normalize the baseline of each to zero. The quiescent spectrum was calculated by interpolating the flux calibrated spectrum (described in Appendix \ref{sec:abscal}) onto the wavelength solution for the light curves. To isolate the flare-only spectrum, we averaged integrations near the flare peak for each pixel, multiplied the value by the corresponding calibrated flux value and then subtracted the quiescent spectrum. 

\begin{figure}
    \centering
    \includegraphics[width=0.5\linewidth]{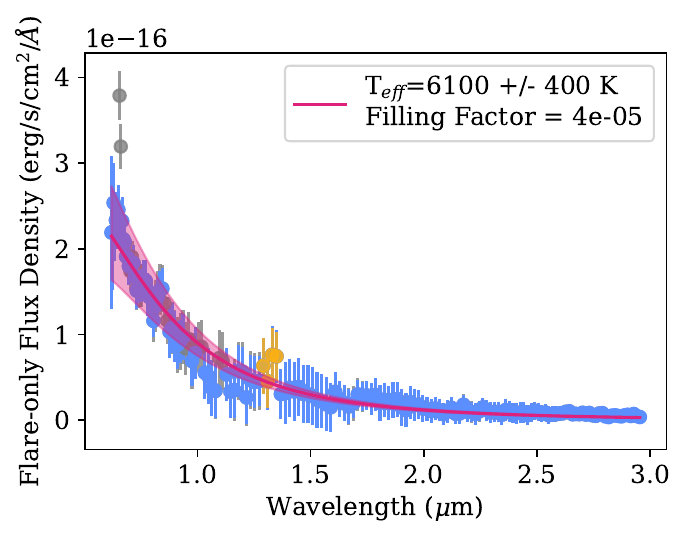}
    \caption{A blackbody curve fit to the continuum flare-only flux density (blue points) implies a temperature of the flare of 6100 $\pm$ 400 K (pink line, 1$\sigma$ range filled in transparent pink). The masked emission line points and the flux increase near 1.3 $\mu$m are shown in grey and orange, respectively. Masking the orange points near 1.3 $\mu$m yielded the same temperature and filling factor as including them in the fit.}
    \label{fig:flaretemp}
\end{figure}

Due to the low resolution of the NIRSpec instrument (wavelength bins range from $\sim$40-200 $\rm \AA$ between 0.6 and 1.5 $\mu$m), individual emission lines are unresolved. To compute the flare temperature, we approximated continuum flare-only flux by masking points containing chromospheric emission lines (H$\alpha$, \ion{He}{1}, Ca IRT, P$\epsilon$, P$\delta$, and He IRT). We note that H$\alpha$ ($\lambda$ = 0.6565 $\mu$m) is the only emission feature with significant flux increase above continuum levels (Figure \ref{fig:flaretemp}). The flare-only spectrum is dominated by continuum flux and displays a sharp rise towards the blue end, typical of flares, and the 0.6 -- 3 $\mu$m region is well approximated by the Rayleigh-Jeans tail of a blackbody curve. We fit for the effective flare temperature (T$_{eff}$) and the filling factor of the flare (X$_{eff}$; the fraction of the visible disk that is flaring) simultaneously with the following expression derived by \cite{Howard2023}:

\begin{equation}
    f_{\lambda,fl,\oplus}(X_{eff},T_{eff}) = X_{eff}\frac{R_\star^2}{d_\star^2}\pi B_{\lambda}(T_{eff})
\end{equation}

Where $f_{\lambda,fl,\oplus}$ is the flux received at the telescope, the stellar radius and distance are R$_\star$=0.1192 $\pm$0.0013 \citep{Agol2021} and d$_\star$=12.46 $\pm$ 0.02 pc \citep{Gaia2023}, and B$_{\lambda}$ is the Planck function. The best fit curve and 1$\sigma$ range yield T$_{eff}$=6100$\pm$400 K and X$_{eff}$=0.004\%, typical of M dwarf flares \citep{Kowalski2016} and specifically those observed on TRAPPIST-1 \citep[2900--7940 K,][]{Maas2022, Howard2023}. We note that the continuum spectrum contains an increase in flux near 1.3 $\mu$m, which is near where the detector saturates (between 1.1-1.3 $\mu$m) and the Brackett jump around 1.5 $\mu$m. It is therefore unclear if the feature is astrophysical or instrumental in origin, but masking these points yields a consistent flare temperature and filling factor, so we present the results with them included. A similar feature is also seen in previous TRAPPIST-1 flares observed with NIRSpec \citep[Flare 1, ][]{Howard2023}.

\subsubsection{Characterizing Flare Lines}

\begin{figure}
    \centering
    \includegraphics[width=0.5\linewidth]{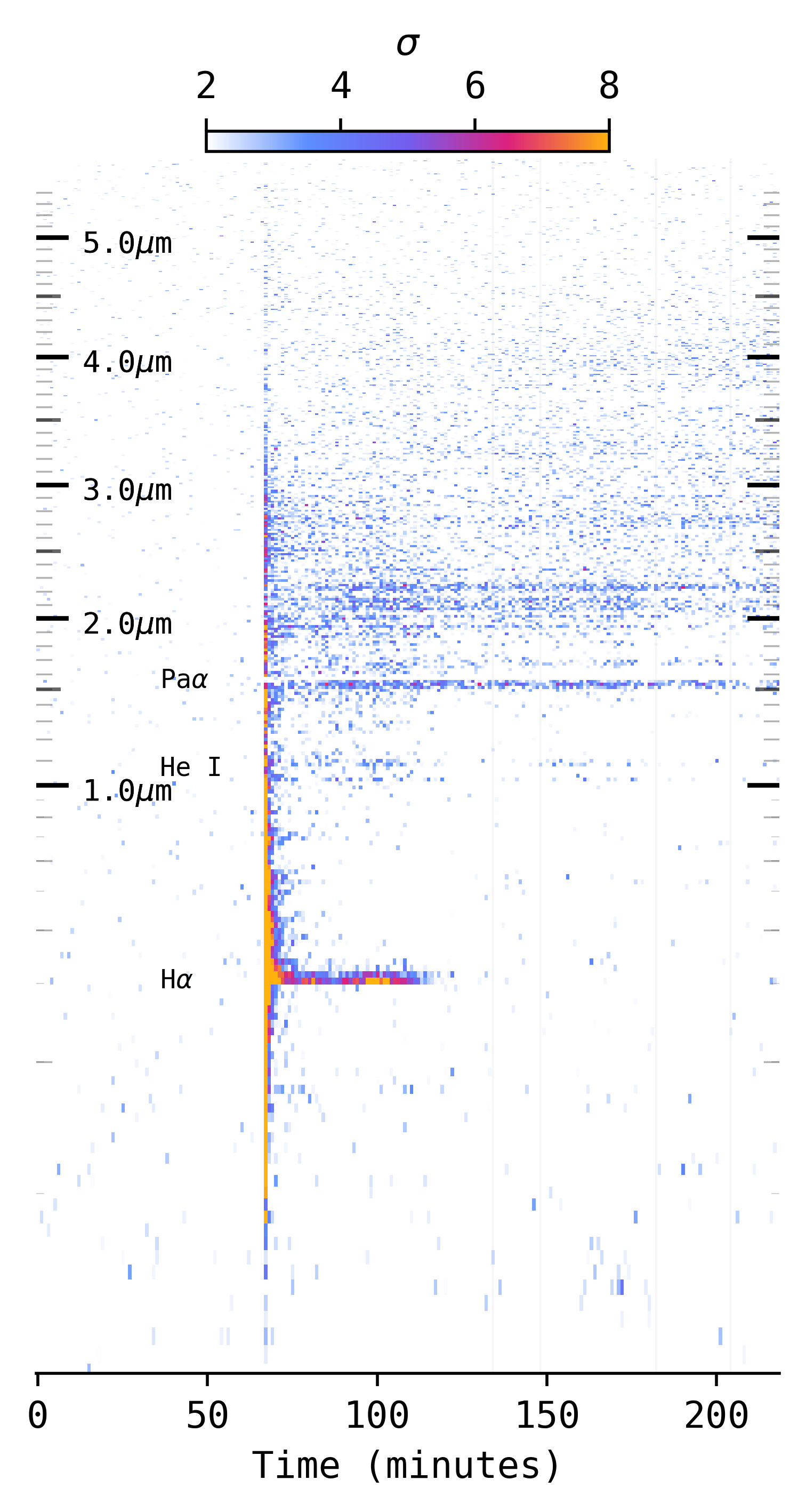}
    \caption{The transit-removed, linearly detrended, and 1-minute binned Visit 2 native resolution PRISM spectrophotometry, with the color axis representing the excess flux in units of standard deviations above the pre-flare quiescent noise level at each wavelength pixel. The colorbar is capped at 8$\sigma$ to accentuate the fainter residual structure. The flare shows a highly structured decay profile, with several lines remaining activated and above the pre-flare noise level for the full duration of the observation at high significance. The stellar flux remains elevated redward of 1 $\mu$m. The ingress/egress times of both transits are shown as light grey vertical lines. No other flares are apparent.}
    \label{fig:flare_isolated}
\end{figure}

We search for structure in the native-resolution, transit-removed, linearly-detrended, and 1-minute binned flare spectrophotometry, defined as the difference between the stellar spectrum at the flare peak and the quiescent spectrum. The excess flux at each wavelength channel is expressed in units of standard deviations above the quiescent noise level, making this approach highly sensitive to sharp continuum and emission-line features in the differential flare spectrum and to the evolving noise levels. Fig. \ref{fig:flare_isolated} shows this excess flare flux, with the flare peaking at well over 10$\sigma$ above the quiescent pre-flare level at all optical channels. There is highly significant non-blackbody excess flux immediately following the flare, with clear and prominent contributions from H$\alpha$ and possibly the neighboring blended 6678 \AA\ He I line that last for approximately 1 hr. Fluxes persist at anomalously elevated levels for the rest of the observation in narrow wavelength ranges at 1.5-1.57, 1.65-1.7, and 1.9-2.3 $\mu$m. An unmitigated bad pixel at 1.58 $\mu$m persists as a low-flux band neighboring a possibly associated high-flux band at 1.5 $\mu$m. The data also show temporarily elevated flux levels at 1.02 and 1.08 $\mu$m that fade out after 50 minutes, and briefly spike again 40 minutes later during the transit of planet b. 

\begin{figure*}
    \centering
    \includegraphics[width=0.9\linewidth]{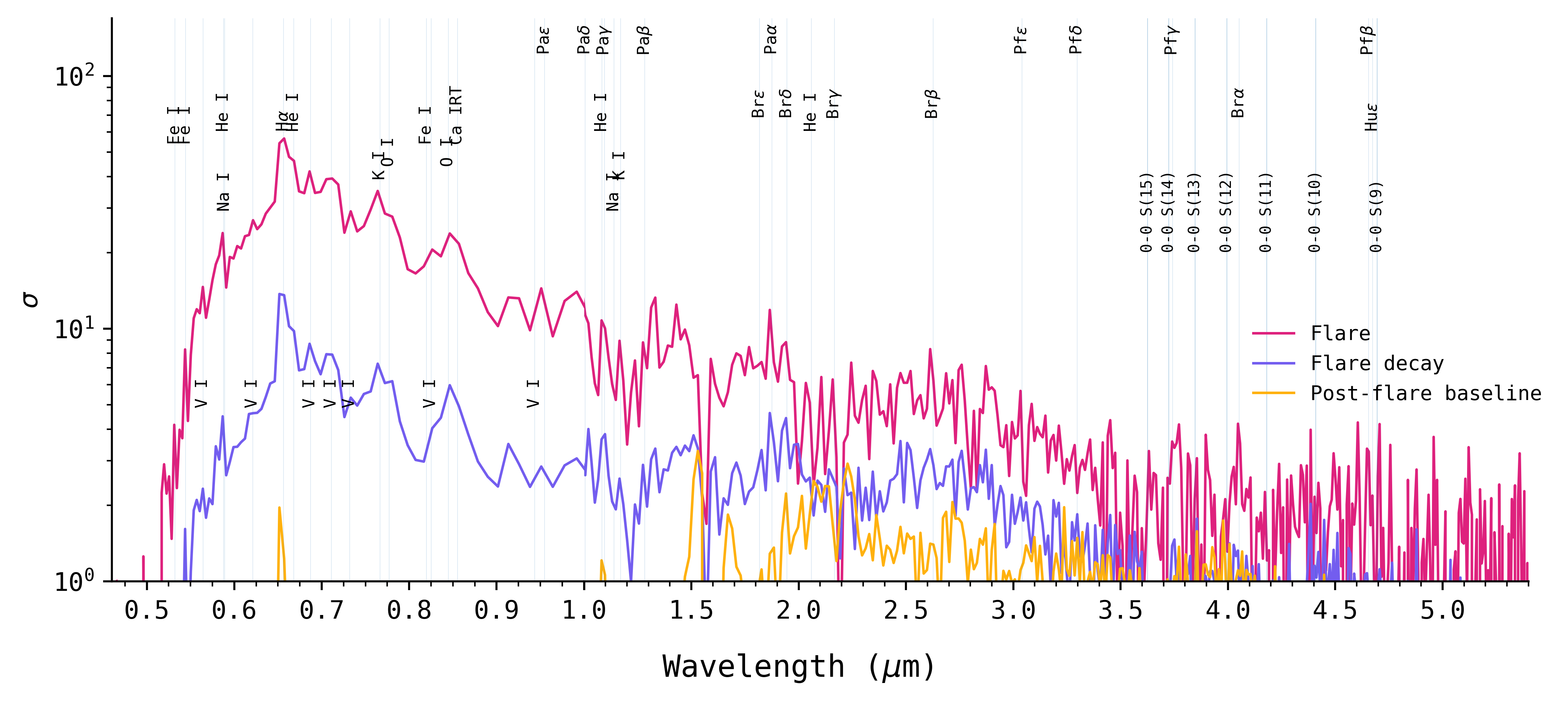}
    \caption{The 1-minute binned distilled flare spectrophotometry, obtained by subtracting the quiescent stellar spectrum from the stellar spectrum at the flare peak, is shown as a $\sigma$-significance above the quiescent noise level for each wavelength channel at native resolution. This differential spectrum isolates the continuum and emission-line enhancements associated with the flare, which appear as bright, highly prominent peaks across the entire wavelength range. Prominent features are labeled with plausible line identifications.}
    \label{fig:flare_line_ID}
\end{figure*}

In Fig. \ref{fig:flare_line_ID}, we show the flare maximum anomaly compared to the average of the anomaly of the post-flare data, and visually identify at least 43 separate and distinct spectral prominences, which survive for a few minutes after the flare maximum. Given PRISM's low wavelength resolution, these peaks are unresolved and highly diluted, despite all of them showing a $\geq$3$\sigma$ flux excess above the quiescent pre-flare level. We note a continuum-like lingering flux excess past 1.6 $\mu$m in the post-flare spectrum, perhaps due to flare-induced heating or structural changes on the stellar surface (e.g., the disappearance of part of a magnetic feature, as suggested by \citealt{Vasilyev2025}), which continues beyond the Visit 2 observation. To attempt to identify the diverse multi-wavelength flare peaks, we use the NIST atomic spectral database to manually search for strong lines at each anomalous peak \citep{nist_asd}. For each peak, if we identify a line in the database with a relative intensity of greater than 10,000, we label Fig. \ref{fig:flare_line_ID} with a gray vertical line. Though it may not be feasible in this work to confirm with certainty these plausible matches, most of our identified lines have precedent in the literature \citep[e.g.,][]{Howard2023} and are reasonable given the known opacity sources in the star's spectrum. In particular, we find peaks that align with the hydrogen Pfund ($\beta$ through $\epsilon$), Brackett ($\alpha$ through $\epsilon$), Paschen ($\alpha$ through $\epsilon$), Balmer ($\alpha$), and Humphreys ($\epsilon$) series transitions. We also identify several peaks that likely correspond to V~I and Fe~I transitions, which is unsurprising given the prominence of these opacity species in the stellar spectrum. We additionally identify two peaks possibly corresponding to K~I, O~I, and an Na~I peak that may be blended or confused with He~I. There are several unidentified peaks that appear near regions where C~I transitions are active, especially in the 1.2-3 $\mu$m range of interest. Lastly, we label the He~I 10830 \AA\ transition, which shows a bright, 10$\sigma$ peak during the flare, followed by 2-3$\sigma$-enhanced flux during the transit of planet b - a feature that appears to be unique to this line. If this slight brightening during transit is associated with the planet occulting the stellar disk, then this may suggest that the TLS effect is operating to dilute the transit depth due to relatively weaker 10830 \AA\ absorption outside the planet's transit chord.

\begin{figure}
    \centering
    \includegraphics[width=0.4\linewidth]{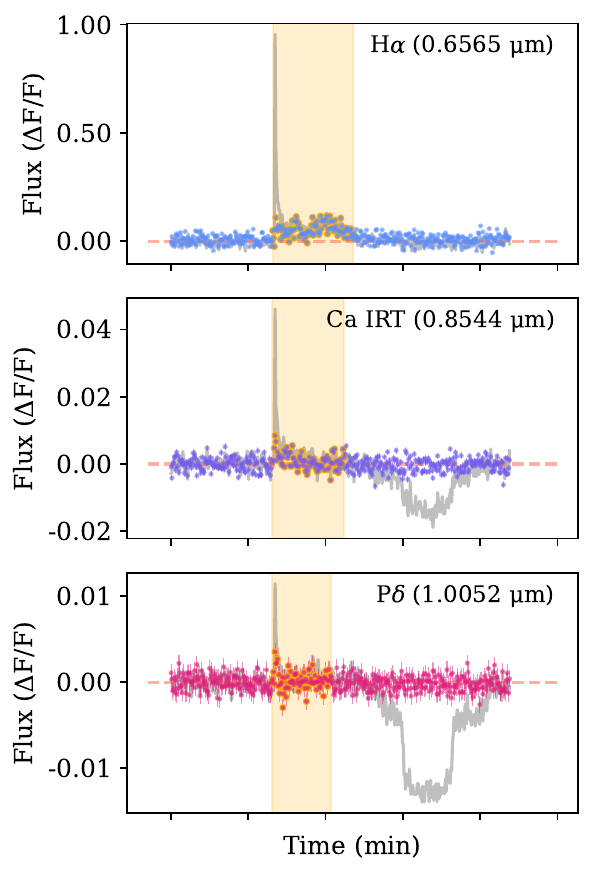}
    \caption{Light curves of detected chromospheric lines binned to $\sim$30 seconds. Colored dots show the extracted line-only flux that have been corrected for systematics and have the transits removed. The pre-corrected light curves (with continuum flux, planet transits, and systematics) are shown in grey. Flare duration is highlighted in yellow, and the baseline is marked with an orange dashed line. We note that Ca IRT and P$\delta$ are tentative detections, as the extracted flare amplitudes are each less than 1\% above the surrounding continuum.}
    \label{fig:flare_chromo}
\end{figure}

The element dispersion and low resolution of the NIRSpec instrument complicates the analysis of flare behavior in specific emission lines. To extract light curves for chromospheric emission lines in the 0.6 -- 3 $\mu$m region (H$\alpha$, \ion{He}{1}, Ca IRT, P$\epsilon$, P$\delta$, and He IRT), we summed the counts from the two pixels nearest the central wavelength of each line, as the size of the spectral resolution element is approximately 2.2 pixels. We then created reference continua by averaging the counts in nearby pixels ($+/-$ 2 from the flux measurement window) and subtracted the reference continuum to extract the light curve of the individual lines. The residual flux enhancement from \ion{He}{1}, P$\epsilon$, and He IRT are negligible ($<$0.1\%) relative to the baseline, so we exclude them from our analysis. Figure \ref{fig:flare_chromo} shows the resulting chromospheric line light curves. We qualify Ca IRT and P$\delta$ as tentative detections due to marginal (but detectable above the error bars) enhancements. H$\alpha$ is clearly detected.

The flare morphology in Figure \ref{fig:flare_chromo} for H$\alpha$ shows a secondary enhancement in flux during the decay phase that occurs 30 minutes after the initial rise. This suggests a complex flare or a decaying QPP, or potentially a flare arcade \citep[e.g.,][]{Kerr2020,Reep2020}. As described in Section \ref{subsub:firefly}, we fit this signal with a damped harmonic oscillator with a white-light amplitude of 400 $\pm$ 40 ppm, and a period of P = 2.15 $\pm$ 0.05 hrs. This is longer than the typical duration of QPPs in M dwarf flares, which range from several seconds to tens of minutes \citep[e.g.,][]{vandoorsselaere2016, million2021, Howard2022}. We fit this signal alongside our flare analysis.

In Table \ref{tab:flare}, we measure various properties of the flare in the chromospheric lines. To quantify the flare duration, we identified the start as the time when the initial rise exceeds the photometric noise and the end time when the cumulative flux of the extracted light curve reached 95\% of the total. The peak flare amplitude is computed as
\begin{equation}
    A_{fl}=\Delta F/F= \frac{F_{peak}-F_0}{F_0}
\end{equation}
where F$_{peak}$ is the highest value of the flare and F$_0$ is the median of the out-of-flare flux values \citep{hawley2014}. We used the flux-calibrated quiescent out-of-flare spectrum to measure the quiescent luminosity (L$_0$), integrating over the continuum-subtracted wavelength range for each line, then multiplying by 4$\pi$d$_\star^2\lambda_{eff}$ (where $\lambda_{eff}$ is the effective wavelength of each line).

The equivalent duration (ED) of a flare is defined as the amount of time needed for the quiescent star to emit the same amount of energy released by the flare. It is calculated via the following time integral:

\begin{equation}
    ED=\int_{t_0}^{t_f} \frac{F_{flare}-F_0}{F_0}dt
\end{equation}

where $t_0$ and $t_f$ are the start and stop times of the flare, F$_{flare}$ is the flare flux and F$_0$ is quiescent, out-of-flare flux.

The luminosity of the flare in a given line is then given by L$_{line}$=A$_{fl}$ $\times$ L$_0$ and the energy by E$_{line}$ = ED $\times$ L$_0$. Formal errors of the spectrum, distance, and light curve are propagated throughout to compute uncertainties on all reported values in Table \ref{tab:flare}.

\subsubsection{Characterizing Flare Continuum}

\begin{figure}
    \centering
    \includegraphics[width=0.4\linewidth]{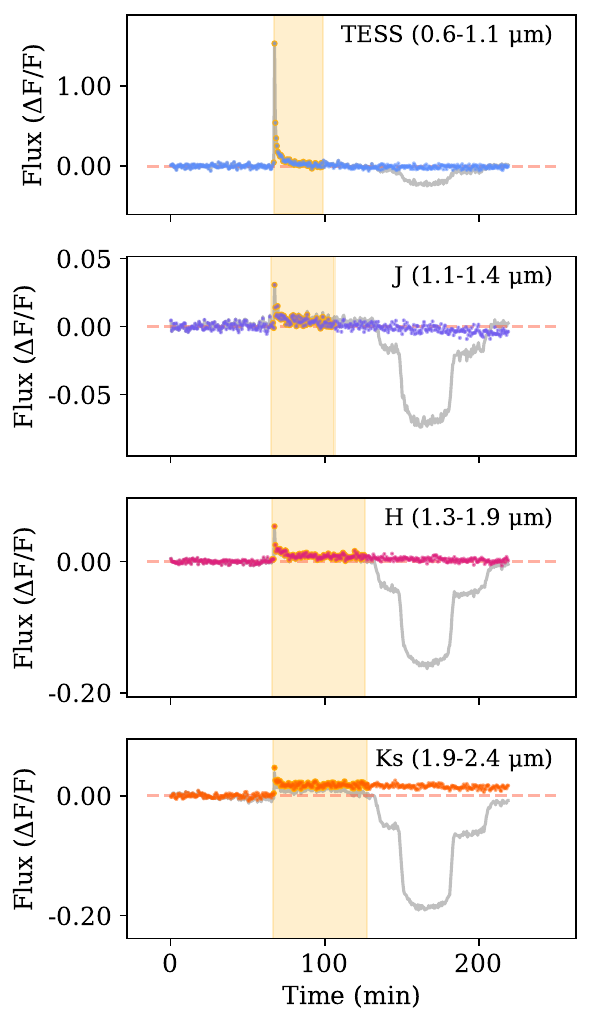}
    \caption{Continuum band light curves binned to $\sim$30 seconds. Detrended curves are shown as colored points. Light curves with systematics and planet transits still included are shown in gray for reference. Flare duration (encompassing 95\% of the cumulative flux) is highlighted in yellow, and the baseline is marked with an orange dashed line. }
    \label{fig:flare_bands}
\end{figure}

In order to more broadly compare this flare to others measured on TRAPPIST-1 with other instruments, we created light curves for the TESS (0.6 --1.1 $\mu$m), 2MASS J (1.1 -- 1.4 $\mu$m), H (1.3 --1 .9 $\mu$m), and Ks (1.9 --2.4 $\mu$m) bandpasses (time binned to 30 seconds). To do this, we convolved the flux-calibrated spectrum during each integration with each band's response function\footnote{Filter response functions were downloaded from the SVO Filter Profile Service:\url{https://svo2.cab.inta-csic.es/theory/fps/}} and then summied the counts (Figure \ref{fig:flare_bands}). To isolate the continuum, we excluded pixels containing flux from chromospheric lines (H$\alpha$, \ion{He}{1}, Ca IRT, P$\epsilon$, P$\delta$, and He IRT) or other potential spectral features or chromospheric flux enhancements (0.676 -- 0.745 $\mu$m, and 1.29 -- 1.35 $\mu$m). We then computed the flare properties in the same manner as for the lines, with the additional step of convolving the flux-calibrated quiescent spectrum with the response functions for the quiescent luminosity calculation.

Comparing this flare to the TRAPPIST-1 NIRSpec flare observations by \cite{Howard2023}, we find that our flare temperature is hotter by $\sim$1000--2000 K, and that the energy released is more localized in the continuum compared to the emission lines. H$\alpha$ has a 12\% enhancement above the continuum (compared to 22--34\% by \citealt{Howard2023} and $\sim$0.2\% by \citealt{Radica2024}), with the majority of the flux increase coming from the secondary rise $\sim$30 minutes after the initial spike of the flare. This lends itself to releasing 2--3$\times$ less energy in H$\alpha$ compared to those by \cite{Howard2023}. Conversely, we find that an order of magnitude more energy is released in the continuum, compared to the previously characterized flares. The flare amplitude in the TESS band, specifically, is higher in this flare, most likely due to the higher flare temperature. Our retrieved values for the TESS band flare energy and flare temperature agrees well with the energy-temperature relationship found by \cite{Howard2020}. We note that the increased scatter in the J band is due to flux saturation between 1.1 -- 1.3 $\mu$m. We also find that the Ks band retains an elevated flux level that does not return to the pre-flare baseline in the observing time. This is similar to trends observed in other TRAPPIST-1 flares measured with \textit{JWST}/NIRISS and analyzed in \cite{Vasilyev2025}.

\begin{deluxetable*}{cccccccccc}
\tablecaption{Line-emission and Continuum-emission Flare Properties \label{tab:flare}} 
\tablehead{
 \colhead{Line/Continuum Band} & 
 \colhead{$\lambda$} & 
 \colhead{Flare Duration} &  
 \colhead{A$_{fl}$} & 
 \colhead{log(L$_0$)} & 
 \colhead{ED} & 
  \colhead{log(L$_{line/band}$)}&
 \colhead{log(E$_{line/band}$)} & 
 \\
 & 
 ($\mu$m) & 
 (m) & 
 ($\Delta$F/F) & 
 (erg s$^{-1}$) & 
 (s) & 
 (erg s$^{-1}$)&
 (erg) 
}
\startdata
    \hline 
    H$\alpha$& 0.6565  &  52.0  &    0.117  $\pm$ 0.008  &  26.4 $\pm$  0.03  &  334  $\pm$  23  & 25.47  $\pm$  0.07  &  28.93  $\pm$  0.07 \\
    Ca IRT$^*$ &0.8544 &46.5 & 0.008 $\pm$ 0.001 &\nodata&\nodata&\nodata&\nodata\\
    P$\delta^*$ & 1.0052&37.9 & 0.004 $\pm$ 0.001 &\nodata&\nodata&\nodata&\nodata\\
    \hline
    TESS & 0.6 -- 1.1 & 31.8 & 1.535 $\pm$ 1.4236 & 29.34 $\pm$ 1.1 & 310 $\pm$ 288 & 29.52 $\pm$ 0.07 & 31.83 $\pm$ 0.06 \\
    J & 1.1 -- 1.4    & 40.9 & 0.031 $\pm$ 0.001 & 29.42 $\pm$0.01 & 21$\pm$ 1 & 27.91 $\pm$ 0.04 & 30.74 $\pm$ 0.04 \\
    H & 1.3 -- 1.9    & 60.1 & 0.054 $\pm$ 0.0002 & 29.42 $\pm$ 0.002 & 65 $\pm$ 2 & 28.15 $\pm$ 0.004 & 31.24 $\pm$ 0.004 \\
    Ks & 1.9 --2.4    & 59.1 & 0.047 $\pm$ 0.0002 & 29.18 $\pm$ 0.002 & 133 $\pm$ 4 & 27.86 $\pm$ 0.004 & 31.31 $\pm$ 0.004\\
\hline
\enddata
\tablecomments{Listed properties: Central wavelength for emission lines or filter bandpass, flare duration (quantified as the time between the initial rise and when the cumulative flux of the extracted light curve reached 95\% of the total), flare amplitude in relative flux, the quiescent luminosity of the continuum subtracted line or the spectrum convolved with listed filter profile, the equivalent duration, the luminosity of the flare in each line or band, and the energy of the flare in each line or band. \\An asterisk (*) denotes the tentative detection of Ca IRT and P$\delta$; the low resolution of the NIRSpec spectrum made it impossible to compute a continuum-subtracted line flux for either of these lines. We therefore were unable to compute L$_0$, ED, L$_{line}$, or E$_{line}$ for these features. }
\end{deluxetable*}

\subsection{Stellar Model Fitting}

We use the absolute flux calibrated stellar out-of-transit spectrum from both visits with \texttt{FIREFLy} (Appendix \ref{sec:abscal}) to characterize the host star and constrain photospheric heterogeneities. We follow the forward modeling methods we have used in similar work to quantify spot and faculae covering fractions (\citetalias{Lustig-YaegerFu2023} \citeyear{Lustig-YaegerFu2023}; \citetalias{MayMacDonald2023} \citeyear{MayMacDonald2023}; \citetalias{Moran2023} \citeyear{Moran2023}; \citealt{Kirk2024}; \citealt{Bennett2025b}). Given that the stellar surface and activity can evolve substantially over the 150 days between observations, we present the results for both visits.

\begin{figure*}
    \centering
    \includegraphics[width=0.9\textwidth]{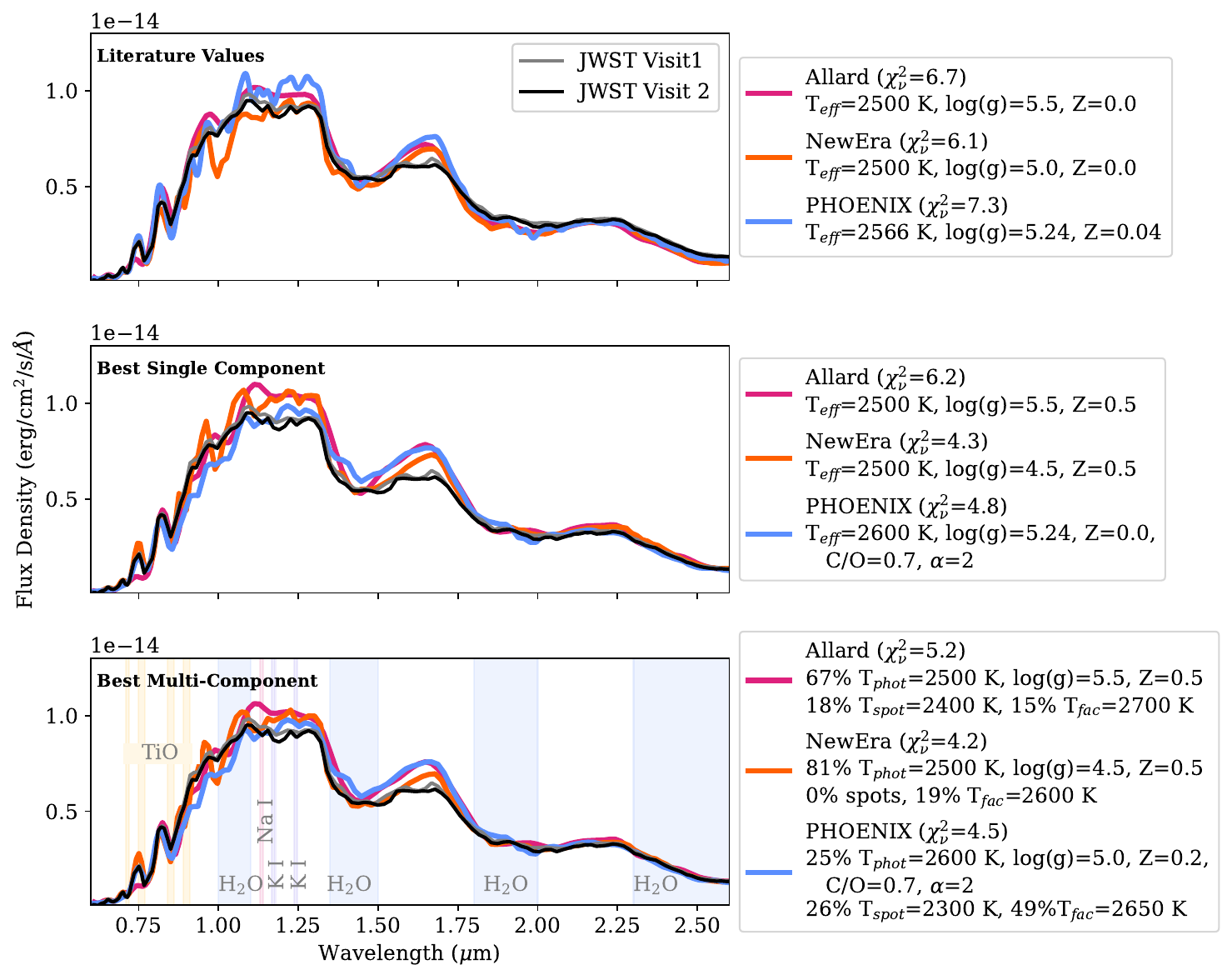}
    \caption{A comparison between our flux-calibrated spectra (gray, Visit 1; black, Visit 2) and various \texttt{PHOENIX} models from the \cite{allard2012} BT-Settl grid (pink) the NewEra grid (orange) or newly computed for this work (blue) that are best matched to Visit 1. No model is able to reproduce the observation between 1.6 -- 1.7 $\mu$m.
    \textit{Top:} Models with \cite{Agol2021} values for $T_{\rm eff}$, log($g$), and Z. 
    \textit{Middle:} Single-component models that yield $\chi_\nu^2$ values closest to 1. 
    \textit{Bottom:} Three-component models that yield $\chi_\nu^2$ values closest to 1. }
    \label{fig:component_spectra} 
\end{figure*}

As a preliminary step, we assumed a homogeneous stellar photosphere with no spots or faculae and used both the \cite{allard2012} BT-Settl \texttt{PHOENIX} grid and the \cite{Hauschildt2025} NewEra \texttt{PHOENIX} model grid to identify a model with stellar parameters similar to the literature values of TRAPPIST-1 from \cite{Agol2021} ($T_{\rm eff}$ = 2566 $\pm$ 26 K, log($g$) = 5.239$^{0.005}_{0.007}$ cm s$^{-2}$, M = 0.0898 $\pm$ 0.0023 M\subsun, Z = 0.04 $\pm$ 0.08). The most similar models from both \texttt{PHOENIX} grids had $T_{\rm eff}$ = 2500 K, log($g$) = 5.0 or 5.5 cm s$^{-2}$, and Z = 0.0; however, when comparing these models with the observations, there was a poor fit (the better matched models are shown in the top panel of Figure \ref{fig:component_spectra}), with large deviations between 0.7 -- 1.3 $\mu$m and 1.55 -- 2.0 $\mu$m. To quantify the fits, we smoothed and interpolated the models to be the same resolution as each visit, and computed $\chi_{\nu}^2$, assuming a general 5\% uncertainty and considering 401 wavelength points\footnote{\textit{note:} We excluded the first five wavelength points ($<$0.635 $\mu$m) since the uncertainties were 1--3 orders of magnitude larger than the rest of the spectrum.} and three free parameters ($T_{\rm eff}$, log($g$), and Z).  The \cite{allard2012} BT-Settl models produced $\chi_{\nu}^2$ of 6.7 and 6.6 for Visits 1 and 2 (log($g$)=5.5 cm s$^{-2}$) and increased to 10.7 and 8.4 for each when log($g$)=5.0 cm s$^{-2}$.
Conversely, the NewEra models produced $\chi_{\nu}^2$ of 9.5 and 9.1 for Visits 1 and 2 (log($g$)=5.5 cm s$^{-2}$) but decreased to 6.1 and 4.8 when log($g$)=5.0 cm s$^{-2}$).

Still considering a homogeneous surface, we next searched the entire \cite{allard2012} precomputed grid and the portion of the NewEra grid with $\alpha$=0 (as models with non-zero $\alpha$ were not available across the full parameter space) for a singular best matching model. We found the same \cite{allard2012} model best fit both visits, and that it had similar parameters to the literature values, $T_{\rm eff}$ = 2500 K and log($g$) = 5.5, but an increased metallicity (Z=0.5). The fit, however, was also poor, with $\chi_{\nu}^2$=6.2 (Visit 1) and 5.9 (Visit 2) driven primarily by discrepancies between 0.74 -- 0.9, 1.15 -- 1.35, and 1.6 -- 1.7 $\mu$m (middle panel of Figure \ref{fig:component_spectra}). Similarly for the NewEra models, the same model best fit both visits, also with $T_{\rm eff}$ = 2500 K and the increased Z=0.5, but with lower surface gravity log($g$) = 4.5 ($\chi_{\nu}^2$=4.3 (Visit 1) and 3.0 (Visit 2)).

Assuming the star has an inhomogeneous surface with some fraction of spots and faculae driving these discrepancies, we next computed multi-component models with weighted linear combinations of three models to represent each feature. For each multi-component model, the three features shared the same surface gravity and metallicity (log($g$) = 3.5 -- 5.5 cm s$^{-2}$, $\Delta$log($g$) = 0.5 cm s$^{-2}$); and Z = -0.5, 0.0, 0.3, 0.5). The temperature of the background photosphere ranged between 2300 -- 2900 K ($\Delta$T = 100 K), with spots and faculae each assumed to have a singular temperature ($T_{\rm spot}$ $\leq$ $T_{\rm eff, photosphere}$ - 50 K; $T_{\rm fac}$ $\geq$ $T_{\rm eff, photosphere}$ + 50 K) and neither was allowed to exceed 50\% of the total surface. From the \cite{allard2012} grid, the best matching multi-component model for Visit 1 shared the same stellar parameters for the photosphere as the single component model, but with 18\% coverage of 2400 K spots and 15\% coverage of 2700 K faculae. This model did not significantly improve the fit, though, diverging from the observation at similar wavelengths and yielding an only slightly smaller $\chi_{\nu}^2$ of 5.2 (\textit{note}: we increased the number of free parameters considered in these $\chi_{\nu}^2$ calculations to seven to account for the additional $T_{\rm eff}$ and coverage fraction of both spots and faculae). Visit 2 had marginally more spots and faculae (22\% 2300 K spots, 20\% 2700 K faculae) and a $\chi_{\nu}^2$ of 3.9. From the NewEra grid, again the best matching multi-component model for both visits shared the same stellar parameters for the photosphere as the single component model, but with 0\% spot coverage and 19\% 2600 K faculae for both Visits ($\chi_{\nu}^2$=4.2 and 2.9 for Visits 1 and 2, respectively). A similar analysis by \cite{Davoudi2024} used \texttt{PHOENIX} ACES \citep{Husser2013} and \texttt{SPHINX} \citep{Iyer2023} models to quantify the surface heterogeneity in the Visit 2 spectrum of TRAPPIST-1 and similarly found poor fits of the multi-component 1D models to the observations.

\subsubsection{New PHOENIX Models}\label{subsec:newphx}
In an effort to improve our model fits to the observations and better characterize the star, we computed new \texttt{PHOENIX} models \citep{allard1995, Hauschildt1999, allard2012, Husser2013} to repeat this process with. Similar to the \cite{allard2012} and NewEra models, we assumed \cite{Asplund2009} solar abundances and included dust clouds, however, these new models were computed with the same latest version of \texttt{PHOENIX} (V20.01) as the NewEra grid and we were able to more finely tune various parameters. A notable difference in this most recent \texttt{PHOENIX} version compared to that used in the \cite{allard2012} models is that it uses updated atomic (mostly coming from the Kurucz database, \citealt{Kurucz2018}) and molecular line lists (mostly coming from the Exomol databse; \citealt{Tennyson2018}), resulting in an order of magnitude more lines than previous versions \citep{Hauschildt2025}.

We first constructed a revised stellar model for TRAPPIST-1 using the precise literature stellar parameters from \cite{Agol2021} (top panel Figure \ref{fig:component_spectra}), which produced a poorer fit than the best matching \cite{allard2012} or NewEra models, with deviations between 1.1 -- 1.3 and 1.6 -- 1.7 $\mu$m driving a $\chi_{\nu}^2$ of 7.3.

We then computed a grid of models, varying several parameters:
\begin{itemize}
    \item $T_{\rm eff}$ = 2300 -- 2700 K; $\Delta$T = 50 K
    \item log($g$) = 4.25 -- 5.25 cm s$^{-2}$; $\Delta$log($g$) = 0.25 cm s$^{-2}$
    \item Z = -0.2 -- 0.2; $\Delta$Z = 0.05
    \item carbon abundance = 8.34 -- 8.47; $\Delta$C$_{abund}$=0.03
    \item oxygen abundance = 8.60 -- 8.72; $\Delta$O$_{abund}$=0.03
    \item mixing length parameter ($\alpha$) = 0.5, 2, 4
\end{itemize}

\begin{figure*}[t!]
    \centering
    \includegraphics[width=0.9\textwidth]{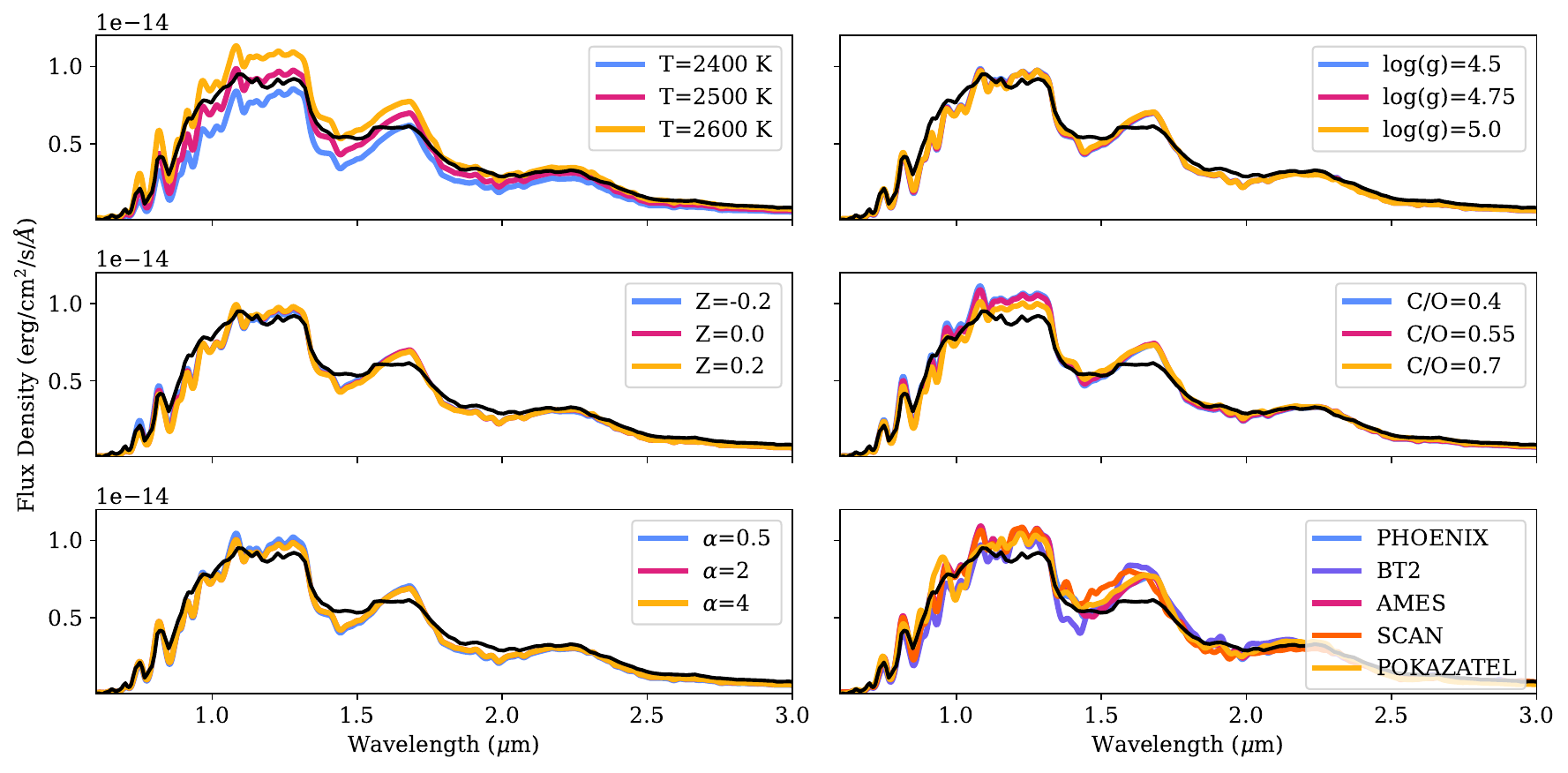}
    \caption{A comparison between our flux-calibrated spectra from Visit 1 (black) and \texttt{PHOENIX} models with different varying stellar parameters: effective temperature (\textit{top left}), surface gravity (\textit{top right}), metallicity (\textit{middle left}), carbon to oxygen ratio (\textit{middle right}), mixing length parameter (\textit{bottom left}), and water vapor line list (\textit{bottom right}). The internal PHOENIX water line list is similar to (and underlying) the POKAZATEL and AMES list curves. References for the water vapor line lists: BT2 \citep{btsettl_h2o}, AMES \citep{ames_h2o,ames_h2o_2}, SCAN \citep{scan_h2o}, POKAZATEL \citep{Polyansky2018}.}
    \label{fig:6phx} 
\end{figure*}

Since all of the models were struggling to fit the observations in the water bands between 1.3 -- 2.1 $\mu$m, we wanted to explore new variables that might be affecting this wavelength region (carbon-to-oxygen (C/O) ratio and the mixing length parameter, which represents the efficiency of convection). Modeling very low mass stars in this specific wavelength region is a documented problem \citep[e.g.][]{allard2012}, with water vapor line lists often being suggested as the culprit. These line lists have been improved over time, but atmosphere models still fail to reproduce the shape of the low resolution IR spectra (bottom right panel of Figure \ref{fig:6phx}). We show how all of the explored parameters in our newly computed grid affect the spectrum in Figure \ref{fig:6phx}, with the most notable improvement to the 1.3 -- 2.1 $\mu$m region stemming from increasing the C/O ratio. Increasing the C/O ratio, however leads to diminished flux short of 1.2 $\mu$m.

From this grid, the best matching single-component model for both Visits 1 and 2 was slightly hotter than the literature value ($T_{\rm eff}$ = 2600$^{+0}_{-50}$ K) with log($g$) = 5.24$^{+0}_{-0.74}$ cm s$^{-2}$ (uncertainties are computed from models with $\chi_\nu^2$ values within 10\% of the minimum; $\pm0$ bounds reflect the finite grid sampling, as in this case, no higher-temperature or gravity models fall within the accepted $\chi_\nu^2$ range). The metallicity was solar (Z=0$^{+0.2}_{-0.0}$), the carbon-to-oxygen ratio was super-solar (C/O=0.7), and the mixing length parameter was 2. The $\chi_\nu^2$ was 4.8 (Visit 1) and 3.8 (Visit 2), with improved fits throughout the whole spectrum except for 0.8 -- 1.1 $\mu$m, where the new models now underestimate the flux. When allowing for spots and faculae, there is very minor change in the agreement between model and observation, and the best matching multi-component models remain near identical for both visits. For both visits, $T_{\rm eff}$ = 2600$^{+0}_{-150}$ K, log($g$) = 5.0$^{+0.24}_{-0.25}$ cm s$^{-2}$, Z=O.2$^{+0}_{-0.2}$, C/O=0.7, $\alpha$=2. The spots and faculae are $T_{\rm spot}$ = 2300$^{+200}_{-0}$ K (26 $^{+23}_{-26}$\% for Visit 1 and 25$^{+24}_{-25}$\% for Visit 2) and $T_{\rm fac}$ = 2650$^{+50}_{-0}$ K (49$^{+0}_{-37}$\% for both visits). The $\chi_\nu^2$ values are 4.5 and 3.5 for Visits 1 and 2 respectively (bottom panel Figure \ref{fig:component_spectra}). These spot/faculae temperatures and the coverage fraction of spots are similar to those found by \cite{Lim2023} and \cite{Radica2025}, however the coverage fraction of faculae is higher here compared to the 7--27\% in the previous works. We also find general agreement with \cite{Piaulet-Ghorayeb2025} in the spot temperatures and in-transit spot coverage fractions, but their models favor significantly hotter faculae ($\sim$3000–3300 K) and much smaller facular coverage fractions ($\lesssim$3\%). Our results are also consistent with recent studies of TLS in the outer TRAPPIST-1 planets. \cite{Glidden2026} suggest that the outer planets (f, g, h) occult more typical regions of the stellar disk and are therefore less affected by the TLS effect than the inner planets (as found in \cite{Lim2026} where there is no evidence for a TLS effect in NIRISS/SOSS transits of planet f), although the bias may vary between visits as active regions evolve.

\begin{figure}[t!]
    \centering
    \includegraphics[width=0.6\linewidth]{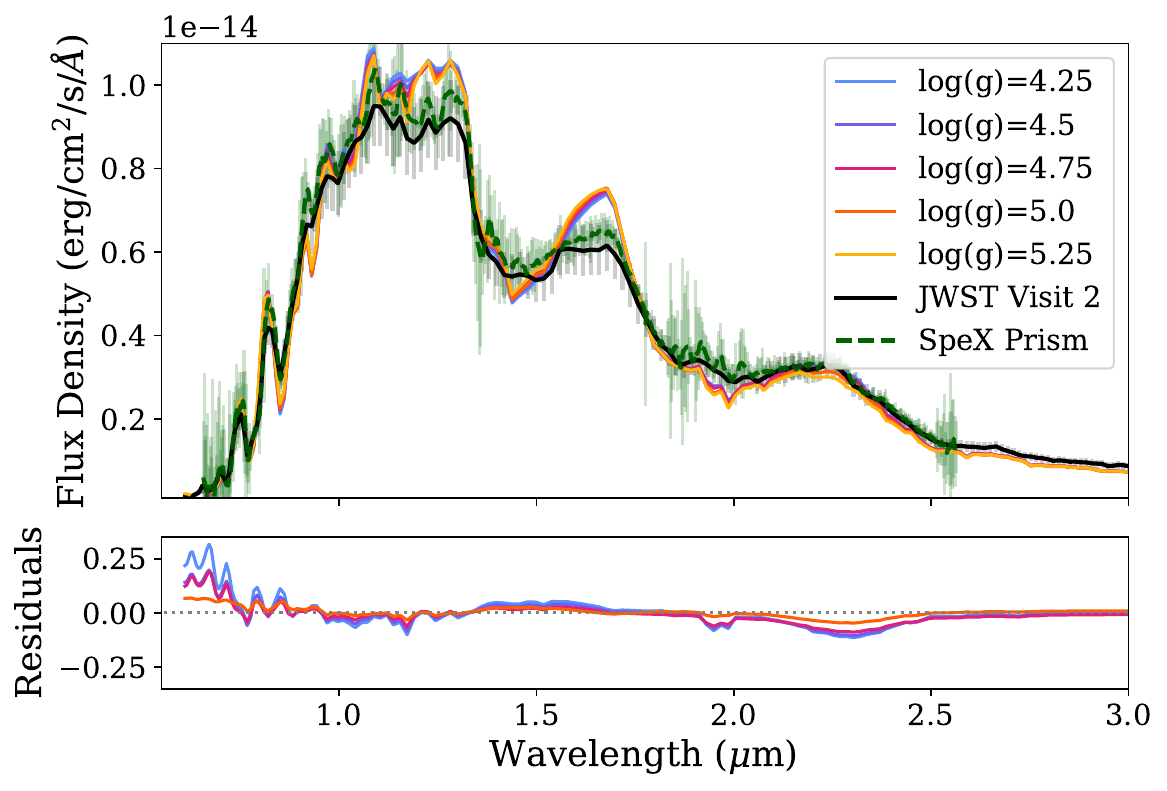}
    \caption{A comparison between our flux-calibrated spectrum of Visit 2 (black) and \texttt{PHOENIX} models with different surface gravities. Residuals between the model with log($g$) = 5.25 and the other models (computed as $\log$(F$_{log(g)=5.25}$)-$\log$(F$_{log(g)=X}$)) are shown in the bottom panel in corresponding colors. The largest differences driven by surface gravity at these wavelengths occur between 0.6 -- 0.8 $\mu$m and between 2.25 -- 2.33 $\mu$m. We also include a SpeX Prism spectrum of TRAPPIST-1 from \citealt{Gillon2016} (green dashed line) to illustrate that our partial detector saturation in the 1.1-1.8 $\mu$m region is not significant and that instrumental effects are unlikely to be responsible for the model discrepancies between 1.6--1.7 $\mu$m.}
    \label{fig:gravity} 
\end{figure}

While the new multi-component \texttt{PHOENIX} models favor a slightly lower gravity at these infrared wavelengths, the mass and radius of TRAPPIST-1 are well constrained, therefore, the gravity is also very certain. Figure \ref{fig:gravity} illustrates the insignificant effects of gravity on the spectral energy distribution in the infrared at low resolution. Surface gravity only causes minor differences in the computed spectrum, with the largest impact occurring between 0.6 -- 0.8 $\mu$m and between 2.25 -- 2.33 $\mu$m. Therefore, gravity is not a dominant source of model uncertainty in the infrared regime and can be considered fixed in subsequent analyses.

This conclusion may appear to differ from results presented by \cite{Lim2023} and \cite{Piaulet-Ghorayeb2025}, who find a stronger dependence of the spectral fit quality on log($g$). However, in those studies, improved fits are obtained at substantially lower surface gravities (log($g$) $\sim$ 3.5), which are inconsistent with the mass and radius of TRAPPIST-1. In contrast, our analysis restricts the model grid to a physically motivated range (log($g$) = 4.25--5.25), near the empirical value of log($g$) = 5.24. Within this narrow and physically plausible parameter space, variations in surface gravity produce only minor changes in the infrared spectrum, and thus do not represent a dominant source of uncertainty.

Our modeling effort failed to yield a stellar spectrum consistent with the observations, primarily flummoxed by matching the 1.6 -- 1.7 $\mu$m region. We plot a SpeX Prism spectrum of TRAPPIST-1 from \citealt{Gillon2016} in Figure \ref{fig:gravity} to demonstrate that instrumental effects are unlikely to be responsible for the model discrepancy. The SpeX Prism spectrum of TRAPPIST-1 is broadly consistent with the NIRSpec/Prism observations. However, differences in spectral resolution, instrument systematics, and stellar activity levels—given that the observations are approximately 10 years apart—introduce small discrepancies between the two observed spectra.

\begin{figure}[t]
    \centering
    \includegraphics[width=0.35\linewidth]{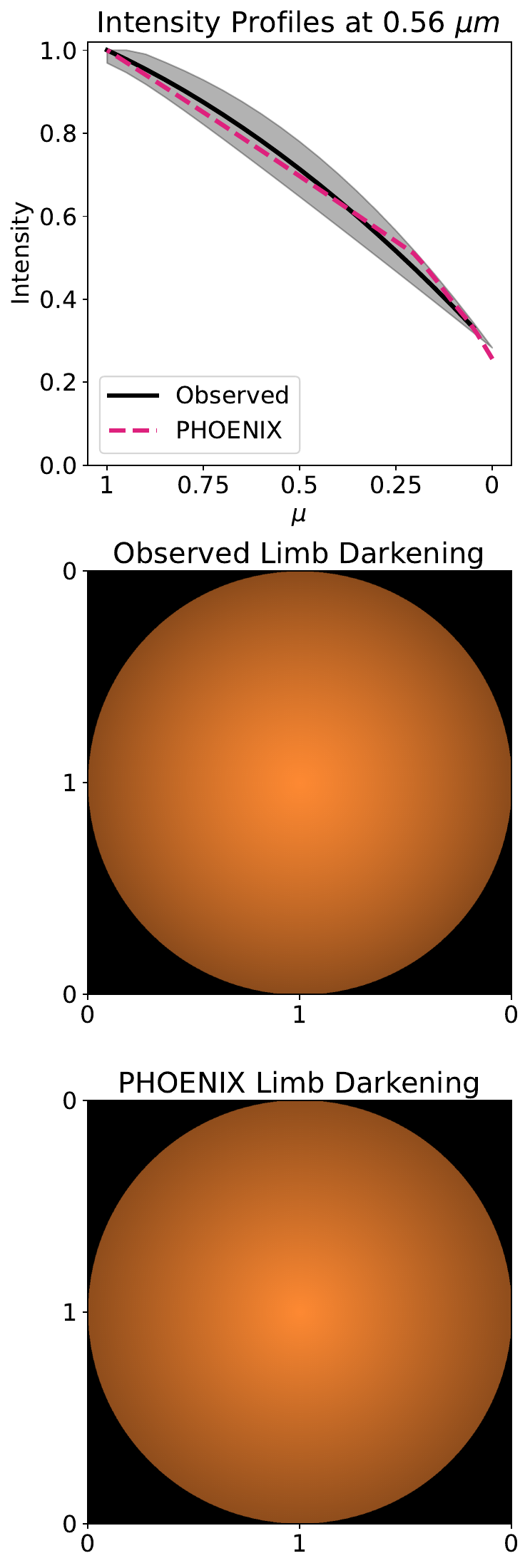}
    \caption{Observed and modeled limb darkening for Visit 2. \textit{Top}: The \texttt{PHOENIX} computed intensity profiles (orange dashed line) are within the 1 $\sigma$ uncertainty of the measured values (gray shading) across the entire center-to-limb. \textit{Middle and Bottom}: 2D projections of the observed and modeled intensity profiles at 0.56 $\mu$m demonstrate the accuracy of the modeled center-to-limb variation.}
    \label{fig:limbdark}
\end{figure}

From the modeling perspective, we have ruled out C/O ratio, $\alpha$, and multi-component linear combination models as potential solutions to improving these 1D models. We consider the possibility that the modeled limb darkening profile could be a clue to understanding the mismatch and in Figure \ref{fig:limbdarkening}, we compare the quadratic limb darkening coefficient, \textit{q1} (Eqn. 8) from Visits 1 and 2 to the best single component \texttt{PHOENIX} model that reproduces the observations (middle panel, Figure \ref{fig:component_spectra}). Despite the different active regions contaminating the stellar disk in both observations, we find that the single-component 1D \texttt{PHOENIX} model reproduces the observed limb darkening profiles well, with a slightly better fit to Visit 2 ($\chi_{\nu}^2$ = 2.6 and 1.5 for Visits 1 and 2, respectively). In Figure \ref{fig:limbdark}, we compare the center-to-limb intensity profiles of Visit 2 and the best fitting \texttt{PHOENIX} model. The modeled profile agrees within the 1$\sigma$ uncertainty of the measured intensity. In contrast to the findings by \cite{Maxted2023} and \cite{Kostogryz2024}, we find that 1D magnetic field-free \texttt{PHOENIX} models yield limb darkening profiles qualitatively consistent with the observations, so this is also unlikely to be the culprit for the 1.6--1.7 $\mu$m discrepancy.

Having ruled out composition and limb darkening discrepancies as explanations for the mismatch, we next consider whether shortcomings in the underlying model physics could be responsible. \cite{Witzke2022} and \cite{Norris2023} both found that the wavelength dependence of facular contrast from 1D radiative-convective models, including \texttt{PHOENIX}, cannot reproduce facular contrasts obtained from 3D modeling. The largest discrepancy in disk-integrated flux between the 1D and 3D models occurs between 1.5 -- 2 $\mu$m. Alternatively, \cite{Gharib2021} highlighted how issues with metal hydride opacities also affect computed M dwarf spectra in the exact same 1.5 -- 2 $\mu$m region, while \cite{Glidden2026} show that overestimating Van der Waals broadening could also be responsible for the model discrepancy. Another possibility is that a missing dust opacity source contributes to the mismatch; current models include dust but may not capture the full complexity of condensation species and grain-size distributions at these temperatures. Finally, unmodeled 3D granulation or limb-darkening effects could alter the emergent spectrum at these wavelengths, particularly if the temperature inhomogeneities across the stellar surface are stronger than assumed in 1D models. Further investigation is required to determine whether the discrepancy arises primarily from limitations in 1D radiative–convective modeling, incomplete or inaccurate opacity data, or from missing dust or 3D surface effects, or some combination thereof.

\section{Conclusion}\label{sec:conclusion}

We analyzed two transit observations of TRAPPIST-1 h with \textit{JWST} NIRSpec/PRISM, taken 150 days apart. The compact configuration of the planetary system and the high activity of the host star resulted in the second transit coincidentally capturing a flare with plausible hours-long decaying QPP and a simultaneous transit of the inner- and outer-most planets. The flare is similar to others that have been recorded, having a temperature of around 6000 K and a total energy on the order of 10$^{32}$ ergs.

The Visit 1 transit spectrum is heavily contaminated by stellar activity, exhibiting inverted water bands indicative of unocculted water-rich regions. The transit spectra of planets b and h from Visit 2 show no significant signs of stellar contamination. The spectrum of planet b, which is likely airless, did not provide a meaningful contamination correction, although the fact that both b and h were not heavily contaminated suggests that the the underlying assumptions needed to decontaminate h using b may have held. 

For planet h, forward model fits to our observed transit spectra cannot discern between an airless, flat-spectrum scenario, or 1-bar N$_2$/CH$_4$ atmospheres. Similarly, atmospheric retrievals confirm that no atmospheric features are present and rule out thick atmospheres dominated by CH$_4$, NH$_3$, H$_2$O, or SO$_2$. Neither method can rule out a hazy Titan-like atmosphere -- a minimum of approximately 9 more uncontaminated transits are needed to reject a featureless spectrum at 5$\sigma$ significance, assuming the planet possesses a hazy Titan-analog atmosphere and the measured noise levels that we observed bin down as $\sqrt{N}$ transits. While TLS may be expected to complicate such coadditions, this estimate still serves as a useful lower limit for probing hazy cases.

We attempted to characterize the surface heterogeneity of TRAPPIST-1 using multi-component \texttt{PHOENIX} models to estimate spot and faculae covering fractions. Initial attempts with precomputed models from the BT-Settl grid failed to reproduce the observed molecular features between 1--2 $\mu$m. Consequently, we computed nearly 2,000 new models, exploring a range of parameters including C/O ratios, water line lists, and mixing length parameters. These new multi-component models improved the fit somewhat and may suggest that the star's disk consists of $\sim$25\% spots and $\sim$50\% faculae. However, the models remain unable to reproduce the spectrum in the 1.6--1.7 $\mu$m region. There are likely unaccounted-for details in the stellar atmosphere that are not well captured by 1D non-magnetized \texttt{PHOENIX} models.

Our five-night APO/KOSMOS monitoring of the star's chromospheric activity levels around our JWST Visit 2 showed 500\% night-to-night variability in H$\alpha$ and H$\beta$ equivalent widths, approximately phased with the 3.3 day stellar rotation rather than individual flares. This suggests that chromospheric active regions may be long-lived and not trivially coupled to the photospheric heterogeneities responsible for TLS signals. Future work should explore the coupled nature of these different aspects of the star's spectrum in order to better grasp its magnetic activity, convective granulation, thermal structure, and the global-longitudinal asymmetries of these properties. Ultimately, stellar contamination remains a significant challenge in the interpretation and signal-stacking of red dwarf transit spectra. The extraordinary precision of \textit{JWST} has highlighted the limitations of current 1D stellar models, particularly in addressing stellar heterogeneity. These challenges underscore the need for further model development and observational strategies to fully leverage the capabilities of \textit{JWST} and advance our understanding of stellar and exoplanetary atmospheres.

\begin{acknowledgments}
This work is based on observations made with the NASA/ESA/CSA James Webb Space Telescope. The data were obtained from the Mikulski Archive for Space Telescopes at the Space Telescope Science Institute, which is operated by the Association of Universities for Research in Astronomy, Inc., under NASA contract NAS 5-03127 for JWST. Support for JWST program GO-1981 was provided by NASA through a grant from the Space Telescope Science Institute, which is operated by the Association of Universities for Research in Astronomy, Inc., under NASA contract NAS 5-26555. A portion of this work was based on data obtained from the ESO Science Archive Facility with DOI: \url{https://doi.org/10.18727/archive/71}. S.P. acknowledges support from NASA under award number  80GSFC24M0006. S.E.M. acknowledges support through the NASA Hubble Fellowship grant HST-HF2-51563 awarded by the Space Telescope Science Institute, which is operated by the Association of Universities for Research in Astronomy, Inc., for NASA, under contract NAS5-26555. L.C.M. and J.L.Y. were in part supported by the National Aeronautics and Space Administration (NASA) under Grant No. 80NSSC23K0268 issued through the Exoplanet Research Program (XRP). 
\end{acknowledgments}

%

\vspace{5mm}
\facilities{JWST/NIRSpec-PRISM}



\bibliography{trappist1_merged}{}

@misc{Zeidler2025,
  author       = {{Zeidler}, Peter and {Proffitt}, Charles and {Frazier}, Elaine and {Fullerton}, Alexander and {Ubeda}, Leonardo and {Hayes}, Christian and {{JWST/NIRSpec Team}}},
  title        = {{The absolute flux calibration of the JWST NIRSpec instrument}},
  year         = {2025},
  month        = jun,
  howpublished = {Bulletin of the American Astronomical Society, Vol. 57, Issue 4, AAS 246 Abstracts, Presentation 228.01},
  url          = {https://baas.aas.org/pub/2025n4i228p01},
  note         = {Accessed 2026 May 28}
}

@misc{STScI2024JWSTAbscal,
  author       = {{Space Telescope Science Institute}},
  title        = {{JWST Absolute Flux Calibration}},
  year         = {2024},
  month        = mar,
  howpublished = {JWST User Documentation},
  url          = {https://jwst-docs.stsci.edu/jwst-calibration-status/jwst-absolute-flux-calibration},
  note         = {Accessed 2026 May 28}
}

@article{Gordon2022,
  author        = {{Gordon}, Karl D. and {Bohlin}, Ralph and {Sloan}, G. C. and {Rieke}, George and {Volk}, Kevin and {Boyer}, Martha and {Muzerolle}, James and {Schlawin}, Everett and {Deustua}, Susana E. and {Hines}, Dean C. and {Kraemer}, Kathleen E. and {Mullally}, Susan E. and {Su}, Kate Y. L.},
  title         = {{The James Webb Space Telescope Absolute Flux Calibration. I. Program Design and Calibrator Stars}},
  journal       = {The Astronomical Journal},
  year          = {2022},
  month         = jun,
  volume        = {163},
  number        = {6},
  eid           = {267},
  pages         = {267},
  doi           = {10.3847/1538-3881/ac66dc},
  archivePrefix = {arXiv},
  eprint        = {2204.06500},
  primaryClass  = {astro-ph.IM},
  adsurl        = {https://ui.adsabs.harvard.edu/abs/2022AJ....163..267G}
}

@misc{STScI2026CALSPEC,
  author       = {{Space Telescope Science Institute}},
  title        = {{CALSPEC}},
  year         = {2026},
  howpublished = {STScI Reference Data for Calibration and Tools},
  url          = {https://www.stsci.edu/hst/instrumentation/reference-data-for-calibration-and-tools/astronomical-catalogs/calspec},
  note         = {Accessed 2026 May 28}
}

@article{mullally2019exo,
  title={The Exo. MAST table for JWST exoplanet atmosphere observability},
  author={Mullally, Susan E and Rodriguez, David R and Stevenson, Kevin B and Wakeford, Hannah R},
  journal={Res. Notes AAS},
  volume={3},
  pages={193},
  year={2019}
}

@ARTICLE{Trotta2008,
       author = {{Trotta}, Roberto},
        title = "{Bayes in the sky: Bayesian inference and model selection in cosmology}",
      journal = {Contemporary Physics},
         year = 2008,
        month = mar,
       volume = {49},
       number = {2},
        pages = {71-104},
          doi = {10.1080/00107510802066753},
archivePrefix = {arXiv},
       eprint = {0803.4089},
 primaryClass = {astro-ph},
       adsurl = {https://ui.adsabs.harvard.edu/abs/2008ConPh..49...71T}
}

@ARTICLE{Christiansen2025,
       author = {{Christiansen}, Jessie L. and {McElroy}, Douglas L. and {Harbut}, Marcy and {Ciardi}, David R. and {Crane}, Megan and {Good}, John and {Hardegree-Ullman}, Kevin K. and {Kesseli}, Aurora Y. and {Lund}, Michael B. and {Lynn}, Meca and {Muthiar}, Ananda and {Nilsson}, Ricky and {Oluyide}, Toba and {Papin}, Michael and {Rivera}, Amalia and {Swain}, Melanie and {Susemiehl}, Nicholas D. and {Tam}, Raymond and {van Eyken}, Julian and {Beichman}, Charles},
        title = "{The NASA Exoplanet Archive and Exoplanet Follow-up Observing Program: Data, Tools, and Usage}",
      journal = {\psj},
         year = 2025,
        month = aug,
       volume = {6},
       number = {8},
          eid = {186},
        pages = {186},
          doi = {10.3847/PSJ/ade3c2},
archivePrefix = {arXiv},
       eprint = {2506.03299},
 primaryClass = {astro-ph.EP},
       adsurl = {https://ui.adsabs.harvard.edu/abs/2025PSJ.....6..186C}
}

@article{koll2019identifying,
  title={Identifying candidate atmospheres on rocky M dwarf planets via eclipse photometry},
  author={Koll, Daniel DB and Malik, Matej and Mansfield, Megan and Kempton, Eliza M-R and Kite, Edwin and Abbot, Dorian and Bean, Jacob L},
  journal={The Astrophysical Journal},
  volume={886},
  number={2},
  pages={140},
  year={2019},
  publisher={The American Astronomical Society}
}

@article{mansfield2019identifying,
  title={Identifying atmospheres on rocky exoplanets through inferred high albedo},
  author={Mansfield, Megan and Kite, Edwin S and Hu, Renyu and Koll, Daniel DB and Malik, Matej and Bean, Jacob L and Kempton, Eliza M-R},
  journal={The Astrophysical Journal},
  volume={886},
  number={2},
  pages={141},
  year={2019},
  publisher={The American Astronomical Society}
}

@article{Allen2026jwst,
  title={JWST TRAPPIST-1 e/b Program: Motivation and first observations},
  author={Allen, Natalie H and Espinoza, N{\'e}stor and Boehm, VA and Ca{\~n}as, Caleb I and Stevenson, Kevin B and Lewis, Nikole K and MacDonald, Ryan J and Morris, Brett M and Agol, Eric and Col{\'o}n, Knicole and others},
  journal={The Astronomical Journal},
  volume={171},
  number={2},
  pages={105},
  year={2026},
  publisher={The American Astronomical Society}
}

@ARTICLE{Ji2025,
       author = {{Ji}, Xuan and {Chatterjee}, Richard D. and {Coy}, Brandon Park and {Kite}, Edwin},
        title = "{The Cosmic Shoreline Revisited: A Metric for Atmospheric Retention Informed by Hydrodynamic Escape}",
      journal = {\apj},
         year = 2025,
        month = oct,
       volume = {992},
       number = {2},
          eid = {198},
        pages = {198},
          doi = {10.3847/1538-4357/adfe69},
archivePrefix = {arXiv},
       eprint = {2504.19872},
 primaryClass = {astro-ph.EP},
       adsurl = {https://ui.adsabs.harvard.edu/abs/2025ApJ...992..198J}
}

@article{pass2025receding,
  title={The receding cosmic shoreline of mid-to-late m dwarfs: Measurements of active lifetimes worsen challenges for atmosphere retention by rocky exoplanets},
  author={Pass, Emily K and Charbonneau, David and Vanderburg, Andrew},
  journal={The Astrophysical Journal Letters},
  volume={986},
  number={1},
  pages={L3},
  year={2025},
  publisher={The American Astronomical Society}
}

@ARTICLE{Lenzuni1991h2h2,
       author = {{Lenzuni}, Paolo and {Chernoff}, David F. and {Salpeter}, Edwin E.},
        title = "{Rosseland and Planck Mean Opacities of a Zero-Metallicity Gas}",
      journal = {\apjs},
         year = 1991,
        month = jun,
       volume = {76},
        pages = {759},
          doi = {10.1086/191580},
       adsurl = {https://ui.adsabs.harvard.edu/abs/1991ApJS...76..759L}
}

@ARTICLE{yurchenko13vibrational,
       author = {{Yurchenko}, Sergei N. and {Tennyson}, Jonathan and {Barber}, Robert J. and {Thiel}, Walter},
        title = "{Vibrational transition moments of CH$_{4}$ from first principles}",
      journal = {Journal of Molecular Spectroscopy},
         year = 2013,
        month = sep,
       volume = {291},
        pages = {69-76},
          doi = {10.1016/j.jms.2013.05.014},
archivePrefix = {arXiv},
       eprint = {1302.1720},
 primaryClass = {astro-ph.SR},
       adsurl = {https://ui.adsabs.harvard.edu/abs/2013JMoSp.291...69Y}
}

@ARTICLE{yurchenko_2014,
       author = {{Yurchenko}, Sergei N. and {Tennyson}, Jonathan},
        title = "{ExoMol line lists - IV. The rotation-vibration spectrum of methane up to 1500 K}",
      journal = {\mnras},
         year = 2014,
        month = may,
       volume = {440},
       number = {2},
        pages = {1649-1661},
          doi = {10.1093/mnras/stu326},
archivePrefix = {arXiv},
       eprint = {1401.4852},
 primaryClass = {astro-ph.EP},
       adsurl = {https://ui.adsabs.harvard.edu/abs/2014MNRAS.440.1649Y}
}

@ARTICLE{HITEMP2010,
       author = {{Rothman}, L.~S. and {Gordon}, I.~E. and {Barber}, R.~J. and {Dothe}, H. and {Gamache}, R.~R. and {Goldman}, A. and {Perevalov}, V.~I. and {Tashkun}, S.~A. and {Tennyson}, J.},
        title = "{HITEMP, the high-temperature molecular spectroscopic database}",
      journal = {\jqsrt},
         year = 2010,
        month = oct,
       volume = {111},
        pages = {2139-2150},
          doi = {10.1016/j.jqsrt.2010.05.001},
       adsurl = {https://ui.adsabs.harvard.edu/abs/2010JQSRT.111.2139R}
}

@ARTICLE{Harris2006hcn,
       author = {{Harris}, G.~J. and {Tennyson}, J. and {Kaminsky}, B.~M. and {Pavlenko}, Ya. V. and {Jones}, H.~R.~A.},
        title = "{Improved HCN/HNC linelist, model atmospheres and synthetic spectra for WZ Cas}",
      journal = {\mnras},
         year = 2006,
        month = mar,
       volume = {367},
       number = {1},
        pages = {400-406},
          doi = {10.1111/j.1365-2966.2005.09960.x},
archivePrefix = {arXiv},
       eprint = {astro-ph/0512363},
 primaryClass = {astro-ph},
       adsurl = {https://ui.adsabs.harvard.edu/abs/2006MNRAS.367..400H}
}

@ARTICLE{azzam16exomol,
       author = {{Azzam}, Ala'a. A.~A. and {Tennyson}, Jonathan and {Yurchenko}, Sergei N. and {Naumenko}, Olga V.},
        title = "{ExoMol molecular line lists - XVI. The rotation-vibration spectrum of hot H$_{2}$S}",
      journal = {\mnras},
         year = 2016,
        month = aug,
       volume = {460},
       number = {4},
        pages = {4063-4074},
          doi = {10.1093/mnras/stw1133},
archivePrefix = {arXiv},
       eprint = {1607.00499},
 primaryClass = {astro-ph.EP},
       adsurl = {https://ui.adsabs.harvard.edu/abs/2016MNRAS.460.4063A}
}

@ARTICLE{Coles2019NH3,
       author = {{Coles}, Phillip A. and {Yurchenko}, Sergei N. and {Tennyson}, Jonathan},
        title = "{ExoMol molecular line lists - XXXV. A rotation-vibration line list for hot ammonia}",
      journal = {\mnras},
         year = 2019,
        month = dec,
       volume = {490},
       number = {4},
        pages = {4638-4647},
          doi = {10.1093/mnras/stz2778},
archivePrefix = {arXiv},
       eprint = {1911.10369},
 primaryClass = {astro-ph.SR},
       adsurl = {https://ui.adsabs.harvard.edu/abs/2019MNRAS.490.4638C}
}

@article{ExoMol15NH3,
    author = {Yurchenko, Sergei N and Bowesman, Charles A and Brady, Ryan P and Guest, Elizabeth R and Kefala, Kyriaki and Mitev, Georgi B and Owens, Alec and Perri, Armando N and Pezzella, Marco and Smola, Oleksiy and Sokolov, Andrei and Zhang, Jingxin and Tennyson, Jonathan},
    title = {{ExoMol} line lists – {LX. M}olecular line list for the ammonia isotopologue {15NH3}},
    journal = {Monthly Notices of the Royal Astronomical Society},
    volume = {533},
    number = {3},
    pages = {3442-3456},
    year = {2024},
    month = {07},
    doi = {10.1093/mnras/stae1849}
}

@ARTICLE{Barber2014HCN,
       author = {{Barber}, R.~J. and {Strange}, J.~K. and {Hill}, C. and {Polyansky}, O.~L. and {Mellau}, G. Ch. and {Yurchenko}, S.~N. and {Tennyson}, Jonathan},
        title = "{ExoMol line lists - III. An improved hot rotation-vibration line list for HCN and HNC}",
      journal = {\mnras},
         year = 2014,
        month = jan,
       volume = {437},
       number = {2},
        pages = {1828-1835},
          doi = {10.1093/mnras/stt2011},
archivePrefix = {arXiv},
       eprint = {1311.1328},
 primaryClass = {astro-ph.SR},
       adsurl = {https://ui.adsabs.harvard.edu/abs/2014MNRAS.437.1828B}
}

@ARTICLE{Hargreaves2020ch4,
       author = {{Hargreaves}, Robert J. and {Gordon}, Iouli E. and {Rey}, Michael and {Nikitin}, Andrei V. and {Tyuterev}, Vladimir G. and {Kochanov}, Roman V. and {Rothman}, Laurence S.},
        title = "{An Accurate, Extensive, and Practical Line List of Methane for the HITEMP Database}",
      journal = {\apjs},
         year = 2020,
        month = apr,
       volume = {247},
       number = {2},
          eid = {55},
        pages = {55},
          doi = {10.3847/1538-4365/ab7a1a},
archivePrefix = {arXiv},
       eprint = {2001.05037},
 primaryClass = {astro-ph.EP},
       adsurl = {https://ui.adsabs.harvard.edu/abs/2020ApJS..247...55H}
}

@ARTICLE{Saumon12,
       author = {{Saumon}, Didier and {Marley}, Mark S. and {Abel}, Martin and {Frommhold}, Lothar and {Freedman}, Richard S.},
        title = "{New H$_{2}$ Collision-induced Absorption and NH$_{3}$ Opacity and the Spectra of the Coolest Brown Dwarfs}",
      journal = {\apj},
         year = 2012,
        month = may,
       volume = {750},
       number = {1},
          eid = {74},
        pages = {74},
          doi = {10.1088/0004-637X/750/1/74},
archivePrefix = {arXiv},
       eprint = {1202.6293},
 primaryClass = {astro-ph.SR},
       adsurl = {https://ui.adsabs.harvard.edu/abs/2012ApJ...750...74S}
}

@ARTICLE{hitran2020,
       author = {{Gordon}, I.~E. and {Rothman}, L.~S. and {Hargreaves}, R.~J. and {Hashemi}, R. and {Karlovets}, E.~V. and {Skinner}, F.~M. and {Conway}, E.~K. and {Hill}, C. and {Kochanov}, R.~V. and {Tan}, Y. and {Wcis{\l}o}, P. and {Finenko}, A.~A. and {Nelson}, K. and {Bernath}, P.~F. and {Birk}, M. and {Boudon}, V. and {Campargue}, A. and {Chance}, K.~V. and {Coustenis}, A. and {Drouin}, B.~J. and {Flaud}, J. -M. and {Gamache}, R.~R. and {Hodges}, J.~T. and {Jacquemart}, D. and {Mlawer}, E.~J. and {Nikitin}, A.~V. and {Perevalov}, V.~I. and {Rotger}, M. and {Tennyson}, J. and {Toon}, G.~C. and {Tran}, H. and {Tyuterev}, V.~G. and {Adkins}, E.~M. and {Baker}, A. and {Barbe}, A. and {Can{\`e}}, E. and {Cs{\'a}sz{\'a}r}, A.~G. and {Dudaryonok}, A. and {Egorov}, O. and {Fleisher}, A.~J. and {Fleurbaey}, H. and {Foltynowicz}, A. and {Furtenbacher}, T. and {Harrison}, J.~J. and {Hartmann}, J. -M. and {Horneman}, V. -M. and {Huang}, X. and {Karman}, T. and {Karns}, J. and {Kassi}, S. and {Kleiner}, I. and {Kofman}, V. and {Kwabia-Tchana}, F. and {Lavrentieva}, N.~N. and {Lee}, T.~J. and {Long}, D.~A. and {Lukashevskaya}, A.~A. and {Lyulin}, O.~M. and {Makhnev}, V. Yu. and {Matt}, W. and {Massie}, S.~T. and {Melosso}, M. and {Mikhailenko}, S.~N. and {Mondelain}, D. and {M{\"u}ller}, H.~S.~P. and {Naumenko}, O.~V. and {Perrin}, A. and {Polyansky}, O.~L. and {Raddaoui}, E. and {Raston}, P.~L. and {Reed}, Z.~D. and {Rey}, M. and {Richard}, C. and {T{\'o}bi{\'a}s}, R. and {Sadiek}, I. and {Schwenke}, D.~W. and {Starikova}, E. and {Sung}, K. and {Tamassia}, F. and {Tashkun}, S.~A. and {Vander Auwera}, J. and {Vasilenko}, I.~A. and {Vigasin}, A.~A. and {Villanueva}, G.~L. and {Vispoel}, B. and {Wagner}, G. and {Yachmenev}, A. and {Yurchenko}, S.~N.},
        title = "{The HITRAN2020 molecular spectroscopic database}",
      journal = {\jqsrt},
         year = 2022,
        month = jan,
       volume = {277},
          eid = {107949},
        pages = {107949},
          doi = {10.1016/j.jqsrt.2021.107949},
       adsurl = {https://ui.adsabs.harvard.edu/abs/2022JQSRT.27707949G}
}

@INPROCEEDINGS{HITRAN2016,
       author = {{Gordon}, Iouli E. and {Rothman}, Laurence S. and {Tan}, Yan and {Kochanov}, Roman V. and {Hill}, Christian},
        title = "{HITRAN2016: Part I. Line lists for H\_2O, CO\_2, O\_3, N\_2O, CO, CH\_4, and O\_2}",
    booktitle = {72nd International Symposium on Molecular Spectroscopy},
         year = 2017,
        month = jun,
          eid = {TJ08},
        pages = {TJ08},
          doi = {10.15278/isms.2017.TJ08},
       adsurl = {https://ui.adsabs.harvard.edu/abs/2017isms.confETJ08G}
}

@ARTICLE{li15rovibrational,
       author = {{Li}, Gang and {Gordon}, Iouli E. and {Rothman}, Laurence S. and
         {Tan}, Yan and {Hu}, Shui-Ming and {Kassi}, Samir and
         {Campargue}, Alain and {Medvedev}, Emile S.},
        title = "{Rovibrational Line Lists for Nine Isotopologues of the CO Molecule in the X $^{1}${\ensuremath{\Sigma}}$^{+}$ Ground Electronic State}",
      journal = {\apjs},
         year = 2015,
        month = jan,
       volume = {216},
       number = {1},
          eid = {15},
        pages = {15},
          doi = {10.1088/0067-0049/216/1/15},
       adsurl = {https://ui.adsabs.harvard.edu/abs/2015ApJS..216...15L}
}

@article{HUANG2014reliable,
title = "Reliable infrared line lists for 13 CO2 isotopologues up to E′=18,000cm−1 and 1500K, with line shape parameters",
journal = "Journal of Quantitative Spectroscopy and Radiative Transfer",
volume = "147",
pages = "134 - 144",
year = "2014",
issn = "0022-4073",
doi = "https://doi.org/10.1016/j.jqsrt.2014.05.015",
url = "http://www.sciencedirect.com/science/article/pii/S0022407314002246",
author = "Xinchuan {Huang} and Robert R. Gamache and Richard S. Freedman and David W. Schwenke and Timothy J. Lee"
}

@ARTICLE{Jones1997,
       author = {{Jones}, Hugh R.~A. and {Tsuji}, Takashi},
        title = "{Spectral Evidence for Dust in Late-Type M Dwarfs}",
      journal = {\apjl},
         year = 1997,
        month = may,
       volume = {480},
       number = {1},
        pages = {L39-L41},
          doi = {10.1086/310619},
archivePrefix = {arXiv},
       eprint = {astro-ph/9702108},
 primaryClass = {astro-ph},
       adsurl = {https://ui.adsabs.harvard.edu/abs/1997ApJ...480L..39J}
}

@ARTICLE{Glidden2026,
       author = {{Glidden}, Ana and {Witzke}, Veronika and {Shapiro}, Alexander I. and {Seager}, Sara},
        title = "{Overestimated Pressure Broadening Misleads Model Spectra in Cool M Dwarf Stars}",
      journal = {arXiv e-prints},
         year = 2026,
        month = jan,
          eid = {arXiv:2601.05313},
        pages = {arXiv:2601.05313},
          doi = {10.48550/arXiv.2601.05313},
archivePrefix = {arXiv},
       eprint = {2601.05313},
 primaryClass = {astro-ph.SR},
       adsurl = {https://ui.adsabs.harvard.edu/abs/2026arXiv260105313G}
}

@ARTICLE{Magic2015,
       author = {{Magic}, Z. and {Chiavassa}, A. and {Collet}, R. and {Asplund}, M.},
        title = "{The Stagger-grid: A grid of 3D stellar atmosphere models. IV. Limb darkening coefficients}",
      journal = {\aap},
         year = 2015,
        month = jan,
       volume = {573},
          eid = {A90},
        pages = {A90},
          doi = {10.1051/0004-6361/201423804},
archivePrefix = {arXiv},
       eprint = {1403.3487},
 primaryClass = {astro-ph.SR},
       adsurl = {https://ui.adsabs.harvard.edu/abs/2015A&A...573A..90M}
}

@misc{Newville2014,
  title = {{{LMFIT}}: {{Non-Linear Least-Square Minimization}} and {{Curve-Fitting}} for {{Python}} (0.8.0)},
  author = {Newville, Matthew and Stensitzki, Till and Allen, Daniel B. and Ingargiola, Antonino},
  year = {2014},
  address = {{Zenodo}}
}

@ARTICLE{Hu2024,
       author = {{Hu}, Renyu and {Bello-Arufe}, Aaron and {Zhang}, Michael and {Paragas}, Kimberly and {Zilinskas}, Mantas and {van Buchem}, Christiaan and {Bess}, Michael and {Patel}, Jayshil and {Ito}, Yuichi and {Damiano}, Mario and {Scheucher}, Markus and {Oza}, Apurva V. and {Knutson}, Heather A. and {Miguel}, Yamila and {Dragomir}, Diana and {Brandeker}, Alexis and {Demory}, Brice-Olivier},
        title = "{A secondary atmosphere on the rocky exoplanet 55 Cancri e}",
      journal = {\nat},
         year = 2024,
        month = jun,
       volume = {630},
       number = {8017},
        pages = {609-612},
          doi = {10.1038/s41586-024-07432-x},
archivePrefix = {arXiv},
       eprint = {2405.04744},
 primaryClass = {astro-ph.EP},
       adsurl = {https://ui.adsabs.harvard.edu/abs/2024Natur.630..609H}
}

@ARTICLE{Teske2025,
       author = {{Teske}, Johanna K. and {Wallack}, Nicole L. and {Piette}, Anjali A.~A. and {Dang}, Lisa and {Lichtenberg}, Tim and {Plotnykov}, Mykhaylo and {Pierrehumbert}, Raymond and {Postolec}, Emma and {Boucher}, Samuel and {McGinty}, Alex and {Peng}, Bo and {Valencia}, Diana and {Hammond}, Mark},
        title = "{A Thick Volatile Atmosphere on the Ultrahot Super-Earth TOI-561 b}",
      journal = {\apjl},
         year = 2025,
        month = dec,
       volume = {995},
       number = {2},
          eid = {L39},
        pages = {L39},
          doi = {10.3847/2041-8213/ae0a4c},
archivePrefix = {arXiv},
       eprint = {2509.17231},
 primaryClass = {astro-ph.EP},
       adsurl = {https://ui.adsabs.harvard.edu/abs/2025ApJ...995L..39T}
}

@ARTICLE{Paragas2025,
       author = {{Paragas}, Kimberly and {Knutson}, Heather A. and {Hu}, Renyu and {Ehlmann}, Bethany L. and {Alemanno}, Giulia and {Helbert}, J{\"o}rn and {Maturilli}, Alessandro and {Zhang}, Michael and {Iyer}, Aishwarya and {Rossman}, George},
        title = "{A New Spectral Library for Modeling the Surfaces of Hot, Rocky Exoplanets}",
      journal = {\apj},
         year = 2025,
        month = mar,
       volume = {981},
       number = {2},
          eid = {130},
        pages = {130},
          doi = {10.3847/1538-4357/ada9eb},
archivePrefix = {arXiv},
       eprint = {2502.04433},
 primaryClass = {astro-ph.EP},
       adsurl = {https://ui.adsabs.harvard.edu/abs/2025ApJ...981..130P}
}

@ARTICLE{WeinerMansfield2024,
       author = {{Weiner Mansfield}, Megan and {Xue}, Qiao and {Zhang}, Michael and {Mahajan}, Alexandra S. and {Ih}, Jegug and {Koll}, Daniel and {Bean}, Jacob L. and {Coy}, Brandon Park and {Eastman}, Jason D. and {Kempton}, Eliza M.-R. and {Kite}, Edwin S.},
        title = "{No Thick Atmosphere on the Terrestrial Exoplanet Gl 486b}",
      journal = {\apjl},
         year = 2024,
        month = nov,
       volume = {975},
       number = {1},
          eid = {L22},
        pages = {L22},
          doi = {10.3847/2041-8213/ad8161},
archivePrefix = {arXiv},
       eprint = {2408.15123},
 primaryClass = {astro-ph.EP},
       adsurl = {https://ui.adsabs.harvard.edu/abs/2024ApJ...975L..22W}
}

@ARTICLE{Monaghan2025,
       author = {{Monaghan}, Christopher and {Roy}, Pierre-Alexis and {Benneke}, Bj{\"o}rn and {Crossfield}, Ian J.~M. and {Coulombe}, Louis-Philippe and {Piaulet-Ghorayeb}, Caroline and {Kreidberg}, Laura and {Dressing}, Courtney D. and {Kane}, Stephen R. and {Dragomir}, Diana and {Werner}, Michael W. and {Parmentier}, Vivien and {Christiansen}, Jessie L. and {Morales}, Farisa Y. and {Berardo}, David and {Gorjian}, Varoujan},
        title = "{Low 4.5 {\ensuremath{\mu}}m Dayside Emission Disfavors a Dark Bare-rock Scenario for the Hot Super-Earth TOI-431 b}",
      journal = {\aj},
         year = 2025,
        month = may,
       volume = {169},
       number = {5},
          eid = {239},
        pages = {239},
          doi = {10.3847/1538-3881/adbe75},
archivePrefix = {arXiv},
       eprint = {2503.09698},
 primaryClass = {astro-ph.EP},
       adsurl = {https://ui.adsabs.harvard.edu/abs/2025AJ....169..239M}
}

@ARTICLE{MeierValdes2025,
       author = {{Meier Vald{\'e}s}, E.~A. and {Demory}, B.-O. and {Diamond-Lowe}, H. and {Mendon{\c{c}}a}, J.~M. and {August}, P.~C. and {Fortune}, M. and {Allen}, N.~H. and {Kitzmann}, D. and {Gressier}, A. and {Hooton}, M. and {Jones}, K.~D. and {Buchhave}, L.~A. and {Espinoza}, N. and {Fisher}, C.~E. and {Gibson}, N.~P. and {Heng}, K. and {Hoeijmakers}, J. and {Prinoth}, B. and {Rathcke}, A.~D. and {Eastman}, J.~D.},
        title = "{Hot Rocks Survey: II. The thermal emission of TOI-1468 b reveals a bare hot rock}",
      journal = {\aap},
         year = 2025,
        month = jun,
       volume = {698},
          eid = {A68},
        pages = {A68},
          doi = {10.1051/0004-6361/202453449},
archivePrefix = {arXiv},
       eprint = {2503.19772},
 primaryClass = {astro-ph.EP},
       adsurl = {https://ui.adsabs.harvard.edu/abs/2025A&A...698A..68M}
}

@ARTICLE{Luque2025,
       author = {{Luque}, Rafael and {Coy}, Brandon Park and {Xue}, Qiao and {Feinstein}, Adina D. and {Ahrer}, Eva-Maria and {Changeat}, Quentin and {Zhang}, Michael and {Moran}, Sarah E. and {Bean}, Jacob L. and {Kite}, Edwin and {Weiner Mansfield}, Megan and {Pall{\'e}}, Enric},
        title = "{A Dark, Bare Rock for TOI-1685 b from a JWST NIRSpec G395H Phase Curve}",
      journal = {\aj},
         year = 2025,
        month = jul,
       volume = {170},
       number = {1},
          eid = {49},
        pages = {49},
          doi = {10.3847/1538-3881/addb40},
archivePrefix = {arXiv},
       eprint = {2412.03411},
 primaryClass = {astro-ph.EP},
       adsurl = {https://ui.adsabs.harvard.edu/abs/2025AJ....170...49L}
}

@ARTICLE{Fortune2025,
       author = {{Fortune}, Mark and {Gibson}, Neale P. and {Diamond-Lowe}, Hannah and {Mendon{\c{c}}a}, Jo{\~a}o M. and {Gressier}, Am{\'e}lie and {Kitzmann}, Daniel and {Allen}, Natalie H. and {August}, Prune C. and {Ih}, Jegug and {Meier Vald{\'e}s}, Erik and {Zgraggen}, Merlin and {Buchhave}, Lars A. and {Demory}, Brice-Olivier and {Espinoza}, N{\'e}stor and {Heng}, Kevin and {Jones}, Kathryn and {Rathcke}, Alexander D.},
        title = "{Hot Rocks Survey: III. A deep eclipse for LHS 1140c and a new Gaussian process method to account for correlated noise in individual pixels}",
      journal = {\aap},
         year = 2025,
        month = sep,
       volume = {701},
          eid = {A25},
        pages = {A25},
          doi = {10.1051/0004-6361/202554198},
archivePrefix = {arXiv},
       eprint = {2505.22186},
 primaryClass = {astro-ph.EP},
       adsurl = {https://ui.adsabs.harvard.edu/abs/2025A&A...701A..25F}
}

@ARTICLE{Xue2025,
       author = {{Xue}, Qiao and {Zhang}, Michael and {Coy}, Brandon Park and {Brady}, Madison and {Ji}, Xuan and {Bean}, Jacob L. and {Radica}, Michael and {Seifahrt}, Andreas and {St{\"u}rmer}, Julian and {Luque}, Rafael and {Basant}, Ritvik and {Brown}, Nina and {Das}, Tanya and {Kasper}, David and {Piaulet-Ghorayeb}, Caroline and {Kempton}, Eliza M.-R. and {Kite}, Edwin},
        title = "{The JWST Rocky Worlds DDT Program Reveals GJ 3929b to Likely Be a Bare Rock}",
      journal = {\apjl},
         year = 2025,
        month = dec,
       volume = {995},
       number = {2},
          eid = {L52},
        pages = {L52},
          doi = {10.3847/2041-8213/ae2098},
archivePrefix = {arXiv},
       eprint = {2508.12516},
 primaryClass = {astro-ph.EP},
       adsurl = {https://ui.adsabs.harvard.edu/abs/2025ApJ...995L..52X}
}

@ARTICLE{Wachiraphan2025,
       author = {{Wachiraphan}, Patcharapol and {Berta-Thompson}, Zachory K. and {Diamond-Lowe}, Hannah and {Winters}, Jennifer G. and {Murray}, Catriona and {Zhang}, Michael and {Xue}, Qiao and {Morley}, Caroline V. and {Rosario-Franco}, Marialis and {Duvvuri}, Girish M.},
        title = "{The Thermal Emission Spectrum of the Nearby Rocky Exoplanet LTT 1445A b from JWST MIRI/LRS}",
      journal = {\aj},
         year = 2025,
        month = jun,
       volume = {169},
       number = {6},
          eid = {311},
        pages = {311},
          doi = {10.3847/1538-3881/adc990},
archivePrefix = {arXiv},
       eprint = {2410.10987},
 primaryClass = {astro-ph.EP},
       adsurl = {https://ui.adsabs.harvard.edu/abs/2025AJ....169..311W}
}

@ARTICLE{August2025,
       author = {{August}, P.~C. and {Buchhave}, L.~A. and {Diamond-Lowe}, H. and {Mendon{\c{c}}a}, J.~M. and {Gressier}, A. and {Rathcke}, A.~D. and {Allen}, N.~H. and {Fortune}, M. and {Jones}, K.~D. and {Meier Vald{\'e}s}, E.~A. and {Demory}, B.-O. and {Espinoza}, N. and {Fisher}, C.~E. and {Gibson}, N.~P. and {Heng}, K. and {Hoeijmakers}, J. and {Hooton}, M.~J. and {Kitzmann}, D. and {Prinoth}, B. and {Eastman}, J.~D. and {Barnes}, R.},
        title = "{Hot Rocks Survey I: A possible shallow eclipse for LHS 1478 b}",
      journal = {\aap},
         year = 2025,
        month = mar,
       volume = {695},
          eid = {A171},
        pages = {A171},
          doi = {10.1051/0004-6361/202452611},
archivePrefix = {arXiv},
       eprint = {2410.11048},
 primaryClass = {astro-ph.EP},
       adsurl = {https://ui.adsabs.harvard.edu/abs/2025A&A...695A.171A}
}

@ARTICLE{Allen2025,
       author = {{Allen}, Natalie H. and {Espinoza}, N{\'e}stor and {Diamond-Lowe}, Hannah and {Mendon{\c{c}}a}, Jo{\~a}o M. and {Demory}, Brice-Olivier and {Gressier}, Am{\'e}lie and {Ih}, Jegug and {Fortune}, Mark and {August}, Prune C. and {Holmberg}, M{\r{a}}ns and {Meier Vald{\'e}s}, Erik and {Zgraggen}, Merlin and {Buchhave}, Lars A. and {Burgasser}, Adam J. and {Fisher}, Chloe and {Gibson}, Neale P. and {Heng}, Kevin and {Hoeijmakers}, Jens and {Kitzmann}, Daniel and {Prinoth}, Bibiana and {Rathcke}, Alexander D. and {Morris}, Brett M.},
        title = "{Hot Rocks Survey. IV. Emission from LTT 3780 b Is Consistent with a Bare Rock}",
      journal = {\aj},
         year = 2025,
        month = oct,
       volume = {170},
       number = {4},
          eid = {240},
        pages = {240},
          doi = {10.3847/1538-3881/adfc51},
archivePrefix = {arXiv},
       eprint = {2508.14210},
 primaryClass = {astro-ph.EP},
       adsurl = {https://ui.adsabs.harvard.edu/abs/2025AJ....170..240A}
}

@ARTICLE{Robinson2017b,
       author = {{Robinson}, Tyler D. and {Fortney}, Jonathan J. and {Hubbard}, William B.},
        title = "{Analytic Scattering and Refraction Models for Exoplanet Transit Spectra}",
      journal = {\apj},
         year = 2017,
        month = dec,
       volume = {850},
       number = {2},
          eid = {128},
        pages = {128},
          doi = {10.3847/1538-4357/aa951e},
archivePrefix = {arXiv},
       eprint = {1711.01278},
 primaryClass = {astro-ph.EP},
       adsurl = {https://ui.adsabs.harvard.edu/abs/2017ApJ...850..128R}
}

@ARTICLE{Misra2014,
       author = {{Misra}, Amit and {Meadows}, Victoria and {Crisp}, Dave},
        title = "{The Effects of Refraction on Transit Transmission Spectroscopy: Application to Earth-like Exoplanets}",
      journal = {\apj},
         year = 2014,
        month = sep,
       volume = {792},
       number = {1},
          eid = {61},
        pages = {61},
          doi = {10.1088/0004-637X/792/1/61},
archivePrefix = {arXiv},
       eprint = {1407.3265},
 primaryClass = {astro-ph.EP},
       adsurl = {https://ui.adsabs.harvard.edu/abs/2014ApJ...792...61M}
}

@article{MacDonald2023, doi = {10.21105/joss.04873}, url = {https://doi.org/10.21105/joss.04873}, year = {2023}, publisher = {The Open Journal}, volume = {8}, number = {81}, pages = {4873}, author = {Ryan J. MacDonald}, title = {POSEIDON: A Multidimensional Atmospheric Retrieval Code for Exoplanet Spectra}, journal = {Journal of Open Source Software} }

@ARTICLE{MacDonald2017,
       author = {{MacDonald}, Ryan J. and {Madhusudhan}, Nikku},
        title = "{HD 209458b in new light: evidence of nitrogen chemistry, patchy clouds and sub-solar water}",
      journal = {\mnras},
         year = 2017,
        month = aug,
       volume = {469},
       number = {2},
        pages = {1979-1996},
          doi = {10.1093/mnras/stx804},
archivePrefix = {arXiv},
       eprint = {1701.01113},
 primaryClass = {astro-ph.EP},
       adsurl = {https://ui.adsabs.harvard.edu/abs/2017MNRAS.469.1979M}
}

@ARTICLE{Bennett2025b,
       author = {{Bennett}, Katherine A. and {MacDonald}, Ryan J. and {Peacock}, Sarah and {Perez}, Junellie and {May}, E.~M. and {Moran}, Sarah E. and {Alderson}, Lili and {Lustig-Yaeger}, Jacob and {Wakeford}, Hannah R. and {Sing}, David K. and {Stevenson}, Kevin B. and {Batalha}, Natasha E. and {L{\'o}pez-Morales}, Mercedes and {Alam}, Munazza K. and {Lothringer}, Joshua D. and {Fu}, Guangwei and {Kirk}, James and {Valenti}, Jeff A. and {Mayorga}, L.~C. and {Sotzen}, Kristin S.},
        title = "{Additional JWST/NIRSpec Transits of the Rocky M Dwarf Exoplanet GJ 1132 b Reveal a Featureless Spectrum}",
      journal = {\aj},
         year = 2025,
        month = oct,
       volume = {170},
       number = {4},
          eid = {205},
        pages = {205},
          doi = {10.3847/1538-3881/adf198},
archivePrefix = {arXiv},
       eprint = {2508.10579},
 primaryClass = {astro-ph.EP},
       adsurl = {https://ui.adsabs.harvard.edu/abs/2025AJ....170..205B}
}

@ARTICLE{Kipping2013,
       author = {{Kipping}, David M.},
        title = "{Efficient, uninformative sampling of limb darkening coefficients for two-parameter laws}",
      journal = {\mnras},
         year = 2013,
        month = nov,
       volume = {435},
       number = {3},
        pages = {2152-2160},
          doi = {10.1093/mnras/stt1435},
archivePrefix = {arXiv},
       eprint = {1308.0009},
 primaryClass = {astro-ph.SR},
       adsurl = {https://ui.adsabs.harvard.edu/abs/2013MNRAS.435.2152K}
}

@ARTICLE{Gillon2025,
       author = {{Gillon}, Micha{\"e}l and {Ducrot}, Elsa and {Bell}, Taylor J. and {Huang}, Ziyu and {Lincowski}, Andrew and {Lyu}, Xintong and {Maurel}, Alice and {Revol}, Alexandre and {Agol}, Eric and {Bolmont}, Emeline and {Dong}, Chuanfei and {Fauchez}, Thomas J. and {Koll}, Daniel D.~B. and {Leconte}, J{\'e}r{\'e}my and {Meadows}, Victoria S. and {Selsis}, Franck and {Turbet}, Martin and {Charnay}, Benjamin and {Delre}, Laetita and {Demory}, Brice-Olivier and {Householder}, Aaron and {Zieba}, Sebastian and {Berardo}, David and {Dyrek}, Achr{\`e}ne and {Edwards}, Billy and {de Wit}, Julien and {Greene}, Thomas P. and {Hu}, Renyu and {Iro}, Nicolas and {Kreidberg}, Laura and {Lagage}, Pierre-Olivier and {Lustig-Yaeger}, Jacob and {Iyer}, Aishwarya},
        title = "{First JWST thermal phase curves of temperate terrestrial exoplanets reveal no thick atmosphere around TRAPPIST-1 b and c}",
      journal = {arXiv e-prints},
         year = 2025,
        month = sep,
          eid = {arXiv:2509.02128},
        pages = {arXiv:2509.02128},
          doi = {10.48550/arXiv.2509.02128},
archivePrefix = {arXiv},
       eprint = {2509.02128},
 primaryClass = {astro-ph.EP},
       adsurl = {https://ui.adsabs.harvard.edu/abs/2025arXiv250902128G}
}

@ARTICLE{VanGrootel2018,
       author = {{Van Grootel}, Val{\'e}rie and {Fernandes}, Catarina S. and {Gillon}, Michael and {Jehin}, Emmanuel and {Manfroid}, Jean and {Scuflaire}, Richard and {Burgasser}, Adam J. and {Barkaoui}, Khalid and {Benkhaldoun}, Zouhair and {Burdanov}, Artem and {Delrez}, Laetitia and {Demory}, Brice-Olivier and {de Wit}, Julien and {Queloz}, Didier and {Triaud}, Amaury H.~M.~J.},
        title = "{Stellar Parameters for Trappist-1}",
      journal = {\apj},
         year = 2018,
        month = jan,
       volume = {853},
       number = {1},
          eid = {30},
        pages = {30},
          doi = {10.3847/1538-4357/aaa023},
archivePrefix = {arXiv},
       eprint = {1712.01911},
 primaryClass = {astro-ph.SR},
       adsurl = {https://ui.adsabs.harvard.edu/abs/2018ApJ...853...30V}
}

@ARTICLE{Harre2021,
       author = {{Harre}, Jan-Vincent and {Heller}, Ren{\'e}},
        title = "{Digital color codes of stars}",
      journal = {Astronomische Nachrichten},
         year = 2021,
        month = mar,
       volume = {342},
       number = {3},
        pages = {578-587},
          doi = {10.1002/asna.202113868},
archivePrefix = {arXiv},
       eprint = {2101.06254},
 primaryClass = {astro-ph.SR},
       adsurl = {https://ui.adsabs.harvard.edu/abs/2021AN....342..578H}
}

@ARTICLE{Rustamkulov2022,
       author = {{Rustamkulov}, Zafar and {Sing}, David K. and {Liu}, Rongrong and {Wang}, Ashley},
        title = "{Analysis of a JWST NIRSpec Lab Time Series: Characterizing Systematics, Recovering Exoplanet Transit Spectroscopy, and Constraining a Noise Floor}",
      journal = {\apjl},
         year = 2022,
        month = mar,
       volume = {928},
       number = {1},
          eid = {L7},
        pages = {L7},
          doi = {10.3847/2041-8213/ac5b6f},
archivePrefix = {arXiv},
       eprint = {2203.04173},
 primaryClass = {astro-ph.EP},
       adsurl = {https://ui.adsabs.harvard.edu/abs/2022ApJ...928L...7R}
}

@ARTICLE{Engle2024,
       author = {{Engle}, Scott G.},
        title = "{Living with a Red Dwarf: X-Ray, UV, and Ca II Activity-Age Relationships of M Dwarfs}",
      journal = {\apj},
         year = 2024,
        month = jan,
       volume = {960},
       number = {1},
          eid = {62},
        pages = {62},
          doi = {10.3847/1538-4357/ad0840},
archivePrefix = {arXiv},
       eprint = {2310.04302},
 primaryClass = {astro-ph.SR},
       adsurl = {https://ui.adsabs.harvard.edu/abs/2024ApJ...960...62E}
}

@ARTICLE{Luger2015,
       author = {{Luger}, R. and {Barnes}, R.},
        title = "{Extreme Water Loss and Abiotic O2Buildup on Planets Throughout the Habitable Zones of M Dwarfs}",
      journal = {Astrobiology},
         year = 2015,
        month = feb,
       volume = {15},
       number = {2},
        pages = {119-143},
          doi = {10.1089/ast.2014.1231},
archivePrefix = {arXiv},
       eprint = {1411.7412},
 primaryClass = {astro-ph.EP},
       adsurl = {https://ui.adsabs.harvard.edu/abs/2015AsBio..15..119L}
}

@article{Glidden2025,
  author       = {Ana Glidden and Sukrit Ranjan and Sara Seager and Néstor Espinoza and Ryan J. MacDonald and Natalie H. Allen and Caleb I. Cañas and David Grant and Amélie Gressier and Kevin B. Stevenson and others},
  title        = {{JWST-TST DREAMS: Secondary Atmosphere Constraints for the Habitable Zone Planet TRAPPIST-1 e}},
  journal      = {The Astrophysical Journal Letters},
  volume       = {990},
  number       = {2},
  pages        = {L53},
  year         = {2025},
  doi          = {10.3847/2041-8213/adf62e},
  publisher    = {American Astronomical Society}
}

@article{Espinoza2025,
  author       = {Néstor Espinoza and Natalie H. Allen and Ana Glidden and Nikole K. Lewis and Sara Seager and Caleb I. Cañas and David Grant and Amélie Gressier and Shelby Courreges and Kevin B. Stevenson and others},
  title        = {{JWST-TST DREAMS: NIRSpec/PRISM Transmission Spectroscopy of the Habitable Zone Planet TRAPPIST-1 e}},
  journal      = {The Astrophysical Journal Letters},
  volume       = {990},
  number       = {2},
  pages        = {L52},
  year         = {2025},
  doi          = {10.3847/2041-8213/adf42e},
  publisher    = {American Astronomical Society}
}

@incollection{Agol2018,
  author = {{Agol}, Eric and {Fabrycky}, Daniel C.},
  title = "{Transit-Timing and Duration Variations for the Discovery and Characterization of Exoplanets}",
  year = {2018},
  booktitle = {Handbook of Exoplanets},
  doi = {10.1007/978-3-319-55333-7_7},
  pages = {7},
  adsurl = {https://ui.adsabs.harvard.edu/abs/2018haex.bookE...7A},
  editor = {{Deeg}, Hans J. and {Belmonte}, Juan Antonio},
  eid = {7}
}

@ARTICLE{Gaia2023,
       author = {{Gaia Collaboration} and {Vallenari}, A. and {Brown}, A.~G.~A. and {Prusti}, T. and {de Bruijne}, J.~H.~J. and {Arenou}, F. and {Babusiaux}, C. and {Biermann}, M. and {Creevey}, O.~L. and {Ducourant}, C. and {Evans}, D.~W. and {Eyer}, L. and {Guerra}, R. and {Hutton}, A. and {Jordi}, C. and {Klioner}, S.~A. and {Lammers}, U.~L. and {Lindegren}, L. and {Luri}, X. and {Mignard}, F. and {Panem}, C. and {Pourbaix}, D. and {Randich}, S. and {Sartoretti}, P. and {Soubiran}, C. and {Tanga}, P. and {Walton}, N.~A. and {Bailer-Jones}, C.~A.~L. and {Bastian}, U. and {Drimmel}, R. and {Jansen}, F. and {Katz}, D. and {Lattanzi}, M.~G. and {van Leeuwen}, F. and {Bakker}, J. and {Cacciari}, C. and {Casta{\~n}eda}, J. and {De Angeli}, F. and {Fabricius}, C. and {Fouesneau}, M. and {Fr{\'e}mat}, Y. and {Galluccio}, L. and {Guerrier}, A. and {Heiter}, U. and {Masana}, E. and {Messineo}, R. and {Mowlavi}, N. and {Nicolas}, C. and {Nienartowicz}, K. and {Pailler}, F. and {Panuzzo}, P. and {Riclet}, F. and {Roux}, W. and {Seabroke}, G.~M. and {Sordo}, R. and {Th{\'e}venin}, F. and {Gracia-Abril}, G. and {Portell}, J. and {Teyssier}, D. and {Altmann}, M. and {Andrae}, R. and {Audard}, M. and {Bellas-Velidis}, I. and {Benson}, K. and {Berthier}, J. and {Blomme}, R. and {Burgess}, P.~W. and {Busonero}, D. and {Busso}, G. and {C{\'a}novas}, H. and {Carry}, B. and {Cellino}, A. and {Cheek}, N. and {Clementini}, G. and {Damerdji}, Y. and {Davidson}, M. and {de Teodoro}, P. and {Nu{\~n}ez Campos}, M. and {Delchambre}, L. and {Dell'Oro}, A. and {Esquej}, P. and {Fern{\'a}ndez-Hern{\'a}ndez}, J. and {Fraile}, E. and {Garabato}, D. and {Garc{\'\i}a-Lario}, P. and {Gosset}, E. and {Haigron}, R. and {Halbwachs}, J.-L. and {Hambly}, N.~C. and {Harrison}, D.~L. and {Hern{\'a}ndez}, J. and {Hestroffer}, D. and {Hodgkin}, S.~T. and {Holl}, B. and {Jan{\ss}en}, K. and {Jevardat de Fombelle}, G. and {Jordan}, S. and {Krone-Martins}, A. and {Lanzafame}, A.~C. and {L{\"o}ffler}, W. and {Marchal}, O. and {Marrese}, P.~M. and {Moitinho}, A. and {Muinonen}, K. and {Osborne}, P. and {Pancino}, E. and {Pauwels}, T. and {Recio-Blanco}, A. and {Reyl{\'e}}, C. and {Riello}, M. and {Rimoldini}, L. and {Roegiers}, T. and {Rybizki}, J. and {Sarro}, L.~M. and {Siopis}, C. and {Smith}, M. and {Sozzetti}, A. and {Utrilla}, E. and {van Leeuwen}, M. and {Abbas}, U. and {{\'A}brah{\'a}m}, P. and {Abreu Aramburu}, A. and {Aerts}, C. and {Aguado}, J.~J. and {Ajaj}, M. and {Aldea-Montero}, F. and {Altavilla}, G. and {{\'A}lvarez}, M.~A. and {Alves}, J. and {Anders}, F. and {Anderson}, R.~I. and {Anglada Varela}, E. and {Antoja}, T. and {Baines}, D. and {Baker}, S.~G. and {Balaguer-N{\'u}{\~n}ez}, L. and {Balbinot}, E. and {Balog}, Z. and {Barache}, C. and {Barbato}, D. and {Barros}, M. and {Barstow}, M.~A. and {Bartolom{\'e}}, S. and {Bassilana}, J.-L. and {Bauchet}, N. and {Becciani}, U. and {Bellazzini}, M. and {Berihuete}, A. and {Bernet}, M. and {Bertone}, S. and {Bianchi}, L. and {Binnenfeld}, A. and {Blanco-Cuaresma}, S. and {Blazere}, A. and {Boch}, T. and {Bombrun}, A. and {Bossini}, D. and {Bouquillon}, S. and {Bragaglia}, A. and {Bramante}, L. and {Breedt}, E. and {Bressan}, A. and {Brouillet}, N. and {Brugaletta}, E. and {Bucciarelli}, B. and {Burlacu}, A. and {Butkevich}, A.~G. and {Buzzi}, R. and {Caffau}, E. and {Cancelliere}, R. and {Cantat-Gaudin}, T. and {Carballo}, R. and {Carlucci}, T. and {Carnerero}, M.~I. and {Carrasco}, J.~M. and {Casamiquela}, L. and {Castellani}, M. and {Castro-Ginard}, A. and {Chaoul}, L. and {Charlot}, P. and {Chemin}, L. and {Chiaramida}, V. and {Chiavassa}, A. and {Chornay}, N. and {Comoretto}, G. and {Contursi}, G. and {Cooper}, W.~J. and {Cornez}, T. and {Cowell}, S. and {Crifo}, F. and {Cropper}, M. and {Crosta}, M. and {Crowley}, C. and {Dafonte}, C. and {Dapergolas}, A. and {David}, M. and {David}, P. and {de Laverny}, P. and {De Luise}, F. and {De March}, R.},
        title = "{Gaia Data Release 3. Summary of the content and survey properties}",
      journal = {\aap},
         year = 2023,
        month = jun,
       volume = {674},
          eid = {A1},
        pages = {A1},
          doi = {10.1051/0004-6361/202243940},
archivePrefix = {arXiv},
       eprint = {2208.00211},
 primaryClass = {astro-ph.GA},
       adsurl = {https://ui.adsabs.harvard.edu/abs/2023A&A...674A...1G}
}

@article{Agol2021,
  author = {{Agol}, Eric and {Dorn}, Caroline and {Grimm}, Simon L. and {Turbet}, Martin and {Ducrot}, Elsa and {Delrez}, Laetitia and {Gillon}, Micha{\"e}l and {Demory}, Brice-Olivier and {Burdanov}, Artem and {Barkaoui}, Khalid and {Benkhaldoun}, Zouhair and {Bolmont}, Emeline and {Burgasser}, Adam and {Carey}, Sean and {de Wit}, Julien and {Fabrycky}, Daniel and {Foreman-Mackey}, Daniel and {Haldemann}, Jonas and {Hernandez}, David M. and {Ingalls}, James and {Jehin}, Emmanuel and {Langford}, Zachary and {Leconte}, J{\'e}r{\'e}my and {Lederer}, Susan M. and {Luger}, Rodrigo and {Malhotra}, Renu and {Meadows}, Victoria S. and {Morris}, Brett M. and {Pozuelos}, Francisco J. and {Queloz}, Didier and {Raymond}, Sean N. and {Selsis}, Franck and {Sestovic}, Marko and {Triaud}, Amaury H.~M.~J. and {Van Grootel}, Valerie},
        title = "{Refining the Transit-timing and Photometric Analysis of TRAPPIST-1: Masses, Radii, Densities, Dynamics, and Ephemerides}",
      journal = {\psj},
         year = 2021,
        month = feb,
       volume = {2},
       number = {1},
          eid = {1},
        pages = {1},
          doi = {10.3847/PSJ/abd022},
archivePrefix = {arXiv},
       eprint = {2010.01074},
 primaryClass = {astro-ph.EP},
       adsurl = {https://ui.adsabs.harvard.edu/abs/2021PSJ.....2....1A}
}

@article{Ahrer2023,
  author = {{Ahrer}, Eva-Maria and {Stevenson}, Kevin B. and {Mansfield}, Megan and {Moran}, Sarah E. and {Brande}, Jonathan and {Morello}, Giuseppe and {Murray}, Catriona A. and {Nikolov}, Nikolay K. and {Petit dit de la Roche}, Dominique J.~M. and {Schlawin}, Everett and {Wheatley}, Peter J. and {Zieba}, Sebastian and {Batalha}, Natasha E. and {Damiano}, Mario and {Goyal}, Jayesh M. and {Lendl}, Monika and {Lothringer}, Joshua D. and {Mukherjee}, Sagnick and {Ohno}, Kazumasa and {Batalha}, Natalie M. and {Battley}, Matthew P. and {Bean}, Jacob L. and {Beatty}, Thomas G. and {Benneke}, Bj{\"o}rn and {Berta-Thompson}, Zachory K. and {Carter}, Aarynn L. and {Cubillos}, Patricio E. and {Daylan}, Tansu and {Espinoza}, N{\'e}stor and {Gao}, Peter and {Gibson}, Neale P. and {Gill}, Samuel and {Harrington}, Joseph and {Hu}, Renyu and {Kreidberg}, Laura and {Lewis}, Nikole K. and {Line}, Michael R. and {L{\'o}pez-Morales}, Mercedes and {Parmentier}, Vivien and {Powell}, Diana K. and {Sing}, David K. and {Tsai}, Shang-Min and {Wakeford}, Hannah R. and {Welbanks}, Luis and {Alam}, Munazza K. and {Alderson}, Lili and {Allen}, Natalie H. and {Anderson}, David R. and {Barstow}, Joanna K. and {Bayliss}, Daniel and {Bell}, Taylor J. and {Blecic}, Jasmina and {Bryant}, Edward M. and {Burleigh}, Matthew R. and {Carone}, Ludmila and {Casewell}, S.~L. and {Changeat}, Quentin and {Chubb}, Katy L. and {Crossfield}, Ian J.~M. and {Crouzet}, Nicolas and {Decin}, Leen and {D{\'e}sert}, Jean-Michel and {Feinstein}, Adina D. and {Flagg}, Laura and {Fortney}, Jonathan J. and {Gizis}, John E. and {Heng}, Kevin and {Iro}, Nicolas and {Kempton}, Eliza M. -R. and {Kendrew}, Sarah and {Kirk}, James and {Knutson}, Heather A. and {Komacek}, Thaddeus D. and {Lagage}, Pierre-Olivier and {Leconte}, J{\'e}r{\'e}my and {Lustig-Yaeger}, Jacob and {MacDonald}, Ryan J. and {Mancini}, Luigi and {May}, E.~M. and {Mayne}, N.~J. and {Miguel}, Yamila and {Mikal-Evans}, Thomas and {Molaverdikhani}, Karan and {Palle}, Enric and {Piaulet}, Caroline and {Rackham}, Benjamin V. and {Redfield}, Seth and {Rogers}, Laura K. and {Roy}, Pierre-Alexis and {Rustamkulov}, Zafar and {Shkolnik}, Evgenya L. and {Sotzen}, Kristin S. and {Taylor}, Jake and {Tremblin}, P. and {Tucker}, Gregory S. and {Turner}, Jake D. and {de Val-Borro}, Miguel and {Venot}, Olivia and {Zhang}, Xi},
        title = "{Early Release Science of the exoplanet WASP-39b with JWST NIRCam}",
      journal = {\nat},
         year = 2023,
        month = feb,
       volume = {614},
       number = {7949},
        pages = {653-658},
          doi = {10.1038/s41586-022-05590-4},
archivePrefix = {arXiv},
       eprint = {2211.10489},
 primaryClass = {astro-ph.EP},
       adsurl = {https://ui.adsabs.harvard.edu/abs/2023Natur.614..653A}
}

@article{Alderson2023,
  author = {{Alderson}, Lili and {Wakeford}, Hannah R. and {Alam}, Munazza K. and {Batalha}, Natasha E. and {Lothringer}, Joshua D. and {Adams Redai}, Jea and {Barat}, Saugata and {Brande}, Jonathan and {Damiano}, Mario and {Daylan}, Tansu and {Espinoza}, N{\'e}stor and {Flagg}, Laura and {Goyal}, Jayesh M. and {Grant}, David and {Hu}, Renyu and {Inglis}, Julie and {Lee}, Elspeth K.~H. and {Mikal-Evans}, Thomas and {Ramos-Rosado}, Lakeisha and {Roy}, Pierre-Alexis and {Wallack}, Nicole L. and {Batalha}, Natalie M. and {Bean}, Jacob L. and {Benneke}, Bj{\"o}rn and {Berta-Thompson}, Zachory K. and {Carter}, Aarynn L. and {Changeat}, Quentin and {Col{\'o}n}, Knicole D. and {Crossfield}, Ian J.~M. and {D{\'e}sert}, Jean-Michel and {Foreman-Mackey}, Daniel and {Gibson}, Neale P. and {Kreidberg}, Laura and {Line}, Michael R. and {L{\'o}pez-Morales}, Mercedes and {Molaverdikhani}, Karan and {Moran}, Sarah E. and {Morello}, Giuseppe and {Moses}, Julianne I. and {Mukherjee}, Sagnick and {Schlawin}, Everett and {Sing}, David K. and {Stevenson}, Kevin B. and {Taylor}, Jake and {Aggarwal}, Keshav and {Ahrer}, Eva-Maria and {Allen}, Natalie H. and {Barstow}, Joanna K. and {Bell}, Taylor J. and {Blecic}, Jasmina and {Casewell}, Sarah L. and {Chubb}, Katy L. and {Crouzet}, Nicolas and {Cubillos}, Patricio E. and {Decin}, Leen and {Feinstein}, Adina D. and {Fortney}, Joanthan J. and {Harrington}, Joseph and {Heng}, Kevin and {Iro}, Nicolas and {Kempton}, Eliza M. -R. and {Kirk}, James and {Knutson}, Heather A. and {Krick}, Jessica and {Leconte}, J{\'e}r{\'e}my and {Lendl}, Monika and {MacDonald}, Ryan J. and {Mancini}, Luigi and {Mansfield}, Megan and {May}, Erin M. and {Mayne}, Nathan J. and {Miguel}, Yamila and {Nikolov}, Nikolay K. and {Ohno}, Kazumasa and {Palle}, Enric and {Parmentier}, Vivien and {Petit dit de la Roche}, Dominique J.~M. and {Piaulet}, Caroline and {Powell}, Diana and {Rackham}, Benjamin V. and {Redfield}, Seth and {Rogers}, Laura K. and {Rustamkulov}, Zafar and {Tan}, Xianyu and {Tremblin}, P. and {Tsai}, Shang-Min and {Turner}, Jake D. and {de Val-Borro}, Miguel and {Venot}, Olivia and {Welbanks}, Luis and {Wheatley}, Peter J. and {Zhang}, Xi},
        title = "{Early Release Science of the exoplanet WASP-39b with JWST NIRSpec G395H}",
      journal = {\nat},
         year = 2023,
        month = feb,
       volume = {614},
       number = {7949},
        pages = {664-669},
          doi = {10.1038/s41586-022-05591-3},
archivePrefix = {arXiv},
       eprint = {2211.10488},
 primaryClass = {astro-ph.EP},
       adsurl = {https://ui.adsabs.harvard.edu/abs/2023Natur.614..664A}
}

@article{Allard1995,
  author = {{Allard}, France and {Hauschildt}, Peter H.},
  title = "{Model Atmospheres for M (Sub)Dwarf Stars. I. The Base Model Grid}",
  year = {1995},
  journal = {\apj},
  eprint = {astro-ph/9601150},
  archiveprefix = {arXiv},
  primaryclass = {astro-ph},
  doi = {10.1086/175708},
  volume = {445},
  pages = {433},
  month = {may},
  adsurl = {https://ui.adsabs.harvard.edu/abs/1995ApJ...445..433A}
}

@article{Allard2012,
  author = {{Allard}, F. and {Homeier}, D. and {Freytag}, B.},
  title = "{Models of very-low-mass stars, brown dwarfs and exoplanets}",
  year = {2012},
  journal = {Philosophical Transactions of the Royal Society of London Series A},
  eprint = {1112.3591},
  archiveprefix = {arXiv},
  primaryclass = {astro-ph.SR},
  doi = {10.1098/rsta.2011.0269},
  volume = {370},
  number = {1968},
  pages = {2765-2777},
  month = {jun},
  adsurl = {https://ui.adsabs.harvard.edu/abs/2012RSPTA.370.2765A}
}

@article{Ames_h2o,
  author = {{Partridge}, Harry and {Schwenke}, David W.},
  title = "{The determination of an accurate isotope dependent potential energy surface for water from extensive ab initio calculations and experimental data}",
  year = {1997},
  journal = {\jcp},
  doi = {10.1063/1.473987},
  volume = {106},
  number = {11},
  pages = {4618-4639},
  month = {mar},
  adsurl = {https://ui.adsabs.harvard.edu/abs/1997JChPh.106.4618P}
}

@article{Ames_h2o_2,
  author = {{Schwenke}, David W. and {Partridge}, Harry},
  title = "{Convergence testing of the analytic representation of an ab initio dipole moment function for water: Improved fitting yields improved intensities}",
  year = {2000},
  journal = {\jcp},
  doi = {10.1063/1.1311392},
  volume = {113},
  number = {16},
  pages = {6592-6597},
  month = {oct},
  adsurl = {https://ui.adsabs.harvard.edu/abs/2000JChPh.113.6592S}
}

@article{Asplund2009,
  author = {{Asplund}, Martin and {Grevesse}, Nicolas and {Sauval}, A. Jacques and {Scott}, Pat},
  title = "{The Chemical Composition of the Sun}",
  year = {2009},
  journal = {\araa},
  eprint = {0909.0948},
  archiveprefix = {arXiv},
  primaryclass = {astro-ph.SR},
  doi = {10.1146/annurev.astro.46.060407.145222},
  volume = {47},
  number = {1},
  pages = {481-522},
  month = {sep},
  adsurl = {https://ui.adsabs.harvard.edu/abs/2009ARA&A..47..481A}
}

@article{Batalha2019,
  author = {{Batalha}, Natasha E. and {Marley}, Mark S. and {Lewis}, Nikole K. and {Fortney}, Jonathan J.},
  title = "{Exoplanet Reflected-light Spectroscopy with PICASO}",
  year = {2019},
  journal = {\apj},
  eprint = {1904.09355},
  archiveprefix = {arXiv},
  primaryclass = {astro-ph.EP},
  doi = {10.3847/1538-4357/ab1b51},
  volume = {878},
  number = {1},
  pages = {70},
  month = {jun},
  adsurl = {https://ui.adsabs.harvard.edu/abs/2019ApJ...878...70B},
  eid = {70}
}

@misc{Batalha2020,
  author = {Natasha Batalha and
                  Richard Freedman and
                  Ehsan Gharib-Nezhad and
                  Roxana Lupu},
  title = {Resampled Opacity Database for PICASO},
  year = {2020},
  doi = {10.5281/zenodo.6928501},
  url = {https://doi.org/10.5281/zenodo.6928501},
  publisher = {Zenodo},
  month = {apr},
  version = {2.0}
}

@article{Bell2012,
  author = {{Bell}, Keaton J. and {Hilton}, Eric J. and {Davenport}, James R.~A. and {Hawley}, Suzanne L. and {West}, Andrew A. and {Rogel}, Allen B.},
  title = "{H{\ensuremath{\alpha}} Emission Variability in Active M Dwarfs}",
  year = {2012},
  journal = {\pasp},
  eprint = {1112.1411},
  archiveprefix = {arXiv},
  primaryclass = {astro-ph.SR},
  doi = {10.1086/664024},
  volume = {124},
  number = {911},
  pages = {14},
  month = {jan},
  adsurl = {https://ui.adsabs.harvard.edu/abs/2012PASP..124...14B}
}

@article{Bell2022,
  author = {{Bell}, Taylor and {Ahrer}, Eva-Maria and {Brande}, Jonathan and {Carter}, Aarynn and {Feinstein}, Adina and {Caloca}, Giannina and {Mansfield}, Megan and {Zieba}, Sebastian and {Piaulet}, Caroline and {Benneke}, Bj{\"o}rn and {Filippazzo}, Joseph and {May}, Erin and {Roy}, Pierre-Alexis and {Kreidberg}, Laura and {Stevenson}, Kevin},
        title = "{Eureka!: An End-to-End Pipeline for JWST Time-Series Observations}",
      journal = {The Journal of Open Source Software},
         year = 2022,
        month = nov,
       volume = {7},
       number = {79},
          eid = {4503},
        pages = {4503},
          doi = {10.21105/joss.04503},
archivePrefix = {arXiv},
       eprint = {2207.03585},
 primaryClass = {astro-ph.IM},
       adsurl = {https://ui.adsabs.harvard.edu/abs/2022JOSS....7.4503B}
}

@article{Bourrier2017,
  author = {{Bourrier}, V. and {de Wit}, J. and {Bolmont}, E. and {Stamenkovi{\'c}}, V. and {Wheatley}, P.~J. and {Burgasser}, A.~J. and {Delrez}, L. and {Demory}, B. -O. and {Ehrenreich}, D. and {Gillon}, M. and {Jehin}, E. and {Leconte}, J. and {Lederer}, S.~M. and {Lewis}, N. and {Triaud}, A.~H.~M.~J. and {Van Grootel}, V.},
  title = "{Temporal Evolution of the High-energy Irradiation and Water Content of TRAPPIST-1 Exoplanets}",
  year = {2017},
  journal = {\aj},
  eprint = {1708.09484},
  archiveprefix = {arXiv},
  primaryclass = {astro-ph.EP},
  doi = {10.3847/1538-3881/aa859c},
  volume = {154},
  number = {3},
  pages = {121},
  month = {sep},
  adsurl = {https://ui.adsabs.harvard.edu/abs/2017AJ....154..121B},
  eid = {121}
}

@article{Btsettl_h2o,
  author = {{Barber}, R.~J. and {Tennyson}, J. and {Harris}, G.~J. and {Tolchenov}, R.~N.},
  title = "{A high-accuracy computed water line list}",
  year = {2006},
  journal = {\mnras},
  eprint = {astro-ph/0601236},
  archiveprefix = {arXiv},
  primaryclass = {astro-ph},
  doi = {10.1111/j.1365-2966.2006.10184.x},
  volume = {368},
  number = {3},
  pages = {1087-1094},
  month = {may},
  adsurl = {https://ui.adsabs.harvard.edu/abs/2006MNRAS.368.1087B}
}

@article{Burgasser2017,
  author = {{Burgasser}, Adam J. and {Mamajek}, Eric E.},
  title = "{On the Age of the TRAPPIST-1 System}",
  year = {2017},
  journal = {\apj},
  eprint = {1706.02018},
  archiveprefix = {arXiv},
  primaryclass = {astro-ph.SR},
  doi = {10.3847/1538-4357/aa7fea},
  volume = {845},
  number = {2},
  pages = {110},
  month = {aug},
  adsurl = {https://ui.adsabs.harvard.edu/abs/2017ApJ...845..110B},
  eid = {110}
}

@misc{Bushouse2022,
  author = {Bushouse, H. and Eisenhamer, J. and Dencheva, N. and Davies, J. and Greenfield, P. and Morrison, J. and others},
  title = {JWST Calibration Pipeline (1.8.2)},
  year = {2022},
  doi = {10.5281/zenodo.7229890},
  url = {https://doi.org/10.5281/zenodo.7229890},
  publisher = {Zenodo}
}

@article{Davoudi2024,
  author = {{Davoudi}, Fatemeh and {Rackham}, Benjamin V. and {Gillon}, Micha{\"e}l and {de Wit}, Julien and {Burgasser}, Adam J. and {Delrez}, Laetitia and {Iyer}, Aishwarya and {Ducrot}, Elsa},
        title = "{Updated Spectral Characteristics for the Ultracool Dwarf TRAPPIST-1}",
      journal = {\apjl},
         year = 2024,
        month = jul,
       volume = {970},
       number = {1},
          eid = {L4},
        pages = {L4},
          doi = {10.3847/2041-8213/ad5c6c},
       adsurl = {https://ui.adsabs.harvard.edu/abs/2024ApJ...970L...4D}
}

@article{deWit2018,
  author = {{de Wit}, Julien and {Wakeford}, Hannah R. and {Lewis}, Nikole K. and {Delrez}, Laetitia and {Gillon}, Micha{\"e}l and {Selsis}, Frank and {Leconte}, J{\'e}r{\'e}my and {Demory}, Brice-Olivier and {Bolmont}, Emeline and {Bourrier}, Vincent and {Burgasser}, Adam J. and {Grimm}, Simon and {Jehin}, Emmanu{\"e}l and {Lederer}, Susan M. and {Owen}, James E. and {Stamenkovi{\'c}}, Vlada and {Triaud}, Amaury H.~M.~J.},
        title = "{Atmospheric reconnaissance of the habitable-zone Earth-sized planets orbiting TRAPPIST-1}",
      journal = {Nature Astronomy},
         year = 2018,
        month = mar,
       volume = {2},
        pages = {214-219},
          doi = {10.1038/s41550-017-0374-z},
archivePrefix = {arXiv},
       eprint = {1802.02250},
 primaryClass = {astro-ph.EP},
       adsurl = {https://ui.adsabs.harvard.edu/abs/2018NatAs...2..214D}
}

@article{Dong2018,
  author = {{Dong}, Chuanfei and {Jin}, Meng and {Lingam}, Manasvi and {Airapetian}, Vladimir S. and {Ma}, Yingjuan and {van der Holst}, Bart},
  title = "{Atmospheric escape from the TRAPPIST-1 planets and implications for habitability}",
  year = {2018},
  journal = {Proceedings of the National Academy of Science},
  eprint = {1705.05535},
  archiveprefix = {arXiv},
  primaryclass = {astro-ph.EP},
  doi = {10.1073/pnas.1708010115},
  volume = {115},
  number = {2},
  pages = {260-265},
  month = {jan},
  adsurl = {https://ui.adsabs.harvard.edu/abs/2018PNAS..115..260D}
}

@article{Ducrot2024,
  author = {{Ducrot}, Elsa and {Lagage}, Pierre-Olivier and {Min}, Michiel and {Gillon}, Micha{\"e}l and {Bell}, Taylor J. and {Tremblin}, Pascal and {Greene}, Thomas and {Dyrek}, Achr{\`e}ne and {Bouwman}, Jeroen and {Waters}, Rens and {G{\"u}del}, Manuel and {Henning}, Thomas and {Vandenbussche}, Bart and {Absil}, Olivier and {Barrado}, David and {Boccaletti}, Anthony and {Coulais}, Alain and {Decin}, Leen and {Edwards}, Billy and {Gastaud}, Ren{\'e} and {Glasse}, Alistair and {Kendrew}, Sarah and {Olofsson}, Goran and {Patapis}, Polychronis and {Pye}, John and {Rouan}, Daniel and {Whiteford}, Niall and {Argyriou}, Ioannis and {Cossou}, Christophe and {Glauser}, Adrian M. and {Krause}, Oliver and {Lahuis}, Fred and {Royer}, Pierre and {Scheithauer}, Silvia and {Colina}, Luis and {van Dishoeck}, Ewine F. and {Ostlin}, G{\"o}ran and {Ray}, Tom P. and {Wright}, Gillian},
        title = "{Combined analysis of the 12.8 and 15 {\ensuremath{\mu}}m JWST/MIRI eclipse observations of TRAPPIST-1 b}",
      journal = {Nature Astronomy},
         year = 2024,
        month = dec,
          doi = {10.1038/s41550-024-02428-z},
archivePrefix = {arXiv},
       eprint = {2412.11627},
 primaryClass = {astro-ph.EP},
       adsurl = {https://ui.adsabs.harvard.edu/abs/2024NatAs.tmp..292D}
}

@article{Ducrot2025,
  author = {{Ducrot}, Elsa and {Lagage}, Pierre-Olivier and {Min}, Michiel and {Gillon}, Micha{\"e}l and {Bell}, Taylor J. and {Tremblin}, Pascal and {Greene}, Thomas and {Dyrek}, Achr{\`e}ne and {Bouwman}, Jeroen and {Waters}, Rens and {G{\"u}del}, Manuel and {Henning}, Thomas and {Vandenbussche}, Bart and {Absil}, Olivier and {Barrado}, David and {Boccaletti}, Anthony and {Coulais}, Alain and {Decin}, Leen and {Edwards}, Billy and {Gastaud}, Ren{\'e} and {Glasse}, Alistair and {Kendrew}, Sarah and {Olofsson}, Goran and {Patapis}, Polychronis and {Pye}, John and {Rouan}, Daniel and {Whiteford}, Niall and {Argyriou}, Ioannis and {Cossou}, Christophe and {Glauser}, Adrian M. and {Krause}, Oliver and {Lahuis}, Fred and {Royer}, Pierre and {Scheithauer}, Silvia and {Colina}, Luis and {van Dishoeck}, Ewine F. and {Ostlin}, G{\"o}ran and {Ray}, Tom P. and {Wright}, Gillian},
        title = "{Combined analysis of the 12.8 and 15 {\ensuremath{\mu}}m JWST/MIRI eclipse observations of TRAPPIST-1 b}",
      journal = {Nature Astronomy},
         year = 2025,
        month = mar,
       volume = {9},
        pages = {358-369},
          doi = {10.1038/s41550-024-02428-z},
archivePrefix = {arXiv},
       eprint = {2412.11627},
 primaryClass = {astro-ph.EP},
       adsurl = {https://ui.adsabs.harvard.edu/abs/2025NatAs...9..358D}
}

@article{emcee2013,
  author = {{Foreman-Mackey}, Daniel and {Hogg}, David W. and {Lang}, Dustin and {Goodman}, Jonathan},
  title = "{emcee: The MCMC Hammer}",
  year = {2013},
  journal = {\pasp},
  eprint = {1202.3665},
  archiveprefix = {arXiv},
  primaryclass = {astro-ph.IM},
  doi = {10.1086/670067},
  volume = {125},
  number = {925},
  pages = {306},
  month = {mar},
  adsurl = {https://ui.adsabs.harvard.edu/abs/2013PASP..125..306F}
}

@article{ERSFirstLook,
  author = {{The JWST Transiting Exoplanet Community Early Release Science Team} and {Ahrer}, Eva-Maria and {Alderson}, Lili and {Batalha}, Natalie M. and {Batalha}, Natasha E. and {Bean}, Jacob L. and {Beatty}, Thomas G. and {Bell}, Taylor J. and {Benneke}, Bj{\"o}rn and {Berta-Thompson}, Zachory K. and {Carter}, Aarynn L. and {Crossfield}, Ian J.~M. and {Espinoza}, N{\'e}stor and {Feinstein}, Adina D. and {Fortney}, Jonathan J. and {Gibson}, Neale P. and {Goyal}, Jayesh M. and {Kempton}, Eliza M. -R. and {Kirk}, James and {Kreidberg}, Laura and {L{\'o}pez-Morales}, Mercedes and {Line}, Michael R. and {Lothringer}, Joshua D. and {Moran}, Sarah E. and {Mukherjee}, Sagnick and {Ohno}, Kazumasa and {Parmentier}, Vivien and {Piaulet}, Caroline and {Rustamkulov}, Zafar and {Schlawin}, Everett and {Sing}, David K. and {Stevenson}, Kevin B. and {Wakeford}, Hannah R. and {Allen}, Natalie H. and {Birkmann}, Stephan M. and {Brande}, Jonathan and {Crouzet}, Nicolas and {Cubillos}, Patricio E. and {Damiano}, Mario and {D{\'e}sert}, Jean-Michel and {Gao}, Peter and {Harrington}, Joseph and {Hu}, Renyu and {Kendrew}, Sarah and {Knutson}, Heather A. and {Lagage}, Pierre-Olivier and {Leconte}, J{\'e}r{\'e}my and {Lendl}, Monika and {MacDonald}, Ryan J. and {May}, E.~M. and {Miguel}, Yamila and {Molaverdikhani}, Karan and {Moses}, Julianne I. and {Murray}, Catriona Anne and {Nehring}, Molly and {Nikolov}, Nikolay K. and {Petit dit de la Roche}, D.~J.~M. and {Radica}, Michael and {Roy}, Pierre-Alexis and {Stassun}, Keivan G. and {Taylor}, Jake and {Waalkes}, William C. and {Wachiraphan}, Patcharapol and {Welbanks}, Luis and {Wheatley}, Peter J. and {Aggarwal}, Keshav and {Alam}, Munazza K. and {Banerjee}, Agnibha and {Barstow}, Joanna K. and {Blecic}, Jasmina and {Casewell}, S.~L. and {Changeat}, Quentin and {Chubb}, K.~L. and {Col{\'o}n}, Knicole D. and {Coulombe}, Louis-Philippe and {Daylan}, Tansu and {de Val-Borro}, Miguel and {Decin}, Leen and {Dos Santos}, Leonardo A. and {Flagg}, Laura and {France}, Kevin and {Fu}, Guangwei and {Garc{\'\i}a Mu{\~n}oz}, A. and {Gizis}, John E. and {Glidden}, Ana and {Grant}, David and {Heng}, Kevin and {Henning}, Thomas and {Hong}, Yu-Cian and {Inglis}, Julie and {Iro}, Nicolas and {Kataria}, Tiffany and {Komacek}, Thaddeus D. and {Krick}, Jessica E. and {Lee}, Elspeth K.~H. and {Lewis}, Nikole K. and {Lillo-Box}, Jorge and {Lustig-Yaeger}, Jacob and {Mancini}, Luigi and {Mandell}, Avi M. and {Mansfield}, Megan and {Marley}, Mark S. and {Mikal-Evans}, Thomas and {Morello}, Giuseppe and {Nixon}, Matthew C. and {Ortiz Ceballos}, Kevin and {Piette}, Anjali A.~A. and {Powell}, Diana and {Rackham}, Benjamin V. and {Ramos-Rosado}, Lakeisha and {Rauscher}, Emily and {Redfield}, Seth and {Rogers}, Laura K. and {Roman}, Michael T. and {Roudier}, Gael M. and {Scarsdale}, Nicholas and {Shkolnik}, Evgenya L. and {Southworth}, John and {Spake}, Jessica J. and {E Steinrueck}, Maria and {Tan}, Xianyu and {Teske}, Johanna K. and {Tremblin}, Pascal and {Tsai}, Shang-Min and {Tucker}, Gregory S. and {Turner}, Jake D. and {Valenti}, Jeff A. and {Venot}, Olivia and {Waldmann}, Ingo P. and {Wallack}, Nicole L. and {Zhang}, Xi and {Zieba}, Sebastian},
        title = "{Identification of carbon dioxide in an exoplanet atmosphere}",
      journal = {arXiv e-prints},
         year = 2022,
        month = aug,
          eid = {arXiv:2208.11692},
        pages = {arXiv:2208.11692},
archivePrefix = {arXiv},
       eprint = {2208.11692},
 primaryClass = {astro-ph.EP},
       adsurl = {https://ui.adsabs.harvard.edu/abs/2022arXiv220811692T}
}

@article{Espinoza2015,
  author = {{Espinoza}, N{\'e}stor and {Jord{\'a}n}, Andr{\'e}s},
  title = "{Limb darkening and exoplanets: testing stellar model atmospheres and identifying biases in transit parameters}",
  year = {2015},
  journal = {\mnras},
  eprint = {1503.07020},
  archiveprefix = {arXiv},
  primaryclass = {astro-ph.EP},
  doi = {10.1093/mnras/stv744},
  volume = {450},
  number = {2},
  pages = {1879-1899},
  month = {jun},
  adsurl = {https://ui.adsabs.harvard.edu/abs/2015MNRAS.450.1879E}
}

@article{Garcia2022,
  author = {{Garcia}, L.~J. and {Moran}, S.~E. and {Rackham}, B.~V. and {Wakeford}, H.~R. and {Gillon}, M. and {de Wit}, J. and {Lewis}, N.~K.},
  title = "{HST/WFC3 transmission spectroscopy of the cold rocky planet TRAPPIST-1h}",
  year = {2022},
  journal = {\aap},
  eprint = {2203.13698},
  archiveprefix = {arXiv},
  primaryclass = {astro-ph.EP},
  doi = {10.1051/0004-6361/202142603},
  volume = {665},
  pages = {A19},
  month = {sep},
  adsurl = {https://ui.adsabs.harvard.edu/abs/2022A&A...665A..19G},
  eid = {A19}
}

@article{Gharib2021,
  author = {{Gharib-Nezhad}, Ehsan and {Iyer}, Aishwarya R. and {Line}, Michael R. and {Freedman}, Richard S. and {Marley}, Mark S. and {Batalha}, Natasha E.},
  title = "{EXOPLINES: Molecular Absorption Cross-section Database for Brown Dwarf and Giant Exoplanet Atmospheres}",
  year = {2021},
  journal = {\apjs},
  eprint = {2104.00264},
  archiveprefix = {arXiv},
  primaryclass = {astro-ph.EP},
  doi = {10.3847/1538-4365/abf504},
  volume = {254},
  number = {2},
  pages = {34},
  month = {jun},
  adsurl = {https://ui.adsabs.harvard.edu/abs/2021ApJS..254...34G},
  eid = {34}
}

@article{Gialluca2024,
  author = {{Gialluca}, Megan T. and {Barnes}, Rory and {Meadows}, Victoria S. and {Garcia}, Rodolfo and {Birky}, Jessica and {Agol}, Eric},
  title = "{The Implications of Thermal Hydrodynamic Atmospheric Escape on the TRAPPIST-1 Planets}",
  year = {2024},
  journal = {\psj},
  eprint = {2405.02401},
  archiveprefix = {arXiv},
  primaryclass = {astro-ph.EP},
  doi = {10.3847/PSJ/ad4454},
  volume = {5},
  number = {6},
  pages = {137},
  month = {jun},
  adsurl = {https://ui.adsabs.harvard.edu/abs/2024PSJ.....5..137G},
  eid = {137}
}

@article{Gillon2016,
  author = {{Gillon}, Micha{\"e}l and {Jehin}, Emmanu{\"e}l and {Lederer}, Susan M. and {Delrez}, Laetitia and {de Wit}, Julien and {Burdanov}, Artem and {Van Grootel}, Val{\'e}rie and {Burgasser}, Adam J. and {Triaud}, Amaury H.~M.~J. and {Opitom}, Cyrielle and {Demory}, Brice-Olivier and {Sahu}, Devendra K. and {Bardalez Gagliuffi}, Daniella and {Magain}, Pierre and {Queloz}, Didier},
        title = "{Temperate Earth-sized planets transiting a nearby ultracool dwarf star}",
      journal = {\nat},
         year = 2016,
        month = may,
       volume = {533},
       number = {7602},
        pages = {221-224},
          doi = {10.1038/nature17448},
archivePrefix = {arXiv},
       eprint = {1605.07211},
 primaryClass = {astro-ph.EP},
       adsurl = {https://ui.adsabs.harvard.edu/abs/2016Natur.533..221G}
}

@article{Gillon2017,
  author = {{Gillon}, Micha{\"e}l and {Triaud}, Amaury H.~M.~J. and {Demory}, Brice-Olivier and {Jehin}, Emmanu{\"e}l and {Agol}, Eric and {Deck}, Katherine M. and {Lederer}, Susan M. and {de Wit}, Julien and {Burdanov}, Artem and {Ingalls}, James G. and {Bolmont}, Emeline and {Leconte}, Jeremy and {Raymond}, Sean N. and {Selsis}, Franck and {Turbet}, Martin and {Barkaoui}, Khalid and {Burgasser}, Adam and {Burleigh}, Matthew R. and {Carey}, Sean J. and {Chaushev}, Aleksander and {Copperwheat}, Chris M. and {Delrez}, Laetitia and {Fernandes}, Catarina S. and {Holdsworth}, Daniel L. and {Kotze}, Enrico J. and {Van Grootel}, Val{\'e}rie and {Almleaky}, Yaseen and {Benkhaldoun}, Zouhair and {Magain}, Pierre and {Queloz}, Didier},
        title = "{Seven temperate terrestrial planets around the nearby ultracool dwarf star TRAPPIST-1}",
      journal = {\nat},
         year = 2017,
        month = feb,
       volume = {542},
       number = {7642},
        pages = {456-460},
          doi = {10.1038/nature21360},
archivePrefix = {arXiv},
       eprint = {1703.01424},
 primaryClass = {astro-ph.EP},
       adsurl = {https://ui.adsabs.harvard.edu/abs/2017Natur.542..456G}
}

@article{Glazier2020,
  author = {{Glazier}, Amy L. and {Howard}, Ward S. and {Corbett}, Hank and {Law}, Nicholas M. and {Ratzloff}, Jeffrey K. and {Fors}, Octavi and {del Ser}, Daniel},
  title = "{Evryscope and K2 Constraints on TRAPPIST-1 Superflare Occurrence and Planetary Habitability}",
  year = {2020},
  journal = {\apj},
  eprint = {2006.14712},
  archiveprefix = {arXiv},
  primaryclass = {astro-ph.EP},
  doi = {10.3847/1538-4357/aba4a6},
  volume = {900},
  number = {1},
  pages = {27},
  month = {sep},
  adsurl = {https://ui.adsabs.harvard.edu/abs/2020ApJ...900...27G},
  eid = {27}
}

@article{Greene2023,
  author = {{Greene}, Thomas P. and {Bell}, Taylor J. and {Ducrot}, Elsa and {Dyrek}, Achr{\`e}ne and {Lagage}, Pierre-Olivier and {Fortney}, Jonathan J.},
  title = "{Thermal emission from the Earth-sized exoplanet TRAPPIST-1 b using JWST}",
  year = {2023},
  journal = {\nat},
  eprint = {2303.14849},
  archiveprefix = {arXiv},
  primaryclass = {astro-ph.EP},
  doi = {10.1038/s41586-023-05951-7},
  volume = {618},
  number = {7963},
  pages = {39-42},
  month = {jun},
  adsurl = {https://ui.adsabs.harvard.edu/abs/2023Natur.618...39G}
}

@misc{Gressier2021,
  author = {{Gressier}, A. and {Mori}, M. and {Changeat}, Q. and {Edwards}, B. and {Beaulieu}, J.~P. and {Marcq}, E. and {Charnay}, B.},
  title = "{VizieR Online Data Catalog: TRAPPIST-1 h NIR spectrum (Gressier+, 2022)}",
  year = {2021},
  doi = {10.26093/cds/vizier.36580133},
  month = {nov},
  adsurl = {https://ui.adsabs.harvard.edu/abs/2021yCat..36580133G},
  eid = {J/A+A/658/A133},
  howpublished = {VizieR On-line Data Catalog: J/A+A/658/A133. Originally published in: 2022A\&A...658A.133G}
}

@article{Guillot2010,
  author = {{Guillot}, T.},
  title = "{On the radiative equilibrium of irradiated planetary atmospheres}",
  year = {2010},
  journal = {\aap},
  eprint = {1006.4702},
  archiveprefix = "arXiv",
  primaryclass = "astro-ph.EP",
  doi = {10.1051/0004-6361/200913396},
  volume = {520},
  pages = {A27},
  month = {sep},
  adsurl = {http://adsabs.harvard.edu/abs/2010A%26A...520A..27G},
  eid = {A27}
}

@article{Hauschildt1999,
  author = {{Hauschildt}, Peter H. and {Allard}, France and {Baron}, E.},
  title = "{The NextGen Model Atmosphere Grid for 3000<=T$_{eff}$<=10,000 K}",
  year = {1999},
  journal = {\apj},
  eprint = {astro-ph/9807286},
  archiveprefix = {arXiv},
  primaryclass = {astro-ph},
  doi = {10.1086/306745},
  volume = {512},
  number = {1},
  pages = {377-385},
  month = {feb},
  adsurl = {https://ui.adsabs.harvard.edu/abs/1999ApJ...512..377H}
}

@article{Hawley2014,
  author = {{Hawley}, Suzanne L. and {Davenport}, James R.~A. and {Kowalski}, Adam F. and {Wisniewski}, John P. and {Hebb}, Leslie and {Deitrick}, Russell and {Hilton}, Eric J.},
  title = "{Kepler Flares. I. Active and Inactive M Dwarfs}",
  year = {2014},
  journal = {\apj},
  eprint = {1410.7779},
  archiveprefix = {arXiv},
  primaryclass = {astro-ph.SR},
  doi = {10.1088/0004-637X/797/2/121},
  volume = {797},
  number = {2},
  pages = {121},
  month = {dec},
  adsurl = {https://ui.adsabs.harvard.edu/abs/2014ApJ...797..121H},
  eid = {121}
}

@article{Horne1986,
  author = {{Horne}, K.},
  title = "{An optimal extraction algorithm for CCD spectroscopy}",
  year = {1986},
  journal = {Publ. Astron. Soc. Pac.},
  doi = {10.1086/131801},
  volume = {98},
  pages = {609-617},
  month = {jun},
  adsurl = {http://adsabs.harvard.edu/abs/1986PASP...98..609H}
}

@article{Howard2020,
  author = {{Howard}, Ward S. and {Corbett}, Hank and {Law}, Nicholas M. and {Ratzloff}, Jeffrey K. and {Galliher}, Nathan and {Glazier}, Amy L. and {Gonzalez}, Ramses and {Vasquez Soto}, Alan and {Fors}, Octavi and {del Ser}, Daniel and {Haislip}, Joshua},
  title = "{EvryFlare. III. Temperature Evolution and Habitability Impacts of Dozens of Superflares Observed Simultaneously by Evryscope and TESS}",
  year = {2020},
  journal = {\apj},
  eprint = {2010.00604},
  archiveprefix = {arXiv},
  primaryclass = {astro-ph.SR},
  doi = {10.3847/1538-4357/abb5b4},
  volume = {902},
  number = {2},
  pages = {115},
  month = {oct},
  adsurl = {https://ui.adsabs.harvard.edu/abs/2020ApJ...902..115H},
  eid = {115}
}

@ARTICLE{Howard2018,
       author = {{Howard}, Ward S. and {Tilley}, Matt A. and {Corbett}, Hank and {Youngblood}, Allison and {Loyd}, R.~O. Parke and {Ratzloff}, Jeffrey K. and {Law}, Nicholas M. and {Fors}, Octavi and {del Ser}, Daniel and {Shkolnik}, Evgenya L. and {Ziegler}, Carl and {Goeke}, Erin E. and {Pietraallo}, Aaron D. and {Haislip}, Joshua},
        title = "{The First Naked-eye Superflare Detected from Proxima Centauri}",
      journal = {\apjl},
         year = 2018,
        month = jun,
       volume = {860},
       number = {2},
          eid = {L30},
        pages = {L30},
          doi = {10.3847/2041-8213/aacaf3},
archivePrefix = {arXiv},
       eprint = {1804.02001},
 primaryClass = {astro-ph.EP},
       adsurl = {https://ui.adsabs.harvard.edu/abs/2018ApJ...860L..30H}
}

@ARTICLE{Hawley2003,
       author = {{Hawley}, Suzanne L. and {Allred}, Joel C. and {Johns-Krull}, Christopher M. and {Fisher}, George H. and {Abbett}, William P. and {Alekseev}, Ilya and {Avgoloupis}, Stavros I. and {Deustua}, Susana E. and {Gunn}, Alastair and {Seiradakis}, John H. and {Sirk}, Martin M. and {Valenti}, Jeff A.},
        title = "{Multiwavelength Observations of Flares on AD Leonis}",
      journal = {\apj},
         year = 2003,
        month = nov,
       volume = {597},
       number = {1},
        pages = {535-554},
          doi = {10.1086/378351},
       adsurl = {https://ui.adsabs.harvard.edu/abs/2003ApJ...597..535H}
}

@ARTICLE{Hawley1991,
       author = {{Hawley}, Suzanne L. and {Pettersen}, Bjorn R.},
        title = "{The Great Flare of 1985 April 12 on AD Leonis}",
      journal = {\apj},
         year = 1991,
        month = sep,
       volume = {378},
        pages = {725},
          doi = {10.1086/170474},
       adsurl = {https://ui.adsabs.harvard.edu/abs/1991ApJ...378..725H}
}

@ARTICLE{Morris2018,
       author = {{Morris}, Brett M. and {Agol}, Eric and {Davenport}, James R.~A. and {Hawley}, Suzanne L.},
        title = "{Possible Bright Starspots on TRAPPIST-1}",
      journal = {\apj},
         year = 2018,
        month = apr,
       volume = {857},
       number = {1},
          eid = {39},
        pages = {39},
          doi = {10.3847/1538-4357/aab6a5},
archivePrefix = {arXiv},
       eprint = {1803.04543},
 primaryClass = {astro-ph.SR},
       adsurl = {https://ui.adsabs.harvard.edu/abs/2018ApJ...857...39M}
}

@ARTICLE{Reep2020,
       author = {{Reep}, Jeffrey W. and {Warren}, Harry P. and {Moore}, Christopher S. and {Suarez}, Crisel and {Hayes}, Laura A.},
        title = "{Simulating Solar Flare Irradiance with Multithreaded Models of Flare Arcades}",
      journal = {\apj},
         year = 2020,
        month = may,
       volume = {895},
       number = {1},
          eid = {30},
        pages = {30},
          doi = {10.3847/1538-4357/ab89a0},
archivePrefix = {arXiv},
       eprint = {2003.10505},
 primaryClass = {astro-ph.SR},
       adsurl = {https://ui.adsabs.harvard.edu/abs/2020ApJ...895...30R}
}

@ARTICLE{Kerr2020,
       author = {{Kerr}, Graham S. and {Allred}, Joel C. and {Polito}, Vanessa},
        title = "{Solar Flare Arcade Modeling: Bridging the Gap from 1D to 3D Simulations of Optically Thin Radiation}",
      journal = {\apj},
         year = 2020,
        month = sep,
       volume = {900},
       number = {1},
          eid = {18},
        pages = {18},
          doi = {10.3847/1538-4357/abaa46},
archivePrefix = {arXiv},
       eprint = {2007.13856},
 primaryClass = {astro-ph.SR},
       adsurl = {https://ui.adsabs.harvard.edu/abs/2020ApJ...900...18K}
}

@INPROCEEDINGS{Kurucz2018,
       author = {{Kurucz}, R.~L.},
        title = "{Including All the Lines: Data Releases for Spectra and Opacities through 2017}",
    booktitle = {Workshop on Astrophysical Opacities},
         year = 2018,
       series = {Astronomical Society of the Pacific Conference Series},
       volume = {515},
        month = aug,
        pages = {47},
       adsurl = {https://ui.adsabs.harvard.edu/abs/2018ASPC..515...47K}
}

@ARTICLE{Hauschildt2025,
       author = {{Hauschildt}, P.~H. and {Barman}, T. and {Baron}, E. and {Aufdenberg}, J.~P. and {Schweitzer}, A.},
        title = "{The NewEra model grid}",
      journal = {\aap},
         year = 2025,
        month = jun,
       volume = {698},
          eid = {A47},
        pages = {A47},
          doi = {10.1051/0004-6361/202554171},
archivePrefix = {arXiv},
       eprint = {2504.17597},
 primaryClass = {astro-ph.SR},
       adsurl = {https://ui.adsabs.harvard.edu/abs/2025A&A...698A..47H}
}

@ARTICLE{Norris2023,
       author = {{Norris}, Charlotte M. and {Unruh}, Yvonne C. and {Witzke}, Veronika and {Solanki}, Sami K. and {Krivova}, Natalie A. and {Shapiro}, Alexander I. and {Yeo}, Kok Leng and {Cameron}, Robert and {Beeck}, Benjamin},
        title = "{Spectral variability of photospheric radiation due to faculae - II. Facular contrasts for cool main-sequence stars}",
      journal = {\mnras},
         year = 2023,
        month = sep,
       volume = {524},
       number = {1},
        pages = {1139-1155},
          doi = {10.1093/mnras/stad1738},
archivePrefix = {arXiv},
       eprint = {2306.04669},
 primaryClass = {astro-ph.SR},
       adsurl = {https://ui.adsabs.harvard.edu/abs/2023MNRAS.524.1139N}
}

@ARTICLE{Wheatley2017,
       author = {{Wheatley}, Peter J. and {Louden}, Tom and {Bourrier}, Vincent and {Ehrenreich}, David and {Gillon}, Micha{\"e}l},
        title = "{Strong XUV irradiation of the Earth-sized exoplanets orbiting the ultracool dwarf TRAPPIST-1}",
      journal = {\mnras},
         year = 2017,
        month = feb,
       volume = {465},
       number = {1},
        pages = {L74-L78},
          doi = {10.1093/mnrasl/slw192},
archivePrefix = {arXiv},
       eprint = {1605.01564},
 primaryClass = {astro-ph.EP},
       adsurl = {https://ui.adsabs.harvard.edu/abs/2017MNRAS.465L..74W}
}

@ARTICLE{Peacock2019,
       author = {{Peacock}, Sarah and {Barman}, Travis and {Shkolnik}, Evgenya L. and {Hauschildt}, Peter H. and {Baron}, E.},
        title = "{Predicting the Extreme Ultraviolet Radiation Environment of Exoplanets around Low-mass Stars: The TRAPPIST-1 System}",
      journal = {\apj},
         year = 2019,
        month = feb,
       volume = {871},
       number = {2},
          eid = {235},
        pages = {235},
          doi = {10.3847/1538-4357/aaf891},
archivePrefix = {arXiv},
       eprint = {1812.06159},
 primaryClass = {astro-ph.SR},
       adsurl = {https://ui.adsabs.harvard.edu/abs/2019ApJ...871..235P}
}

@ARTICLE{Hawley1992,
       author = {{Hawley}, Suzanne L. and {Fisher}, George H.},
        title = "{X-Ray--heated Models of Stellar Flare Atmospheres: Theory and Comparison with Observations}",
      journal = {\apjs},
         year = 1992,
        month = feb,
       volume = {78},
        pages = {565},
          doi = {10.1086/191640},
       adsurl = {https://ui.adsabs.harvard.edu/abs/1992ApJS...78..565H}
}

@ARTICLE{Vasilyev2025,
       author = {{Vasilyev}, Valeriy and {Kostogryz}, Nadiia and {Shapiro}, Alexander I. and {Veronig}, Astrid M. and {Rackham}, Benjamin V. and {Schirninger}, Christoph and {de Wit}, Julien and {Howard}, Ward and {Valenti}, Jeff and {Feinstein}, Adina D. and {Lim}, Olivia and {Seager}, Sara and {Gizon}, Laurent and {Solanki}, Sami K.},
        title = "{Flares on TRAPPIST-1 Reveal the Spectrum of Magnetic Features on Its Surface}",
      journal = {\apjl},
         year = 2025,
        month = aug,
       volume = {989},
       number = {2},
          eid = {L53},
        pages = {L53},
          doi = {10.3847/2041-8213/adf841},
archivePrefix = {arXiv},
       eprint = {2508.04793},
 primaryClass = {astro-ph.EP},
       adsurl = {https://ui.adsabs.harvard.edu/abs/2025ApJ...989L..53V}
}

@article{Howard2022,
  author = {{Howard}, Ward S. and {MacGregor}, Meredith A.},
  title = "{No Such Thing as a Simple Flare: Substructure and Quasi-periodic Pulsations Observed in a Statistical Sample of 20 s Cadence TESS Flares}",
  year = {2022},
  journal = {\apj},
  eprint = {2110.13155},
  archiveprefix = {arXiv},
  primaryclass = {astro-ph.SR},
  doi = {10.3847/1538-4357/ac426e},
  volume = {926},
  number = {2},
  pages = {204},
  month = {feb},
  adsurl = {https://ui.adsabs.harvard.edu/abs/2022ApJ...926..204H},
  eid = {204}
}

@article{Howard2023,
  author = {{Howard}, Ward S. and {Kowalski}, Adam F. and {Flagg}, Laura and {MacGregor}, Meredith A. and {Lim}, Olivia and {Radica}, Michael and {Piaulet}, Caroline and {Roy}, Pierre-Alexis and {Lafreni{\`e}re}, David and {Benneke}, Bj{\"o}rn and {Brown}, Alexander and {Espinoza}, N{\'e}stor and {Doyon}, Ren{\'e} and {Coulombe}, Louis-Philippe and {Johnstone}, Doug and {Cowan}, Nicolas B. and {Jayawardhana}, Ray and {Turner}, Jake D. and {Dang}, Lisa},
        title = "{Characterizing the Near-infrared Spectra of Flares from TRAPPIST-1 during JWST Transit Spectroscopy Observations}",
      journal = {\apj},
         year = 2023,
        month = dec,
       volume = {959},
       number = {1},
          eid = {64},
        pages = {64},
          doi = {10.3847/1538-4357/acfe75},
archivePrefix = {arXiv},
       eprint = {2310.03792},
 primaryClass = {astro-ph.EP},
       adsurl = {https://ui.adsabs.harvard.edu/abs/2023ApJ...959...64H}
}

@article{Howarth2011,
  author = {{Howarth}, Ian D.},
  title = "{On stellar limb darkening and exoplanetary transits}",
  year = {2011},
  journal = {\mnras},
  eprint = {1106.4659},
  archiveprefix = {arXiv},
  primaryclass = {astro-ph.SR},
  doi = {10.1111/j.1365-2966.2011.19568.x},
  volume = {418},
  number = {2},
  pages = {1165-1175},
  month = {dec},
  adsurl = {https://ui.adsabs.harvard.edu/abs/2011MNRAS.418.1165H}
}

@article{Husser2013,
  author = {{Husser}, T. -O. and {Wende-von Berg}, S. and {Dreizler}, S. and {Homeier}, D. and {Reiners}, A. and {Barman}, T. and {Hauschildt}, P.~H.},
  title = "{A new extensive library of PHOENIX stellar atmospheres and synthetic spectra}",
  year = {2013},
  journal = {\aap},
  eprint = {1303.5632},
  archiveprefix = {arXiv},
  primaryclass = {astro-ph.SR},
  doi = {10.1051/0004-6361/201219058},
  volume = {553},
  pages = {A6},
  month = {may},
  adsurl = {https://ui.adsabs.harvard.edu/abs/2013A&A...553A...6H},
  eid = {A6}
}

@article{Ih2023,
  author = {{Ih}, Jegug and {Kempton}, Eliza M. -R. and {Whittaker}, Emily A. and {Lessard}, Madeline},
  title = "{Constraining the Thickness of TRAPPIST-1 b's Atmosphere from Its JWST Secondary Eclipse Observation at 15 {\ensuremath{\mu}}m}",
  year = {2023},
  journal = {\apjl},
  eprint = {2305.10414},
  archiveprefix = {arXiv},
  primaryclass = {astro-ph.EP},
  doi = {10.3847/2041-8213/ace03b},
  volume = {952},
  number = {1},
  pages = {L4},
  month = {jul},
  adsurl = {https://ui.adsabs.harvard.edu/abs/2023ApJ...952L...4I},
  eid = {L4}
}

@article{Iyer2023,
  author = {{Iyer}, Aishwarya R. and {Line}, Michael R. and {Muirhead}, Philip S. and {Fortney}, Jonathan J. and {Gharib-Nezhad}, Ehsan},
  title = "{The SPHINX M-dwarf Spectral Grid. I. Benchmarking New Model Atmospheres to Derive Fundamental M-dwarf Properties}",
  year = {2023},
  journal = {\apj},
  eprint = {2206.12010},
  archiveprefix = {arXiv},
  primaryclass = {astro-ph.SR},
  doi = {10.3847/1538-4357/acabc2},
  volume = {944},
  number = {1},
  pages = {41},
  month = {feb},
  adsurl = {https://ui.adsabs.harvard.edu/abs/2023ApJ...944...41I},
  eid = {41}
}

@article{Kirk2024,
  author = {{Kirk}, James and {Stevenson}, Kevin B. and {Fu}, Guangwei and {Lustig-Yaeger}, Jacob and {Moran}, Sarah E. and {Peacock}, Sarah and {Alam}, Munazza K. and {Batalha}, Natasha E. and {Bennett}, Katherine A. and {Gonzalez-Quiles}, Junellie and {L{\'o}pez-Morales}, Mercedes and {Lothringer}, Joshua D. and {MacDonald}, Ryan J. and {May}, E.~M. and {Mayorga}, L.~C. and {Rustamkulov}, Zafar and {Sing}, David K. and {Sotzen}, Kristin S. and {Valenti}, Jeff A. and {Wakeford}, Hannah R.},
  title = "{JWST/NIRCam Transmission Spectroscopy of the Nearby Sub-Earth GJ 341b}",
  year = {2024},
  journal = {\aj},
  eprint = {2401.06043},
  archiveprefix = {arXiv},
  primaryclass = {astro-ph.EP},
  doi = {10.3847/1538-3881/ad19df},
  volume = {167},
  number = {3},
  pages = {90},
  month = {mar},
  adsurl = {https://ui.adsabs.harvard.edu/abs/2024AJ....167...90K},
  eid = {90}
}

@article{Kostogryz2024,
  author = {{Kostogryz}, Nadiia M. and {Shapiro}, Alexander I. and {Witzke}, Veronika and {Cameron}, Robert H. and {Gizon}, Laurent and {Krivova}, Natalie A. and {Ludwig}, Hans-G. and {Maxted}, Pierre F.~L. and {Seager}, Sara and {Solanki}, Sami K. and {Valenti}, Jeff},
  title = "{Magnetic origin of the discrepancy between stellar limb-darkening models and observations}",
  year = {2024},
  journal = {Nature Astronomy},
  doi = {10.1038/s41550-024-02252-5},
  month = {apr},
  adsurl = {https://ui.adsabs.harvard.edu/abs/2024NatAs.tmp...73K}
}

@article{Kowalski2016,
  author = {{Kowalski}, Adam F. and {Mathioudakis}, Mihalis and {Hawley}, Suzanne L. and {Wisniewski}, John P. and {Dhillon}, Vik S. and {Marsh}, Tom R. and {Hilton}, Eric J. and {Brown}, Benjamin P.},
  title = "{M Dwarf Flare Continuum Variations on One-second Timescales: Calibrating and Modeling of ULTRACAM Flare Color Indices}",
  year = {2016},
  journal = {\apj},
  eprint = {1602.04879},
  archiveprefix = {arXiv},
  primaryclass = {astro-ph.SR},
  doi = {10.3847/0004-637X/820/2/95},
  volume = {820},
  number = {2},
  pages = {95},
  month = {apr},
  adsurl = {https://ui.adsabs.harvard.edu/abs/2016ApJ...820...95K},
  eid = {95}
}

@article{Kreidberg2015,
  author = {{Kreidberg}, Laura},
  title = "{batman: BAsic Transit Model cAlculatioN in Python}",
  year = {2015},
  journal = {\pasp},
  eprint = {1507.08285},
  archiveprefix = {arXiv},
  primaryclass = {astro-ph.EP},
  doi = {10.1086/683602},
  volume = {127},
  number = {957},
  pages = {1161},
  month = {nov},
  adsurl = {https://ui.adsabs.harvard.edu/abs/2015PASP..127.1161K}
}

@article{Kruse2010,
  author = {{Kruse}, E.~A. and {Berger}, E. and {Knapp}, G.~R. and {Laskar}, T. and {Gunn}, J.~E. and {Loomis}, C.~P. and {Lupton}, R.~H. and {Schlegel}, D.~J.},
  title = "{Chromospheric Variability in Sloan Digital Sky Survey M Dwarfs. II. Short-timescale H{\ensuremath{\alpha}} Variability}",
  year = {2010},
  journal = {\apj},
  eprint = {0911.2712},
  archiveprefix = {arXiv},
  primaryclass = {astro-ph.SR},
  doi = {10.1088/0004-637X/722/2/1352},
  volume = {722},
  number = {2},
  pages = {1352-1359},
  month = {oct},
  adsurl = {https://ui.adsabs.harvard.edu/abs/2010ApJ...722.1352K}
}

@article{Lee2010,
  author = {{Lee}, Khee-Gan and {Berger}, Edo and {Knapp}, Gillian R.},
  title = "{Short-term H{\ensuremath{\alpha}} Variability in M Dwarfs}",
  year = {2010},
  journal = {\apj},
  eprint = {0905.3182},
  archiveprefix = {arXiv},
  primaryclass = {astro-ph.SR},
  doi = {10.1088/0004-637X/708/2/1482},
  volume = {708},
  number = {2},
  pages = {1482-1491},
  month = {jan},
  adsurl = {https://ui.adsabs.harvard.edu/abs/2010ApJ...708.1482L}
}

@article{Lim2023,
  author = {{Lim}, Olivia and {Benneke}, Bj{\"o}rn and {Doyon}, Ren{\'e} and {MacDonald}, Ryan J. and {Piaulet}, Caroline and {Artigau}, {\'E}tienne and {Coulombe}, Louis-Philippe and {Radica}, Michael and {L'Heureux}, Alexandrine and {Albert}, Lo{\"\i}c and {Rackham}, Benjamin V. and {de Wit}, Julien and {Salhi}, Salma and {Roy}, Pierre-Alexis and {Flagg}, Laura and {Fournier-Tondreau}, Marylou and {Taylor}, Jake and {Cook}, Neil J. and {Lafreni{\`e}re}, David and {Cowan}, Nicolas B. and {Kaltenegger}, Lisa and {Rowe}, Jason F. and {Espinoza}, N{\'e}stor and {Dang}, Lisa and {Darveau-Bernier}, Antoine},
        title = "{Atmospheric Reconnaissance of TRAPPIST-1 b with JWST/NIRISS: Evidence for Strong Stellar Contamination in the Transmission Spectra}",
      journal = {\apjl},
         year = 2023,
        month = sep,
       volume = {955},
       number = {1},
          eid = {L22},
        pages = {L22},
          doi = {10.3847/2041-8213/acf7c4},
archivePrefix = {arXiv},
       eprint = {2309.07047},
 primaryClass = {astro-ph.EP},
       adsurl = {https://ui.adsabs.harvard.edu/abs/2023ApJ...955L..22L}
}

@article{Lincowski2018,
  author = {{Lincowski}, Andrew P. and {Meadows}, Victoria S. and {Crisp}, David and {Robinson}, Tyler D. and {Luger}, Rodrigo and {Lustig-Yaeger}, Jacob and {Arney}, Giada N.},
  title = "{Evolved Climates and Observational Discriminants for the TRAPPIST-1 Planetary System}",
  year = {2018},
  journal = {\apj},
  eprint = {1809.07498},
  archiveprefix = {arXiv},
  primaryclass = {astro-ph.EP},
  doi = {10.3847/1538-4357/aae36a},
  volume = {867},
  number = {1},
  pages = {76},
  month = {nov},
  adsurl = {https://ui.adsabs.harvard.edu/abs/2018ApJ...867...76L},
  eid = {76}
}

@article{Line2013a,
  author = {{Line}, M.~R. and {Wolf}, A.~S. and {Zhang}, X. and {Knutson}, H. and 
	{Kammer}, J.~A. and {Ellison}, E. and {Deroo}, P. and {Crisp}, D. and 
	{Yung}, Y.~L.},
  title = "{A Systematic Retrieval Analysis of Secondary Eclipse Spectra. I. A Comparison of Atmospheric Retrieval Techniques}",
  year = {2013},
  journal = {\apj},
  eprint = {1304.5561},
  archiveprefix = "arXiv",
  primaryclass = "astro-ph.EP",
  doi = {10.1088/0004-637X/775/2/137},
  volume = {775},
  pages = {137},
  month = {oct},
  adsurl = {http://adsabs.harvard.edu/abs/2013ApJ...775..137L},
  eid = {137}
}

@article{Line2013b,
  author = {{Line}, M.~R. and {Yung}, Y.~L.},
  title = "{A Systematic Retrieval Analysis of Secondary Eclipse Spectra. III. Diagnosing Chemical Disequilibrium in Planetary Atmospheres}",
  year = {2013},
  journal = {\apj},
  eprint = {1309.6679},
  archiveprefix = "arXiv",
  primaryclass = "astro-ph.EP",
  doi = {10.1088/0004-637X/779/1/3},
  volume = {779},
  pages = {3},
  month = {dec},
  adsurl = {http://adsabs.harvard.edu/abs/2013ApJ...779....3L},
  eid = {3}
}

@article{Line2014-C/O,
  author = {{Line}, M.~R. and {Knutson}, H. and {Wolf}, A.~S. and {Yung}, Y.~L.
	},
  title = "{A Systematic Retrieval Analysis of Secondary Eclipse Spectra. II. A Uniform Analysis of Nine Planets and their C to O Ratios}",
  year = {2014},
  journal = {\apj},
  eprint = {1309.6663},
  archiveprefix = "arXiv",
  primaryclass = "astro-ph.EP",
  doi = {10.1088/0004-637X/783/2/70},
  volume = {783},
  pages = {70},
  month = {mar},
  adsurl = {http://adsabs.harvard.edu/abs/2014ApJ...783...70L},
  eid = {70}
}

@article{Llama2015,
  author = {{Llama}, J. and {Shkolnik}, E.~L.},
  title = "{Transiting the Sun: the Impact of Stellar Activity on X-Ray and Ultraviolet Transits}",
  year = {2015},
  journal = {\apj},
  eprint = {1501.04963},
  archiveprefix = {arXiv},
  primaryclass = {astro-ph.EP},
  doi = {10.1088/0004-637X/802/1/41},
  volume = {802},
  number = {1},
  pages = {41},
  month = {mar},
  adsurl = {https://ui.adsabs.harvard.edu/abs/2015ApJ...802...41L},
  eid = {41}
}

@article{Luger2017,
  author = {{Luger}, Rodrigo and {Sestovic}, Marko and {Kruse}, Ethan and {Grimm}, Simon L. and {Demory}, Brice-Olivier and {Agol}, Eric and {Bolmont}, Emeline and {Fabrycky}, Daniel and {Fernandes}, Catarina S. and {Van Grootel}, Val{\'e}rie and {Burgasser}, Adam and {Gillon}, Micha{\"e}l and {Ingalls}, James G. and {Jehin}, Emmanu{\"e}l and {Raymond}, Sean N. and {Selsis}, Franck and {Triaud}, Amaury H.~M.~J. and {Barclay}, Thomas and {Barentsen}, Geert and {Howell}, Steve B. and {Delrez}, Laetitia and {de Wit}, Julien and {Foreman-Mackey}, Daniel and {Holdsworth}, Daniel L. and {Leconte}, J{\'e}r{\'e}my and {Lederer}, Susan and {Turbet}, Martin and {Almleaky}, Yaseen and {Benkhaldoun}, Zouhair and {Magain}, Pierre and {Morris}, Brett M. and {Heng}, Kevin and {Queloz}, Didier},
        title = "{A seven-planet resonant chain in TRAPPIST-1}",
      journal = {Nature Astronomy},
         year = 2017,
        month = jun,
       volume = {1},
          eid = {0129},
        pages = {0129},
          doi = {10.1038/s41550-017-0129},
archivePrefix = {arXiv},
       eprint = {1703.04166},
 primaryClass = {astro-ph.EP},
       adsurl = {https://ui.adsabs.harvard.edu/abs/2017NatAs...1E.129L}
}

@article{Lustig-YaegerFu2023,
  author = {{Lustig-Yaeger}, J. and {Fu}, G. and {May}, E.~M. and {Ortiz Ceballos}, K.~N. and {Moran}, S.~E. and {Peacock}, S. and {Stevenson}, K.~B. and {L{\'o}pez-Morales}, M. and {MacDonald}, R.~J. and {Mayorga}, L.~C. and {Sing}, D.~K. and {Sotzen}, K.~S. and {Valenti}, J.~A. and {Adams}, J. and {Alam}, M.~K. and {Batalha}, N.~E. and {Bennett}, K.~A. and {Gonzalez-Quiles}, J. and {Kirk}, J. and {Kruse}, E. and {Lothringer}, J.~D. and {Rustamkulov}, Z. and {Wakeford}, H.~R.},
  title = "{A JWST transmission spectrum of a nearby Earth-sized exoplanet}",
  year = {2023},
  journal = {arXiv e-prints},
  eprint = {2301.04191},
  archiveprefix = {arXiv},
  primaryclass = {astro-ph.EP},
  doi = {10.48550/arXiv.2301.04191},
  pages = {arXiv:2301.04191},
  month = {jan},
  adsurl = {https://ui.adsabs.harvard.edu/abs/2023arXiv230104191L},
  eid = {arXiv:2301.04191}
}

@article{LustigYaeger2019,
  author = {{Lustig-Yaeger}, Jacob and {Meadows}, Victoria S. and {Lincowski}, Andrew P.},
  title = "{The Detectability and Characterization of the TRAPPIST-1 Exoplanet Atmospheres with JWST}",
  year = {2019},
  journal = {\aj},
  eprint = {1905.07070},
  archiveprefix = {arXiv},
  primaryclass = {astro-ph.EP},
  doi = {10.3847/1538-3881/ab21e0},
  volume = {158},
  number = {1},
  pages = {27},
  month = {jul},
  adsurl = {https://ui.adsabs.harvard.edu/abs/2019AJ....158...27L},
  eid = {27}
}

@article{Maas2022,
  author = {{Maas}, A.~J. and {Ilin}, E. and {Oshagh}, M. and {Pall{\'e}}, E. and {Parviainen}, H. and {Molaverdikhani}, K. and {Quirrenbach}, A. and {Esparza-Borges}, E. and {Murgas}, F. and {B{\'e}jar}, V.~J.~S. and {Narita}, N. and {Fukui}, A. and {Lin}, C. -L. and {Mori}, M. and {Klagyivik}, P.},
  title = "{Lower-than-expected flare temperatures for TRAPPIST-1}",
  year = {2022},
  journal = {\aap},
  eprint = {2210.11103},
  archiveprefix = {arXiv},
  primaryclass = {astro-ph.SR},
  doi = {10.1051/0004-6361/202243869},
  volume = {668},
  pages = {A111},
  month = {dec},
  adsurl = {https://ui.adsabs.harvard.edu/abs/2022A&A...668A.111M},
  eid = {A111}
}

@article{Mandt2022,
  author = {{Mandt}, Kathleen and {Luspay-Kuti}, Adrienn and {Lustig-Yaeger}, Jacob and {Felton}, Ryan and {Domagal-Goldman}, Shawn},
  title = "{TRAPPIST-1h as an Exo-Titan. I. The Role of Assumptions about Atmospheric Parameters in Understanding an Exoplanet Atmosphere}",
  year = {2022},
  journal = {\apj},
  eprint = {2207.12358},
  archiveprefix = {arXiv},
  primaryclass = {astro-ph.EP},
  doi = {10.3847/1538-4357/ac59bb},
  volume = {930},
  number = {1},
  pages = {73},
  month = {may},
  adsurl = {https://ui.adsabs.harvard.edu/abs/2022ApJ...930...73M},
  eid = {73}
}

@article{Maxted2023,
  author = {{Maxted}, Pierre F.~L.},
  title = "{Limb darkening measurements from TESS and Kepler light curves of transiting exoplanets}",
  year = {2023},
  journal = {\mnras},
  eprint = {2212.09117},
  archiveprefix = {arXiv},
  primaryclass = {astro-ph.EP},
  doi = {10.1093/mnras/stac3741},
  volume = {519},
  number = {3},
  pages = {3723-3735},
  month = {mar},
  adsurl = {https://ui.adsabs.harvard.edu/abs/2023MNRAS.519.3723M}
}

@ARTICLE{Lim2026,
       author = {{Lim}, Olivia and {Doyon}, Ren{\'e} and {MacDonald}, Ryan J. and {Artigau}, {\'E}tienne and {Radica}, Michael and {Plotnykov}, Mykhaylo and {L'Heureux}, Alexandrine and {Piaulet-Ghorayeb}, Caroline and {Coulombe}, Louis-Philippe and {Lafreni{\`e}re}, David and {Fauchez}, Thomas J. and {Turbet}, Martin and {Valencia}, Diana and {Albert}, Lo{\"\i}c and {Flagg}, Laura and {Benneke}, Bj{\"o}rn and {Cook}, Neil J. and {Roy}, Pierre-Alexis and {Kaltenegger}, Lisa and {Cadieux}, Charles and {Cowan}, Nicolas B. and {Gillon}, Micha{\"e}l and {Allart}, Romain and {Dang}, Lisa and {Johnstone}, Doug and {Pelletier}, Stefan and {Splinter}, Jared and {Taylor}, Jake},
        title = "{Atmospheric Reconnaissance of TRAPPIST-1 f with JWST NIRISS SOSS: No Evidence for the Transit Light Source Effect}",
      journal = {\aj},
         year = 2026,
        month = oct,
       volume = {172},
       number = {4},
          eid = {200},
        pages = {200},
          doi = {10.3847/1538-3881/ae990a},
archivePrefix = {arXiv},
       eprint = {2608.17207},
 primaryClass = {astro-ph.EP},
       adsurl = {https://ui.adsabs.harvard.edu/abs/2026AJ....172..200L}
}

@article{MayMacDonald2023,
  author = {{May}, E.~M. and {MacDonald}, Ryan J. and {Bennett}, Katherine A. and {Moran}, Sarah E. and {Wakeford}, Hannah R. and {Peacock}, Sarah and {Lustig-Yaeger}, Jacob and {Highland}, Alicia N. and {Stevenson}, Kevin B. and {Sing}, David K. and {Mayorga}, L.~C. and {Batalha}, Natasha E. and {Kirk}, James and {L{\'o}pez-Morales}, Mercedes and {Valenti}, Jeff A. and {Alam}, Munazza K. and {Alderson}, Lili and {Fu}, Guangwei and {Gonzalez-Quiles}, Junellie and {Lothringer}, Joshua D. and {Rustamkulov}, Zafar and {Sotzen}, Kristin S.},
  title = "{Double Trouble: Two Transits of the Super-Earth GJ 1132 b Observed with JWST NIRSpec G395H}",
  year = {2023},
  journal = {\apjl},
  eprint = {2310.10711},
  archiveprefix = {arXiv},
  primaryclass = {astro-ph.EP},
  doi = {10.3847/2041-8213/ad054f},
  volume = {959},
  number = {1},
  pages = {L9},
  month = {dec},
  adsurl = {https://ui.adsabs.harvard.edu/abs/2023ApJ...959L...9M},
  eid = {L9}
}

@article{McCullough2014,
  author = {{McCullough}, P.~R. and {Crouzet}, N. and {Deming}, D. and {Madhusudhan}, N.},
  title = "{Water Vapor in the Spectrum of the Extrasolar Planet HD 189733b. I. The Transit}",
  year = {2014},
  journal = {\apj},
  eprint = {1407.2462},
  archiveprefix = {arXiv},
  primaryclass = {astro-ph.SR},
  doi = {10.1088/0004-637X/791/1/55},
  volume = {791},
  number = {1},
  pages = {55},
  month = {aug},
  adsurl = {https://ui.adsabs.harvard.edu/abs/2014ApJ...791...55M},
  eid = {55}
}

@inproceedings{Million2021,
  author = {{Million}, Chase and {Kolotkov}, Dmitrii and {Fleming}, Scott W.},
  title = "{Fast Quasi-Periodic Pulsations in M Dwarf Flares Observed by TESS}",
  year = {2021},
  booktitle = {The 20.5th Cambridge Workshop on Cool Stars, Stellar Systems, and the Sun (CS20.5)},
  doi = {10.5281/zenodo.4567692},
  pages = {272},
  month = {mar},
  adsurl = {https://ui.adsabs.harvard.edu/abs/2021csss.confE.272M},
  eid = {272},
  series = {Cambridge Workshop on Cool Stars, Stellar Systems, and the Sun}
}

@article{Moehler2014,
  author = {{Moehler}, S. and {Modigliani}, A. and {Freudling}, W. and {Giammichele}, N. and {Gianninas}, A. and {Gonneau}, A. and {Kausch}, W. and {Lan{\c{c}}on}, A. and {Noll}, S. and {Rauch}, T. and {Vinther}, J.},
  title = "{Flux calibration of medium-resolution spectra from 300 nm to 2500 nm: Model reference spectra and telluric correction}",
  year = {2014},
  journal = {\aap},
  eprint = {1408.1797},
  archiveprefix = {arXiv},
  primaryclass = {astro-ph.IM},
  doi = {10.1051/0004-6361/201423790},
  volume = {568},
  pages = {A9},
  month = {aug},
  adsurl = {https://ui.adsabs.harvard.edu/abs/2014A&A...568A...9M},
  eid = {A9}
}

@article{Moran2023,
  author = {{Moran}, Sarah E. and {Stevenson}, Kevin B. and {Sing}, David K. and {MacDonald}, Ryan J. and {Kirk}, James and {Lustig-Yaeger}, Jacob and {Peacock}, Sarah and {Mayorga}, L.~C. and {Bennett}, Katherine A. and {L{\'o}pez-Morales}, Mercedes and {May}, E.~M. and {Rustamkulov}, Zafar and {Valenti}, Jeff A. and {Adams Redai}, J{\'e}a I. and {Alam}, Munazza K. and {Batalha}, Natasha E. and {Fu}, Guangwei and {Gonzalez-Quiles}, Junellie and {Highland}, Alicia N. and {Kruse}, Ethan and {Lothringer}, Joshua D. and {Ortiz Ceballos}, Kevin N. and {Sotzen}, Kristin S. and {Wakeford}, Hannah R.},
  title = "{High Tide or Riptide on the Cosmic Shoreline? A Water-rich Atmosphere or Stellar Contamination for the Warm Super-Earth GJ 486b from JWST Observations}",
  year = {2023},
  journal = {\apjl},
  eprint = {2305.00868},
  archiveprefix = {arXiv},
  primaryclass = {astro-ph.EP},
  doi = {10.3847/2041-8213/accb9c},
  volume = {948},
  number = {1},
  pages = {L11},
  month = {may},
  adsurl = {https://ui.adsabs.harvard.edu/abs/2023ApJ...948L..11M},
  eid = {L11}
}

@article{Moranstevenson2023,
  author = {{Moran}, Sarah E. and {Stevenson}, Kevin B. and {Sing}, David K. and {MacDonald}, Ryan J. and {Kirk}, James and {Lustig-Yaeger}, Jacob and {Peacock}, Sarah and {Mayorga}, L.~C. and {Bennett}, Katherine A. and {L{\'o}pez-Morales}, Mercedes and {May}, E.~M. and {Rustamkulov}, Zafar and {Valenti}, Jeff A. and {Adams Redai}, J{\'e}a I. and {Alam}, Munazza K. and {Batalha}, Natasha E. and {Fu}, Guangwei and {Gonzalez-Quiles}, Junellie and {Highland}, Alicia N. and {Kruse}, Ethan and {Lothringer}, Joshua D. and {Ortiz Ceballos}, Kevin N. and {Sotzen}, Kristin S. and {Wakeford}, Hannah R.},
  title = "{High Tide or Riptide on the Cosmic Shoreline? A Water-rich Atmosphere or Stellar Contamination for the Warm Super-Earth GJ 486b from JWST Observations}",
  year = {2023},
  journal = {\apjl},
  eprint = {2305.00868},
  archiveprefix = {arXiv},
  primaryclass = {astro-ph.EP},
  doi = {10.3847/2041-8213/accb9c},
  volume = {948},
  number = {1},
  pages = {L11},
  month = {may},
  adsurl = {https://ui.adsabs.harvard.edu/abs/2023ApJ...948L..11M},
  eid = {L11}
}

@article{Morley2017,
  author = {{Morley}, Caroline V. and {Kreidberg}, Laura and {Rustamkulov}, Zafar and {Robinson}, Tyler and {Fortney}, Jonathan J.},
  title = "{Observing the Atmospheres of Known Temperate Earth-sized Planets with JWST}",
  year = {2017},
  journal = {\apj},
  eprint = {1708.04239},
  archiveprefix = {arXiv},
  primaryclass = {astro-ph.EP},
  doi = {10.3847/1538-4357/aa927b},
  volume = {850},
  number = {2},
  pages = {121},
  month = {dec},
  adsurl = {https://ui.adsabs.harvard.edu/abs/2017ApJ...850..121M},
  eid = {121}
}

@misc{nist_asd,
  author = {Kramida, A. and Ralchenko, Yu. and Reader, J. and NIST ASD Team},
  title = {{NIST Atomic Spectra Database (version 5.11.1)}},
  year = {2023},
  doi = {10.18434/T4W30F},
  note = {National Institute of Standards and Technology, Gaithersburg, MD},
  howpublished = {\url{https://physics.nist.gov/asd}}
}

@article{Notsu2024,
  author = {{Notsu}, Yuta and {Kowalski}, Adam F. and {Maehara}, Hiroyuki and {Namekata}, Kosuke and {Hamaguchi}, Kenji and {Enoto}, Teruaki and {Tristan}, Isaiah I. and {Hawley}, Suzanne L. and {Davenport}, James R.~A. and {Honda}, Satoshi and {Ikuta}, Kai and {Inoue}, Shun and {Namizaki}, Keiichi and {Nogami}, Daisaku and {Shibata}, Kazunari},
  title = "{Apache Point Observatory (APO)/SMARTS Flare Star Campaign Observations. I. Blue Wing Asymmetries in Chromospheric Lines during Mid-M-Dwarf Flares from Simultaneous Spectroscopic and Photometric Observation Data}",
  year = {2024},
  journal = {\apj},
  eprint = {2310.02450},
  archiveprefix = {arXiv},
  primaryclass = {astro-ph.SR},
  doi = {10.3847/1538-4357/ad062f},
  volume = {961},
  number = {2},
  pages = {189},
  month = {feb},
  adsurl = {https://ui.adsabs.harvard.edu/abs/2024ApJ...961..189N},
  eid = {189}
}

@article{Oshagh2014,
  author = {{Oshagh}, M. and {Santos}, N.~C. and {Ehrenreich}, D. and {Haghighipour}, N. and {Figueira}, P. and {Santerne}, A. and {Montalto}, M.},
  title = "{Impact of occultations of stellar active regions on transmission spectra. Can occultation of a plage mimic the signature of a blue sky?}",
  year = {2014},
  journal = {\aap},
  eprint = {1407.2066},
  archiveprefix = {arXiv},
  primaryclass = {astro-ph.EP},
  doi = {10.1051/0004-6361/201424059},
  volume = {568},
  pages = {A99},
  month = {aug},
  adsurl = {https://ui.adsabs.harvard.edu/abs/2014A&A...568A..99O},
  eid = {A99}
}

@article{Paudel2018,
  author = {{Paudel}, Rishi R. and {Gizis}, John E. and {Mullan}, D.~J. and {Schmidt}, Sarah J. and {Burgasser}, Adam J. and {Williams}, Peter K.~G. and {Berger}, Edo},
  title = "{K2 Ultracool Dwarfs Survey. III. White Light Flares Are Ubiquitous in M6-L0 Dwarfs}",
  year = {2018},
  journal = {\apj},
  eprint = {1803.07708},
  archiveprefix = {arXiv},
  primaryclass = {astro-ph.SR},
  doi = {10.3847/1538-4357/aab8fe},
  volume = {858},
  number = {1},
  pages = {55},
  month = {may},
  adsurl = {https://ui.adsabs.harvard.edu/abs/2018ApJ...858...55P},
  eid = {55}
}

@article{Paudel2019,
  author = {{Paudel}, R.~R. and {Gizis}, J.~E. and {Mullan}, D.~J. and {Schmidt}, S.~J. and {Burgasser}, A.~J. and {Williams}, P.~K.~G. and {Youngblood}, A. and {Stassun}, K.~G.},
  title = "{K2 Ultracool Dwarfs Survey - V. High superflare rates on rapidly rotating late-M dwarfs}",
  year = {2019},
  journal = {\mnras},
  eprint = {1812.07631},
  archiveprefix = {arXiv},
  primaryclass = {astro-ph.SR},
  doi = {10.1093/mnras/stz886},
  volume = {486},
  number = {1},
  pages = {1438-1447},
  month = {jun},
  adsurl = {https://ui.adsabs.harvard.edu/abs/2019MNRAS.486.1438P}
}

@article{Pont2013,
  author = {{Pont}, F. and {Sing}, D.~K. and {Gibson}, N.~P. and {Aigrain}, S. and {Henry}, G. and {Husnoo}, N.},
  title = "{The prevalence of dust on the exoplanet HD 189733b from Hubble and Spitzer observations}",
  year = {2013},
  journal = {\mnras},
  eprint = {1210.4163},
  archiveprefix = {arXiv},
  primaryclass = {astro-ph.EP},
  doi = {10.1093/mnras/stt651},
  volume = {432},
  number = {4},
  pages = {2917-2944},
  month = {jul},
  adsurl = {https://ui.adsabs.harvard.edu/abs/2013MNRAS.432.2917P}
}

@article{Rackham2018,
  author = {{Rackham}, Benjamin V. and {Apai}, D{\'a}niel and {Giampapa}, Mark S.},
  title = "{The Transit Light Source Effect: False Spectral Features and Incorrect Densities for M-dwarf Transiting Planets}",
  year = {2018},
  journal = {\apj},
  eprint = {1711.05691},
  archiveprefix = {arXiv},
  primaryclass = {astro-ph.EP},
  doi = {10.3847/1538-4357/aaa08c},
  volume = {853},
  number = {2},
  pages = {122},
  month = {feb},
  adsurl = {https://ui.adsabs.harvard.edu/abs/2018ApJ...853..122R},
  eid = {122}
}

@article{Rackham2023,
  author = {{Rackham}, Benjamin V. and {Espinoza}, N{\'e}stor and {Berdyugina}, Svetlana V. and {Korhonen}, Heidi and {MacDonald}, Ryan J. and {Montet}, Benjamin T. and {Morris}, Brett M. and {Oshagh}, Mahmoudreza and {Shapiro}, Alexander I. and {Unruh}, Yvonne C. and {Quintana}, Elisa V. and {Zellem}, Robert T. and {Apai}, D{\'a}niel and {Barclay}, Thomas and {Barstow}, Joanna K. and {Bruno}, Giovanni and {Carone}, Ludmila and {Casewell}, Sarah L. and {Cegla}, Heather M. and {Criscuoli}, Serena and {Fischer}, Catherine and {Fournier}, Damien and {Giampapa}, Mark S. and {Giles}, Helen and {Iyer}, Aishwarya and {Kopp}, Greg and {Kostogryz}, Nadiia M. and {Krivova}, Natalie and {Mallonn}, Matthias and {McGruder}, Chima and {Molaverdikhani}, Karan and {Newton}, Elisabeth R. and {Panja}, Mayukh and {Peacock}, Sarah and {Reardon}, Kevin and {Roettenbacher}, Rachael M. and {Scandariato}, Gaetano and {Solanki}, Sami and {Stassun}, Keivan G. and {Steiner}, Oskar and {Stevenson}, Kevin B. and {Tregloan-Reed}, Jeremy and {Valio}, Adriana and {Wedemeyer}, Sven and {Welbanks}, Luis and {Yu}, Jie and {Alam}, Munazza K. and {Davenport}, James R.~A. and {Deming}, Drake and {Dong}, Chuanfei and {Ducrot}, Elsa and {Fisher}, Chloe and {Gilbert}, Emily and {Kostov}, Veselin and {L{\'o}pez-Morales}, Mercedes and {Line}, Mike and {Mo{\v{c}}nik}, Teo and {Mullally}, Susan and {Paudel}, Rishi R. and {Ribas}, Ignasi and {Valenti}, Jeff A.},
  title = "{The effect of stellar contamination on low-resolution transmission spectroscopy: needs identified by NASA's Exoplanet Exploration Program Study Analysis Group 21}",
  year = {2023},
  journal = {RAS Techniques and Instruments},
  eprint = {2201.09905},
  archiveprefix = {arXiv},
  primaryclass = {astro-ph.IM},
  doi = {10.1093/rasti/rzad009},
  volume = {2},
  number = {1},
  pages = {148-206},
  month = {jan},
  adsurl = {https://ui.adsabs.harvard.edu/abs/2023RASTI...2..148R}
}

@article{Radica2024,
  author = {{Radica}, Michael and {Piaulet-Ghorayeb}, Caroline and {Taylor}, Jake and {Coulombe}, Louis-Philippe and {Albert}, Lo{\"\i}c and {Artigau}, {\'E}tienne and {Benneke}, Bj{\"o}rn and {Cowan}, Nicolas B. and {Doyon}, Ren{\'e} and {Lafreni{\`e}re}, David and {L'Heureux}, Alexandrine and {Lim}, Olivia},
        title = "{Promise and Peril: Stellar Contamination and Strict Limits on the Atmosphere Composition of TRAPPIST-1c from JWST NIRISS Transmission Spectra}",
      journal = {arXiv e-prints},
         year = 2024,
        month = sep,
          eid = {arXiv:2409.19333},
        pages = {arXiv:2409.19333},
          doi = {10.48550/arXiv.2409.19333},
archivePrefix = {arXiv},
       eprint = {2409.19333},
 primaryClass = {astro-ph.EP},
       adsurl = {https://ui.adsabs.harvard.edu/abs/2024arXiv240919333R}
}

@article{Radica2025,
  author = {{Radica}, Michael and {Piaulet-Ghorayeb}, Caroline and {Taylor}, Jake and {Coulombe}, Louis-Philippe and {Benneke}, Bj{\"o}rn and {Albert}, Loic and {Artigau}, {\'E}tienne and {Cowan}, Nicolas B. and {Doyon}, Ren{\'e} and {Lafreni{\`e}re}, David and {L'Heureux}, Alexandrine and {Lim}, Olivia},
        title = "{Promise and Peril: Stellar Contamination and Strict Limits on the Atmosphere Composition of TRAPPIST-1 c from JWST NIRISS Transmission Spectra}",
      journal = {\apjl},
         year = 2025,
        month = jan,
       volume = {979},
       number = {1},
          eid = {L5},
        pages = {L5},
          doi = {10.3847/2041-8213/ada381},
archivePrefix = {arXiv},
       eprint = {2409.19333},
 primaryClass = {astro-ph.EP},
       adsurl = {https://ui.adsabs.harvard.edu/abs/2025ApJ...979L...5R}
}

@article{Rathcke2025,
  author = {{Rathcke}, Alexander D. and {Buchhave}, Lars A. and {de Wit}, Julien and {Rackham}, Benjamin V. and {August}, Prune C. and {Diamond-Lowe}, Hannah and {Mendon{\c{C}}a}, Jo{\~a}o M. and {Bello-Arufe}, Aaron and {L{\'o}pez-Morales}, Mercedes and {Kitzmann}, Daniel and {Heng}, Kevin},
  title = "{Stellar Contamination Correction Using Back-to-back Transits of TRAPPIST-1 b and c}",
  year = {2025},
  journal = {\apjl},
  eprint = {2412.16541},
  archiveprefix = {arXiv},
  primaryclass = {astro-ph.EP},
  doi = {10.3847/2041-8213/ada5c7},
  volume = {979},
  number = {1},
  pages = {L19},
  month = {jan},
  adsurl = {https://ui.adsabs.harvard.edu/abs/2025ApJ...979L..19R},
  eid = {L19}
}

@article{Robinson2014,
  author = {{Robinson}, Tyler D. and {Maltagliati}, Luca and {Marley}, Mark S. and {Fortney}, Jonathan J.},
  title = "{Titan solar occultation observations reveal transit spectra of a hazy world}",
  year = {2014},
  journal = {Proceedings of the National Academy of Science},
  eprint = {1406.3314},
  archiveprefix = {arXiv},
  primaryclass = {astro-ph.EP},
  doi = {10.1073/pnas.1403473111},
  volume = {111},
  number = {25},
  pages = {9042-9047},
  month = {jun},
  adsurl = {https://ui.adsabs.harvard.edu/abs/2014PNAS..111.9042R}
}

@ARTICLE{Piaulet-Ghorayeb2025,
       author = {{Piaulet-Ghorayeb}, Caroline and {Benneke}, Bj{\"o}rn and {Turbet}, Martin and {Moore}, Keavin and {Roy}, Pierre-Alexis and {Lim}, Olivia and {Doyon}, Ren{\'e} and {Fauchez}, Thomas J. and {Albert}, Lo{\"\i}c and {Radica}, Michael and {Coulombe}, Louis-Philippe and {Lafreni{\`e}re}, David and {Cowan}, Nicolas B. and {Belzile}, Danika and {Musfirat}, Kamrul and {Kaur}, Mehramat and {L'Heureux}, Alexandrine and {Johnstone}, Doug and {MacDonald}, Ryan J. and {Allart}, Romain and {Dang}, Lisa and {Kaltenegger}, Lisa and {Pelletier}, Stefan and {Rowe}, Jason F. and {Taylor}, Jake and {Turner}, Jake D.},
        title = "{Strict Limits on Potential Secondary Atmospheres on the Temperate Rocky Exo-Earth TRAPPIST-1 d}",
      journal = {\apj},
         year = 2025,
        month = aug,
       volume = {989},
       number = {2},
          eid = {181},
        pages = {181},
          doi = {10.3847/1538-4357/adf207},
archivePrefix = {arXiv},
       eprint = {2508.08416},
 primaryClass = {astro-ph.EP},
       adsurl = {https://ui.adsabs.harvard.edu/abs/2025ApJ...989..181P}
}

@article{Rustamkulov2023,
  author = {{Rustamkulov}, Z. and {Sing}, D.~K. and {Mukherjee}, S. and {May}, E.~M. and {Kirk}, J. and {Schlawin}, E. and {Line}, M.~R. and {Piaulet}, C. and {Carter}, A.~L. and {Batalha}, N.~E. and {Goyal}, J.~M. and {L{\'o}pez-Morales}, M. and {Lothringer}, J.~D. and {MacDonald}, R.~J. and {Moran}, S.~E. and {Stevenson}, K.~B. and {Wakeford}, H.~R. and {Espinoza}, N. and {Bean}, J.~L. and {Batalha}, N.~M. and {Benneke}, B. and {Berta-Thompson}, Z.~K. and {Crossfield}, I.~J.~M. and {Gao}, P. and {Kreidberg}, L. and {Powell}, D.~K. and {Cubillos}, P.~E. and {Gibson}, N.~P. and {Leconte}, J. and {Molaverdikhani}, K. and {Nikolov}, N.~K. and {Parmentier}, V. and {Roy}, P. and {Taylor}, J. and {Turner}, J.~D. and {Wheatley}, P.~J. and {Aggarwal}, K. and {Ahrer}, E. and {Alam}, M.~K. and {Alderson}, L. and {Allen}, N.~H. and {Banerjee}, A. and {Barat}, S. and {Barrado}, D. and {Barstow}, J.~K. and {Bell}, T.~J. and {Blecic}, J. and {Brande}, J. and {Casewell}, S. and {Changeat}, Q. and {Chubb}, K.~L. and {Crouzet}, N. and {Daylan}, T. and {Decin}, L. and {D{\'e}sert}, J. and {Mikal-Evans}, T. and {Feinstein}, A.~D. and {Flagg}, L. and {Fortney}, J.~J. and {Harrington}, J. and {Heng}, K. and {Hong}, Y. and {Hu}, R. and {Iro}, N. and {Kataria}, T. and {Kempton}, E.~M. -R. and {Krick}, J. and {Lendl}, M. and {Lillo-Box}, J. and {Louca}, A. and {Lustig-Yaeger}, J. and {Mancini}, L. and {Mansfield}, M. and {Mayne}, N.~J. and {Miguel}, Y. and {Morello}, G. and {Ohno}, K. and {Palle}, E. and {Petit dit de la Roche}, D.~J.~M. and {Rackham}, B.~V. and {Radica}, M. and {Ramos-Rosado}, L. and {Redfield}, S. and {Rogers}, L.~K. and {Shkolnik}, E.~L. and {Southworth}, J. and {Teske}, J. and {Tremblin}, P. and {Tucker}, G.~S. and {Venot}, O. and {Waalkes}, W.~C. and {Welbanks}, L. and {Zhang}, X. and {Zieba}, S.},
  title = "{Early Release Science of the exoplanet WASP-39b with JWST NIRSpec PRISM}",
  year = {2023},
  journal = {\nat},
  eprint = {2211.10487},
  archiveprefix = {arXiv},
  primaryclass = {astro-ph.EP},
  doi = {10.1038/s41586-022-05677-y},
  volume = {614},
  number = {7949},
  pages = {659-663},
  month = {feb},
  adsurl = {https://ui.adsabs.harvard.edu/abs/2023Natur.614..659R}
}

@ARTICLE{Sing2024,
       author = {{Sing}, David K. and {Rustamkulov}, Zafar and {Thorngren}, Daniel P. and {Barstow}, Joanna K. and {Tremblin}, Pascal and {Alves de Oliveira}, Catarina and {Beck}, Tracy L. and {Birkmann}, Stephan M. and {Challener}, Ryan C. and {Crouzet}, Nicolas and {Espinoza}, N{\'e}stor and {Ferruit}, Pierre and {Giardino}, Giovanna and {Gressier}, Am{\'e}lie and {Lee}, Elspeth K.~H. and {Lewis}, Nikole K. and {Maiolino}, Roberto and {Manjavacas}, Elena and {Rauscher}, Bernard J. and {Sirianni}, Marco and {Valenti}, Jeff A.},
        title = "{A warm Neptune's methane reveals core mass and vigorous atmospheric mixing}",
      journal = {\nat},
         year = 2024,
        month = jun,
       volume = {630},
       number = {8018},
        pages = {831-835},
          doi = {10.1038/s41586-024-07395-z},
archivePrefix = {arXiv},
       eprint = {2405.11027},
 primaryClass = {astro-ph.EP},
       adsurl = {https://ui.adsabs.harvard.edu/abs/2024Natur.630..831S}
}

@article{Scan_h2o,
  author = {{J{\o}rgensen}, U.~G. and {Jensen}, P. and {S{\o}rensen}, G.~O. and {Aringer}, B.},
  title = "{H$_{2}$O in stellar atmospheres}",
  year = {2001},
  journal = {\aap},
  doi = {10.1051/0004-6361:20010285},
  volume = {372},
  pages = {249-259},
  month = {jun},
  adsurl = {https://ui.adsabs.harvard.edu/abs/2001A&A...372..249J}
}

@article{Seager2003,
  author = {{Seager}, S. and {Mall{\'e}n-Ornelas}, G.},
  title = "{A Unique Solution of Planet and Star Parameters from an Extrasolar Planet Transit Light Curve}",
  year = {2003},
  journal = {\apj},
  eprint = {astro-ph/0206228},
  archiveprefix = {arXiv},
  primaryclass = {astro-ph},
  doi = {10.1086/346105},
  volume = {585},
  number = {2},
  pages = {1038-1055},
  month = {mar},
  adsurl = {https://ui.adsabs.harvard.edu/abs/2003ApJ...585.1038S}
}

@article{Sing2011,
  author = {{Sing}, D.~K. and {Pont}, F. and {Aigrain}, S. and {Charbonneau}, D. and {D{\'e}sert}, J. -M. and {Gibson}, N. and {Gilliland}, R. and {Hayek}, W. and {Henry}, G. and {Knutson}, H. and {Lecavelier Des Etangs}, A. and {Mazeh}, T. and {Shporer}, A.},
  title = "{Hubble Space Telescope transmission spectroscopy of the exoplanet HD 189733b: high-altitude atmospheric haze in the optical and near-ultraviolet with STIS}",
  year = {2011},
  journal = {\mnras},
  eprint = {1103.0026},
  archiveprefix = {arXiv},
  primaryclass = {astro-ph.EP},
  doi = {10.1111/j.1365-2966.2011.19142.x},
  volume = {416},
  number = {2},
  pages = {1443-1455},
  month = {sep},
  adsurl = {https://ui.adsabs.harvard.edu/abs/2011MNRAS.416.1443S}
}

@article{Turbet2018,
  author = {{Turbet}, Martin and {Bolmont}, Emeline and {Leconte}, Jeremy and {Forget}, Fran{\c{c}}ois and {Selsis}, Franck and {Tobie}, Gabriel and {Caldas}, Anthony and {Naar}, Joseph and {Gillon}, Micha{\"e}l},
        title = "{Modeling climate diversity, tidal dynamics and the fate of volatiles on TRAPPIST-1 planets}",
      journal = {\aap},
         year = 2018,
        month = may,
       volume = {612},
          eid = {A86},
        pages = {A86},
          doi = {10.1051/0004-6361/201731620},
archivePrefix = {arXiv},
       eprint = {1707.06927},
 primaryClass = {astro-ph.EP},
       adsurl = {https://ui.adsabs.harvard.edu/abs/2018A&A...612A..86T}
}

@article{Turbet2020,
  author = {{Turbet}, Martin and {Bolmont}, Emeline and {Bourrier}, Vincent and {Demory}, Brice-Olivier and {Leconte}, J{\'e}r{\'e}my and {Owen}, James and {Wolf}, Eric T.},
  title = "{A Review of Possible Planetary Atmospheres in the TRAPPIST-1 System}",
  year = {2020},
  journal = {\ssr},
  eprint = {2007.03334},
  archiveprefix = {arXiv},
  primaryclass = {astro-ph.EP},
  doi = {10.1007/s11214-020-00719-1},
  volume = {216},
  number = {5},
  pages = {100},
  month = {jul},
  adsurl = {https://ui.adsabs.harvard.edu/abs/2020SSRv..216..100T},
  eid = {100}
}

@article{Vandoorsselaere2016,
  author = {{Van Doorsselaere}, Tom and {Kupriyanova}, Elena G. and {Yuan}, Ding},
  title = "{Quasi-periodic Pulsations in Solar and Stellar Flares: An Overview of Recent Results (Invited Review)}",
  year = {2016},
  journal = {\solphys},
  eprint = {1609.02689},
  archiveprefix = {arXiv},
  primaryclass = {astro-ph.SR},
  doi = {10.1007/s11207-016-0977-z},
  volume = {291},
  number = {11},
  pages = {3143-3164},
  month = {nov},
  adsurl = {https://ui.adsabs.harvard.edu/abs/2016SoPh..291.3143V}
}

@article{VanLooveren2024,
  author = {{Van Looveren}, Gwena{\"e}l and {G{\"u}del}, Manuel and {Boro Saikia}, Sudeshna and {Kislyakova}, Kristina},
        title = "{Airy worlds or barren rocks? On the survivability of secondary atmospheres around the TRAPPIST-1 planets}",
      journal = {\aap},
         year = 2024,
        month = mar,
       volume = {683},
          eid = {A153},
        pages = {A153},
          doi = {10.1051/0004-6361/202348079},
archivePrefix = {arXiv},
       eprint = {2401.16490},
 primaryClass = {astro-ph.EP},
       adsurl = {https://ui.adsabs.harvard.edu/abs/2024A&A...683A.153V}
}

@article{Vida2017,
  author = {{Vida}, K. and {K{\H{o}}v{\'a}ri}, Zs. and {P{\'a}l}, A. and {Ol{\'a}h}, K. and {Kriskovics}, L.},
  title = "{Frequent Flaring in the TRAPPIST-1 System{\textemdash}Unsuited for Life?}",
  year = {2017},
  journal = {\apj},
  eprint = {1703.10130},
  archiveprefix = {arXiv},
  primaryclass = {astro-ph.SR},
  doi = {10.3847/1538-4357/aa6f05},
  volume = {841},
  number = {2},
  pages = {124},
  month = {jun},
  adsurl = {https://ui.adsabs.harvard.edu/abs/2017ApJ...841..124V},
  eid = {124}
}

@article{Witzke2022,
  author = {{Witzke}, Veronika and {Shapiro}, Alexander I. and {Kostogryz}, Nadiia M. and {Cameron}, Robert and {Rackham}, Benjamin V. and {Seager}, Sara and {Solanki}, Sami K. and {Unruh}, Yvonne C.},
  title = "{Can 1D Radiative-equilibrium Models of Faculae Be Used for Calculating Contamination of Transmission Spectra?}",
  year = {2022},
  journal = {\apjl},
  eprint = {2211.02860},
  archiveprefix = {arXiv},
  primaryclass = {astro-ph.SR},
  doi = {10.3847/2041-8213/aca671},
  volume = {941},
  number = {2},
  pages = {L35},
  month = {dec},
  adsurl = {https://ui.adsabs.harvard.edu/abs/2022ApJ...941L..35W},
  eid = {L35}
}

@article{Zahnle2017,
  author = {{Zahnle}, Kevin J. and {Catling}, David C.},
  title = "{The Cosmic Shoreline: The Evidence that Escape Determines which Planets Have Atmospheres, and what this May Mean for Proxima Centauri B}",
  year = {2017},
  journal = {\apj},
  eprint = {1702.03386},
  archiveprefix = {arXiv},
  primaryclass = {astro-ph.EP},
  doi = {10.3847/1538-4357/aa7846},
  volume = {843},
  number = {2},
  pages = {122},
  month = {jul},
  adsurl = {https://ui.adsabs.harvard.edu/abs/2017ApJ...843..122Z},
  eid = {122}
}

@article{Zieba2023,
  author = {{Zieba}, Sebastian and {Kreidberg}, Laura and {Ducrot}, Elsa and {Gillon}, Micha{\"e}l and {Morley}, Caroline and {Schaefer}, Laura and {Tamburo}, Patrick and {Koll}, Daniel D.~B. and {Lyu}, Xintong and {Acu{\~n}a}, Lorena and {Agol}, Eric and {Iyer}, Aishwarya R. and {Hu}, Renyu and {Lincowski}, Andrew P. and {Meadows}, Victoria S. and {Selsis}, Franck and {Bolmont}, Emeline and {Mandell}, Avi M. and {Suissa}, Gabrielle},
        title = "{No thick carbon dioxide atmosphere on the rocky exoplanet TRAPPIST-1 c}",
      journal = {\nat},
         year = 2023,
        month = aug,
       volume = {620},
       number = {7975},
        pages = {746-749},
          doi = {10.1038/s41586-023-06232-z},
archivePrefix = {arXiv},
       eprint = {2306.10150},
 primaryClass = {astro-ph.EP},
       adsurl = {https://ui.adsabs.harvard.edu/abs/2023Natur.620..746Z}
}

@ARTICLE{Mullens2024,
       author = {{Mullens}, Elijah and {Lewis}, Nikole K. and {MacDonald}, Ryan J.},
        title = "{Implementation of Aerosol Mie Scattering in POSEIDON with Application to the Hot Jupiter HD 189733 b's Transmission, Emission, and Reflected Light Spectrum}",
      journal = {\apj},
         year = 2024,
        month = dec,
       volume = {977},
       number = {1},
          eid = {105},
        pages = {105},
          doi = {10.3847/1538-4357/ad8575},
archivePrefix = {arXiv},
       eprint = {2410.19253},
 primaryClass = {astro-ph.EP},
       adsurl = {https://ui.adsabs.harvard.edu/abs/2024ApJ...977..105M}
}

@ARTICLE{Polyansky2018,
       author = {{Polyansky}, Oleg L. and {Kyuberis}, Aleksandra A. and {Zobov}, Nikolai F. and {Tennyson}, Jonathan and {Yurchenko}, Sergei N. and {Lodi}, Lorenzo},
        title = "{ExoMol molecular line lists XXX: a complete high-accuracy line list for water}",
      journal = {\mnras},
         year = 2018,
        month = oct,
       volume = {480},
       number = {2},
        pages = {2597-2608},
          doi = {10.1093/mnras/sty1877},
archivePrefix = {arXiv},
       eprint = {1807.04529},
 primaryClass = {astro-ph.EP},
       adsurl = {https://ui.adsabs.harvard.edu/abs/2018MNRAS.480.2597P}
}

@ARTICLE{Yurchenko2020,
       author = {{Yurchenko}, S.~N. and {Mellor}, Thomas M. and {Freedman}, Richard S. and {Tennyson}, J.},
        title = "{ExoMol line lists - XXXIX. Ro-vibrational molecular line list for CO$_{2}$}",
      journal = {\mnras},
         year = 2020,
        month = aug,
       volume = {496},
       number = {4},
        pages = {5282-5291},
          doi = {10.1093/mnras/staa1874},
archivePrefix = {arXiv},
       eprint = {2007.02122},
 primaryClass = {astro-ph.EP},
       adsurl = {https://ui.adsabs.harvard.edu/abs/2020MNRAS.496.5282Y}
}

@ARTICLE{Yurchenko2024,
       author = {{Yurchenko}, Sergei N. and {Owens}, Alec and {Kefala}, Kyriaki and {Tennyson}, Jonathan},
        title = "{ExoMol line lists - LVII. High accuracy ro-vibrational line list for methane (CH$_{4}$)}",
      journal = {\mnras},
         year = 2024,
        month = feb,
       volume = {528},
       number = {2},
        pages = {3719-3729},
          doi = {10.1093/mnras/stae148},
       adsurl = {https://ui.adsabs.harvard.edu/abs/2024MNRAS.528.3719Y}
}

@ARTICLE{Li2015,
       author = {{Li}, Gang and {Gordon}, Iouli E. and {Rothman}, Laurence S. and {Tan}, Yan and {Hu}, Shui-Ming and {Kassi}, Samir and {Campargue}, Alain and {Medvedev}, Emile S.},
        title = "{Rovibrational Line Lists for Nine Isotopologues of the CO Molecule in the X $^{1}${\ensuremath{\Sigma}}$^{+}$ Ground Electronic State}",
      journal = {\apjs},
         year = 2015,
        month = jan,
       volume = {216},
       number = {1},
          eid = {15},
        pages = {15},
          doi = {10.1088/0067-0049/216/1/15},
       adsurl = {https://ui.adsabs.harvard.edu/abs/2015ApJS..216...15L}
}

@ARTICLE{Underwood2016,
       author = {{Underwood}, Daniel S. and {Tennyson}, Jonathan and {Yurchenko}, Sergei N. and {Huang}, Xinchuan and {Schwenke}, David W. and {Lee}, Timothy J. and {Clausen}, S{\o}nnik and {Fateev}, Alexander},
        title = "{ExoMol molecular line lists - XIV. The rotation-vibration spectrum of hot SO$_{2}$}",
      journal = {\mnras},
         year = 2016,
        month = jul,
       volume = {459},
       number = {4},
        pages = {3890-3899},
          doi = {10.1093/mnras/stw849},
archivePrefix = {arXiv},
       eprint = {1603.04065},
 primaryClass = {astro-ph.EP},
       adsurl = {https://ui.adsabs.harvard.edu/abs/2016MNRAS.459.3890U}
}

@ARTICLE{Karman2019,
       author = {{Karman}, Tijs and {Gordon}, Iouli E. and {van der Avoird}, Ad and {Baranov}, Yury I. and {Boulet}, Christian and {Drouin}, Brian J. and {Groenenboom}, Gerrit C. and {Gustafsson}, Magnus and {Hartmann}, Jean-Michel and {Kurucz}, Robert L. and {Rothman}, Laurence S. and {Sun}, Kang and {Sung}, Keeyoon and {Thalman}, Ryan and {Tran}, Ha and {Wishnow}, Edward H. and {Wordsworth}, Robin and {Vigasin}, Andrey A. and {Volkamer}, Rainer and {van der Zande}, Wim J.},
        title = "{Update of the HITRAN collision-induced absorption section}",
      journal = {\icarus},
         year = 2019,
        month = aug,
       volume = {328},
        pages = {160-175},
          doi = {10.1016/j.icarus.2019.02.034},
       adsurl = {https://ui.adsabs.harvard.edu/abs/2019Icar..328..160K}
}

@ARTICLE{Tennyson2018,
       author = {{Tennyson}, Jonathan and {Yurchenko}, Sergei N.},
        title = "{The ExoMol Atlas of Molecular Opacities}",
      journal = {Atoms},
         year = 2018,
        month = may,
       volume = {6},
       number = {2},
          eid = {26},
        pages = {26},
          doi = {10.3390/atoms6020026},
archivePrefix = {arXiv},
       eprint = {1805.03711},
 primaryClass = {astro-ph.SR},
       adsurl = {https://ui.adsabs.harvard.edu/abs/2018Atoms...6...26T}
}

@ARTICLE{Tennyson2024,
       author = {{Tennyson}, Jonathan and {Yurchenko}, Sergei N. and {Zhang}, Jingxin and {Bowesman}, Charles A. and {Brady}, Ryan P. and {Buldyreva}, Jeanna and {Chubb}, Katy L. and {Gamache}, Robert R. and {Gorman}, Maire N. and {Guest}, Elizabeth R. and {Hill}, Christian and {Kefala}, Kyriaki and {Lynas-Gray}, A.~E. and {Mellor}, Thomas M. and {McKemmish}, Laura K. and {Mitev}, Georgi B. and {Mizus}, Irina I. and {Owens}, Alec and {Peng}, Zhijian and {Perri}, Armando N. and {Pezzella}, Marco and {Polyansky}, Oleg L. and {Qu}, Qianwei and {Semenov}, Mikhail and {Smola}, Oleksiy and {Solokov}, Andrei and {Somogyi}, Wilfrid and {Upadhyay}, Apoorva and {Wright}, Samuel O.~M. and {Zobov}, Nikolai F.},
        title = "{The 2024 release of the ExoMol database: Molecular line lists for exoplanet and other hot atmospheres}",
      journal = {\jqsrt},
         year = 2024,
        month = nov,
       volume = {326},
          eid = {109083},
        pages = {109083},
          doi = {10.1016/j.jqsrt.2024.109083},
archivePrefix = {arXiv},
       eprint = {2406.06347},
 primaryClass = {astro-ph.GA},
       adsurl = {https://ui.adsabs.harvard.edu/abs/2024JQSRT.32609083T}
}

@ARTICLE{Coles2019,
       author = {{Coles}, Phillip A. and {Yurchenko}, Sergei N. and {Tennyson}, Jonathan},
        title = "{ExoMol molecular line lists - XXXV. A rotation-vibration line list for hot ammonia}",
      journal = {\mnras},
         year = 2019,
        month = dec,
       volume = {490},
       number = {4},
        pages = {4638-4647},
          doi = {10.1093/mnras/stz2778},
archivePrefix = {arXiv},
       eprint = {1911.10369},
 primaryClass = {astro-ph.SR},
       adsurl = {https://ui.adsabs.harvard.edu/abs/2019MNRAS.490.4638C}
}

@ARTICLE{Feroz2009,
       author = {{Feroz}, F. and {Hobson}, M.~P. and {Bridges}, M.},
        title = "{MULTINEST: an efficient and robust Bayesian inference tool for cosmology and particle physics}",
      journal = {\mnras},
         year = 2009,
        month = oct,
       volume = {398},
       number = {4},
        pages = {1601-1614},
          doi = {10.1111/j.1365-2966.2009.14548.x},
archivePrefix = {arXiv},
       eprint = {0809.3437},
 primaryClass = {astro-ph},
       adsurl = {https://ui.adsabs.harvard.edu/abs/2009MNRAS.398.1601F}
}

@ARTICLE{Robinson2017,
       author = {{Robinson}, Tyler D.},
        title = "{A Theory of Exoplanet Transits with Light Scattering}",
      journal = {\apj},
         year = 2017,
        month = feb,
       volume = {836},
       number = {2},
          eid = {236},
        pages = {236},
          doi = {10.3847/1538-4357/aa5ea8},
archivePrefix = {arXiv},
       eprint = {1701.05564},
 primaryClass = {astro-ph.EP},
       adsurl = {https://ui.adsabs.harvard.edu/abs/2017ApJ...836..236R}
}

@ARTICLE{Betremieux2015,
       author = {{B{\'e}tr{\'e}mieux}, Yan and {Kaltenegger}, Lisa},
        title = "{Refraction in planetary atmospheres: improved analytical expressions and comparison with a new ray-tracing algorithm}",
      journal = {\mnras},
         year = 2015,
        month = aug,
       volume = {451},
       number = {2},
        pages = {1268-1283},
          doi = {10.1093/mnras/stv1078},
archivePrefix = {arXiv},
       eprint = {1507.02107},
 primaryClass = {astro-ph.EP},
       adsurl = {https://ui.adsabs.harvard.edu/abs/2015MNRAS.451.1268B}
}

@ARTICLE{Buchner2014,
       author = {{Buchner}, J. and {Georgakakis}, A. and {Nandra}, K. and {Hsu}, L. and {Rangel}, C. and {Brightman}, M. and {Merloni}, A. and {Salvato}, M. and {Donley}, J. and {Kocevski}, D.},
        title = "{X-ray spectral modelling of the AGN obscuring region in the CDFS: Bayesian model selection and catalogue}",
      journal = {\aap},
         year = 2014,
        month = apr,
       volume = {564},
          eid = {A125},
        pages = {A125},
          doi = {10.1051/0004-6361/201322971},
archivePrefix = {arXiv},
       eprint = {1402.0004},
 primaryClass = {astro-ph.HE},
       adsurl = {https://ui.adsabs.harvard.edu/abs/2014A&A...564A.125B}
}

@ARTICLE{Benneke2012,
       author = {{Benneke}, Bjoern and {Seager}, Sara},
        title = "{Atmospheric Retrieval for Super-Earths: Uniquely Constraining the Atmospheric Composition with Transmission Spectroscopy}",
      journal = {\apj},
         year = 2012,
        month = jul,
       volume = {753},
       number = {2},
          eid = {100},
        pages = {100},
          doi = {10.1088/0004-637X/753/2/100},
archivePrefix = {arXiv},
       eprint = {1203.4018},
 primaryClass = {astro-ph.EP},
       adsurl = {https://ui.adsabs.harvard.edu/abs/2012ApJ...753..100B}
}

@ARTICLE{Townsend2023,
       author = {{Townsend}, Rich and {Lopez}, Aaron},
        title = "{MSG: A software package for interpolating stellar spectra in pre-calculated grids}",
      journal = {The Journal of Open Source Software},
         year = 2023,
        month = jan,
       volume = {8},
       number = {81},
          eid = {4602},
        pages = {4602},
          doi = {10.21105/joss.04602},
archivePrefix = {arXiv},
       eprint = {2301.12533},
 primaryClass = {astro-ph.IM},
       adsurl = {https://ui.adsabs.harvard.edu/abs/2023JOSS....8.4602T}
}

@TECHREPORT{Regan2023,
       author = {{Regan}, Michael and {Bergeron}, Eddie},
        title = "{Nonlinearity in JWST Detectors: II. The Effect of Non-linearity Correction Errors on the Measurement of Transit Depth}",
  institution = {STScI},
         year = 2023,
       number = {Technical Report JWST-STScI-007963},
 howpublished = {JWST STScI Technical Report, JWST-STScI-007693},
       adsurl = {https://ui.adsabs.harvard.edu/abs/2023jwst.rept.7963R}
}

@ARTICLE{Turbet2023,
       author = {{Turbet}, Martin and {Fauchez}, Thomas J. and {Leconte}, Jeremy and {Bolmont}, Emeline and {Chaverot}, Guillaume and {Forget}, Francois and {Millour}, Ehouarn and {Selsis}, Franck and {Charnay}, Benjamin and {Ducrot}, Elsa and {Gillon}, Micha{\"e}l and {Maurel}, Alice and {Villanueva}, Geronimo L.},
        title = "{Water condensation zones around main sequence stars}",
      journal = {\aap},
         year = 2023,
        month = nov,
       volume = {679},
          eid = {A126},
        pages = {A126},
          doi = {10.1051/0004-6361/202347539},
archivePrefix = {arXiv},
       eprint = {2308.15110},
 primaryClass = {astro-ph.EP},
       adsurl = {https://ui.adsabs.harvard.edu/abs/2023A&A...679A.126T}
}

@ARTICLE{Schmidt2025,
       author = {{Schmidt}, Stephen P. and {MacDonald}, Ryan J. and {Tsai}, Shang-Min and {Radica}, Michael and {Wang}, Le-Chris and {Ahrer}, Eva-Maria and {Bell}, Taylor J. and {Fisher}, Chloe and {Thorngren}, Daniel P. and {Wogan}, Nicholas and {May}, Erin M. and {Ferrari}, Piero and {Bennett}, Katherine A. and {Rustamkulov}, Zafar and {L{\'o}pez-Morales}, Mercedes and {Sing}, David K.},
        title = "{A Comprehensive Reanalysis of K2-18 b's JWST NIRISS+NIRSpec Transmission Spectrum}",
      journal = {\aj},
         year = 2025,
        month = dec,
       volume = {170},
       number = {6},
          eid = {298},
        pages = {298},
          doi = {10.3847/1538-3881/ae019a},
archivePrefix = {arXiv},
       eprint = {2501.18477},
 primaryClass = {astro-ph.EP},
       adsurl = {https://ui.adsabs.harvard.edu/abs/2025AJ....170..298S}
}

@BOOK{Haynes2014,
       author = {{Haynes}, William M.},
        title = "{CRC Handbook of Chemistry and Physics}",
         year = 2014,
          doi = {10.1201/b17118},
       adsurl = {https://ui.adsabs.harvard.edu/abs/2014chcp.book.....H}
}

@ARTICLE{Sneep2005,
       author = {{Sneep}, Maarten and {Ubachs}, Wim},
        title = "{Direct measurement of the Rayleigh scattering cross section in various gases}",
      journal = {Journal of Quantitative Spectroscopy and Radiative Transfer},
         year = "2005",
        month = "May",
       volume = {92},
       number = {3},
        pages = {293-310},
          doi = {10.1016/j.jqsrt.2004.07.025},
       adsurl = {https://ui.adsabs.harvard.edu/abs/2005JQSRT..92..293S}
}

@ARTICLE{Hohm1994,
       author = {{Hohm}, Uwe},
        title = "{Dispersion of polarizability anisotropy of H$_{2}$, O$_{2}$, N$_{2}$O, CO$_{2}$, NH$_{3}$, C$_{2}$H$_{6}$, and cyclo-C$_{3}$H$_{6}$ and evaluation of isotropic and anisotropic dispersion-interaction energy coefficients}",
      journal = {Chemical Physics},
         year = "1994",
        month = "Feb",
       volume = {179},
       number = {3},
        pages = {533-541},
          doi = {10.1016/0301-0104(94)87028-4},
       adsurl = {https://ui.adsabs.harvard.edu/abs/1994CP....179..533H}
}

@TECHREPORT{Proffitt2025,
       author = {{Proffitt}, C.~R. and {Hayes}, C. and {Zeidler}, P. and {Frazer}, E. and {Fullerton}, A. and {Muzzerolle Page}, J.},
        title = "{NIRSpec Sensitivity Monitor Observations: Description and Analysis of Cycle 1 and 2 Data}",
  institution = {STScI},
         year = 2025,
       number = {Technical Report JWST-STScI-009204},
 howpublished = {Technical Report JWST-STScI-009204, 21 pages},
       adsurl = {https://ui.adsabs.harvard.edu/abs/2025jwst.rept.9204P}
}

@ARTICLE{Hill1986,
       author = {{Hill}, R.~J. and {Lawrence}, R.~S.},
        title = "{Refractive index of water vapor in infrared windows}",
      journal = {Infrared Physics},
         year = "1986",
        month = "Nov",
       volume = {26},
        pages = {371-376},
          doi = {10.1016/0020-0891(86)90060-6},
       adsurl = {https://ui.adsabs.harvard.edu/\#abs/1986InfPh..26..371H}
}
\bibliographystyle{aasjournal}



\appendix

\section{Red noise and Non-linearity}\label{sec:nonlinearity}

The white light curve exhibits additional structured red noise at  1-20 minute timescales, as discussed in Subsection \ref{subsub:wlc-fit} and shown in Fig. \ref{fig:wlc_variance}. The spectral light curves similarly have additional red noise which should be taken into account in the transit depth uncertainty, since a poorly-placed red noise ``wave" may bias the inferred transit depth. The systematic red noise level is computed by binning the spectral light curve residuals at 1,000 bin widths between 2 seconds and 60 minutes, extrapolating the 1/$\sqrt{N}$ white noise level from the standard deviation of the unbinned residuals, and computing the median excess noise above the white noise scaling law at 10-60 minute timescales. We repeat this exercise for our ``low", ``medium", and ``high" resolution spectral light curves for both visits, and estimate more realistic transit depth uncertainties for both planets by adding the noise term in quadrature with the fitted random uncertainties. In both visits, we find that the excess red noise is most detectable in the ``low" resolution spectra (since the wide bins result in a higher binned SNR), with maxima in the 0.5-1 $\mu$m channels, which retains residual chromatic variability related to the flare, and in the 1.1-1.7 $\mu$m region, which is affected by non-linearity. We address the effects non-linearity in the next paragraph. We show both the formal transit depth uncertainties and the transit depth uncertainties with the calculated excess red noise in Fig. \ref{fig:red_noise_lores}. Beyond 2-2.5 $\mu$m, the formal transit depth uncertainties for planet h hover around 40 ppm in Visit 1, and 60 ppm in Visit 2, and show little to no excess red noise. The Visit 2 uncertainties are higher due to the mild fitting covariances between the transit depths of each planets, the flare, and the QPP sinusoid amplitude. Blueward of 2 $\mu$m, both visits show excess noise that increases the transit depth uncertainties by several tens of ppm, owing to the effects of non-linearity in the 1.1-1.7$\mu$m range, and the residual chromospheric flare activity in Visit 2, largely from the complex and long-lasting H$\alpha$ emission. The excess red-optical red noise in the much quieter Visit 1, however, is of unclear origin, and may point to subtle variability in the star, or occulted inhomogeneities or chromospheric activity. Regardless, the extra noise in both visits is taken into account in our subsequent analysis and interpretation, and we find that its inclusion does not significantly impact any of our scientific conclusions. Future observations of TRAPPIST-1 with NIRSpec PRISM with N = 5 groups per integration should consider these effects in their SNR estimates.

\begin{figure*}
    \centering
    \includegraphics[width=1\linewidth]{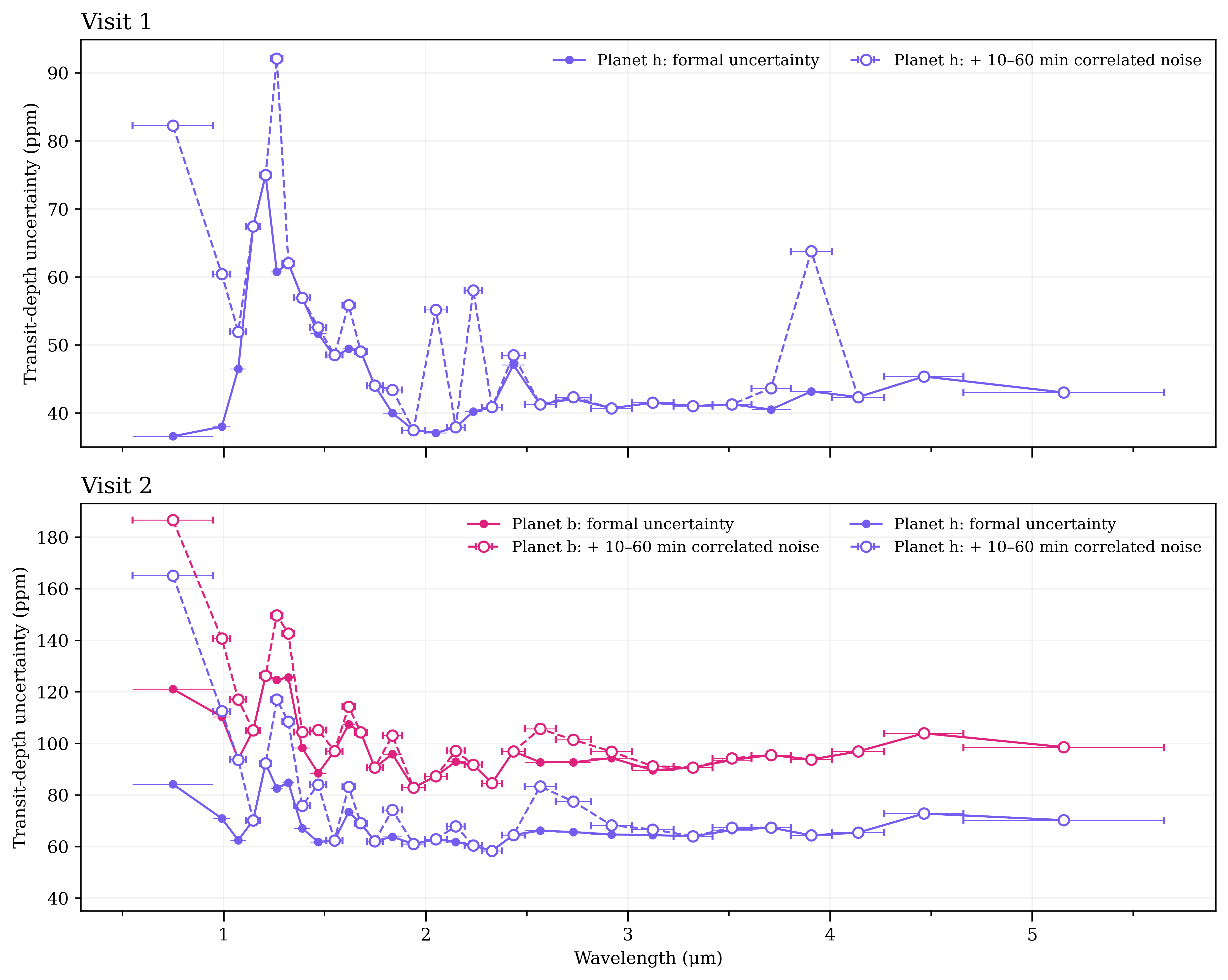}
    \caption{The transit depth uncertainties for the ``low" resolution reduction with (dashed lines) and without (solid lines) the effect of systematic red noise taken into account. The excess red noise is computed at the transit timescales, resulting in as much as 40 ppm of additional uncertainty in the red-optical channel of Visit 1, and as much as 80 ppm in the same channel for Visit 2, owing to the strong H$\alpha$ modulation in that visit. Additionally, excess noise is seen in the brightest regions of the detector, where the spectrum approaches detector non-linearity. These systematic uncertainties are propagated through the subsequent analysis.}
    \label{fig:red_noise_lores}
\end{figure*}

As discussed in Section \ref{sec:firefly-reduction}, we take measures to reduce the impact of non-linearity on our time series light curves by manually flagging the affected groups as ``saturated" in the raw data quality flag layers. Namely, pixels that approach 80$\%$ of nonlinearity at any group are manually marked this way, thereby excluding them from the up-the-ramp fitting. In the core of the saturated region at 1.2 $\mu$m, we use only the first two groups for count rate estimation, while less illuminated pixels use correspondingly more groups. This mitigates the effects of charge trapping, persistence, blooming, and other inter-pixel phenomena---which fall under the umbrella of the ``brighter-fatter effect" (BFE). BFE-related pathologies tend to arise in the non-linear regime, and result in blurring of the spectral trace along both the dispersion- and cross-dispersion axes. The excess red noise observed in the non-linear region suggests that non-linearity and saturation effects are present, so we quantify their impact on the measured transit depths in this subsection.

The majority of the flux in the non-linear regions (pixels $\sim$91-132, 1.0-1.7 $\mu$m) falls onto three pixel rows, rows 14-16, which are encompassed by our trace extraction region. Using the uncalibrated raw image data for the Visit 1 out-of-transit data, we fit ramp slopes to the raw counts in Groups 1--3, and
calculate the residual of every measured group relative to this fit, normalized by the expected total accumulated flux (shown in Fig. \ref{fig:nonlinearity_BFE}). The figure shows our manually-flagged saturation regions as vertical bands, whose shading opacity is proportional to the number of groups omitted from the ramp fits. The horizontal shaded band encapsulates $\pm2\%$. The figure shows that, when only the first three groups are used (everywhere except the red banded area), the in-row flux residuals never exceed 3$\%$, with typical values ranging from 1-2$\%$. In each row of pixels, the third group has the lowest residual flux relative to the total integrated stellar spectrum. Groups 4 and 5 show significant departures on the order of tens of percent, with the central trace pixel row losing flux to its neighboring rows with progressing group number. This is consistent with the BFE and detector non-linearity. The strongest departures occur within the shaded regions, which we manually flag as saturated and do not include in the ramp fitting stage. Consequently, these reads do not contribute to the science ramp slopes used for spectral extraction, and only result in minor degraded photometric precision, as seen in Fig. \ref{fig:red_noise_lores}. We find that the net impact of non-linearity in the saturated regions at the pixel-scale is confined to the 3$\%$-level, reflecting the maximum ramp flux residuals of the pixel rows surrounding the saturated core of the spectral trace. This is consistent with a JWST NIRSpec-BOTS technical report that found that a 1$\%$ uncertainty in the nonlinearity near saturation results in at most a 10 ppm bias in the transit depth \citep{Regan2023}. Therefore, we estimate that our reported transit depths in the saturated region are biased by no more than 30 ppm, which is well accounted for by our reported random and systematic uncertainties of 60 to 120 ppm.

\begin{figure*}
    \centering
    \includegraphics[width=0.8\linewidth]{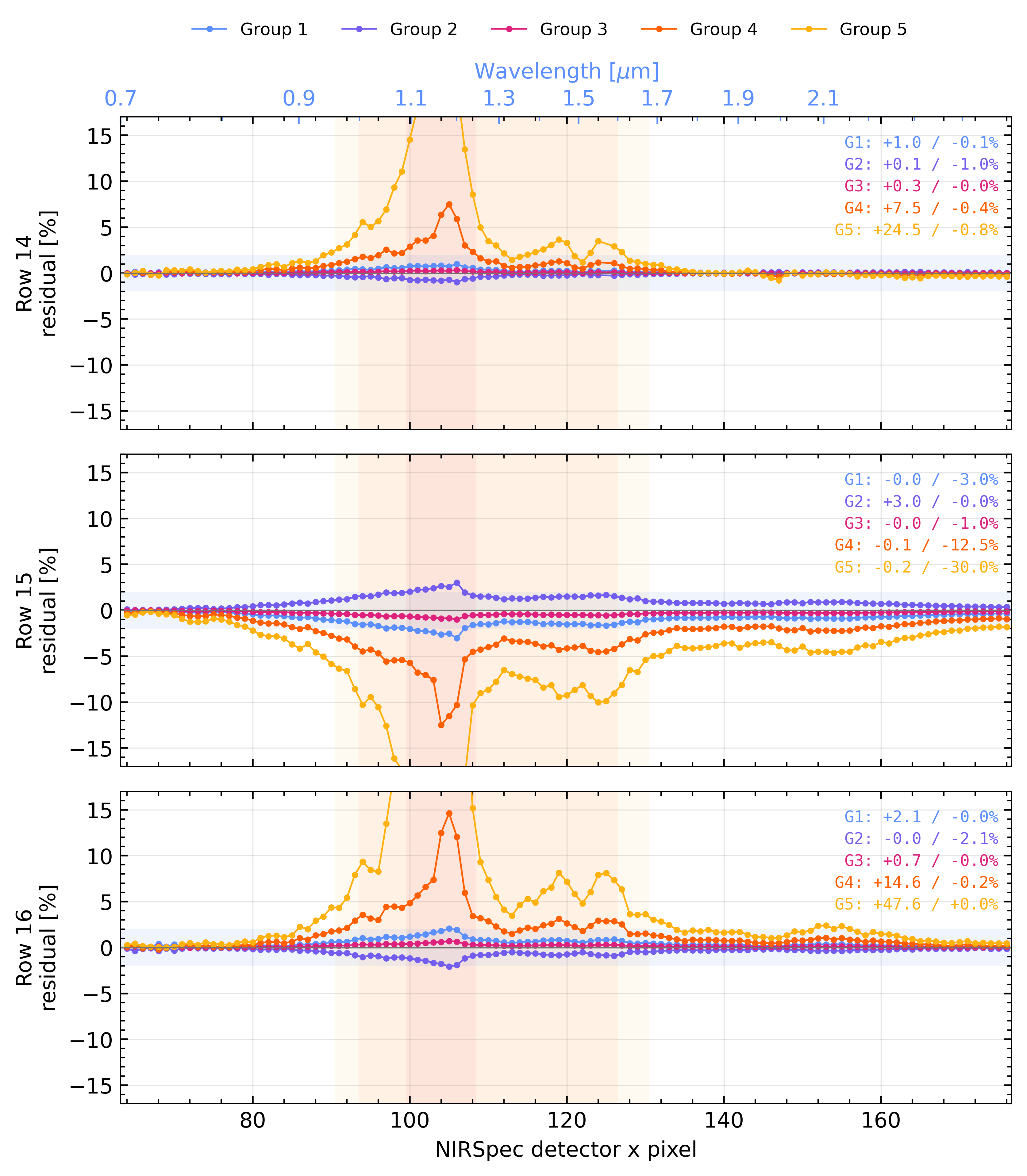}
    \caption{Median out-of-transit ramp residuals relative to linear fits to Groups 1–3 for the saturated region, shown for the central row of trace pixels and its directly adjacent neighbor rows. Residuals are shown as a percentage of the expected total accumulated signal. The gray horizontal band marks $\pm2\%$, while the colored vertical regions indicate the detector columns in which the corresponding groups were manually flagged as saturated (red band indicates we only used Groups 1 and 2, orange band indicates we used Groups 1--3, yellow means we used Groups 1--4).}
    \label{fig:nonlinearity_BFE}
\end{figure*}

\section{Additional Data Reduction and Analysis Tables}\label{tdepthtable}

We present fitted and fixed parameters for the \texttt{Eureka!} white light curve analysis in Table \ref{tab:wlc_fits_eureka}.

We present \texttt{FIREFly} transit depths and the limb darkening parameter, $q_1$, as a function of wavelength for both visits in Tables \ref{tab:transit_depths_ppm1} and \ref{tab:transit_depths_ppm2}.

\begin{table*}[ht!]
    \centering
    \begin{tabular}{cccccccc} \hline
Parameter & Description & Units & \multicolumn{2}{c}{Value} & Visit & Prior \\ \\ \cline{4-5}
 & & & Planet b & Planet h & \\ \hline

\textit{Fixed parameters} \\ 

$P$ & orbital period & days & 1.510826  & 18.772866 & \nodata &fixed\\

$e$ & eccentricity &  & 0 & 0 & \nodata & fixed\\

\hline
\textit{Fitted parameters} \\

$T_0$ & transit center time & BJD$_\mathrm{TDB}$ & 289.884953(9) & 289.887449(7) & 2 & \(\mathcal{N}(T_{0,\rm pred},\,0.10)\)\\
 & & +2460000 & - & 139.74926(7) & 1 &\\

$a/R_\star$ & scaled semi-major axis &  & 19.092 $\pm$ 0.134 & 103.539 $\pm$ 1.353 & 2 & \textit{b: }\(\mathcal{N}(19.0,\,10.0)\) \\
 & &  & - & 102.266 $\pm$ 1.144 & 1 &\textit{h: }\(\mathcal{N}(103.0,\,10.0)\) \\

$i$ & orbital inclination & degrees & 89.736 $\pm$ 0.050 & 89.719 $\pm$ 0.014 & 2 & \textit{b: }\(\mathcal{N}(89.8,0.25)\)\\
 & &  & - & 89.697 $\pm$ 0.012 & 1 &\textit{h: }\(\mathcal{N}(89.8,0.25)\)\\ 

 $R_{\mathrm{p}}/R_{\star}$ & radius ratio &  & 0.0869 $\pm$ 0.0002 & 0.0611 $\pm$ 0.0003 & 2 & \textit{b: }\(\mathcal{N}(0.086,\,0.03)\)    \\
 & &  & - & 0.0594 $\pm$ 0.0001 & 1 &\textit{h: }\(\mathcal{N}(0.059,\,0.03)\) \\

 \hline
\textit{Inferred parameters} \\

$R_{\mathrm{p}}$ & radius & km & 7213 $\pm$ 19(60) & 5063 $\pm$ 25(42) & 2 &\\
 & &  & - & 4930 $\pm$ 8(41) & 1 &\\

 $\delta$ & transit depth & $\%$ & 0.755 $\pm$ 0.003 & 0.373 $\pm$ 0.004 & 2 &\\
 & &  & - & 0.353 $\pm$ 0.001 & 1 &\\

 $q_1$ $\&$ $q_2$ & limb darkening &  & \multicolumn{2}{c}{0.0510 $\&$ 0.4085} & 2 &\\
 &  coefficients &  & \multicolumn{2}{c}{0.0407 $\&$ 0.4093} & 1 &\\

\hline
\\

    \end{tabular}
    \footnotesize{}
    \caption{Fixed, best-fit (with 1$\sigma$ uncertainties given in parentheses), and inferred system parameters from each visit. Fitted parameters come from \texttt{Eureka!} white light curve results. Stellar limb darkening coefficients are printed centrally between the columns for planetary parameter values. }
    \label{tab:wlc_fits_eureka}
\end{table*}

\begin{table}[b!]
    \centering
    \begin{tabular}{cccc}
    \toprule
    $\lambda_{\rm cen}$ ($\mu$m) & $\Delta\lambda$ ($\mu$m) & $\delta_p^h$ (ppm) & $q_1$ \\
    \midrule
    0.75 & 0.200 & 3676 $\pm$ 37 & 0.487 $\pm$ 0.045 \\
    0.99 & 0.042 & 3524 $\pm$ 38 & 0.305 $\pm$ 0.043 \\
    1.07 & 0.039 & 3442 $\pm$ 47 & 0.343 $\pm$ 0.053 \\
    1.15 & 0.034 & 3342 $\pm$ 67 & 0.585 $\pm$ 0.094 \\
    1.21 & 0.027 & 3359 $\pm$ 75 & 0.202 $\pm$ 0.072 \\
    1.26 & 0.028 & 3501 $\pm$ 61 & 0.423 $\pm$ 0.071 \\
    1.32 & 0.029 & 3493 $\pm$ 62 & 0.393 $\pm$ 0.073 \\
    1.39 & 0.039 & 3382 $\pm$ 57 & 0.388 $\pm$ 0.068 \\
    1.47 & 0.040 & 3307 $\pm$ 52 & 0.314 $\pm$ 0.059 \\
    1.55 & 0.040 & 3303 $\pm$ 48 & 0.228 $\pm$ 0.052 \\
    1.62 & 0.030 & 3355 $\pm$ 49 & 0.374 $\pm$ 0.061 \\
    1.68 & 0.030 & 3440 $\pm$ 49 & 0.365 $\pm$ 0.059 \\
    1.75 & 0.039 & 3393 $\pm$ 44 & 0.260 $\pm$ 0.046 \\
    1.84 & 0.048 & 3331 $\pm$ 40 & 0.328 $\pm$ 0.050 \\
    1.94 & 0.056 & 3346 $\pm$ 38 & 0.309 $\pm$ 0.043 \\
    2.05 & 0.054 & 3260 $\pm$ 37 & 0.223 $\pm$ 0.038 \\
    2.15 & 0.044 & 3351 $\pm$ 38 & 0.209 $\pm$ 0.038 \\
    2.24 & 0.043 & 3363 $\pm$ 40 & 0.230 $\pm$ 0.042 \\
    2.33 & 0.050 & 3311 $\pm$ 41 & 0.278 $\pm$ 0.046 \\
    2.43 & 0.056 & 3320 $\pm$ 47 & 0.225 $\pm$ 0.046 \\
    2.57 & 0.076 & 3391 $\pm$ 41 & 0.280 $\pm$ 0.044 \\
    2.73 & 0.087 & 3443 $\pm$ 42 & 0.146 $\pm$ 0.035 \\
    2.92 & 0.102 & 3395 $\pm$ 41 & 0.153 $\pm$ 0.035 \\
    3.12 & 0.102 & 3399 $\pm$ 42 & 0.148 $\pm$ 0.035 \\
    3.32 & 0.096 & 3420 $\pm$ 41 & 0.106 $\pm$ 0.029 \\
    3.51 & 0.096 & 3492 $\pm$ 41 & 0.142 $\pm$ 0.033 \\
    3.71 & 0.097 & 3439 $\pm$ 41 & 0.096 $\pm$ 0.028 \\
    3.91 & 0.102 & 3458 $\pm$ 43 & 0.089 $\pm$ 0.029 \\
    4.14 & 0.130 & 3428 $\pm$ 42 & 0.164 $\pm$ 0.037 \\
    4.46 & 0.195 & 3473 $\pm$ 45 & 0.077 $\pm$ 0.028 \\
    5.16 & 0.497 & 3402 $\pm$ 43 & 0.078 $\pm$ 0.027 \\
    \bottomrule
    \end{tabular}
    \caption{\texttt{FIREFly} Visit 1 transit depths ($\delta_p$) in ppm for TRAPPIST-1 h and b, and the limb darkening parameter $q_1$, as a function of wavelength.}
    \label{tab:transit_depths_ppm1}
\end{table}

\begin{table}[b!]
    \centering
    \begin{tabular}{ccccc}
    \toprule
    $\lambda_{\rm cen}$ ($\mu$m) & $\Delta\lambda$ & $\delta_p^h$ (ppm) & $\delta_p^b$ (ppm) & $q_1$ \\
    \midrule
    0.75 & 0.2 & 3689 $\pm$ 84 & 7663 $\pm$ 121 & 0.545 $\pm$ 0.043 \\
    0.99 & 0.042 & 3503 $\pm$ 71 & 7415 $\pm$ 110 & 0.493 $\pm$ 0.041 \\
    1.07 & 0.039 & 3578 $\pm$ 62 & 7365 $\pm$ 94  & 0.368 $\pm$ 0.032 \\
    1.15 & 0.034 & 3607 $\pm$ 70 & 7259 $\pm$ 105 & 0.397 $\pm$ 0.037 \\
    1.21 & 0.027 & 3426 $\pm$ 92 & 7519 $\pm$ 126 & 0.273 $\pm$ 0.039 \\
    1.26 & 0.028 & 3552 $\pm$ 83 & 7456 $\pm$ 125 & 0.323 $\pm$ 0.040 \\
    1.32 & 0.029 & 3571 $\pm$ 85 & 7216 $\pm$ 126 & 0.377 $\pm$ 0.042 \\
    1.39 & 0.039 & 3453 $\pm$ 67 & 7415 $\pm$ 98  & 0.466 $\pm$ 0.037 \\
    1.47 & 0.040 & 3658 $\pm$ 62 & 7315 $\pm$ 88  & 0.393 $\pm$ 0.032 \\
    1.55 & 0.040 & 3544 $\pm$ 62 & 7393 $\pm$ 97  & 0.341 $\pm$ 0.030 \\
    1.62 & 0.030 & 3174 $\pm$ 73 & 6919 $\pm$ 107 & 0.331 $\pm$ 0.039 \\
    1.68 & 0.030 & 3560 $\pm$ 69 & 7322 $\pm$ 104 & 0.253 $\pm$ 0.031 \\
    1.75 & 0.039 & 3581 $\pm$ 62 & 7650 $\pm$ 91  & 0.227 $\pm$ 0.025 \\
    1.84 & 0.048 & 3548 $\pm$ 64 & 7429 $\pm$ 96  & 0.339 $\pm$ 0.029 \\
    1.94 & 0.056 & 3583 $\pm$ 61 & 7376 $\pm$ 83  & 0.313 $\pm$ 0.028 \\
    2.05 & 0.054 & 3593 $\pm$ 63 & 7388 $\pm$ 87  & 0.211 $\pm$ 0.025 \\
    2.15 & 0.044 & 3594 $\pm$ 62 & 7423 $\pm$ 93  & 0.221 $\pm$ 0.027 \\
    2.24 & 0.043 & 3590 $\pm$ 60 & 7384 $\pm$ 92  & 0.174 $\pm$ 0.023 \\
    2.33 & 0.050 & 3488 $\pm$ 58 & 7598 $\pm$ 85  & 0.160 $\pm$ 0.022 \\
    2.43 & 0.056 & 3572 $\pm$ 65 & 7391 $\pm$ 97  & 0.222 $\pm$ 0.027 \\
    2.57 & 0.076 & 3491 $\pm$ 66 & 7545 $\pm$ 93  & 0.217 $\pm$ 0.027 \\
    2.73 & 0.087 & 3534 $\pm$ 66 & 7492 $\pm$ 94  & 0.155 $\pm$ 0.022 \\
    2.92 & 0.102 & 3435 $\pm$ 65 & 7600 $\pm$ 94  & 0.137 $\pm$ 0.021 \\
    3.12 & 0.102 & 3496 $\pm$ 64 & 7600 $\pm$ 90  & 0.096 $\pm$ 0.018 \\
    3.32 & 0.096 & 3557 $\pm$ 64 & 7371 $\pm$ 91  & 0.137 $\pm$ 0.022 \\
    3.51 & 0.096 & 3558 $\pm$ 66 & 7465 $\pm$ 94  & 0.092 $\pm$ 0.018 \\
    3.71 & 0.097 & 3555 $\pm$ 67 & 7298 $\pm$ 96  & 0.066 $\pm$ 0.016 \\
    3.91 & 0.102 & 3547 $\pm$ 64 & 7553 $\pm$ 94  & 0.108 $\pm$ 0.021 \\
    4.14 & 0.130 & 3523 $\pm$ 65 & 7385 $\pm$ 97  & 0.084 $\pm$ 0.019 \\
    4.46 & 0.195 & 3493 $\pm$ 73 & 7405 $\pm$ 104 & 0.066 $\pm$ 0.017 \\
    5.16 & 0.497 & 3567 $\pm$ 70 & 7357 $\pm$ 99  & 0.066 $\pm$ 0.017 \\
    \bottomrule
    \end{tabular}
    \caption{\texttt{FIREFly} Visit 2 transit depths ($\delta_p$) in ppm for TRAPPIST-1 h and b, and the limb darkening parameter $q_1$, as a function of wavelength.}
    \label{tab:transit_depths_ppm2}
\end{table}

\section{Limb Darkening Considerations and Correlations Potentially Affecting Transit Depths}\label{LDconsid}

An exoplanet's transmission spectrum is sensitive to the treatment of the wavelength-dependent stellar limb darkening coefficients, which directly affect the inferred transit depths. For each visit, we iteratively test the effects of fixing versus freeing them for the three different binning resolutions. Given that the spectral LD coefficients for TRAPPIST-1 are unknown, deviate somewhat from model expectations, may be resolution dependent, and are conceivably variable due to the star's evolving inhomogeneities, we elect to fit for them rather than fixing them to an assumed value. This has the effect of increasing the transit depth uncertainties relative to fits where the LDs are fixed to model values. In the case of Visit 2, however, the deep and short transit of planet b allows for a simultaneous high-SNR constraint of the spectral LD profile, which is helpful in breaking the degeneracy with planet h's transit spectrum. Furthermore, the fortuitous transit of b also diminishes the confusion between the post-flare oscillation and both planets' transit properties. However, since the planets' impact parameters are measured to be different by $\sim$0.25, they sample different transit chords on the stellar photosphere (Figure \ref{fig:T1_LD_true}), which may result in significant differences in inferred parameters due to plausible small-scale inhomogeneities such as banding. Future studies combining several epochs of PRISM transit data will grant better clarity on the ideal procedures for characterizing transits in this system. In the meantime, we use \texttt{FIREFLy} to test various combinations of choices on fixing versus freeing the LDCs, and for Visit 2, the flare and oscillation parameters.

\begin{figure}[b!]
    \centering
    \includegraphics[width=0.3\linewidth]{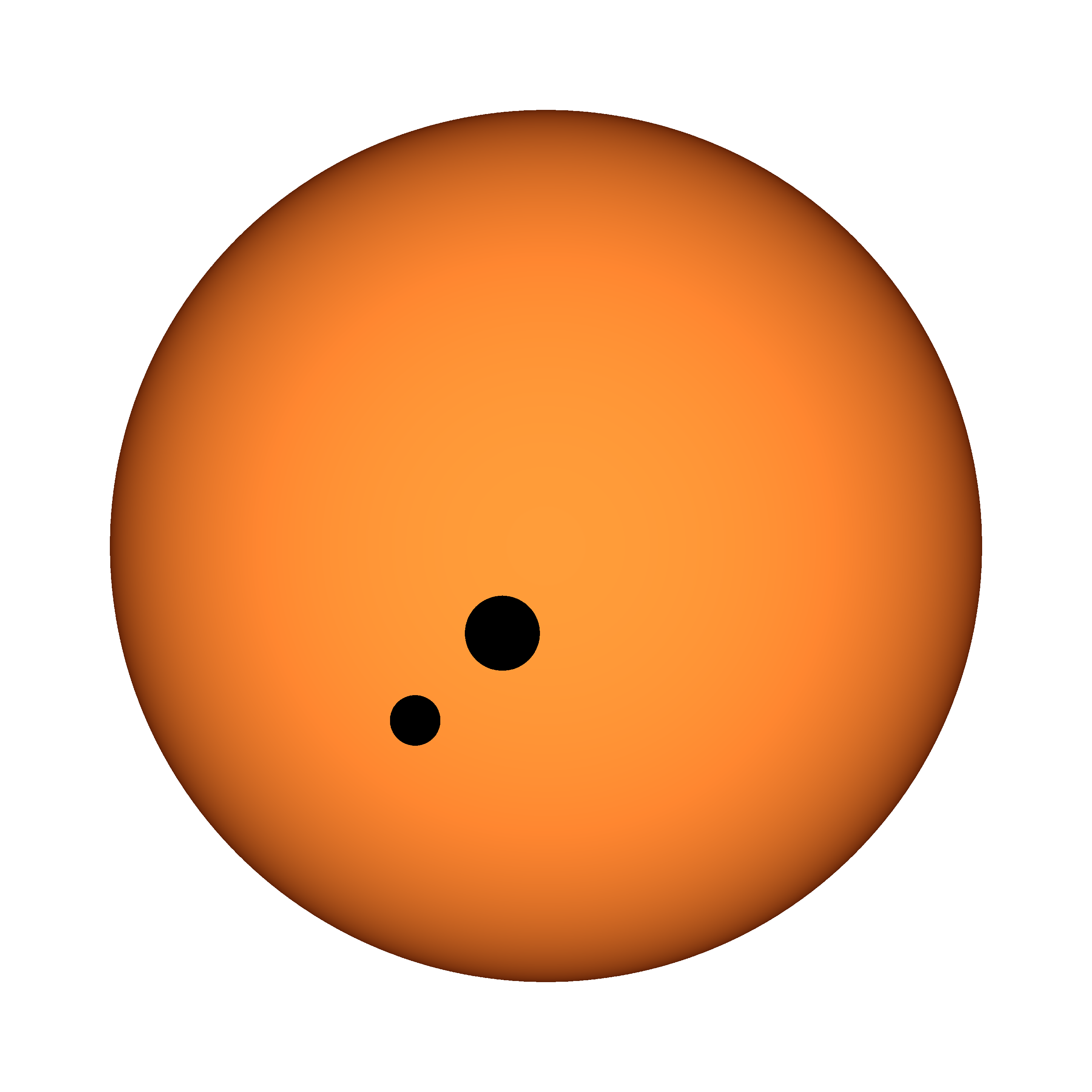}
    \caption{A true-color visualization of TRAPPIST-1 being transited by planets b and h, based on an extrapolation of our measured optical limb darkening spectrum and best-fit planetary and orbital parameters. The color is obtained from true empirical measurements of ultracool dwarfs \citep{Harre2021}. While the planets do not appear to directly occult large active regions, the actual star likely has light yellow and dark red patches of unknown size and distribution.}
    \label{fig:T1_LD_true}
\end{figure}

Figure \ref{fig:limbdarkening} compares the free LDC constraints on TRAPPIST-1 obtained from Visits 1 and 2 against constraints from Spitzer and PHOENIX stellar model expectations.  
Like our measurements, the PHOENIX LDCs show a declining trend with wavelength, and sharp features near the water absorption bands. However, fixing the LDCs to the PHOENIX values results in larger light curve fit residuals, as well as spurious deviations in the transit spectra on the order of 100 ppm. We therefore elect to fit rather than fix the LDCs. On the other hand, the choice of fixing, fitting, or entirely zeroing out the hour-long oscillation amplitude in Visit 2 does not significantly influence the recovered spectra of the planets at the 50 ppm level, nor the limb darkening coefficient. The lack of cross-talk is reassuring, suggesting that the curvature of the oscillation does not strongly bias the more sharply-defined planetary signals. Out of an abundance of caution, we proceed by freeing the wavelength-dependent QPP oscillation amplitude at all binning resolutions. Figure \ref{fig:QPP_cov} shows the covariance between the QPP amplitude ($A_\mathrm{QPP}$), the limb darkening term $q_1$, and each planet's transit depth, at three representative wavelength channels, alongside their respective light curve fits. The QPP is visually well-fit, and its correlations with $q_1$ and the transit depths are weaker than the covariance between the two transit depths themselves. These well-sampled covariances indicate that freeing $A_\mathrm{QPP}$ is well motivated and that the reported uncertainties appropriately capture the moderate parameter correlations. Overall, the Visit 2 low-resolution fits do not appear to be significantly biased by parameter crosstalk, and importantly, the possible post-flare oscillation does not bias the transit spectra of either planet. The low-resolution spectrum of the QPP amplitude is shown in Fig. \ref{fig:QPP_flux}. It shows a strong wavelength dependence that correlates with the calibrated flux of the star.

\begin{figure*}
    \centering
    \includegraphics[width=0.6\linewidth]{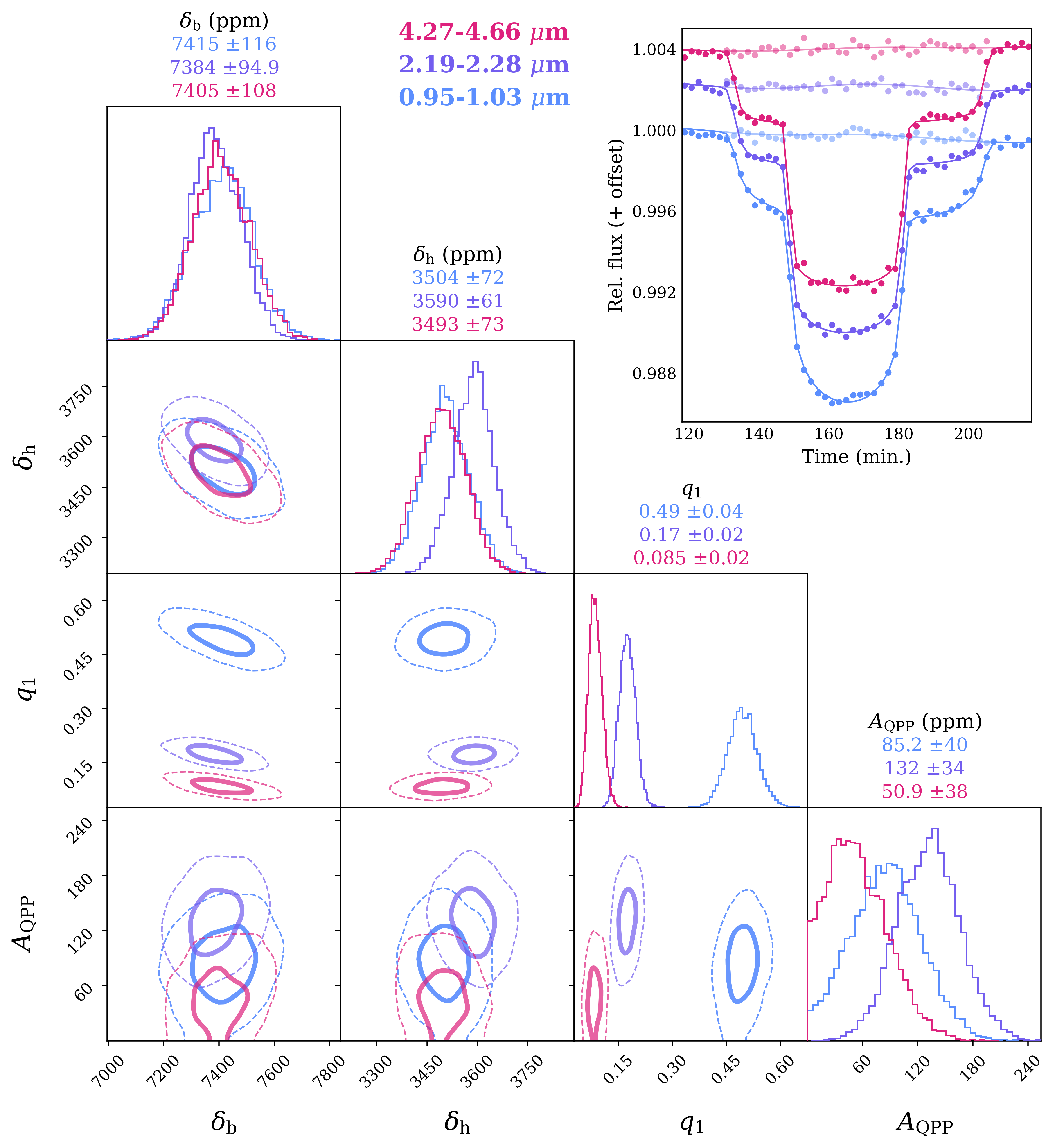}
    \caption{Corner plot showing the posterior distributions of 3 representative wavelength channels spanning PRISM in the Visit 2 low resolution spectral light curves. Upper right panel shows the 2-minute cadence binned spectrophotometry overplotted with the best-fit model, and the best-fit QPP model. The lack of trends in transit depth versus the QPP amplitude ($A_{\rm QPP}$), the transit depth of planet b ($\delta_{\rm b}$), and the limb darkening coefficient ($q_1$) suggest that our spectra are not biased by the covariances between parameters.}
    \label{fig:QPP_cov}
\end{figure*}

\begin{figure}
    \centering
    \includegraphics[width=0.8\linewidth]{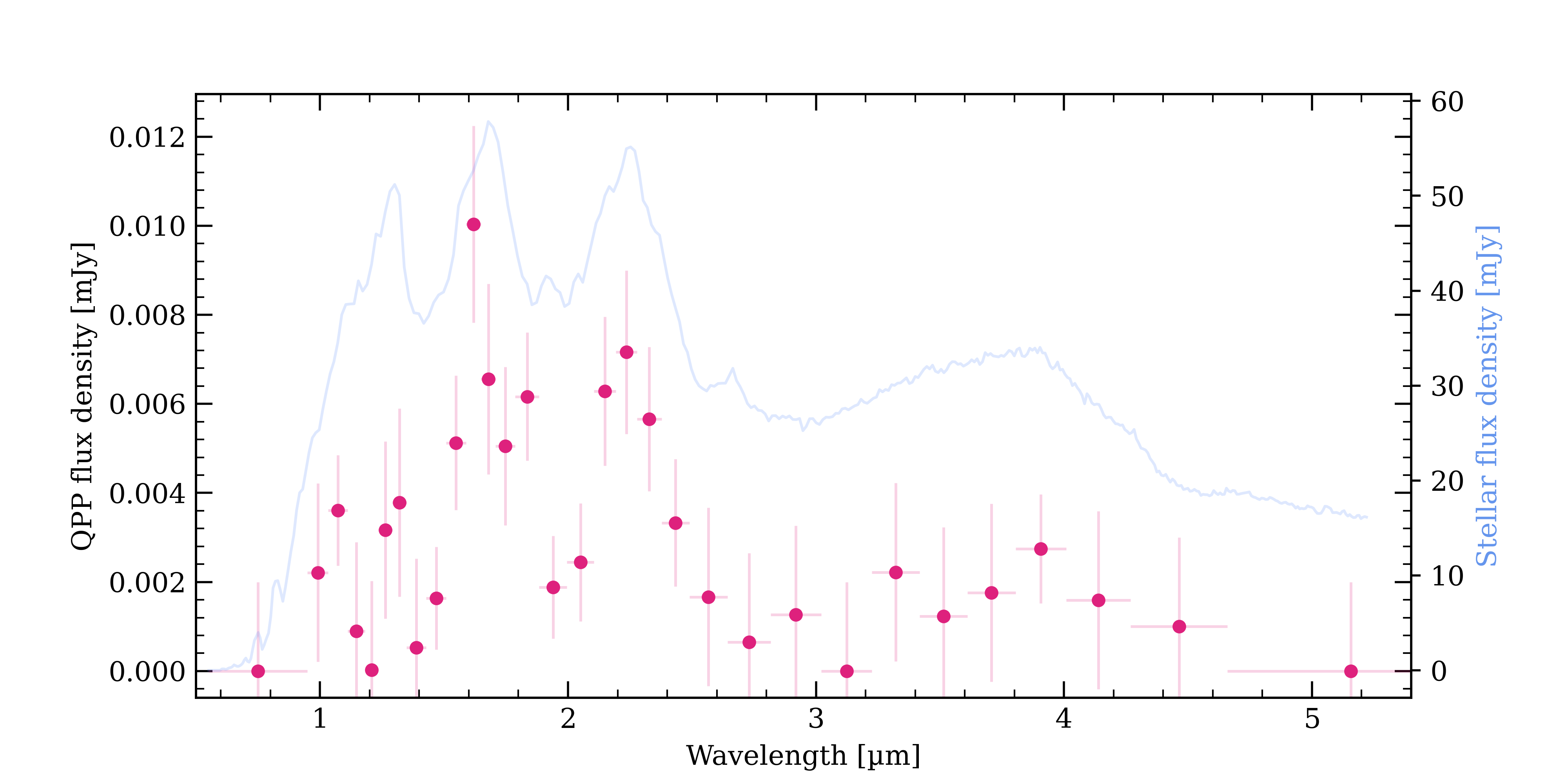}
    \caption{The low-resolution spectral flux density of the plausible QPP signal shows strong features that correlate with the overlaid stellar spectrum.}
    \label{fig:QPP_flux}
\end{figure}

Given the unique nature of the Visit 2 light curve, we study the strengths of the covariances between the fitted parameters to determine whether the transmission spectra are biased by spurious correlations. We evaluate the Pearson R correlation coefficient from the MCMC fit posterior chain of each spectroscopic channel in the low resolution \texttt{FIREFLy} reduction, as shown in Figures  \ref{fig:Visit2_corr} and \ref{fig:Visit1_corr} for Visits 2 and 1, respectively. We find that the transit depths of planets b and h correlate inversely at all wavelength channels with a coefficient of -0.53, indicating that the transit depth of planet h effectively toggles the baseline flux level ($f_0$) surrounding planet b's transit---i.e., a deeper h transit depth is compensated by a shallower b depth. Similarly, the transit depth of planet b is correlated with the limb darkening parameter $q_1$ with a coefficient of -0.67, establishing an indirect covariance relationship with planet h's transit depths. Interestingly, the QPP amplitude term only weakly correlates with any transit parameters, with the strongest correlation of R = -0.2 shared with $q_1$. The remaining significant correlations are due to trivial degeneracies between the flare parameters and the baseline levels and their slopes. The flare parameters do not show significant correlations with the transit depths. Since our recovered transit spectra are both statistically flat, and since the limb darkening coefficients are not drastically different between visits, we conclude that neither Cov($\delta_b$, $\delta_h$) nor Cov($\delta_b$, $q_1$) are significantly shaping the recovered transmission spectra of either planet. This claim is bolstered by our \texttt{FIREFLy} tests, where we alternate between freeing and fixing $q_1$ and $A_\mathrm{QPP}$, finding only small $<1-\sigma$ shifts in the transit depths. 

\begin{figure}
    \centering
    \includegraphics[width=.6\linewidth]{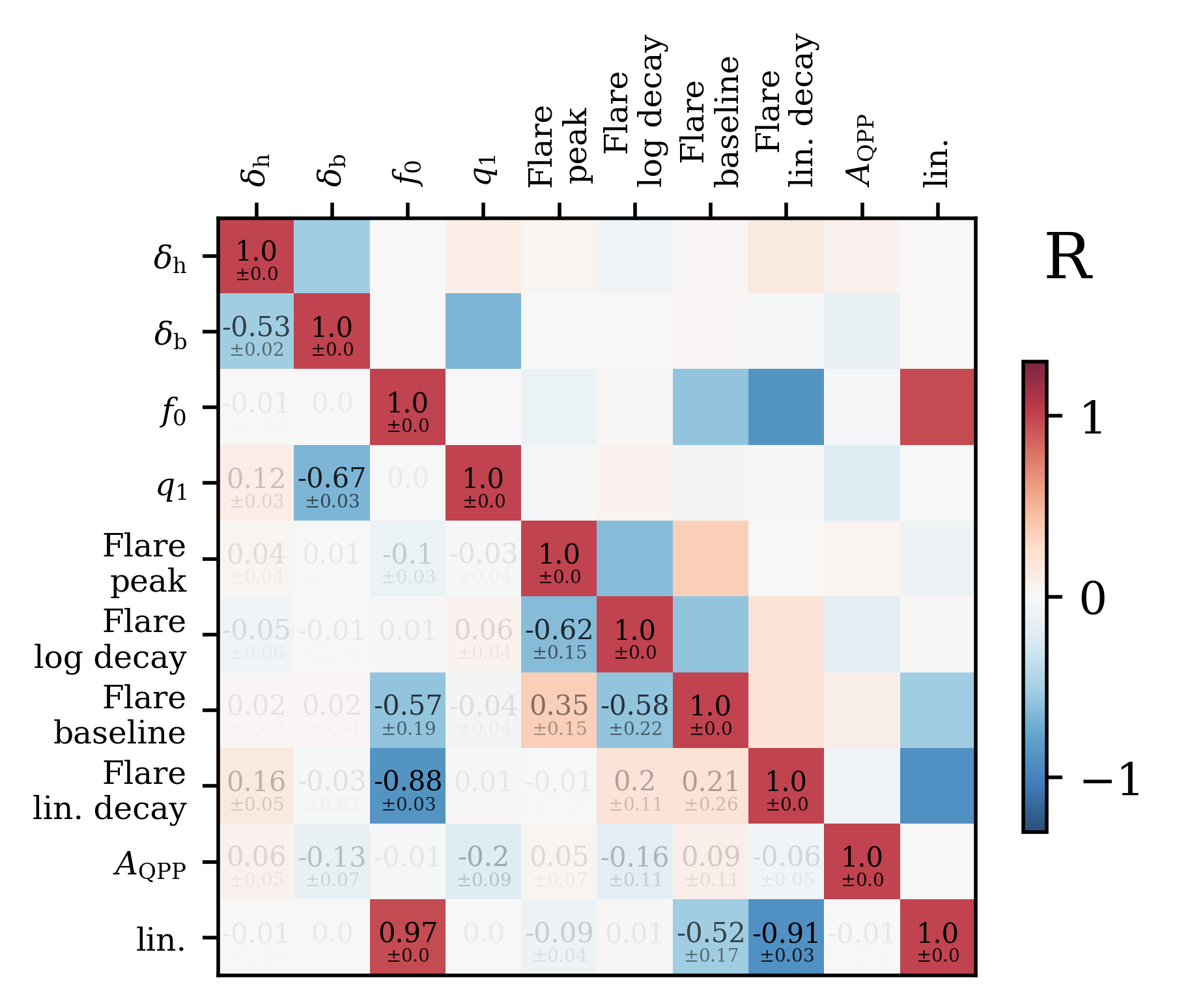}
    \caption{The Pearson-R correlation matrix of all fitted parameters averaged over the 30 spectroscopic channels of the Visit 2 low resolution reduction. Correlation significance is represented by the color and opacity of each cell, and the 1-$\sigma$ standard deviations of the coefficients in wavelength are faintly shown. Parameters are defined as follows: $\delta_{b,h}$ are the transit depths of planets b and h, $f_0$ is the baseline flux, $q_1$ is the limb darkening coefficient, $A_\mathrm{QPP}$ is the amplitude of the QPP, and lin. is the global linear systematic trend. The flare parameters are described in Eq. \ref{eq:flare}}.
    \label{fig:Visit2_corr}
\end{figure}

\begin{figure}
    \centering
    \includegraphics[width=0.5\linewidth]{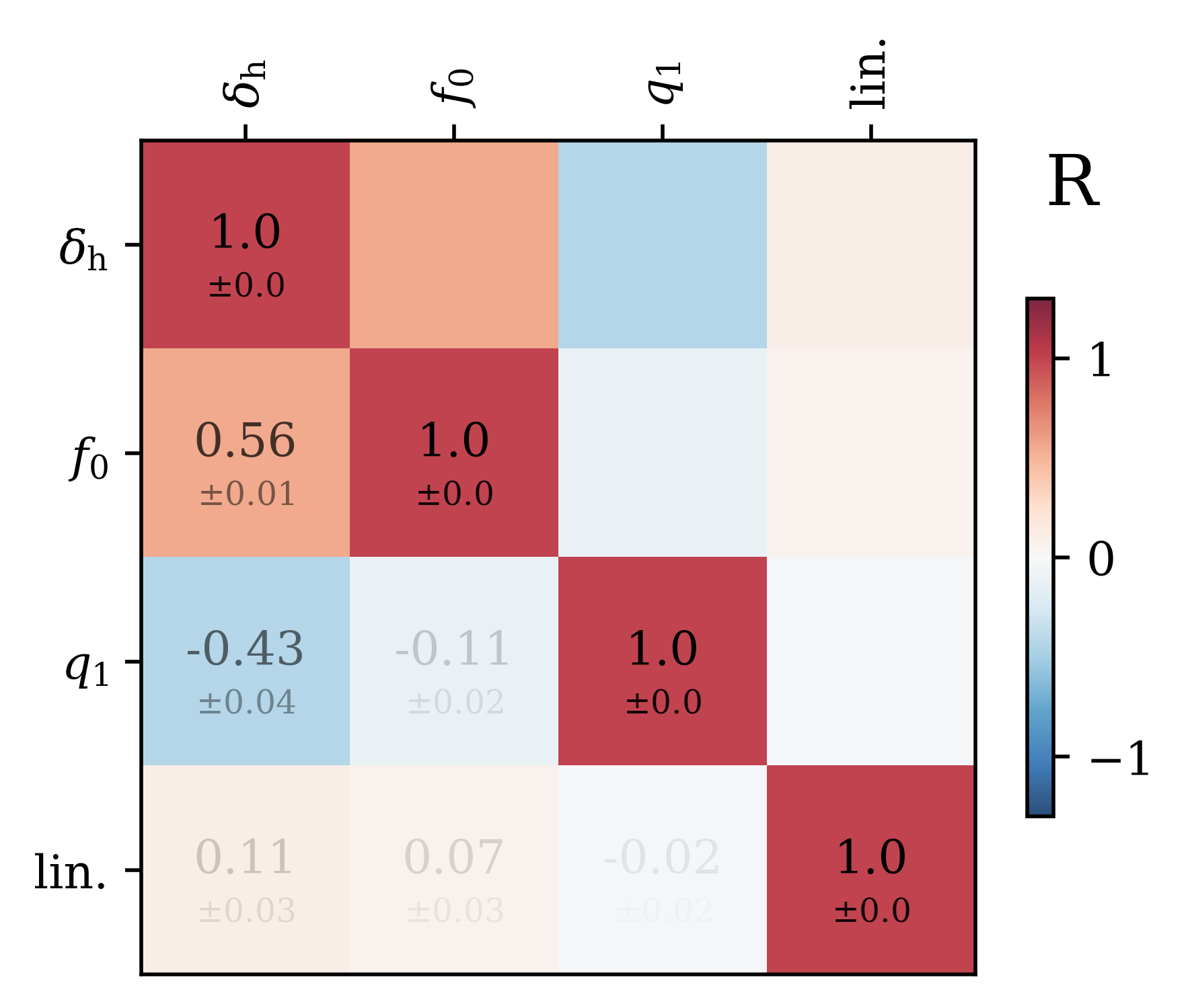}
    \caption{The same Pearson-R correlation matrix for Visit 1 is much simpler. As expected, some correlation relates the transit depth with the limb darkening term $q_1$, but to a larger extent than Visit 2 due to the lack of a second simultaneous transit.}
    \label{fig:Visit1_corr}
\end{figure}

\section{Chromospheric Variability} \label{sec:KOSMOS}



TRAPPIST-1 has prominently variable chromospheric emission lines. We observe TRAPPIST-1 in the 5 nights surrounding the second JWST visit (December 10--14) using the medium-resolution optical spectrograph KOSMOS mounted on the APO 3.5-meter telescope. We center the wide 4.5'$\times$7.1" slit on TRAPPIST-1 and the nearby bright reference star UCAC4 425-132254 (1.85' away), and ensure minimal slit-losses. 

We expose on the targets nightly with a handful of 2-6 minute exposure times, averaging 30 minutes of exposure time per night. We use 2x column binning along the cross-dispersion axis to decrease the readout time to $\sim$30 s. The exposures alternate between the red and blue grism dispersers (380-660 and 560-940 nm, respectively) in order to redundantly capture the 656.3 nm H$\alpha$ emission line and to build up the full SED. Each exposure yields a seeing-dependent spectral resolution of $\sim$2000, with a typical per-pixel SNR of $\sim$50 near 600 nm, and below 1 blueward of 500 nm. We observe the bright (V = 11.5) white dwarf standard star Feige 110 for flux calibration, using the ESO X-Shooter reference spectrum \citep{Moehler2014}\footnote{https://www.eso.org/sci/observing/tools/standards/spectra/feige110.html}. The star is 3.3 degrees separated from TRAPPIST-1 with a similar airmass at the time of observation, meaning it samples a similar instance of telluric contamination. 

We obtained He/Ne/Ar wavelength calibration spectra before and after each night, and used the white dwarf's prominent absorption lines to obtain corrections to the resulting wavelength solution with a low-order polynomial fit. To remove the $\sim$30-count herringbone noise above the bias, we apply a custom row-by-row FFT subtraction algorithm on the non-illuminated detector regions. This reduces the dominant noise mode, though high-frequency structure persists, and is prominent in the faint blue end of the spectrum. For both amplifier regions, we perform a 1D Fourier transform of the unilluminated regions at each row, subtracting a sinusoid at the best frequency, amplitude, and phase of the noise. This technique removes much of the noise, but some high frequency noise persists in our spectra, and future work should use longer exposures or attempt a 2D FFT solution. To extract spectra of TRAPPIST-1 and the reference star, we first greatly bin the spectral images along the dispersion axis to capture the position and curvature of each faint trace. The spectral trace is fitted by a Gaussian profile at each row, and the x-position of the trace is recorded. We use a smoothed low order polynomial fit to the trace centers to define our flux extraction regions for each star. The stellar spectral count levels are extracted at each row, with the extraction width equaling approximately 2 FWHM to account for the strong night-to-night seeing variations. The telluric background fluxes are subtracted, but we do not correct for the seeing-dependent spectral resolution changes. We use the heavily smoothed flux-to-counts calibration curve derived from Feige 110 to perform absolute flux calibration on TRAPPIST-1.

Each extracted KOSMOS spectrum shows a prominent and variable 6562 \AA\ H$\alpha$ emission peak with SNR $\sim$100, and a much more subtle SNR $\sim$10 4861 \AA\ H$\beta$ peak on nights 2, 3, and 4 (Fig. \ref{fig:KOSMOS_PRISM}). No other chromospheric indicators are obvious in the data. We bin the stellar spectra by 3 pixels around each chromospheric line to average over the residual detector noise, and fit a Gaussian profile to the peak with a first order polynomial pseudocontinuum baseline. We use the Gaussian fit parameters to calculate the best-fit area under the curve, accounting for the numerical fit uncertainties. In this process, we correct for slight 10 \AA\ wavelength calibration shifts from night to night by leaving the center of the Gaussian as a free parameter. We repeat this exercise for all spectral images on the red and blue dispersers. Both chromospheric emission lines have time-averaged equivalent widths of approximately -10, ranging from -4 \AA\ to -15 \AA\ from night to night. 

TRAPPIST-1 shows 500\% variability in both of the detected chromosphere lines, H$\alpha$ and H$\beta$, over the 5 nights surrounding Visit 2 (Fig. \ref{fig:Ha_EW} left panel). The H$\alpha$ variability is stronger than the 50-300\% amplitudes expected for typical M8 dwarfs on long and short timescales \citep{Lee2010, Kruse2010, Bell2012}. The H$\alpha$ equivalent width shows a possible factor of 3 decrease on Night 2, 5 hours before the Visit 2 PRISM time series, and a possible 30\% positive trend the following night, but these may be exaggerated somewhat by systematic differences between the dispersers in our estimation of the surrounding pseudocontinuum level. \cite{Lee2010} and \cite{Notsu2024} report similar changes on similar hour-long timescales for very active M dwarfs, and the latter work similarly finds that both hydrogen lines tend to activate by a similar degree. The PRISM Visit 2 flare in H$\alpha$ showed a structured afterglow that returned to the quiescent level within 2 hours. However, given PRISM's wide, 50 \AA\ wavelength bins, the line is unresolved, and is split among two pixel columns by the instrumental point spread function. The 6500-6560 \AA\ pixel shows a somewhat different flux profile to the adjacent 6560-6620 \AA\ bin (Fig. \ref{fig:Ha_EW} right panel), with the bluer pixel showing a stronger chromospheric component. While this may be indicative of blue wing asymmetry due to the flare's line-of-sight Doppler velocity component as has been observed at higher resolution for more active red dwarfs \citep[e.g.,][]{Notsu2024}, given the low resolution and unknown sub-pixel instrumental response, we cannot confidently make this attribution. Future studies of TRAPPIST-1 should focus on the changing activity indicators at high resolution to capture the velocities of ejected material during a flare, which may be on the order of hundreds of kilometers per second.

\begin{figure*}
    \centering
    \includegraphics[width=1\linewidth]{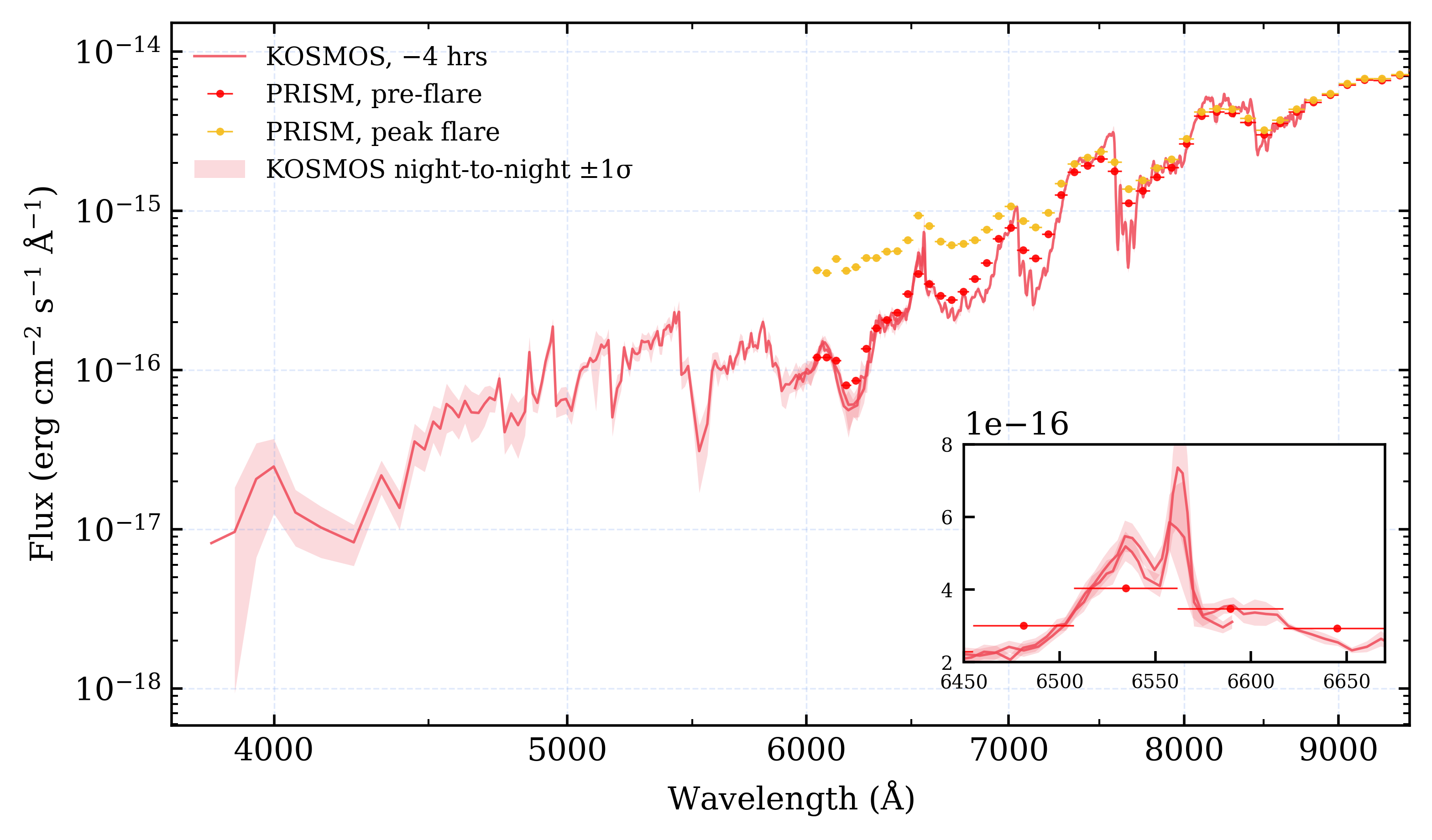}
    \caption{The flux-calibrated night-averaged KOSMOS spectra of TRAPPIST-1 taken with the Blue and Red detector channels (red lines; the shaded envelope indicates the minimum-to-maximum range across the five nights) compared to the flux-calibrated PRISM Visit 2 spectrum (red dots) obtained 4 hours later. Yellow dots show the calibrated PRISM spectrum during the flare, with a notable flux increase at wavelengths blueward of 8000 \AA. The chromospheric 6562 \AA\ H$\alpha$ and 4861 \AA\ H$\beta$ lines are prominently visible with similar equivalent widths. The noticeable difference in H$\alpha$ peak height between the Blue and Red detectors (see overlapping lines in figure inset) is the result of subtle differences in the spectral resolution between the two diffraction gratings, and does not impact the resulting equivalent width measurements.}
    \label{fig:KOSMOS_PRISM}
\end{figure*}


\begin{figure*}
    \centering
    \includegraphics[width=1\linewidth]{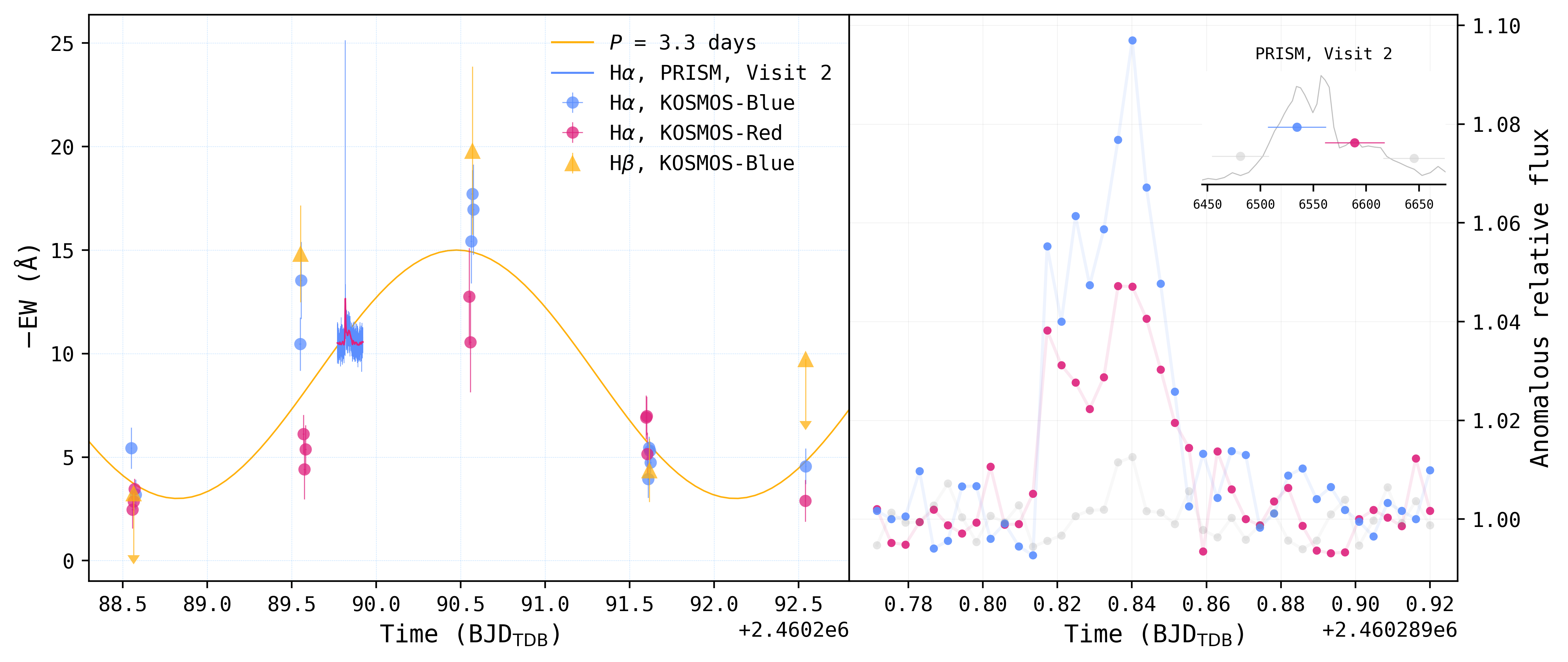}
    \caption{Left: the night-to-night chromospheric activity levels of TRAPPIST-1 obtained from our KOSMOS campaign (dots) and Visit 2 (thin lines) overlaid by a sinusoid with the star's 3.3-day rotational period. Both chromospheric indicators tend to align well with the 3.3 day signal, while the H$\alpha$ emission restored to quiescent levels shortly after the Visit 2 flare. Right: the flare-subtracted anomalous relative flux in the two PRISM pixels surrounding H$\alpha$ show significant post-flare brightening that returns to pre-flare levels within a few hours.}
    \label{fig:Ha_EW}
\end{figure*}

Over our 5-day baseline, the changing chromospheric activity levels of TRAPPIST-1 correlate more strongly with the 3.3-day rotation period than with the behavior of individual flares. If we take this campaign to be representative of the star's overall behavior, then this indicates that the hydrogen emission lines trace persistent active regions that concentrate in longitude. Interestingly, however, given the larger equivalent widths on the nights surrounding Visit 2, it is perhaps surprising that the planetary transit spectra show little to no inhomogeneities via the TLS effect. This suggests that chromospheric line variability may be decoupled from photospheric spot modulation---a sign that the magnetic configuration of the star has a non-trivial relationship with the active regions of the photosphere.

\section{Absolute Flux Calibration of the Stellar Spectrum}\label{sec:abscal}

In this Section, we detail the separate procedure to perform absolute flux calibration on the out-of-transit stellar spectrum for both visits using the same version of \texttt{FIREFly}. We begin with the raw Stage 0 uncal.fits files as downloaded from MAST. We ingested the files into FIREFly $\texttt{stage\_0\_to\_stage1.py}$ script, and initiated calibrations with the $\texttt{jwst}$ package.  We call the usual $\texttt{GroupScaleStep}$, $\texttt{DQInitStep}$, $\texttt{SaturationStep}$, and $\texttt{SuperBiasStep}$ functions, in that order. Then, we perform 1/$f$ amplifier noise destriping at the group stage using $\texttt{FIREFly\_roof\_mask\_step}$, which measures the out-of-trace median columnar count level to subtract the stripes and background flux. This step has been shown to reduce the white noise level of NIRSpec spectrophotometry. We then use the $\texttt{RefPixStep}$ to remove bias drift, the $\texttt{LinearityStep}$ to apply a pixel-level nonlinearity correction from the CRDS reference files, and the $\texttt{JumpStep}$ with a rejection threshold of 25 to remove outliers due to bad pixels and cosmic rays. Then we use the $\texttt{RampFitStep}$ to fit the corrected up-the-ramp reads to measure the pixel-level count rate, and the $\texttt{GainScaleStep}$ to apply the gain rescaling. These steps produce ramp-fitted and destriepd count-rate images in units of DN\,s$^{-1}$.

Then, we run the $\texttt{AssignWcsStep}$ and the $\texttt{Extract2dStep}$ to construct slit-level two-dimensional spectral products. The $\texttt{WavecorrStep}$ uses the exact position of the target in the slit to generate the final wavelength array. Then, we perform flat field correction using the $\texttt{FlatFieldStep}$ with the relevant CRDS context files. We run $\texttt{PhotomStep}$ to apply the JWST/CRDS photometric calibration and $\texttt{PixelReplaceStep}$ to replace flagged pixels. FIREFly reloads the calibrated intermediate products, combines the time series segments into a single data dictionary, and attaches an updated wavelength map. The resulting FIREFly data dictionary contains calibrated image data, which is used in the subsequent custom cleaning, tracing, and extraction stages.

With the 2D spectrophotometric images calibrated, we further clean the images to remove bad pixels and cosmic rays. For each 2D image in the time series, we use the pixel quality flag maps to replace any pixels flagged with $\texttt{DO\_NOT\_USE}$ with the running median of the neighboring 11 pixels along the dispersion axis. Then, we flag and similarly replace any pixels whose variance across the time series rises above the local running median of the variance layer by a factor of $\geq$1.2. This addressed pixels whose poor reliability is not captured by the quality flags. We visually inspected the images to ensure that this step did not overcorrect. Next, we used the package $\texttt{lacosmic}$ to detect and replace pixels affected by cosmic rays in individual frames, using a contrast value of 10 and a detection threshold of 100. Lastly, we ran a final temporal cosmic ray cleaning step to detect and correct 4-$\sigma$ anomalies relative to the temporal median images. Finally, with the images cleaned of all cosmic rays and bad pixels, we defined a generously wide PSF mask, which demarcate the illuminated and un-illuminated detector regions.  This mask completely encloses the PSF and its faint wings. We performed one last background subtraction and 1/$f$ median destriping, and saved the final cleaned 2D images.

\subsection{Extraction of Reference Spectra}
To clean the 1D spectra from the images, we used the original $\texttt{AssignWcsStep}$, and replaced the $\texttt{datamodels}$ layer with our thoroughly cleaned 2D images. This was done in order to preserve the WCS metadata while operating on the cleaned image data. Then, we reran the following JWST spectroscopic calibration steps on the $\texttt{AssignWcsStep}$ object: $\texttt{Extract2dStep}$, $\texttt{SourceTypeStep}$, $\texttt{FlatFieldStep}$, and $\texttt{PhotomStep}$. The last step applies the flux calibration using the appropriate CRDS context files. Next, we applied another iteration of the aforementioned bad pixel and cosmic ray cleaning, and determined the y-center of the spectral trace at each cross-dispersion column. We fitted this profile with a third-order polynomial, and saved it as the trace. Then, we summed the fluxes and variances within a box with 5 pixel full-width. Finally, we remove any remaining extreme 4-$\sigma$ flux outliers, and stored the calibrated fluxes, wavelengths, and uncertainties in FITS files that include each dither.

Recent calibration work reports that the latest reference-file release reaches $2\%$ absolute flux accuracy for NIRSpec fixed-slit modes, with repeatable stability better than 0.5$\%$ with the gratings \citep{Zeidler2025}. Given that our measured systematic stability is closely consistent with this work, and also that it is significantly smaller than the reported $2\%$ absolute flux accuracy, it is safe to say that the absolute precision of our reference spectra is limited by the flux calibration of the observatory and the CALSPEC standard star network \citep{Gordon2022, STScI2024JWSTAbscal, STScI2026CALSPEC, Proffitt2025}.  

\end{document}